\documentclass[11pt]{article}
\usepackage[margin=1in]{geometry}
\usepackage{fullpage,amsmath,amssymb,bm,url,mathrsfs}
\newif\ifPortableAlgorithms
\IfFileExists{algorithm2e.sty}{\usepackage[ruled,linesnumbered]{algorithm2e}}{\PortableAlgorithmstrue}
\ifPortableAlgorithms
  \usepackage{float}
  \floatstyle{ruled}
  \newfloat{algorithm}{tbp}{loa}
  \floatname{algorithm}{Algorithm}
  \newcommand{\SetKwInput}[2]{%
    \expandafter\newcommand\csname #1\endcsname[1]{\par\noindent\textbf{#2:} ##1\par\smallskip}}
  \newcommand{\For}[2]{\par\noindent\textbf{for }#1\textbf{ do}\par
    \begin{list}{}{\setlength{\leftmargin}{1em}\setlength{\topsep}{2pt}\setlength{\parsep}{2pt}}\item[]#2\end{list}}
\fi

\usepackage{amsthm}
\usepackage{hyperref}
\usepackage{makecell}
\usepackage{comment}
\IfFileExists{soul.sty}{\usepackage{soul}}{} 
\usepackage{graphics,graphicx}
\usepackage{pdfpages}
\usepackage{subcaption,caption,cleveref}
\hypersetup{hidelinks}
\usepackage{booktabs}
\usepackage{placeins}
\usepackage{multirow}
\usepackage{multicol}
\usepackage{natbib}

\newcommand{\Base}{\textsf{Base}}
\newcommand{\Bias}{\textsf{Bias}}
\newcommand{\SE}{\textsf{SE}}
\newcommand{\Nuis}{\textsf{Nuis}}
\newcommand{\Main}{\textsf{Main}}
\IfFileExists{dsfont.sty}{\usepackage{dsfont}}{} 
\IfFileExists{bbm.sty}{\usepackage{bbm}}{} 
\usepackage{enumitem}
\usepackage{blkarray}
\usepackage{amsfonts}
\IfFileExists{accents.sty}{\usepackage{accents}}{} 

\def\frakP{{\mathfrak P}}

\def\calB{{\mathcal B}}

\def\calE{{\mathcal E}}

\def\calG{{\mathcal G}}

\def\calI{{\mathcal I}}
\def\calJ{{\mathcal J}}

\def\calO{{\mathcal O}}

\def\calQ{{\mathcal Q}}

\def\EE{{\mathbb E}}

\def\II{{\mathbb I}}

\def\PP{{\mathbb P}}

\def\RR{{\mathbb R}}

\def\a{{\boldsymbol a}}
\def\b{{\boldsymbol b}}

\def\d{{\boldsymbol d}}
\def\e{{\boldsymbol e}}
\def\f{{\boldsymbol f}}
\def\g{{\boldsymbol g}}
\def\h{{\boldsymbol h}}

\def\q{{\boldsymbol q}}
\def\r{{\boldsymbol r}}
\def\s{{\boldsymbol s}}

\def\u{{\boldsymbol u}}
\def\v{{\boldsymbol v}}
\def\w{{\boldsymbol w}}
\def\x{{\boldsymbol x}}
\def\y{{\boldsymbol y}}
\def\z{{\boldsymbol z}}
\def\bmu{{\boldsymbol \mu}}

\DeclareMathOperator*{\argmax}{arg\,max}
\DeclareMathOperator*{\argmin}{arg\,min}
\DeclareMathOperator{\diag}{diag}
\DeclareMathOperator{\Cov}{Cov}

\def\bs{\boldsymbol{s}}

\def\calB{{\cal B}}

\def\calE{{\cal E}} 
 
\def\calG{{\cal G}} 
 
\def\calI{{\cal I}} 
\def\calJ{{\cal J}}

\def\calO{{\cal O}} 
 
\def\calQ{{\cal Q}}

\def\bzero{\bfm 0}

\newcommand{\bfm}[1]{\ensuremath{\boldsymbol{#1}}}

 \def\bA{\bfm A}
 \def\bB{\bfm B} 
\def\bc{\bfm c} \def\bC{\bfm C} 
\def\bd{\bfm d} \def\bD{\bfm D} 
\def\be{\bfm e} \def\bE{\bfm E} \def\EE{\mathbb{E}}
 \def\bF{\bfm F} 
 \def\bG{\bfm G} 
 \def\bH{\bfm H} 
 \def\bI{\bfm I} \def\II{\mathbb{I}}
  
 \def\bK{\bfm K} 
 \def\bL{\bfm L} 
 \def\bM{\bfm M}

 \def\bP{\bfm P} \def\PP{\mathbb{P}}
 \def\bQ{\bfm Q} 
 \def\bR{\bfm R} \def\RR{\mathbb{R}}
\def\bs{\bfm s} \def\bS{\bfm S} 
 \def\bT{\bfm T} 
\def\bu{\bfm u} \def\bU{\bfm U} 
\def\bv{\bfm v} \def\bV{\bfm V} 
 \def\bW{\bfm W} 
\def\bx{\bfm x} \def\bX{\bfm X} 
\def\by{\bfm y} \def\bY{\bfm Y} 
\def\bz{\bfm z} \def\bZ{\bfm Z} 

\def\btheta{\bfm \theta}

\def\bSigma{\bfm \Sigma}

\def\bLambda{\bfm \Lambda}

\def\bdelta{\bfm \delta}
\def\bxi{\bfm \xi}

\def\meta{\boldsymbol{\eta}}

\def\hat{\widehat}
\def\wt{\widetilde}

\newcommand\inp[2]{\left\langle #1, #2 \right\rangle}

\newcommand\fro[1]{\left\| #1 \right\|_{\rm F}}
\newcommand\op[1]{\left\|#1\right\|}
\newcommand\bop[1]{\big\|#1\big \|}
\newcommand\infn[1]{\left\|#1\right\|_{2,\infty}}

\newcommand{\norm}[1]{\left\|#1\right\|}
\newcommand{\suppnorm}[1]{\left\|#1\right\|_{2,\infty}}
\DeclareMathOperator{\tr}{\textsf{Tr}}

\newcommand\brac[1]{\left(#1\right)}
\newcommand\bbrac[1]{\big(#1\big)}
\newcommand\ebrac[1]{\left\{#1\right\}}
\newcommand\sqbrac[1]{\left[#1\right]}
\newcommand\ab[1]{\left|#1\right|}

\SetKwInput{KwData}{Input}
\SetKwInput{KwResult}{Output}

\newtheorem{theorem}{Theorem}
\newtheorem{definition}{Definition}
\newtheorem{proposition}{Proposition}
\newtheorem{remark}{Remark}

\newtheorem{assumption}{Assumption}
\newtheorem{lemma}{Lemma}
\newtheorem{claim}{Claim}
\newtheorem{corollary}{Corollary}

\newtheorem{exmp}{Example}[section]
\theoremstyle{remark}
\crefname{assumption}{assumption}{assumptions}
\Crefname{assumption}{Assumption}{Assumptions}

\newcommand{\E}{\mathbb{E}}

\def\spacingset#1{\renewcommand{\baselinestretch}{#1}\small\normalsize}
\spacingset{1}
\newif\ifexactpdfrebuild
\exactpdfrebuildfalse

\begin{document}

\title{Adaptive Transfer Learning for Generalized Latent Factor Models}
\author{Yuqi Gu\thanks{Department of Statistics and Data Science Institute, Columbia University. Email: \texttt{yuqi.gu@columbia.edu}.}
  \and Zhongyuan Lyu\thanks{The University of Sydney Business School. Email: \texttt{zhongyuan.lyu@sydney.edu.au}.}
  \and Kaizheng Wang\thanks{Department of IEOR and Data Science Institute, Columbia University. Email: \texttt{kaizheng.wang@columbia.edu}.}}
\date{}
\maketitle
\begingroup
\renewcommand{\thefootnote}{}
\footnotetext[0]{Author names are sorted alphabetically.}
\endgroup

\begin{abstract}
Auxiliary measurements on the same units can substantially improve latent factor estimation, but their usefulness depends on the unknown degree of similarity between the underlying latent structures. Complete pooling can introduce substantial bias when the latent factors differ, whereas separate estimation may sacrifice valuable information. We develop an adaptive transfer learning framework for generalized latent factor models, allowing the target and source views to differ in observation dimensions, loading structures, distribution families, and signal strengths. A row-wise fusion penalty on paired latent factors induces a regularization path from target-only estimation to complete pooling. We develop a bootstrap-calibrated Goldenshluger–Lepski procedure to select the pooling strength by balancing transfer bias against variance reduction, including a score bootstrap based on local quadratic approximations for non-Gaussian likelihoods. We establish nonasymptotic oracle inequalities that explicitly account for loading estimation error and characterize the interplay between factor discrepancy and relative signal strengths. Under suitable conditions, the adaptive estimator attains the complete-pooling rate when the latent factors coincide, even when the source dimension far exceeds the target dimension, while preserving the target-only convergence rate under factor discrepancy. Simulation studies and applications to large language model ability estimation and macroeconomic data imputation demonstrate the benefits of adaptive information borrowing.
\end{abstract}%

\spacingset{1.1}
\emergencystretch=3em

\section{Introduction}

Factor models provide a parsimonious representation of high-dimensional data through a small number of unobserved factors. They are standard tools in econometrics, psychometrics, genomics and other fields in which many noisy measurements are collected on the same set of units. In the classical approximate factor model, the observations are continuous and the latent factors are commonly estimated by principal components or likelihood-based procedures. A substantial theory has been developed for factor estimation, factor-number selection, forecasting and covariance estimation in this setting; see \citet{bai2002determining, stock2002forecasting, bai2003inferential, bai2012statistical, fan2013large, fan2016projected,fan2024can, lyu2025large}, among others. Many modern data sets, however, contain binary responses, counts and other non-Gaussian measurements. Generalized latent factor models and generalized low-rank models extend the factor-model idea by linking latent low-dimensional structure to the natural parameters of an exponential-family model \citep{collins2001generalization, udell2016generalized, liu2018epca}. Recent work has begun to develop statistical guarantees for estimation and factor-number selection in such models \citep{wang2022maximum, chen2022determining}.

In many applications, a target high-dimensional data matrix is accompanied by an auxiliary source view measured on the same units. The source view may be collected with a different technology, have a different dimension, follow a different response model, or exhibit a different signal strength. It can be useful because it may contain information about the low-dimensional structure of the target view. At the same time, the source view is rarely an exact replica of the target: it may have its own view-specific variation, and its degree of alignment with the target is unknown. Complete pooling can therefore introduce bias, whereas target-only estimation may discard useful auxiliary information. The statistical question is how to borrow from the source view without knowing the amount of alignment a priori.

\paragraph{Our contributions}
We make {two }main contributions.
\begin{itemize}[leftmargin=*]

%
\item \textbf{{Transfer learning }methodology.}
We develop a transfer learning framework for generalized latent factor models (TL-GFM), with the goal of estimating target factors that may be imperfectly aligned with the source factors. The target and source data may have different dimensions, loading spaces and distribution families.
We propose a penalized likelihood estimator that traces a path from target-only estimation to complete pooling, with the penalty parameter serving as the {pooling }strength. We further develop a data-driven procedure for choosing {the penalty parameter} by optimizing an estimated bias-variance tradeoff.


\item \textbf{Theory.}
We establish nonasymptotic guarantees for both fixed and adaptively chosen {penalty parameters}. The analysis proceeds through a sequence of oracle and ideal estimators that separates baseline stochastic error, transfer bias, residual {stochastic} error and nuisance parameters estimation error. The main technical difficulties come from the absence of a closed-form estimator, and we address them using local analysis based on the thresholding structure of the $\ell_2$ fusion penalty, stability bounds for the associated optimization problems, and local quadratic and bootstrap approximations. {These tools make it possible to analyze transfer under nonlinear likelihoods with latent factors in both views.}
\end{itemize}

\paragraph{Related work}
We briefly discuss the connections of our work and the current literature.
\begin{itemize}[leftmargin=*]
\item \textbf{Factor models and generalized {latent }factor models.} Our work uses the single-view factor-model literature as a baseline for loading estimation. {For linear panels, \citet{bai2002determining} study factor-number selection, \citet{stock2002forecasting} use estimated factors for forecasting, and \citet{bai2003inferential} and \citet{bai2012statistical} develop inference for factors and loadings. Other work uses factors for covariance estimation \citep{fan2013large}, uses projected or weighted PCA for factor estimation \citep{fan2016projected,lyu2025large}, and studies inference for weak factors \citep{fan2024can}. For non-Gaussian panels, exponential-family PCA and generalized low-rank models accommodate different response distributions \citep{collins2001generalization,udell2016generalized,liu2018epca}. In generalized factor models, \citet{wang2022maximum} studies likelihood-based estimation and inference, and \citet{chen2022determining} study factor-number selection.}

\item \textbf{Transfer learning and unsupervised transfer.}
Our work is also related to statistical transfer learning, where source data are used to improve target inference while controlling negative transfer \citep{pan2010survey}. Existing statistical theory has mainly focused on supervised settings, including nonparametric classification \citep{cai2021transfer, reeve2021adaptive}, high-dimensional linear regression \citep{li2022transfer}, and high-dimensional generalized linear models \citep{tian2023transfer, li2024estimation}. In these problems, the transferred object is usually an observed prediction rule or a regression parameter. Here the target is a matrix of unobserved factors, and the source--target discrepancy is a row-wise latent discrepancy between paired factors. Relevant unsupervised exceptions include \citet{tian2022robust} and \citet{duan2024target}, who study transfer learning specialized to Gaussian mixture models and linear factor models, respectively. Closest in adaptive spirit is \citet{gu2024adaptive}, which calibrates transfer for clustering through a data-driven bias--variance tradeoff. That work targets discrete latent labels under a Gaussian mixture model and uses an explicit piecewise estimator to analyze misclustering error. %
{Our setting concerns continuous target factors and allows {for} different likelihoods across views. The isotropic Gaussian example in Section~\ref{sec:warmup} has an explicit solution, but general loading geometries and nonquadratic losses require a different analysis.}

\item \textbf{Integrative and multi-view analysis.}
Our work connects to integrative and multi-view analysis. Existing methods, such as integrative clustering, joint-and-individual variation decomposition, multi-study factor analysis and probabilistic multi-omics factor analysis are designed to recover shared and view-specific structure across multiple data types \citep{shen2009integrative, lock2013jive, devito2019multi, argelaguet2018multi, argelaguet2020mofa+}. These methods are natural when the scientific goal is joint dimension reduction, clustering, or decomposition of multi-view variation. Our goal is target-specific factor estimation under an unknown degree of source--target alignment. We do not require an exact decomposition into shared and individual components. Instead, the source is used as an auxiliary view whose reliability is calibrated for estimation of the target factors.
\end{itemize}

{%
\paragraph{Notation}
For an integer $m\ge1$, write $[m]=\{1,\ldots,m\}$. For a finite index set $\calJ$, $|\calJ|$ denotes its cardinality and $\bA_{\calJ}$ denotes the submatrix of $\bA$ formed by the rows indexed by $\calJ$. For scalars $a,b$, write $a\wedge b=\min\{a,b\}$, $a\vee b=\max\{a,b\}$, and $a_+=\max\{a,0\}$. For vectors, $\op{\x}$ denotes the Euclidean norm and $\inp{\x}{\y}=\x^\top\y$ the inner product. For a matrix $\bA=(a_{ij})$, $\op{\bA}$ and $\fro{\bA}$ denote the spectral and Frobenius norms, respectively, and $\infn{\bA}=\max_i(\sum_j a_{ij}^2)^{1/2}$ is the maximum Euclidean norm of its rows. We write $\bI_r$ for the $r\times r$ identity matrix, $\mathbb O_{m,r}$ for the set of $m\times r$ matrices with orthonormal columns, and $\mathbb O(r)=\mathbb O_{r,r}$. For a random variable $Z$, $\|Z\|_{\psi_1}$ denotes its sub-exponential norm.

Throughout the paper, $c,C>0$ denote constants that may vary from line to line. Unless stated otherwise, they may depend on fixed constants in the assumptions and theorem statements, but not on the sample size, dimensions, rank, or factor strengths. For nonnegative $a,b$, $a\lesssim b$ (equivalently, $b\gtrsim a$) means $a\le Cb$, and $a\asymp b$ means $cb\le a\le Cb$.%
}

\paragraph{Organization} {The rest of the paper is organized as follows.  Section~\ref{sec:warmup} develops the method in a Gaussian model with known loadings. Section~\ref{sec:model} introduces the general model and transfer estimator. Section~\ref{sec:fixedgamma} brings together bounds at a fixed pooling strength, adaptive calibration and a concrete loading initializer. Sections~\ref{sec:numerical} and~\ref{sec:real-data} report simulations and data analyses, and Section~\ref{sec:discussion} discusses limitations and extensions. The Supplementary Material contains the proof roadmap, computational and initialization details, additional empirical information and all proofs.}

{%
\section{A Gaussian warmup with known loadings}\label{sec:warmup}
We start by considering a Gaussian model where the loadings are known and have equal strength. 
{For each $i\in[n]$, we observe a target vector $\x_{0,i}\in\RR^{d_0}$ and a source vector $\x_{1,i}\in\RR^{d_1}$. For $k\in\{0,1\}$, suppose}
\begin{equation}\label{eq:warmup-model}
\x_{k,i}=\bB_k^\star\f_{k,i}^\star+\e_{k,i},
\qquad
\bB_k^{\star\top}\bB_k^\star=\lambda_k\bI_r,
\qquad
\e_{k,i}\sim N_{d_k}(\bzero,\bI_{d_k}),
\end{equation}
where the noises are independent across rows and views,
$\bB_k^\star\in\RR^{d_k\times r}$ is known, and
$\lambda_k>0$. {We treat $\f_{k,i}^\star\in\RR^r$ as fixed unknown factors in common coordinates across views.} The loading directions have equal strength within each
view, while $\lambda_0$ and $\lambda_1$ may differ.
{Write $\bF_k^\star=(\f_{k,1}^\star,\ldots,\f_{k,n}^\star)^\top\in\RR^{n\times r}$.
Our goal is to estimate the target factors $\bF_0^\star$ from the paired observations
$(\x_{0,i},\x_{1,i})_{i=1}^n$.}
Projecting onto the known loading directions gives
\[
\z_{k,i}
:=\lambda_k^{-1}\bB_k^{\star\top}\x_{k,i}
=\f_{k,i}^\star+\boldsymbol\xi_{k,i},
\qquad
\boldsymbol\xi_{k,i}\sim
N_r(\bzero,\lambda_k^{-1}\bI_r).
\]

\paragraph{From separate estimation to pooling.}
For each $i\in[n]$, using $\z_{0,i}$ alone gives a
\emph{target-only} estimate of $\f_{0,i}^\star$.
On the other hand, \emph{complete pooling} uses a single
factor vector $\f$ to fit both $\z_{0,i}$ and $\z_{1,i}$.
When $\f_{0,i}^\star$ and $\f_{1,i}^\star$ are close,
pooling can improve upon target-only estimation by combining
information from the two views, but it may introduce substantial
bias when the factors differ considerably.

To allow {for} partial borrowing, we estimate $\f_0$ and $\f_1$
jointly by combining the two Gaussian likelihoods with a
penalty on $\|\f_0-\f_1\|$. Varying the pooling strength $\gamma$
interpolates between target-only estimation and complete
pooling. Specifically, for each row $i$ and $\gamma\ge0$, define
\begin{equation}\label{eq:warmup-objective}
\frac{\lambda_0}{2}\|\f_0-\z_{0,i}\|^2
+\frac{\lambda_1}{2}\|\f_1-\z_{1,i}\|^2
+\gamma\|\f_0-\f_1\|.
\end{equation}
In \eqref{eq:warmup-objective}, a larger $\gamma$ encourages the two factors to be close while a smaller $\gamma$ allows them to differ.
The unique minimizer is
\begin{equation}\label{eq:warmup-solution}
\begin{aligned}
\hat\f_{0,i}^{\gamma}
&=\z_{0,i}
-\min\left\{\frac{\gamma}{\lambda_0\|\z_{0,i}-\z_{1,i}\|},
\frac{\lambda_1}{\lambda_0+\lambda_1}\right\}
(\z_{0,i}-\z_{1,i}),\\
\hat\f_{1,i}^{\gamma}
&=\z_{1,i}
+\min\left\{\frac{\gamma}{\lambda_1\|\z_{0,i}-\z_{1,i}\|},
\frac{\lambda_0}{\lambda_0+\lambda_1}\right\}
(\z_{0,i}-\z_{1,i}).
\end{aligned}
\end{equation}
At $\gamma=0$, the two estimates are simply $\z_{0,i}$ and $\z_{1,i}$. As $\gamma$ increases, they move toward each other and coincide at the complete-pooling estimate
$(\lambda_0\z_{0,i}+\lambda_1\z_{1,i})/(\lambda_0+\lambda_1)$
once
$\gamma\ge\|\z_{0,i}-\z_{1,i}\|/(\lambda_0^{-1}+\lambda_1^{-1})$.
Note that rows with closer separate estimates reach complete pooling at smaller values of $\gamma$ though the same $\gamma$ is used for all rows.

To see how $\gamma$ affects the target risk, first suppose that $\f_{0,i}^\star=\f_{1,i}^\star$. The mean squared error along the transfer path is
\begin{equation}\label{eq:warmup-exact-risk}
\begin{aligned}
\EE\|\hat\f_{0,i}^{\gamma}-\f_{0,i}^\star\|^2
&=\frac{r}{\lambda_0+\lambda_1}
+\left(\frac{\lambda_1}{\lambda_0+\lambda_1}\right)^2
\EE\left[\left(
\|\boldsymbol\xi_{0,i}-\boldsymbol\xi_{1,i}\|
-\gamma(\lambda_0^{-1}+\lambda_1^{-1})
\right)_+^2\right].
\end{aligned}
\end{equation}
In this case, increasing $\gamma$ reduces the MSE from $r/\lambda_0$ to $r/(\lambda_0+\lambda_1)$. However, pooling also introduces bias when there is a discrepancy between the factors $\f_{0,i}^\star$ and $\f_{1,i}^\star$. The risks at $\gamma=0$ and $\gamma=\infty$, for any target and source factors, are
\begin{equation}\label{eq:warmup-endpoint-risk}
\begin{aligned}
\EE\|\hat\f_{0,i}^{0}-\f_{0,i}^\star\|^2=\frac{r}{\lambda_0},\qquad \EE\|\hat\f_{0,i}^{\infty}-\f_{0,i}^\star\|^2
=\frac{r}{\lambda_0+\lambda_1}
+\left(\frac{\lambda_1}{\lambda_0+\lambda_1}\right)^2
\|\f_{0,i}^\star-\f_{1,i}^\star\|^2.
\end{aligned}
\end{equation}
These risks suggest using a larger $\gamma$ when the source--target discrepancy is small relative to the noise level. When the discrepancy is large, the bias from pooling can outweigh its variance reduction, so a smaller $\gamma$ may be preferable. Figure~\ref{fig:warmup-pooling-intuition} illustrates this tradeoff.

\begin{figure}[!tbp]
\centering
\includegraphics[width=\textwidth]{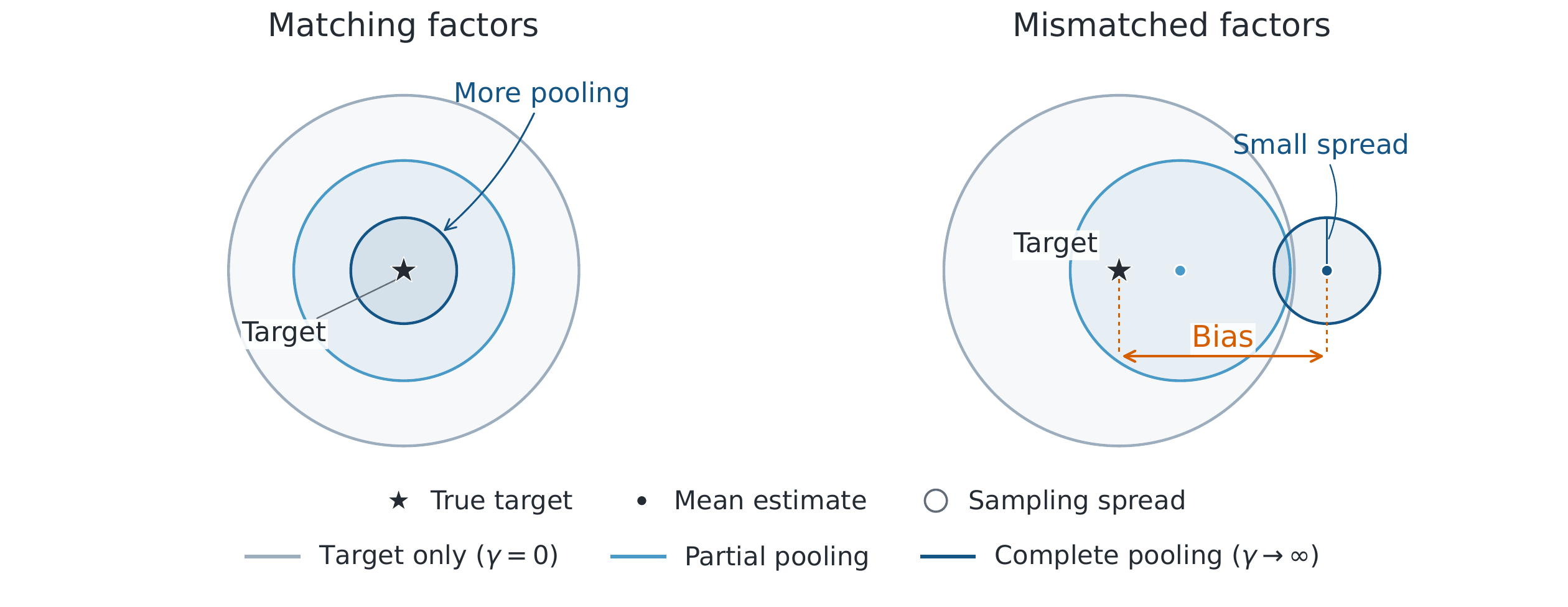}
\caption{\textbf{Pooling and the bias--variance tradeoff.}
Circles indicate sampling spread around mean target estimates, and stars mark the true target. When the factors agree, pooling reduces spread without moving the center. When they differ, stronger pooling can move the center away from the target despite reducing spread.}
\label{fig:warmup-pooling-intuition}
\end{figure}

\paragraph{Choosing the pooling strength.}
The main difficulty in {applying} \eqref{eq:warmup-objective} is choosing $\gamma$, since the source--target discrepancy is unknown. To address this, we consider a finite  grid $\calG\subset[0,\infty]$. For each $\gamma\in\calG$, we compute the target estimates in \eqref{eq:warmup-solution} and stack them as rows of $\hat\bF_0^\gamma$. We then compare $\hat\bF_0^\gamma$ with estimates at smaller values $\gamma'<\gamma$. The change caused by the additional pooling is measured by the root mean squared difference across rows,
\[
\frac{\|\hat\bF_0^\gamma-\hat\bF_0^{\gamma'}\|_{\rm F}}{\sqrt n},
\qquad \gamma'\in\calG,\quad\gamma'<\gamma.
\]
When $\bF_0^\star=\bF_1^\star$, differences between estimates at different values of $\gamma$ arise solely from noise. {For any $\alpha\in(0,1)$, on a single event of probability at least $1-\alpha$,}
\begin{equation}\label{eq:warmup-noise-comparison}
\frac{\|\hat\bF_0^\gamma-\hat\bF_0^{\gamma'}\|_{\rm F}}{\sqrt n}
\le \SE(\gamma')
\qquad{\text{simultaneously for all }}0\le\gamma'<\gamma\le\infty,
\end{equation}
where the stochastic error (SE) proxy is given by
\begin{equation}\label{eq:warmup-se}
\SE(\gamma):=\frac{1}{\lambda_0}
\left[
\sqrt{\frac{\lambda_0\lambda_1}{\lambda_0+\lambda_1}}
\left(\sqrt r+\sqrt{2\log(2n/\alpha)}\right)-\gamma
\right]_+,
\qquad \SE(\infty)=0.
\end{equation}
We use $\SE(\gamma')$ as the noise threshold when comparing $\hat\bF_0^\gamma$ with $\hat\bF_0^{\gamma'}$ for $\gamma'<\gamma$. Although the source and target factors may differ in general, \eqref{eq:warmup-noise-comparison} helps determine whether an observed change can be explained by noise alone. A difference larger than the noise threshold suggests that the additional pooling introduces transfer bias.   For each $\gamma$, we subtract this threshold from each comparison with $\gamma'<\gamma$ and retain the largest positive excess as the bias proxy,

\begin{figure}[!tbp]
\centering
\includegraphics[width=\textwidth]{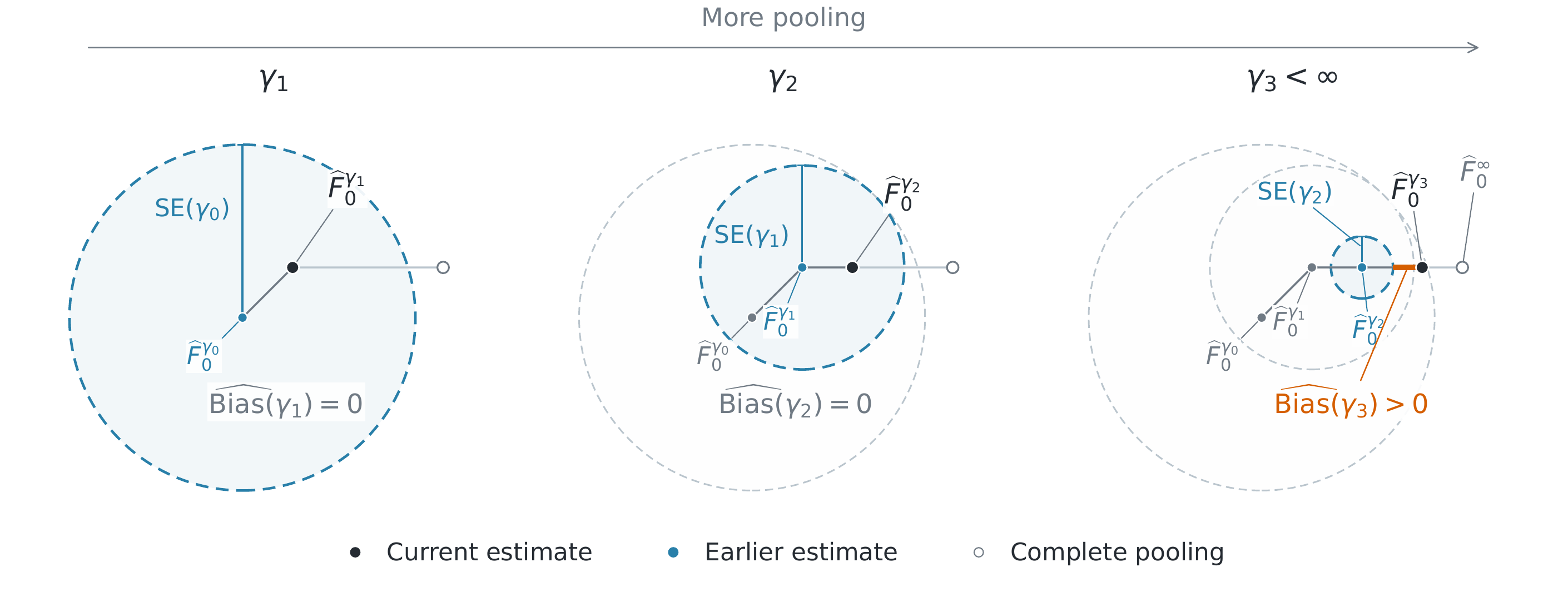}
\caption{\textbf{Comparisons as pooling increases.}
All panels use the same data and scale, with $\gamma_0=0<\gamma_1<\gamma_2<\gamma_3<\infty$. Dashed circles are centered at earlier estimates with radii $\SE(\gamma')$, measured in $\|\cdot\|_{\rm F}/\sqrt n$; blue highlights the newly added circle. The first two candidates lie inside all earlier circles. At $\gamma_3$, the estimate leaves the smallest circle before reaching complete pooling; the orange segment gives the largest excess, $\widehat{\Bias}(\gamma_3)$.}
\label{fig:warmup-gamma-path}
\end{figure}

\begin{equation}\label{eq:warmup-bias-score}
\widehat{\Bias}(\gamma):=
\max_{\gamma'\in\calG,\,\gamma'<\gamma}
\left[
\frac{\|\hat\bF_0^\gamma-\hat\bF_0^{\gamma'}\|_{\rm F}}{\sqrt n}
-\SE(\gamma')
\right]_+.
\end{equation}
We then choose $\gamma$ by minimizing
\begin{equation}\label{eq:warmup-selection}
\hat\gamma\in\argmin_{\gamma\in\calG}
\{\widehat{\Bias}(\gamma)+\SE(\gamma)\}.
\end{equation}
 The final target estimate is given by $\hat\bF_0^{\hat\gamma}$.  Since $\SE(\gamma)$ is non-increasing, it favors stronger pooling, while the bias proxy penalizes changes that exceed the noise thresholds. Figure~\ref{fig:warmup-gamma-path} shows how the comparisons change as $\gamma$ increases, and Algorithm~\ref{alg:warmup} summarizes the procedure.

\begin{algorithm}[t]
\caption{Adaptive transfer in the Gaussian warmup}\label{alg:warmup}
\KwData{Separate estimates $\z_{k,i}$, precisions $\lambda_k$, error probability $\alpha$, and a finite deterministic grid $\calG\subset[0,\infty]$ containing $0$}
For each $\gamma\in\calG$ and $i\in[n]$, compute $\hat\f_{0,i}^{\gamma}$ from \eqref{eq:warmup-solution} and stack the rows into $\hat\bF_0^\gamma$. Use the complete-pooling value when $\z_{0,i}=\z_{1,i}$ or $\gamma=\infty$.\\
For each $\gamma\in\calG$, compute $\SE(\gamma)$ from \eqref{eq:warmup-se} and $\widehat{\Bias}(\gamma)$ from \eqref{eq:warmup-bias-score}.\\
Select $\hat\gamma$ using \eqref{eq:warmup-selection}.\\
{\KwResult{The target estimate $\hat\bF_0^{\hat\gamma}$}}
\end{algorithm}

The following result states the tradeoff and justifies the comparison rule.
\begin{theorem}[Known-loading Gaussian guarantee]\label{thm:warmup}
Under \eqref{eq:warmup-model}, with probability at least $1-\alpha$,
\begin{equation}\label{eq:warmup-fixed-bound}
\frac{\|\hat\bF_0^\gamma-\bF_0^\star\|_{\rm F}}{\sqrt n}
\le \Base+\Bias(\gamma)+\SE(\gamma)
\quad\text{for every }\gamma\in[0,\infty],
\end{equation}
where $\Base$ and $\Bias(\gamma)$ are defined by
\[
\begin{aligned}
\Base
&:=\frac{\sqrt r+\sqrt{2\log(2/\alpha)/n}}{\sqrt{\lambda_0+\lambda_1}},\\
\Bias(\gamma)
&:=\min\left\{
\frac{\lambda_1}{\lambda_0+\lambda_1}
\frac{\|\bF_0^\star-\bF_1^\star\|_{\rm F}}{\sqrt n},
\frac{2\gamma}{\lambda_0}\right\},
\end{aligned}
\]
and
$\Bias(\infty):={\lambda_1}\brac{\lambda_0+\lambda_1}^{-1}
{\|\bF_0^\star-\bF_1^\star\|_{\rm F}}/{\sqrt n}$.
The output of Algorithm~\ref{alg:warmup} satisfies
\begin{equation}\label{eq:warmup-adaptive-bound}
\frac{\|\hat\bF_0^{\hat\gamma}-\bF_0^\star\|_{\rm F}}{\sqrt n}
\le \Base+3\min_{\gamma\in\calG}
\{\Bias(\gamma)+\SE(\gamma)\}.
\end{equation}
If the grid also contains
$\sqrt{\lambda_0\lambda_1/(\lambda_0+\lambda_1)}
(\sqrt r+\sqrt{2\log(2n/\alpha)})$ or $\infty$, then
\begin{equation}\label{eq:warmup-adaptive-simple}
\frac{\|\hat\bF_0^{\hat\gamma}-\bF_0^\star\|_{\rm F}}{\sqrt n}
\le \Base+3\min\Bigg\{
\frac{\lambda_1}{\lambda_0+\lambda_1}
\frac{\|\bF_0^\star-\bF_1^\star\|_{\rm F}}{\sqrt n},\sqrt{\frac{\lambda_1}{\lambda_0(\lambda_0+\lambda_1)}}
\left(\sqrt r+\sqrt{2\log(2n/\alpha)}\right)
\Bigg\}.
\end{equation}
\end{theorem}

In \eqref{eq:warmup-fixed-bound}, $\Base$ bounds the estimation error under complete pooling when the source and target factors are equal. The terms $\Bias(\gamma)$ and $\SE(\gamma)$ account for transfer bias and the additional stochastic error at pooling strength $\gamma$, respectively. The oracle inequality \eqref{eq:warmup-adaptive-bound} shows that the data-driven choice of $\gamma$ attains the best bound over $\calG$, up to a constant factor, without knowing the source--target discrepancy. In \eqref{eq:warmup-adaptive-simple}, the term added to $\Base$ is small when the factors are close{, and it is} bounded by a noise term when their discrepancy is large. The proof, including the derivations of \eqref{eq:warmup-solution} and \eqref{eq:warmup-exact-risk}, is given in \Cref{app:warmup-proof}.

}%
\section{Model and transfer estimator}\label{sec:model}
{We now consider generalized latent factor models, where the transfer estimator generally has no closed form and the loading matrices must be estimated from the data. We specify the model and define the transfer estimator using the same fusion penalty as in the Gaussian example.}
\subsection{Generalized {latent }factor model}
Suppose we observe a target matrix $\bX_0\in\RR^{n\times d_0}$ and a source matrix $\bX_1\in\RR^{n\times d_1}$ on the same $n$ units. For each view $k\in\{0,1\}$ and each unit $i\in[n]$, let $\f_{k,i}^\star\in\RR^r$ denote the latent factor, and $\bB_k^\star=(\b_{k,1}^\star,\ldots,\b_{k,d_k}^\star)^\top\in\RR^{d_k\times r}$ denote the loading matrix. Conditional on $\f_{k,i}^\star$, the coordinates of $\x_{k,i}\in\RR^{d_k}$ follow an exponential-family model with natural parameter $\bB_k^\star\f_{k,i}^\star$ {and cumulant function $\psi_k$ common to all coordinates within view $k$. The density or mass function is}
\begin{align*}
p^\star_{k,ij}\brac{x\mid m}
:=
\exp\ebrac{ \sqbrac{x m-{\psi_k(m)}} / \phi_{k,j}
	-c_{k,j}(x,\phi_{k,j})},
\qquad i\in[n],\ j\in[d_k],\ k\in\{0,1\}.
\end{align*}
We write $M_{k,ij}^\star:=\f_{k,i}^{\star\top}\b_{k,j}^{\star}$ for the true natural parameter. Standard calculations give
\[
\EE X_{k,ij}={\psi_k'}\bbrac{\f_{k,i}^{\star\top}\b_{k,j}^{\star}},
\qquad
\mathrm{Var}(X_{k,ij})=\phi_{k,j}{\psi_k''}\bbrac{\f_{k,i}^{\star\top}\b_{k,j}^{\star}}.
\]
Write $\bF_k^\star=(\f_{k,1}^\star,\ldots,\f_{k,n}^\star)^\top\in\RR^{n\times r}$, {and normalize the loading matrices by}
\begin{align}\label{eq:loading-iden}
\bB_k^{\star\top}\bB_k^\star=\bLambda_k^\star=\diag\brac{\lambda_{k,1}^\star,\ldots,\lambda_{k,r}^\star},
\qquad
\lambda_{k,1}^\star\ge \cdots\ge \lambda_{k,r}^\star>0.
\end{align}
{The factors and loadings enter through $\bF_k^\star\bB_k^{\star\top}$. For example, under the unit factor Gram normalization of \citet{bai2013principal}, distinct entries in \eqref{eq:loading-iden} fix the remaining orthogonal rotation up to column signs.} The smallest eigenvalue $\lambda_{k,r}^\star$ measures the effective factor strength of the $k$th view, and $\kappa_k:=\lambda_{k,1}^\star/\lambda_{k,r}^\star$ is its condition number. Throughout the paper, we consider a wide range of factor strengths where $\lambda_{k,r}^\star$ ranges from a slowly diverging sequence $\omega(1)$ to $O(d_k)$, which covers both weak and strong factor models.

Because a source--target factor discrepancy is not invariant to separate changes of latent coordinates, the factors and loadings are understood in a common scale and coordinate convention across the two views. Section~\ref{sec:init} gives a concrete normalization under which it is estimable.

Throughout the generalized {latent }factor model, the latent factor matrices
$(\bF_0^\star,\bF_1^\star)$ are treated as fixed unknown quantities instead of random ones for full generality. Moreover, conditional on $(\bF_0^\star,\bF_1^\star)$, the entries in the data matrices are mutually independent across rows, coordinates and views.

{Allowing the nuisance dispersion $\phi_{k,j}$ to vary across coordinates, we use the quasi log-likelihood}
\[
\ell_{k,i}(\f,\bB_k)
:=
\sum_{j=1}^{d_k}\Big\{\psi_k(\f^\top\b_{k,j})-X_{k,ij}\f^\top\b_{k,j}\Big\}.
\]

This formulation covers Gaussian and non-Gaussian responses, including several important cases for our purposes:
\begin{exmp}[Gaussian]
For Gaussian responses, $\psi(x)=x^2/2$, $\psi^\prime(x)=x$, and $\psi^{\prime\prime}(x)=1$.
\end{exmp}
\begin{exmp}[{Bernoulli}]
{For Bernoulli responses with a logit link, $\psi(x)=\log(1+e^x)$ and $\psi^\prime(x)=(1+e^{-x})^{-1}$.}
\end{exmp}
\begin{exmp}[Poisson]
Under the log link, $\psi(x)=e^x$, so $\psi^\prime(x)=\psi^{\prime\prime}(x)=e^x$.
\end{exmp}

\subsection{Transfer estimator for a fixed \texorpdfstring{$\gamma$}{gamma}}
Given loading estimates $(\hat\bB_0,\hat\bB_1)$, we define the transfer estimator by
\begin{align}\label{eq:GTL-estB}
(\hat\bF_0^\gamma,\hat\bF_1^\gamma)
\in
\argmin_{\bF_0,\bF_1\in\RR^{n\times r}}
\ebrac{
L_0(\bF_0,\hat\bB_0)+L_1(\bF_1,\hat\bB_1)+\gamma\sum_{i=1}^n\op{\f_{0,i}-\f_{1,i}}
},
\end{align}
where $\bF_k=(\f_{k,1},\ldots,\f_{k,n})^\top$ and $L_k(\bF_k,\bB_k):=\sum_{i=1}^n\ell_{k,i}(\f_{k,i},\bB_k)$.
The penalty $\sum_{i=1}^n\|\f_{0,i}-\f_{1,i}\|$ encourages paired target and source factors to agree, while still allowing genuine discrepancy.

This penalty is a row-wise latent-factor analogue of fusion regularization, which is commonly used to borrow strength across related parameters while allowing some differences to remain nonzero, as in the fused lasso, group lasso and related joint estimation procedures \citep{tibshirani2005fused,LPv11,danaher2014joint}. 
Our use is different in two respects. First, the fused objects are not observed regression coefficients or precision matrices, but latent factors whose loadings must be estimated, which makes the problem more challenging. Second, the two views may have different likelihoods and different loading spaces, so the {pooling }strength $\gamma$ controls statistical transfer rather than equality of two directly comparable parameter vectors.

Since the objective {can be decoupled }across rows,%
 \eqref{eq:GTL-estB} is equivalently computed from the row-wise problems
\begin{align}\label{eq:estB-def}
(\hat\f_{0,i}^{\gamma},\hat\f_{1,i}^{\gamma})
\in
\argmin_{\f_0,\f_1\in \RR^{r}}
\ebrac{
\ell_{0,i}(\f_0,\hat\bB_0)+\ell_{1,i}(\f_1,\hat\bB_1)+\gamma\op{\f_0-\f_1}
},
\qquad i\in[n].
\end{align}
The two endpoints have simple interpretations:
\[
\gamma=0 \quad \Longrightarrow \quad
\hat\f_{0,i}^{0}\in\argmin_{\f\in\RR^r}\ell_{0,i}(\f,\hat\bB_0),
\qquad
\gamma=\infty \quad \Longrightarrow \quad \hat\f_{0,i}^\infty=\hat\f_{1,i}^\infty.
\]
Here $\gamma=\infty$ denotes the constrained problem with $\f_0=\f_1$. Thus $\gamma$ indexes a continuous path from target-only estimation to complete-pooling. %
{Algorithm~\ref{alg:main} summarizes transfer estimation for a fixed $\gamma$. Given the estimated loadings, it solves \eqref{eq:estB-def} for each paired row and stacks the target estimates into $\hat\bF_0^\gamma$, extending the closed-form estimator in \eqref{eq:warmup-solution} from the Gaussian warmup to the general model. {A} proximal-gradient implementation for \eqref{eq:estB-def} is given in Appendix~\ref{sec:implement-PGD}.}

\begin{algorithm}[!ht]
\footnotesize
\caption{Transfer estimation for a fixed $\gamma$}\label{alg:main}
\KwData{Target data $\bX_0\in\RR^{n\times d_0}$, source data $\bX_1\in\RR^{n\times d_1}$, estimated loadings $(\hat\bB_0,\hat\bB_1)$, {pooling }strength $\gamma$, rank $r$}
\For{$i=1,\ldots,n$}{
Compute $(\hat\f_{0,i}^{\gamma},\hat\f_{1,i}^{\gamma})$ by solving \eqref{eq:estB-def}.
}
\KwResult{$\hat\bF_0^\gamma=(\hat\f_{0,1}^{\gamma},\ldots,\hat\f_{0,n}^{\gamma})^\top$}
\end{algorithm}

{%
\section{Statistical guarantees}\label{sec:fixedgamma}
In this section, we first derive an error bound for the target estimator in Algorithm~\ref{alg:main} at a fixed pooling strength $\gamma$, accounting explicitly for error in the estimated loadings. We then develop a comparison rule for selecting $\gamma$ and establish its guarantees for Gaussian and canonical exponential-family models. Finally, we derive an asymptotic error rate when the loadings are estimated by penalized quasi-likelihood.
}

\subsection{{Analysis at a fixed pooling strength}}\label{subsec:sample-splitting}

To facilitate the analysis, we {split }the row indices {into two disjoint sets }$\calI$ {and }$\calI_{\circ}$ such that $\calI\cup\calI_{\circ}=[n]$ {and }$\calI\cap\calI_{\circ}=\varnothing$.
{Using $(\bX_{0,\calI_\circ},\bX_{1,\calI_\circ})$, we obtain the loading estimates $(\hat\bB_0,\hat\bB_1)$. We then solve \eqref{eq:estB-def} for each row in $\calI$, with these estimated loadings and a fixed pooling strength $\gamma$. Independence across rows allows us to analyze the resulting factor estimates conditional on $(\hat\bB_0,\hat\bB_1)$.}

{To quantify loading-estimation error, we assume that the estimated loadings satisfy the same normalization conditions as the true loadings and can be aligned with them by a common orthogonal matrix $\bQ\in\mathbb O(r)$. Define%
}
\[
\delta_k:=\bop{\hat\bB_k\bQ^\top-\bB_k^\star},
\qquad k\in\{0,1\}.
\]
Without loss of generality, we may therefore work with $\bQ=\bI_r$, so that $\delta_k=\bop{\hat\bB_k-\bB_k^\star}$.
{%
We emphasize that our analysis applies to any loading estimators computed using only the data in $\calI_\circ$, provided their errors $\delta_k$ are sufficiently small.%
} 

For notational simplicity, we write $n_{*}:=|\calI|$, $n_{\circ}:=|\calI_{\circ}|$, $N:=n\vee d_0\vee d_1$, $
\theta_{k}(a,b):=\bbrac{\infn{\bF_{k}^\star}+a}\bbrac{\infn{\bB_k^{\star}}+b}$, and
\[
\Delta_{\calI}:=\frac{1}{\sqrt{n_{*}}}\fro{\bF_{0,\calI}^\star-\bF_{1,\calI}^\star},
\qquad
M_{k,\calI}:=1+\frac{1}{\sqrt{n_{*}}}\fro{\bF_{k,\calI}^\star},
\qquad k\in\{0,1\}.
\]

{Before stating the error bound, we impose local curvature and loading regularity conditions.}

\begin{assumption}[Local curvature and smoothness]\label{assump:compact-second-derivative}
For each $k\in\{0,1\}$, $\psi_k$ is three times differentiable. There exist universal constants $c_f,c_B,c_0,C_0>0$ and $C_1\ge 0$ such that
\begin{enumerate}
\item[(i)] $c_0\le \inf_{\ab{x}\le \theta_k(c_f,c_B)}\psi_k^{\prime\prime}(x)\le \sup_{\ab{x}\le \theta_k(c_f,c_B)}\psi_k^{\prime\prime}(x)\le C_0$.
\item[(ii)] $\sup_{\ab{x}\le \theta_k(c_f,c_B)}\ab{\psi_k^{\prime\prime\prime}(x)}\le C_1$.
\end{enumerate}
\end{assumption}
\begin{assumption}[Incoherence of the loading matrices]\label{assump:loadings-inc}
For each $k\in\{0,1\}$, $\infn{\bB_k^\star}\le \sqrt{\lambda_{k,1}^\star r/d_k}$ and $\lambda_{k,1}^\star\lesssim d_k$.
\end{assumption}

{%
Assumption~\ref{assump:compact-second-derivative} bounds the likelihood curvature away from zero and controls the Taylor remainder near the true parameters. These conditions hold globally for Gaussian models and on fixed bounded natural-parameter intervals for Bernoulli and Poisson models. Similar boundedness conditions on the factors and loadings are used in generalized latent factor models \citep{chen2020structured,chen2022determining}; related derivative bounds appear in \citet{chen2024entrywise}. Assumption~\ref{assump:loadings-inc} limits the concentration of loading magnitudes in a few rows. Related incoherence conditions are used in low-rank matrix and factor estimation \citep{candes2009exact,fan2018eigenvector,abbe2020entrywise,chen2024entrywise}.%
}

For notational simplicity, define $q_{r,N}:=\sqrt{r\log N}+\log^2N$, and the effective factor strengths $\mu_k:=c_0\lambda_{k,r}^\star$ and $\bar\mu_k:=C_0\lambda_{k,1}^\star$ where $c_0,C_0$ are the constants in \Cref{assump:compact-second-derivative}, the overall condition number $\kappa:=\kappa_0\vee\kappa_1$, and the noise level $\upsilon_k:=\max_{i,j}\op{X_{k,ij}-\EE X_{k,ij}}_{\psi_1}$ and $\upsilon:=\upsilon_0\vee\upsilon_1$, the gradient and Hessian at the ground truth $\g_{k,i}^\star:=\nabla_{\f}\ell_{k,i}(\f_{k,i}^\star,\bB_k^\star)$ and $
\bH_{k,i}^\star:=\nabla_{\f}^2\ell_{k,i}(\f_{k,i}^\star,\bB_k^\star)$.

{The next theorem describes how the target-estimation error depends on the pooling strength $\gamma$. The proof is in \Cref{pf-thm:main-ind-bound}.}
\begin{theorem}\label{thm:main-ind-bound}
Suppose \Cref{assump:compact-second-derivative,assump:loadings-inc} hold. Let $\calI\subseteq[n]$ be such that $(\hat\bB_0,\hat\bB_1)$ is independent of $\{(\x_{0,i},\x_{1,i}):i\in\calI\}$.
{Fix a constant }$C_\gamma>0$. Assume
\[
\frac{\lambda_{k,r}^\star}{\upsilon_k^2}\ge C\kappa^9r^3q_{r,N}^2,
\qquad k\in\{0,1\},
\qquad
\max_{i\in[n]}\bop{\f_{0,i}^\star-\f_{1,i}^\star}
\le c(\kappa\sqrt r)^{-3},
\]
and
\[
\delta_k\le c\min\ebrac{
\frac{\upsilon_kq_{r,N}}{\sqrt{\kappa_k}(\max_{i\in\calI}\bop{\f_{k,i}^\star}+1)},
\sqrt{\frac{\lambda_{k,r}^\star}{\kappa_k}},
1
},
\qquad k\in\{0,1\},
\]
{where $c$ and $C$ are sufficiently small and large constants, respectively, and may depend on $C_\gamma$. Then, for every fixed
}\[
0\le\gamma\le C_\gamma q_{r,N}
\left(\upsilon_0\sqrt{\mu_0}\wedge\upsilon_1\sqrt{\mu_1}\right),
\]
with probability at least $1-CN^{-10}$,
\[
\bop{\hat\f_{0,i}^{\gamma}-\f_{0,i}^\star}
\lesssim
\underbrace{\Base}_{\substack{\text{oracle}\\\text{pooling rate}}}
+\underbrace{\Bias_i(\gamma)}_{\text{transfer bias}}
+\underbrace{\SE_i(\gamma)}_{\substack{\text{stochastic error}\\\text{proxy}}}
+\underbrace{\Nuis_i}_{\substack{\text{loading estimation}\\\text{error}}},
\qquad i\in\calI.
\]
{Here},
\[
\Base
:=\kappa^{1/2}q_{r,N}\frac{\upsilon_0\sqrt{\mu_0}+\upsilon_1\sqrt{\mu_1}}{\mu_0+\mu_1}.
\]
For $i\in\calI$, define
\begin{align*}
\Bias_i(\gamma)
&:=
\min\left\{
\frac{\gamma}{\mu_0},
\kappa\op{\f_{0,i}^\star-\f_{1,i}^\star},
\kappa^2\frac{\mu_1}{\mu_0}\op{\f_{0,i}^\star-\f_{1,i}^\star}
\right\},\\
\SE_i(\gamma)
&:=
\frac{\kappa\mu_1}{\mu_0+\mu_1}\brac{\frac{1}{\mu_0}+\frac{1}{\mu_1}}(\bar\gamma_i-\gamma)_+,\\
\Nuis_i
&:=
\kappa^{5/2}\brac{
\frac{\delta_0\bbrac{\bop{\f_{0,i}^\star}+1}}{\sqrt{\mu_0}}
+
\frac{\delta_1\bbrac{\bop{\f_{1,i}^\star}+1}}{\sqrt{\mu_1}}
},
\end{align*}
where \[
\bar\gamma_i
:=
\frac{\op{\bbrac{\bH_{1,i}^\star}^{-1}\g_{1,i}^\star-\bbrac{\bH_{0,i}^\star}^{-1}\g_{0,i}^\star}}
{\lambda_{\min} \brac{\bbrac{\bH_{0,i}^\star}^{-1}+\bbrac{\bH_{1,i}^\star}^{-1}}}.
\]
\end{theorem}

{The first three terms correspond to those in \eqref{eq:warmup-fixed-bound}. The term $\Base$ represents the estimation error rate under complete pooling with known loadings and no source--target factor discrepancy. We refer to it as the \emph{oracle pooling rate}. The term $\Bias_i(\gamma)$ accounts for transfer bias. It is nondecreasing in $\gamma$, is bounded by a multiple of $\|\f_{0,i}^\star-\f_{1,i}^\star\|$, and vanishes when the two factors are equal.} 
{The stochastic error proxy $\SE_i(\gamma)$ bounds the additional stochastic error at pooling strength $\gamma$. It is nonincreasing in $\gamma$ and is zero for $\gamma\ge\bar\gamma_i$.}
{The additional term $\Nuis_i$ accounts for error in the estimated loadings.}

{The following corollary gives a simpler bound in terms of the signal strengths and the source--target discrepancy.}

\begin{corollary}\label{cor:main-ind-bound-av}

Adopt the setting of \Cref{thm:main-ind-bound}, assume $\kappa,\upsilon_0,\upsilon_1\asymp 1$, and recall the block summaries $\Delta_{\calI}$ and $M_{k,\calI}$ from \Cref{subsec:sample-splitting}. Choose $\gamma = C q_{r,N}\sqrt{{\mu_0\mu_1}/\brac{\mu_0+\mu_1}}$
for a sufficiently large fixed universal constant $C>0$. Then, with probability at least %
$1-CN^{-10}$%
,
\begin{align*}
\frac{1}{\sqrt{|\calI|}}&\fro{\hat\bF_{0,\calI}^{\gamma}-\bF_{0,\calI}^\star}\lesssim
\frac{q_{r,N}}{\sqrt{\mu_0+\mu_1}}
+
\min\left\{
\frac{q_{r,N}}{\sqrt{\mu_0+\mu_1}}\sqrt{\frac{\mu_1}{\mu_0}},
\Delta_{\calI}\brac{
\frac{\mu_1}{\mu_0}\wedge 1}
\right\}+\sum_{k=0}^1\frac{\delta_k M_{k,\calI}}{\sqrt{\mu_k}}.
\end{align*}

\end{corollary}

{\Cref{cor:main-ind-bound-av} shows how the error bound depends on the relative strengths of the source and target signals. When $r\asymp 1$ and loading-estimation error is negligible, the bound simplifies to%
}
$$\begin{cases}
\widetilde O\brac{\frac{1}{\sqrt{\mu_0+\mu_1}}+\min\ebrac{\frac{1}{\sqrt{\mu_0}},\Delta_{\calI}}},&\text{if }\mu_1\gg \mu_0,\\
\widetilde O\brac{\frac{1}{\sqrt{\mu_0+\mu_1}}},&\text{if }\mu_0\gg \mu_1.
\end{cases}$$
{%
}
{For bounded $r$ and negligible loading-estimation error, the target-only rate is $O(\mu_0^{-1/2})$ up to logarithmic factors \citep{wang2022maximum,chen2022determining}. When $\mu_1\gg\mu_0$, the bound improves on this rate if $\Delta_{\calI}=o(\mu_0^{-1/2})$ and remains of the target-only order otherwise, up to logarithmic factors. When $\mu_0\gg\mu_1$, the bound is of the target-only order.}

\subsection{{Adaptation by an estimated bias--variance tradeoff}}\label{sec:adaptive}
{%
The choice of $\gamma$ in \Cref{cor:main-ind-bound-av} yields the stated error bound, but depends on the unknown signal strengths $\mu_0$ and $\mu_1$ and an unspecified multiplicative constant. This makes it difficult to use directly in practice. We therefore extend the comparison rule in the Gaussian warm-up (Algorithm~\ref{alg:warmup}) to obtain a data-driven choice of $\gamma$.%
}

{This rule is motivated by the Goldenshluger--Lepski method.}
 Lepski-type methods
choose a tuning parameter by comparing estimators across candidate smoothing levels, and the
Goldenshluger--Lepski formulation yields oracle inequalities in a broad range of adaptive estimation
problems \citep{lepski1991adaptive, goldenshluger2011bandwidth}. In our setting, increasing
$\gamma$ plays the role of increasing the amount of smoothing or pooling. In particular, consider a finite deterministic grid $\calG\subset[0,\infty]$ satisfying $\log|\calG|\lesssim \log N$. Given any stochastic error proxy $\widehat{\SE}_{\calI}(\gamma)$ on $\calG$, define
\[
\begin{aligned}
\widehat{\Bias}_{\calI}(\gamma)
&=
\max_{\gamma^\prime\in\calG,\ \gamma^\prime<\gamma}
\sqbrac{
\frac{1}{\sqrt{n_*}}\fro{\hat\bF_{0,\calI}^\gamma-\hat\bF_{0,\calI}^{\gamma^\prime}}
-\widehat{\SE}_{\calI}(\gamma^\prime)
}_+,\\
\hat\gamma_{\calI}
&\in
\argmin_{\gamma\in\calG}
\ebrac{
\widehat{\Bias}_{\calI}(\gamma)
+
\widehat{\SE}_{\calI}(\gamma)
}.
\end{aligned}
\]
For a given $\gamma$, the selector estimates the bias by comparing {its }target-factor estimate with estimates at smaller {pooling }strengths $\gamma'$, subtracting {the corresponding stochastic error }proxy $\widehat{\SE}_{\calI}(\gamma')$.

{In the Gaussian warm-up, the explicit stochastic error proxy in \eqref{eq:warmup-se} is derived under equal source and target factors. We use the same idea for the general model, but construct $\widehat{\SE}_{\calI}(\gamma)$ directly from the data by bootstrap, rather than separately estimating the quantities entering the theoretical stochastic error bound.}

{We first form quadratic approximations to the two losses. In the source approximation, we replace $\f-\f_{1,i}^\star$ by $\f-\f_{0,i}^\star$, keeping the original score and Hessian unchanged. The resulting auxiliary problem has no factor discrepancy:}
\begin{align*}
(\bar\f_{0,i}^{\gamma},\bar\f_{1,i}^{\gamma})
\in\argmin_{\f_0,\f_1\in\RR^r}
\ebrac{\wt\ell_{0,i}(\f_0,\bB_0^\star)+\bar\ell_{1,i}(\f_1,\bB_1^\star)+\gamma\op{\f_0-\f_1}},
\end{align*}
{where we define the quadratic approximations:}
\begin{align*}
\wt\ell_{0,i}(\f,\bB_0^\star)
&:=\inp{\f-\f_{0,i}^\star}{\g_{0,i}^\star}
+\tfrac12\inp{\f-\f_{0,i}^\star}{\bH_{0,i}^\star(\f-\f_{0,i}^\star)},\\
\bar\ell_{1,i}(\f,\bB_1^\star)
&:=\inp{\f-\f_{0,i}^\star}{\g_{1,i}^\star}
+\tfrac12\inp{\f-\f_{0,i}^\star}{\bH_{1,i}^\star(\f-\f_{0,i}^\star)}.
\end{align*}
{Terms independent of $\f$ are omitted. In this auxiliary problem, the difference $\bar\f_{0,i}^{\gamma}-\bar\f_{0,i}^{\infty}$ arises only from noise, and its norm is bounded by a constant multiple of $\SE_i(\gamma)$. Since the auxiliary problem contains no factor discrepancy, we can approximate the distribution of this difference by bootstrap using estimated score covariances and Hessians. We then use an upper bootstrap quantile of the root mean squared difference across rows to construct $\widehat{\SE}_{\calI}(\gamma)$.}

\begin{algorithm}[!tb]
\footnotesize
\caption{Goldenshluger--Lepski selection of $\gamma$}\label{alg:GL}
\KwData{Data $(\bX_{0,\calI},\bX_{1,\calI})$, estimated loadings $(\hat\bB_0,\hat\bB_1)$, grid $\calG$, SE proxy $\widehat{\SE}_{\calI}$ on $\calG$}
For each $\gamma\in\calG$, compute $\hat \bF_{0,\calI}^{\gamma}$ from \eqref{eq:GTL-estB} row-wise on $\calI$.\\
For each $\gamma\in\calG$, compute
\[
\widehat{\Bias}_{\calI}(\gamma)=\max_{\gamma^\prime\in\calG,\ \gamma^\prime<\gamma}
\sqbrac{\frac{1}{\sqrt{n_*}}\fro{\hat \bF_{0,\calI}^{\gamma}-\hat \bF_{0,\calI}^{\gamma^\prime}}-\widehat{\SE}_{\calI}(\gamma^\prime)}_+.
\]

Let $\hat\gamma_{\calI}\in \argmin_{\gamma\in\calG}\ebrac{\widehat{\Bias}_{\calI}(\gamma)+\widehat{\SE}_{\calI}(\gamma)}$.

\KwResult{$\hat\gamma_{\calI}$}
\end{algorithm}

\subsection{Gaussian latent factor model: adaptivity}\label{subsec:gaussian-specialization}

{{In the Gaussian latent factor model, the quadratic Taylor expansions of the two losses at their respective true factors are exact.} We construct the stochastic error proxy by a Gaussian bootstrap using estimated loadings and noise covariance matrices. Specifically, suppose%
}
\begin{align}\label{eq:linear-model}
\bX_k=\bF_k^\star\bB_k^{\star\top}+\bE_k,
\qquad
\e_{k,i}\stackrel{\mathrm{i.i.d.}}{\sim}N_{d_k}({\bzero},\bSigma_k),
\qquad
k\in\{0,1\}.
\end{align}
Then
\[
\ell_{k,i}(\f,\bB_k)=\sum_{j=1}^{d_k}\sqbrac{\frac12(\f^\top\b_{k,j})^2-(\f^\top\b_{k,j})X_{k,ij}},
\qquad
\g_{k,i}^\star=\bLambda_k^\star\f_{k,i}^\star-\bB_k^{\star\top}\x_{k,i},
\qquad
\bH_{k,i}^\star=\bLambda_k^\star.
\]
We allow $(\bSigma_0,\bSigma_1)$ to be non-isotropic, so the Gaussian specialization is more general than the coordinate-independent GFM considered in \Cref{sec:model}. The Gaussian bootstrap is given in \Cref{alg:gaussian-bootstrap}. We use the sample split from \Cref{subsec:sample-splitting} and estimate $(\hat\bB_0,\hat\bB_1,\hat\bSigma_0,\hat\bSigma_1)$ on $\calI_{\circ}$, and then use the raw-data bootstrap in Algorithm~\ref{alg:gaussian-bootstrap} to estimate the residual-SE curve.

\begin{algorithm}[!ht]
\footnotesize
\caption{Gaussian raw-data bootstrap SE proxy}\label{alg:gaussian-bootstrap}
\KwData{Estimated loadings $(\hat\bB_0,\hat\bB_1)$ and covariance estimates $(\hat\bSigma_0,\hat\bSigma_1)$, quantile level $\alpha$, grid $\calG$, rank $r$, bootstrap size $B$}
\For{$t=1,\ldots,B$}{
Generate $\bF_0^t\in\RR^{n_*\times r}$ with i.i.d.\ $N_r({\bzero},\bI_r)$ rows.\\
Generate $\e_{k,i}^t\stackrel{\mathrm{i.i.d.}}{\sim}N_{d_k}({\bzero},\hat\bSigma_k)$ for $k\in\{0,1\}$ and $i\in\calI$.\\
Set $\bX_k^t=\bF_0^t\hat\bB_k^\top+\bE_k^t$ for $k\in\{0,1\}$.\\
\For{$\gamma\in\calG\cup\{\infty\}$}{
Compute $(\bF_0^{\gamma,t,\mathrm{boot}},\bF_1^{\gamma,t,\mathrm{boot}})$ by solving the Gaussian analogue of \eqref{eq:GTL-estB} on $(\bX_0^t,\bX_1^t)$ with loadings $(\hat\bB_0,\hat\bB_1)$.
}
}
For each $\gamma\in\calG$, let $\hat q_{1-\alpha/3,\calI}^\gamma$ be the empirical $(1-\alpha/3)$ quantile of $\ebrac{n_{*}^{-1/2}\fro{\bF_0^{\gamma,t,\mathrm{boot}}-\bF_0^{\infty,t,\mathrm{boot}}}}_{t=1}^B$, and set $\widehat{\SE}_{\calI,{\sf G}}(\gamma)=1.01\hat q_{1-\alpha/3,\calI}^\gamma$.\\
\KwResult{$\widehat{\SE}_{\calI,{\sf G}}(\gamma)$ for $\gamma\in\calG$}
\end{algorithm}
\begin{remark}[The auxiliary Gaussian factor in the bootstrap]
{The Gaussian draws in Algorithm~\ref{alg:gaussian-bootstrap} specify the distribution of the auxiliary factors only.} More generally, the same
bootstrap statistic is obtained if $\bF_0^t$ is replaced by any
matrix $\bA^t\in\mathbb R^{n_*\times r}$, deterministic or random,
provided that the same $\bA^t$ is used in both views. Let $\a_i^t$ be the $i$-th row of $\bA^t$ and $\hat\bLambda_k:=\hat\bB_k^\top\hat\bB_k$. Indeed, for a
bootstrap row
$\x_{k,i}^t=\hat\bB_k \a_i^t+\e_{k,i}^t$, the change of variables
$\g_k=\f_k-\a_i^t$ transforms the row-wise objective into
\[
\frac12\g_0^\top\hat\bLambda_0\g_0
-\g_0^\top\hat\bB_0^\top\e_{0,i}^t
+
\frac12\g_1^\top\hat\bLambda_1\g_1
-\g_1^\top\hat\bB_1^\top\e_{1,i}^t
+
\gamma\|\g_0-\g_1\|
\]
up to constants independent of $(\g_0,\g_1)$. Hence
$\f_{0,i}^{\gamma,t,\mathrm{boot}}-
\f_{0,i}^{\infty,t,\mathrm{boot}}$
depends only on the projected noises
$(\hat\bB_0^\top\e_{0,i}^t,\hat\bB_1^\top\e_{1,i}^t)$.

\end{remark}
{For the Gaussian analysis, consider the auxiliary source sample}
\[
\bar\x_{1,i}=\bB_1^\star\f_{0,i}^\star+\e_{1,i},
\qquad i\in\calI,
\]
which uses the same source noise as the observed source row but replaces the source factor by the target factor. If $\bar\bF_{0,\calI}^\gamma$ denotes the corresponding ideal transfer estimator and $\check\bF_{0,\calI}^\gamma$ the oracle estimator based on the true loadings, then
\begin{align*}
&\ab{\frac{1}{\sqrt{n_{*}}}\fro{\hat\bF_{0,\calI}^\gamma-\bF_{0,\calI}^\star}-\frac{1}{\sqrt{n_{*}}}\fro{\bar\bF_{0,\calI}^\infty-\bF_{0,\calI}^\star}}\\
&\qquad \le
\underbrace{\frac{1}{\sqrt{n_{*}}}\fro{\bar\bF_{0,\calI}^\gamma-\bar\bF_{0,\calI}^\infty}}_{\text{stochastic fluctuation}}
+
\underbrace{\frac{1}{\sqrt{n_{*}}}\fro{\check{\bF}_{0,\calI}^\gamma - \bar{\bF}_{0,\calI}^\gamma}}_{\text{bias}}+
\underbrace{\frac{1}{\sqrt{n_{*}}}\fro{\hat\bF_{0,\calI}^\gamma-\check\bF_{0,\calI}^\gamma}}_{\text{loading nuisance}}.
\end{align*}
To state the guarantee of \Cref{alg:gaussian-bootstrap}, define
\begin{align*}
\bar\bSigma_\infty
:=
(\bLambda_0^\star+\bLambda_1^\star)^{-1}
\bbrac{\bB_{0}^{\star\top}\bSigma_0\bB_{0}^{\star}+\bB_{1}^{\star\top}\bSigma_1\bB_{1}^{\star}}
(\bLambda_0^\star+\bLambda_1^\star)^{-1},\\
\bSigma_V
:=
(\bLambda_0^\star)^{-1}\bB_{0}^{\star\top}\bSigma_0\bB_{0}^{\star}(\bLambda_0^\star)^{-1}
+
(\bLambda_1^\star)^{-1}\bB_{1}^{\star\top}\bSigma_1\bB_{1}^{\star}(\bLambda_1^\star)^{-1}.
\end{align*}
The next theorem gives the guarantee of adaptivity for the G--L method under Gaussian, whose proof can be found in \Cref{pf-thm:gaussian-adaptive}.

\begin{theorem}[Adaptive Gaussian guarantee with sample-splitting]\label{thm:gaussian-adaptive}

Let $\hat\gamma_{\calI}$ be the output of Algorithm~\ref{alg:GL} with SE proxy obtained from Algorithm~\ref{alg:gaussian-bootstrap}. Fix $\alpha\in(0,1/2)$ with $N^{-10}\le c\alpha$. Suppose $(\hat\bB_0,\hat\bB_1,\hat\bSigma_0,\hat\bSigma_1)$ is independent of $\{(\x_{0,i},\x_{1,i}):i\in\calI\}$. Assume the Gaussian specialization of the conditions in \Cref{thm:main-ind-bound} holds on $\calI$, $\rho_k:=\bop{\hat\bSigma_k-\bSigma_k}\le \lambda_{\min}(\bSigma_k)/2$, and, for sufficiently small and large universal constants $c,C>0$, respectively,
\[
\begin{gathered}
\lambda_{\min}(\bSigma_k)>0,\qquad
\delta_k\le c\brac{1\wedge\sqrt{\mu_k/\kappa_k}},\\
\delta_k\max_{i\in\calI}\|\f_{k,i}^\star\|\le c\sqrt{\kappa_k\op{\bSigma_k}(r+\log N)},\qquad
\frac{\lambda_{k,r}^\star}{\op{\bSigma_k}}\ge C\kappa_k(r+\log N),\quad k\in\{0,1\}.
\end{gathered}
\]
Also assume $n_*\ge C\log N$, $B\ge C\alpha^{-1}\log\brac{|\calG|/\alpha}$, {and
}\[
\max_{\gamma\in\calG}\gamma
\le c\sqrt{r+\log N}\min_{k=0,1}\sqrt{\kappa_k\lambda_{k,r}^\star\,\bop{\bSigma_k}}.
\] Then, with probability at least $1-\alpha-C(n_*^{-10}+N^{-10})$,
\[
\frac{1}{\sqrt{n_*}}\fro{\hat\bF_{0,\calI}^{\hat\gamma_{\calI}}-\bF_{0,\calI}^\star}
\lesssim
\Base_{\sf G}
+
\min_{\gamma\in\calG}\ebrac{\Bias_{\calI,{\sf G}}(\gamma)+\SE_{\sf G}(\gamma)}
+
\Nuis_{\calI,{\sf G}}.
\]
{The terms in this bound are defined by
}\begin{align}
\Base_{\sf G}
&:=\sqrt{\textsf{Tr}(\bar\bSigma_\infty)},\qquad \Bias_{\calI,{\sf G}}(\gamma)
:=
\min\ebrac{
\frac{\gamma}{\mu_0},
\frac{\bar\mu_0\bar\mu_1}{\mu_0(\bar\mu_1+\mu_0)}\Delta_{\calI}},\label{eq:gaussian-base-maintext}
\\
\SE_{\sf G}(\gamma)
&:=
\kappa\,
\frac{\bar\mu_1}{\mu_0+\mu_1}\,
\sqrt{\op{\bSigma_V}}\,
\Psi_r \left(
\frac{\gamma\,\lambda_{\min}((\bLambda_0^\star)^{-1}+(\bLambda_1^\star)^{-1})}{\sqrt{\op{\bSigma_V}}}
\right),\label{eq:gaussian-var-maintext}
\\
\Nuis_{\calI,{\sf G}}
&:=\sqrt{\kappa\,\op{\bSigma_V}}\,
\frac{\bar\mu_1}{\mu_0+\mu_1}\,
\sqrt{\frac{\log(\ab{\calG}/\alpha)}{n_{*}}}
+\kappa^{5/2}\sum_{k=0}^1\frac{\delta_kM_{k,\calI}}{\sqrt{\mu_k}}
+\kappa^{3/2}\sum_{k=0}^1\frac{\rho_k\sqrt{r}}{\sqrt{\mu_k\lambda_{\min}(\bSigma_k)}},\label{eq:gaussian-nuis-maintext}
\end{align}
where
$\Psi_r(t):=\brac{\EE(X_r-t)_+^2}^{1/2}$ with $
X_r:=\op{\z}$ and $\z\sim N_r({\bzero},\bI_r)$. \end{theorem}

To illustrate the implication of \Cref{thm:gaussian-adaptive}, we can further simplify the bound under some regularity conditions, leading to the following corollary.

\begin{corollary}\label{cor:gaussian-adaptive-signal-abstract}
Adopt the setting of \Cref{thm:gaussian-adaptive}, and assume in addition that
\begin{enumerate}[label=(\roman*)]
\item $\lambda_{k,1}^\star\asymp \lambda_{k,r}^\star\asymp \mu_k$ for $k\in\{0,1\}$;
\item $\op{\bSigma_k}\vee \op{\bSigma_k^{-1}}\lesssim 1$ for $k\in\{0,1\}$;
\item $n_{*}^{-1}\sum_{i\in\calI}\bbrac{\bop{\f_{k,i}^\star}+1}^{2}\lesssim 1$ for $k\in\{0,1\}$;
\item the average factor mismatch $\Delta_{\calI}$ defined in \Cref{subsec:sample-splitting} satisfies $\Delta_{\calI}\le 1$;
\item $\calG$ contains the following two points, both satisfying the grid upper bound in \Cref{thm:gaussian-adaptive},
\[
\gamma_{\rm bal}\asymp \sqrt{\frac{r\mu_0\mu_1}{\mu_0+\mu_1}},
\qquad
\gamma_{\rm sat}\asymp
\sqrt{\frac{r\mu_0\mu_1}{\mu_0+\mu_1}}
+
\sqrt{\frac{\mu_0\mu_1}{\mu_0+\mu_1}\log \brac{e+\frac{\mu_1}{\mu_0}}},
\]
{%
where $\gamma_{\rm sat}$ is a sufficiently large constant multiple of the expression on the right.
}\end{enumerate}
Then, with probability at least %
$1-\alpha-C(n_*^{-10}+N^{-10})$%
,
\[
\begin{aligned}
\frac{1}{\sqrt{n_*}}\fro{\hat\bF_{0,\calI}^{\hat\gamma_{\calI}}-\bF_{0,\calI}^\star}\lesssim &
\sqrt{\frac{r}{\mu_0+\mu_1}}+\brac{\frac{\mu_1}{\mu_0+\mu_1}\Delta_{\calI}\wedge\sqrt{\frac{r\mu_1}{\mu_0(\mu_0+\mu_1)}}
}\\
&\quad+
\sqrt{\frac{\mu_1\log(\ab{\calG}/\alpha)}{n_{*}\mu_0(\mu_0+\mu_1)}}+\sum_{k=0}^1\frac{\delta_k}{\sqrt{\mu_k}}+\sqrt r\sum_{k=0}^1\frac{\rho_k}{\sqrt{\mu_k}}.
\end{aligned}
\]
\end{corollary}
{With known loadings, the target-only Gaussian estimator has root mean squared factor error $O_p(\sqrt{r/\mu_0})$.} {The first term in \Cref{cor:gaussian-adaptive-signal-abstract} gives the oracle pooling rate, while the second accounts for source--target factor differences. Their dependence on the signal strengths and $\Delta_{\calI}$ agrees, up to logarithmic factors, with the bound in \Cref{cor:main-ind-bound-av}.}
 The third term is the price of adaptivity, which is negligible when $n_*$ is sufficiently large. The last two terms are the nuisance terms, which are  negligible when the loading estimation error and covariance estimation error are sufficiently small. Therefore, the G--L method with the Gaussian bootstrap SE proxy matches the non-adaptive benchmark when the nuisance terms are lower order.

\subsection{Canonical exponential families: adaptivity}\label{subsec:non-gaussian-adaptive}
{We construct a score bootstrap to select the pooling strength and bound the resulting target-factor error in canonical exponential families.} Suppose that each observation comes from a \emph{unit-dispersion} canonical exponential family, for which $\phi_{k,j}\equiv 1$. Then
\[
\Cov\bigl(\g_{k,i}^\star\mid \f_{k,i}^\star\bigr)=\bH_{k,i}^\star,
\qquad i\in\calI,\ \ k\in\{0,1\}.
\]
{In the Gaussian model, both the Hessian $\bLambda_k^\star$ and the score covariance $\bB_k^{\star\top}\bSigma_k\bB_k^\star$ do not depend on the row factor, and their estimates are obtained from $(\hat\bB_k,\hat\bSigma_k)$. In a non-Gaussian canonical model, $\bH_{k,i}^\star$ generally depends on $\f_{k,i}^\star$. We therefore first estimate the row factors.}

{To that end, we retain the sample split of Section~\ref{subsec:sample-splitting}, estimating the loadings $(\hat\bB_0,\hat\bB_1)$ on $\calI_\circ$. With these loadings fixed, we fit the two views separately on $\calI$ by setting $\gamma=0$ in \eqref{eq:estB-def}. The resulting estimates $\hat\f_{k,i}^{0}$ give the plug-in Hessians
}\[
\hat\bH_{k,i}
:=\hat\bB_k^\top
\diag\Bigl(\psi_k''(\hat\b_{k,j}^\top\hat\f_{k,i}^{0})\Bigr)_{j=1}^{d_k}
\hat\bB_k,
\qquad i\in\calI,\quad k\in\{0,1\}.
\]
{In the auxiliary quadratic problem of Section~\ref{sec:adaptive}, randomness enters only through the likelihood scores. Each score can be written as
\[
-\g_{k,i}^\star
=\sum_{j=1}^{d_k}\b_{k,j}^\star
\sqbrac{X_{k,ij}-\psi_k'\bigl(\b_{k,j}^{\star\top}\f_{k,i}^\star\bigr)}.
\]
This sum of independent, mean-zero vectors motivates a multivariate normal approximation with covariance $\bH_{k,i}^\star$. Algorithm~\ref{alg:bootstrap} uses $\hat\bH_{k,i}$ in place of the unknown Hessian, both in the quadratic loss and as the covariance of the Gaussian score.}

{Within each bootstrap replicate, we use the same score draws for all pooling strengths, including complete pooling. The bootstrap distribution of}
\[
n_*^{-1/2}\fro{\hat\bU_{0,\calI}^{\gamma,t}-\hat\bU_{0,\calI}^{\infty,t}}
\]
{approximates that of $n_*^{-1/2}\fro{\bar\bF_{0,\calI}^{\gamma}-\bar\bF_{0,\calI}^{\infty}}$. Since the auxiliary problem contains no factor discrepancy, this difference is due solely to noise. An upper bootstrap quantile therefore provides the stochastic error proxy $\widehat{\SE}_{\calI}(\gamma)$ used in the estimator comparisons, without requiring an estimate of the source--target factor discrepancy. This construction applies to unit-dispersion canonical exponential families, including Bernoulli and Poisson models.}

\begin{algorithm}[!ht]
\footnotesize
\caption{Score-bootstrap SE proxy }\label{alg:bootstrap}
\KwData{Estimated loadings $(\hat\bB_0,\hat\bB_1)$ from the nuisance split $\calI_\circ$, grid $\calG$, rank $r$, bootstrap size $B$, quantile level $\alpha$}
Compute $(\hat\bF_{0,\calI}^{0},\hat\bF_{1,\calI}^{0})$ from \eqref{eq:GTL-estB} row-wise on $\calI$ with $\gamma=0$.\\
For each $i\in\calI$ and $k\in\{0,1\}$, compute
\[
\hat\bH_{k,i}
=
\hat\bB_k^\top
\diag \Bigl(
\psi_{k}^{\prime\prime}\bigl(\hat\b_{k,j}^\top\hat\f_{k,i}^{0}\bigr)
\Bigr)_{j=1}^{d_k}
\hat\bB_k.
\]
Set $\alpha_0=\alpha/(5|\calG|)$.\\
\For{$t=1,\ldots,B$}{
Generate $\bxi_{k,i}^{t}\stackrel{\mathrm{i.i.d.}}{\sim}N_r(\bzero,\bI_r)$ for $k\in\{0,1\}$ and $i\in\calI$, and set $\hat{\boldsymbol{\zeta}}_{k,i}^{t}=\hat\bH_{k,i}^{1/2}\bxi_{k,i}^{t}$.\\
\For{$\gamma\in\calG\cup\{\infty\}$ and $i\in\calI$}{
Compute $(\hat\u_{0,i}^{\gamma,t},\hat\u_{1,i}^{\gamma,t})$ by solving
\[
\argmin_{\u_0,\u_1\in\RR^r}
\Bigl\{
\tfrac12\u_0^\top\hat\bH_{0,i}\u_0-\hat{\boldsymbol{\zeta}}_{0,i}^{t\top}\u_0
+\tfrac12\u_1^\top\hat\bH_{1,i}\u_1-\hat{\boldsymbol{\zeta}}_{1,i}^{t\top}\u_1
+\gamma\op{\u_0-\u_1}
\Bigr\}.
\]
}
}
Set $\hat\bU_{k,\calI}^{\gamma,t}:=(\hat\u_{k,i}^{\gamma,t})_{i\in\calI}$ for $k\in\{0,1\}$.
For each $\gamma\in\calG$, let $\hat q_{1-5\alpha_0/2,\calI}^\gamma$ be the empirical $(1-5\alpha_0/2)$ quantile of
\[
\ebrac{
n_*^{-1/2}\fro{\hat\bU_{0,\calI}^{\gamma,t}-\hat\bU_{0,\calI}^{\infty,t}}
}_{t=1}^{B},
\]
and set $\widehat{\SE}_{\calI}(\gamma)=1.01\hat q_{1-5\alpha_0/2,\calI}^\gamma$.\\
\KwResult{$\widehat{\SE}_{\calI}(\gamma)$ for $\gamma\in\calG$}
\end{algorithm}

{The following theorem gives an error bound for the resulting adaptive estimator.}

\begin{theorem}\label{thm:adaptive-EF}
Let $\hat\gamma_{\calI}$ be the output of Algorithm~\ref{alg:GL} with the SE proxy given by Algorithm~\ref{alg:bootstrap}. Suppose the conditions of \Cref{thm:main-ind-bound} hold, and the nuisance estimators $(\hat\bB_0,\hat\bB_1)$ are obtained from the split $\calI_\circ$.
Fix $\alpha\in(0,1/2)$ and set $\alpha_0=\alpha/(5|\calG|)$. Define
\begin{align}
\textsf{Hess}_{\calI}
&:=
\max_{k=0,1}
\kappa_k\Biggl\{
\delta_k\Bigl(1+\max_{i\in\calI}\norm{\f_{k,i}^\star}\Bigr)
+
\suppnorm{\bB_k^\star}\,\kappa_k^{1/2}q_{r,N}\frac{\upsilon_k}{\sqrt{\lambda_{k,r}^\star}}
\Biggr\}.
\label{eq:EF-Hess-maintext}
\end{align}
Assume $\lambda_{k,1}^\star\gtrsim1$ for $k\in\{0,1\}$ and
\begin{align}
\kappa^6r^{5/2}(r+\log N)(\log N)^6&\le c(d_0\wedge d_1),
&\log(|\calG|/\alpha)&\lesssim\log N,
\label{eq:EF-relative-growth}\\
\textsf{Hess}_{\calI}(\kappa^{3/2}+r+\log N)&\le c,
&B&\ge C\alpha_0^{-1}\log(|\calG|/\alpha_0).
\label{eq:EF-relative-H-main}
\end{align}
The grid satisfies $\max_{\gamma\in\calG}\gamma
\le c q_{r,N}\min_{k=0,1}\{\upsilon_k\sqrt{\lambda_{k,r}^\star}\}$, where $c,C>0$ are sufficiently small and large universal constants. Then, with probability at least $1-CN^{-10}$,
\[
\frac{\fro{\hat\bF_{0,\calI}^{\hat\gamma_{\calI}}-\bF_{0,\calI}^\star}}{\sqrt{n_*}}
\lesssim\Base+
\min_{\gamma\in\calG}\{\Bias_{\calI,{\sf EF}}(\gamma)+\SE_{\calI,{\sf EF}}(\gamma)\}
+\Nuis_{\calI,{\sf EF}},
\]
where $\Base$ is the {oracle pooling rate defined in }\Cref{thm:main-ind-bound},
{and the remaining terms are defined, for $\gamma\in\calG$, by
}\begin{align}
\Bias_{\calI,{\sf EF}}(\gamma)
&:=
\min\left\{
\frac{\gamma}{\mu_0},
\frac{\bar\mu_0\bar\mu_1}{\mu_0(\bar\mu_1+\mu_0)}\,\Delta_{\calI}
\right\},
\label{eq:EF-bias-maintext}
\\
\SE_{\calI,{\sf EF}}(\gamma)
&:=\kappa
\sqrt{\frac{\mu_1}{\mu_0(\mu_0+\mu_1)}}
\Psi_r\left(
c\kappa^{-1}\gamma\sqrt{\frac{\mu_0+\mu_1}{\mu_0\mu_1}}
\right),
\label{eq:EF-var-maintext}
\\
\Nuis_{\calI,{\sf EF}}
&:=\kappa^{5/2}\sum_{k=0}^1\frac{\delta_kM_{k,\calI}}{\sqrt{\mu_k}}
+\kappa\sqrt{\frac{\mu_1}{\mu_0(\mu_0+\mu_1)}}
\sqrt{\frac{(r+\log N)\log N}{n_*}}.\label{eq:EF-nuis-maintext}
\end{align}
\end{theorem}
{The proof is in \Cref{pf-thm:adaptive-EF}. In \eqref{eq:EF-nuis-maintext}, the sum involving $\delta_k$ records loading-estimation error, while the term proportional to $n_*^{-1/2}$ comes from averaging row residuals. The score and Hessian approximations are controlled by \eqref{eq:EF-relative-growth}--\eqref{eq:EF-relative-H-main}, which are relatively mild. To see this, consider $r,\kappa\asymp 1$, these conditions simplify to
}\[
(\log N)^7\le c(d_0\wedge d_1),
\qquad
\textsf{Hess}_{\calI}\log N\le c.
\]
{The first  places a polylogarithmic lower bound on the dimensions, and the second requires relative Hessian estimation error to be of order at most $1/\log N$.}

\begin{remark}[{Loading estimates and initial factor fits}]\label{rem:outer-inner-bootstrapxxx}
The independence requirement {concerns the loading estimates}: $(\hat\bB_0,\hat\bB_1)$ are {computed from }$\calI_\circ$ and are independent of {the analysis rows in }$\calI$. {The initial }factors $\hat\f_{k,i}^{0}$ are {instead }computed on $\calI$ {by fitting the two views separately}. {Their sole additional role in Algorithm}~{\ref{alg:bootstrap} is to estimate }the row-specific Hessians. In the Gaussian specialization {of Section}~{\ref{subsec:gaussian-specialization}}, $\bH_{k,i}^\star\equiv\bLambda_k^\star$ {does not depend on the row factor}, so this {separate initial fitting }step is unnecessary {for constructing }the bootstrap.
\end{remark}

\subsection{{End-to-end estimation}}\label{sec:init}
{We derive the target-factor error when both the loadings and the pooling strength are estimated from the data.} {We first fit a factor model separately to each view on $\calI_\circ$. We jointly estimate the factors and loadings by a penalized quasi-likelihood method adapted from \citet{wang2022maximum}. Let $\hat\bB_k^{\rm ML}$ denote the resulting loading estimates in the assumed common latent coordinates. Using $\hat\bB_k=\hat\bB_k^{\rm ML}$, we then estimate the target factors on $\calI$ and select the pooling strength by \Cref{alg:GL}. Supplement~\ref{app:loading-details} gives the algorithmic details and tuning conditions.}

\begin{corollary}[{Asymptotic end-to-end rate}]
\label{cor:mle-adaptive-strong}
\label{cor:gaussian-adaptive-strong}
\label{cor:adaptive-EF-strong}
{Let $n=n_*+n_\circ\to\infty$ with $n_*\asymp n_\circ$ and $d_0,d_1\to\infty$.} {Suppose \Cref{assump:compact-second-derivative,assump:loadings-inc} hold, $r,\upsilon_0,\upsilon_1\lesssim1$, and $\Delta_{\calI}\le1$. For $k\in\{0,1\}$, suppose
\[
n_\circ^{-1}\bF_{k,\calI_\circ}^{\star\top}\bF_{k,\calI_\circ}^\star
=d_k^{-1}\bLambda_k^\star\longrightarrow\bar\bLambda_k,
\qquad d_k=o(n_\circ^{1-\epsilon}),
\]
where $\epsilon\in(0,1)$ is fixed and $\bar\bLambda_k$ is diagonal with strictly decreasing positive entries. {Thus $\mu_k\asymp\bar\mu_k\asymp d_k$ for $k=0,1$.} The entries of $\bF_k^\star$ and $\bB_k^\star$ are uniformly bounded. One of the following two settings applies.}
\begin{enumerate}
\item \emph{Gaussian linear model.} Adopt \Cref{thm:gaussian-adaptive} {and assume $\log N=o(d_0\wedge d_1)$}. {Each }$\bSigma_k$ is diagonal with entries bounded {above and away from zero}. {Use \Cref{alg:gaussian-bootstrap} with }$\hat\bSigma_k=\hat\bSigma_k^{\rm diag}$ {from }\eqref{eq:diag-cov-est}.
\item \emph{Unit-dispersion canonical exponential family.} Adopt the canonical model and the conditions of \Cref{thm:main-ind-bound}. Assume
\[
q_{r,N}^4=O(d_0+d_1),\qquad
q_{r,N}^2(\log N)^3=o(d_0\wedge d_1).
\]
{Use \Cref{alg:bootstrap}.} {Bernoulli and Poisson} models {are included }under \Cref{assump:compact-second-derivative}.
\end{enumerate}
{Use $\hat\bB_k=\hat\bB_k^{\rm ML}$ under the identification conditions and \hyperref[par:end-to-end-tuning]{tuning requirements} in Supplement~\ref{subsec:init}. {In particular, fix the penalty coefficient and assume that the loading-split sign convention recovers the prescribed common orientation in both views with probability tending to one.} Then the adaptive estimator satisfies
}\[
\frac{1}{\sqrt{n_*}}\fro{\hat\bF_{0,\calI}^{\hat\gamma_{\calI}}-\bF_{0,\calI}^\star}
=
{O_p\Bigg(
\sqrt{\frac{1}{d_0+d_1}}
+
\min\ebrac{
\frac{d_1}{d_0+d_1}\Delta_{\calI},
\sqrt{\frac{d_1}{d_0(d_0+d_1)}}
}
\Bigg).}
\]
\end{corollary}

{This corollary gives an end-to-end guarantee for target-factor estimation with estimated loadings and a data-driven pooling strength.} {When $\Delta_{\calI}=0$, the adaptive estimator attains the pooled rate $(d_0+d_1)^{-1/2}$ even when $d_1/d_0$ diverges.} {The preceding non-asymptotic transfer bounds also apply to other loading estimators computed on $\calI_\circ$, provided the conditions of the corresponding results hold. The proof is in Supplement~\ref{pf-cor:mle-adaptive-strong}.}
\section{Simulation studies}\label{sec:numerical}

{We run simulation experiments to compare the target-factor error at the selected penalty with the minimum error over the candidate grid.} {We then compare adaptive transfer with target-only estimation, complete pooling, and a shared-factor method as the source--target mismatch increases.}
{Code to reproduce the figures, tables, and experiments is available at \url{https://github.com/ZhongyuanLyu/ATL-GLFM}.}

\subsection{Experimental setup}

We generate target factors $\bF_0^\star\in\mathbb R^{n\times r}$ with i.i.d. $N(0,1)$ entries. {Independently}, {we generate }$\bZ\in\mathbb R^{n\times r}$ with i.i.d. $N(0,1)$ entries {and set%
}
\[
\bF_1^\star=(1-\varepsilon^2)\bF_0^\star+
\sqrt{\varepsilon^2(2-\varepsilon^2)}\,\bZ .
\]
The loading matrices are $\bB_k^\star=\bV_k(\bLambda_k^\star)^{1/2}$, where $\bV_k\in\mathbb O_{d_k,r}$ {is obtained by QR decomposition of an i.i.d. standard Gaussian matrix} and
\[
\bLambda_k^\star
=
s_k^2 d_k\cdot
\diag\{1,\ldots,1/2\},
\]
with $s_0$ and $s_1$ controlling the target and source signal strengths. Given $(\bF_k^\star,\bB_k^\star)$, we consider {three data-generating processes }({DGPs}):
\begin{itemize}
\item DGP-1  (Gaussian, misspecified, heteroskedastic): $\bX_k=\bF_k^\star\bB_k^{\star\top}+\bE_k$, where $\e_{k,i}\stackrel{\mathrm{i.i.d.}}{\sim}N_{d_k}({\bzero},\bSigma_k)$ and $\bSigma_k$ is diagonal with entries drawn independently from Uniform$(1,2)$.
\item DGP-2 (Bernoulli): $X_{k,ij}\sim \mathrm{Bernoulli}\big(\{1+\exp(-\f_{k,i}^{\star\top}\b_{k,j}^\star)\}^{-1}\big)$.
\item DGP-3 (Poisson): $X_{k,ij}\sim \mathrm{Poisson}\big(\exp(\f_{k,i}^{\star\top}\b_{k,j}^\star)\big)$.
\end{itemize}
In DGP-1 we still fit the quasi-likelihood-based estimator with $\phi_k=1$, so this design also probes robustness to covariance misspecification.

\subsection{Adaptive choice of \texorpdfstring{$\gamma$}{gamma}}\label{subsec:sim-adaptive}

\begin{figure}[!tbp]
\centering
\begin{subfigure}[b]{0.49\textwidth}
\centering
\includegraphics[width=\textwidth]{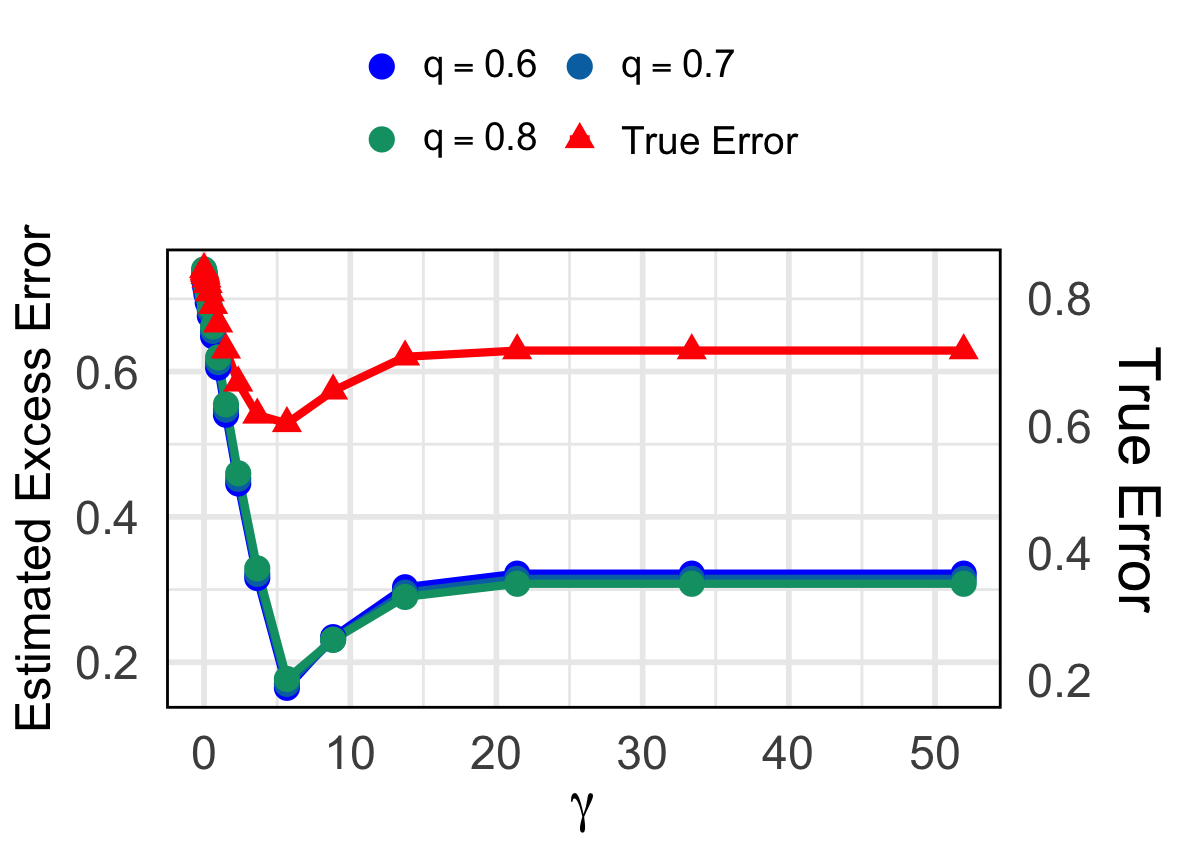}
\caption{Gaussian -- Gaussian}
\label{fig:gg-sigma-rd}
\end{subfigure}
\hfill
\begin{subfigure}[b]{0.49\textwidth}
\centering
\includegraphics[width=\textwidth]{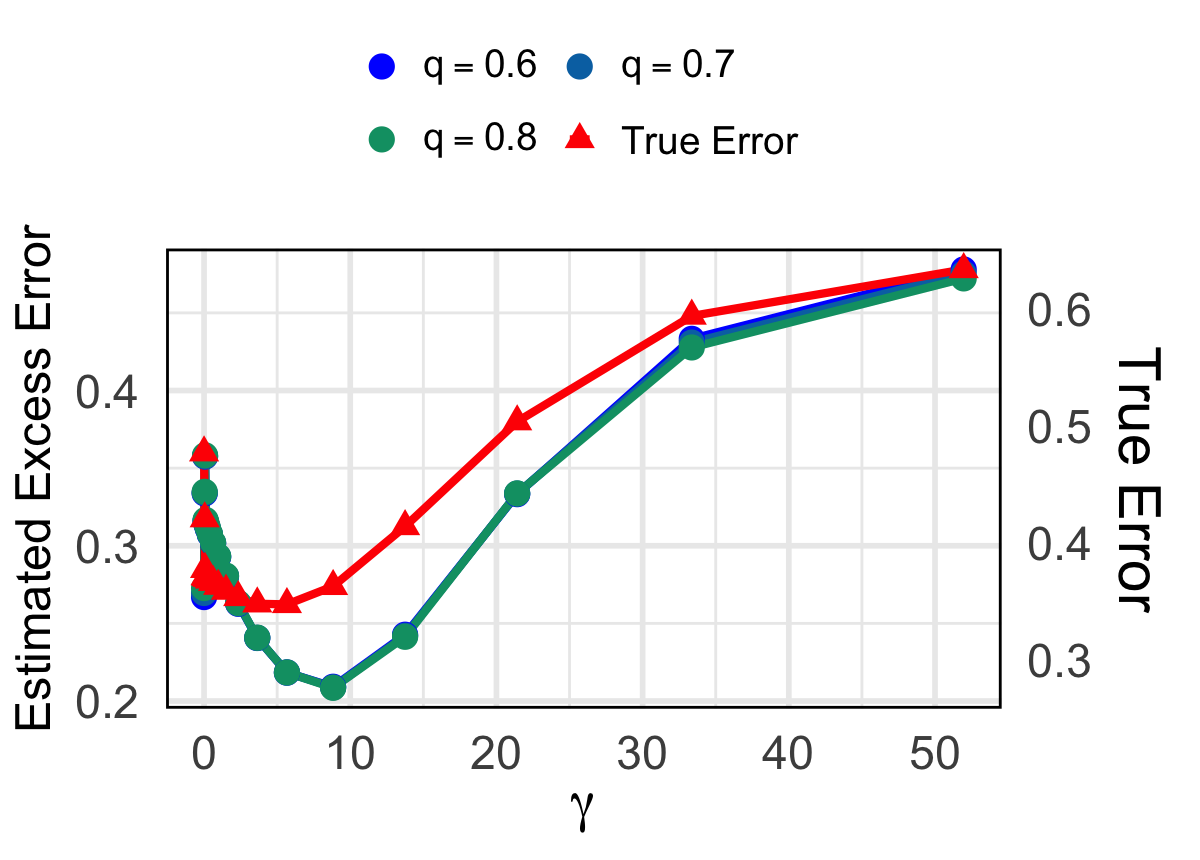}
\caption{Gaussian -- Poisson}
\label{fig:gp-sigma-rd}
\end{subfigure}
\begin{subfigure}[b]{0.49\textwidth}
\centering
\includegraphics[width=\textwidth]{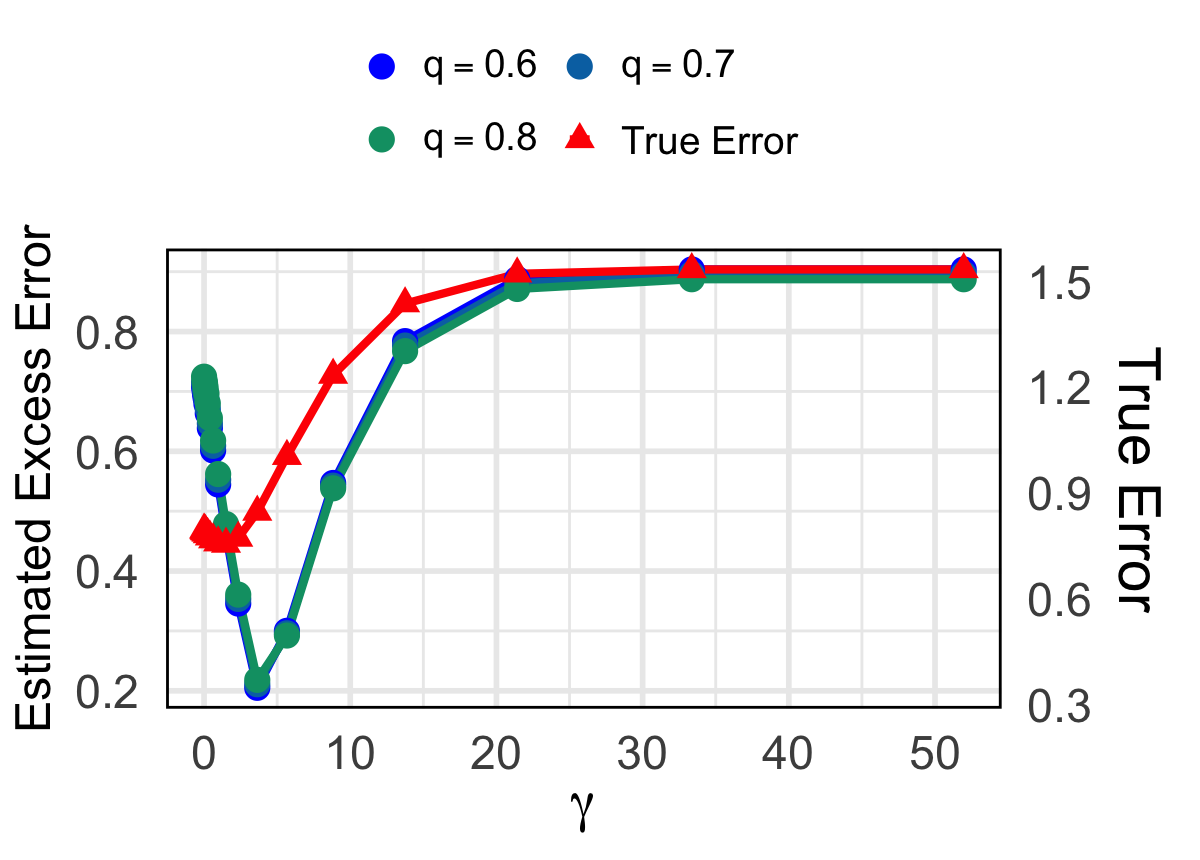}
\caption{Poisson -- Bernoulli}
\label{fig:pb-sigma-rd}
\end{subfigure}
\hfill
\begin{subfigure}[b]{0.49\textwidth}
\centering
\includegraphics[width=\textwidth]{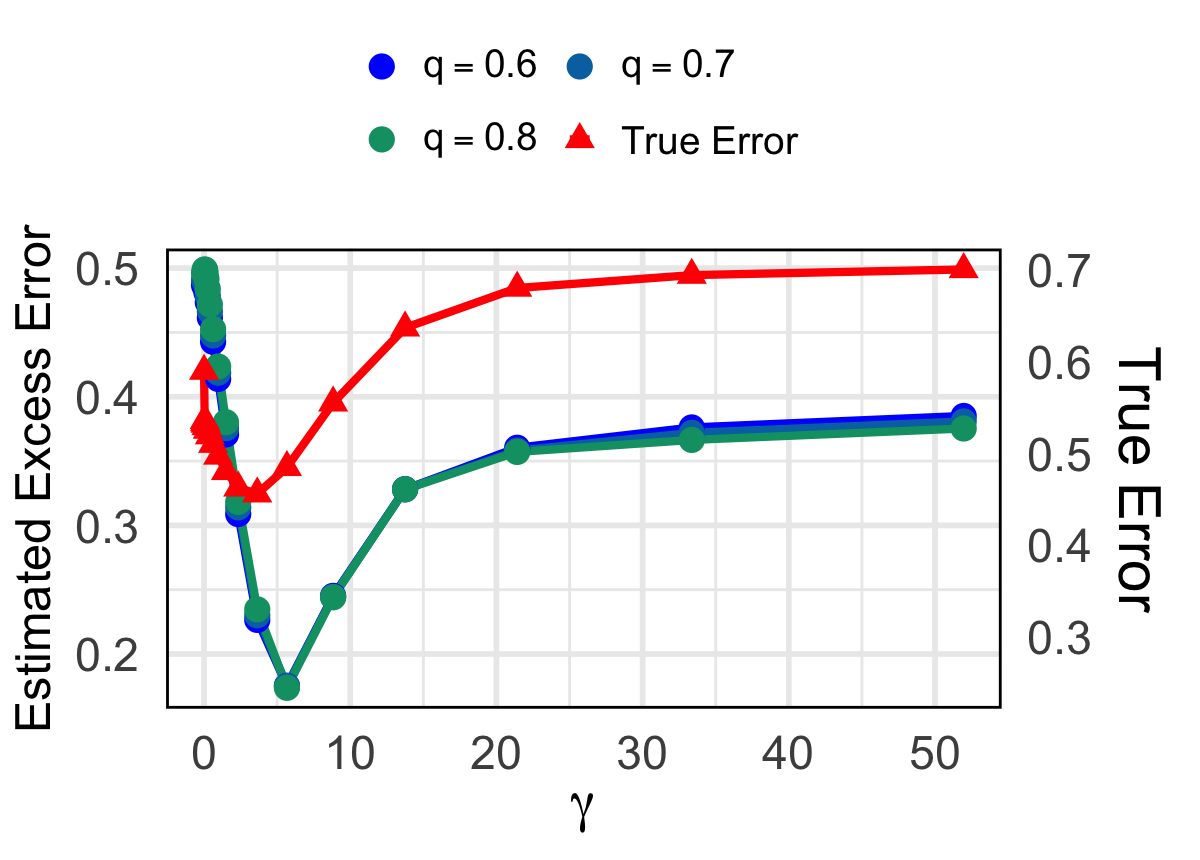}
\caption{Poisson -- Poisson}
\label{fig:pp-sigma-rd}
\end{subfigure}
\caption{Comparison of estimated and true error curves for settings $(\text{DGP-1},\text{DGP-1})$, $(\text{DGP-1},\text{DGP-3})$, $(\text{DGP-3},\text{DGP-2})$ and $(\text{DGP-3},\text{DGP-3})$. \protect{The G--L criterion and true error use the left and right axes, respectively.}}
\label{fig:sim-GL-1}
\end{figure}

\begin{figure}[!tbp]
\centering
\includegraphics[width=\textwidth]{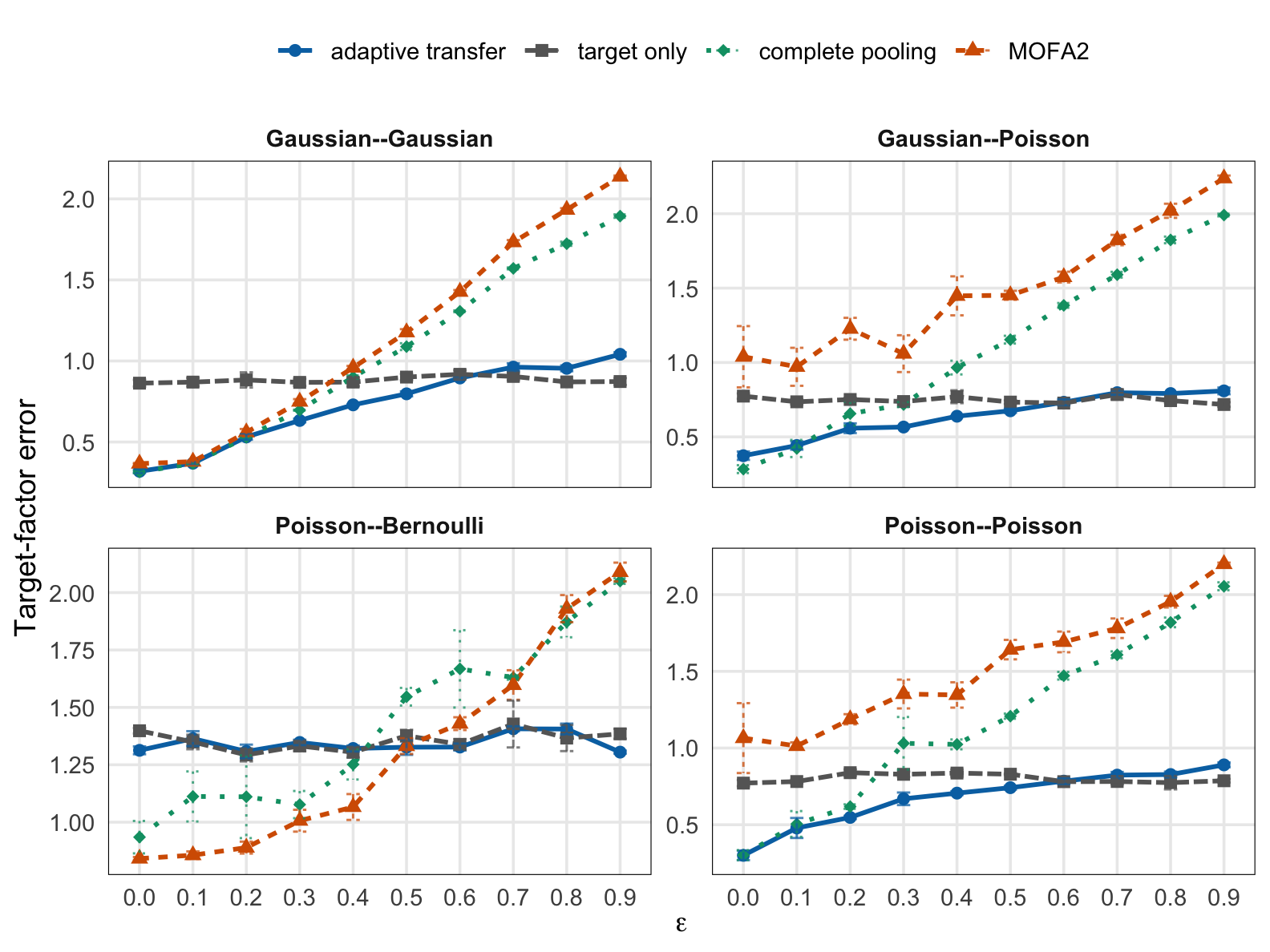}
\caption{{Target-factor error of adaptive transfer, target-only estimation, complete pooling, and MOFA2 for settings $(\text{DGP-1},\text{DGP-1})$, $(\text{DGP-1},\text{DGP-3})$, $(\text{DGP-3},\text{DGP-2})$ and $(\text{DGP-3},\text{DGP-3})$. MOFA2 is the software implementation of Multi-Omics Factor Analysis (MOFA+), which fits shared factors with view-specific loadings and likelihoods.}}
\label{fig:sim-GL-2}
\end{figure}

We set $n=150$, $d_0=d_1=50$, rank $r=3$, and use the estimator with estimated loadings and no sample splitting. We fix $\varepsilon=0.3$ in all settings, and consider four target--source pairs:
\[
\begin{array}{c|c|c|c}
\text{setting} & (s_0,s_1) & \text{bootstrap} & \text{DGP pair}\\
\hline
\text{Gaussian--Gaussian} & (0.4,2.5) & \text{Gaussian raw} & (\text{DGP-1},\text{DGP-1})\\
\text{Gaussian--Poisson} & (1.0,1.3) & \text{score} & (\text{DGP-1},\text{DGP-3})\\
\text{Poisson--Bernoulli} & (0.35,1.2) & \text{score} & (\text{DGP-3},\text{DGP-2})\\
\text{Poisson--Poisson} & (0.5,1.2) & \text{score} & (\text{DGP-3},\text{DGP-3})
\end{array}
\]
The candidate grid for $\gamma$ is log-spaced:
\[
\mathcal G=\{0\}\cup
\left\{
\sqrt{\frac{r d_0 d_1}{d_0+d_1}}
\exp\!\left(t_\ell\right):
t_\ell \text{ equally spaced } \log(0.005) \text{ to } \log(6)
\right\},
\]
with $|\mathcal G|=18$. {We use $B=500$ bootstrap draws and the empirical $q$-quantile as the stochastic error proxy, with $q\in\{0.6,0.7,0.8\}$.}
For $q\in\{0.6,0.7,0.8\}$, the selected $\gamma$ is unchanged within each setting. The selected/oracle error ratios are $1.000$, $1.044$, {$1.011$}, and {$1.057$} for (DGP-1, DGP-1), (DGP-1, DGP-3), (DGP-3, DGP-2), and (DGP-3, DGP-3), respectively.
{We compare the estimated excess error $\widehat{\Bias}_{\calI}(\gamma)+\widehat{\SE}_{\calI}(\gamma)$ with the actual target-factor error $\mathcal E(\gamma)$ over the candidate grid. In these four settings, \Cref{fig:sim-GL-1} shows that the estimator at the selected pooling strength achieves an error close to the best error on the grid. }

\subsection{Overall performance}\label{sec:sim-mofa2}

{\Cref{fig:sim-GL-2} compares the target-factor errors of TL-GFM,} target-only {estimation}, {complete pooling}, {and Multi-Omics Factor Analysis}, {using the MOFA2 implementation of }MOFA{+ }\citep{argelaguet2018multi,argelaguet2020mofa+}. {This }probabilistic multi-view model estimates a shared latent score matrix together with view-specific loading matrices and supports the Gaussian, Poisson, and Bernoulli likelihoods used {here}.

We use the same simulation design as above, with $n=150$, $d_0=d_1=50$ and $r=3$, and consider the same four DGP settings in \Cref{subsec:sim-adaptive}. We use family-specific target and source signal strengths and vary the mismatch over $\varepsilon\in\{0.0, 0.1, \cdots, 0.9\}$. The signal strengths for four settings are (DGP-1, DGP-1): $(0.40,1.2)$; (DGP-1, DGP-3): $(0.50,1.0)$; (DGP-3, DGP-2): $(0.20,0.7)$; (DGP-3, DGP-3): $(0.35,1.0)$.
{The three TL-GFM fits use the same estimated loadings, with $\gamma=0$ for target-only estimation and $\gamma=\infty$ for complete pooling. We use the same candidate grid as in \Cref{subsec:sim-adaptive}, with $B=15$ bootstrap draws and $q=0.8$. We report the factor error $n^{-1/2}\min_{\bQ\in\mathbb O_{r,r}}\fro{\hat\bF_0\bQ-\bF_0^\star}$, centering and standardizing the MOFA2 factors before comparison. Curves show averages over three independent replicates, with error bars of one standard error.}
When $\varepsilon$ is small, MOFA's complete-pooling assumption is close to the data-generating mechanism and can be competitive. As $\varepsilon$ increases, the shared-factor constraint may over-borrow from the source view, while the adaptive TL-GFM estimator can move toward weaker transfer.

\section{Real-data applications}
\label{sec:real-data}

{Our two real-data applications concern} {latent ability estimation for large language models and missing-data imputation in macroeconomic panels. The row split in Section~\ref{subsec:sample-splitting} is used for the theoretical guarantees; these applications estimate loadings and perform transfer on the same observed data.}

\subsection{LLM reasoning benchmark}
\label{subsec:real-lart}

{We analyze the LaRT benchmark of \citet{xu2025latency}\footnote{The dataset is available at \url{https://github.com/Toby-X/Latency-Response-Theory-Model}.}, which records the answers of $128$ LLM--prompt pairs. Each row $i$  corresponds to an LLM under
one prompting condition, and each column $j$ to a mathematics item from AIME 2024, AIME 2025,
or AMC 2023.  For each answer, the data contain its correctness and the length of its chain-of-thought (CoT). We estimate the latent reasoning ability of each LLM--prompt pair with correctness as the target view and CoT length as the source view. We assess the estimated factors by predicting held-out correctness.

The target matrix $\bX_0\in\{0,1\}^{128\times100}$ records correctness on all 100 items. We identify constant target items within each fit and evaluate predictions on all items. For the source, we take $\log(1+\text{CoT length})$ and center each column using available entries to obtain $\bX_1\in\RR^{128\times100}$. We fit a logistic generalized latent factor model for target data $\bX_0$:}
\[
\PP(X_{0,ij}=1\mid \f_{0,i})
=
\brac{1+\exp\{-(a_j+\b_{0,j}^{\top}\f_{0,i})\}}^{-1}.
\]
{This is a multidimensional item response model \citep[Example~1]{chen2022determining}, where $\f_{0,i}\in\RR^r$ represents latent ability, $\b_{0,j}\in\RR^r$ contains the item discrimination coefficients, and $a_j$ reflects item difficulty. Such models have also been used for LLM evaluation \citep{huang2026glfm,xu2025latency}. For the source data $\bX_1$, we fit a Gaussian factor model, in line with log-normal models for response times \citep{vanderlinden2006lognormal,xu2025latency}.}

{For a given rank $r$, we estimate $(\hat a_j,\hat\bB_0)$ by regularized marginal likelihood using \texttt{mirt} \citep{chalmers2012mirt} and $\hat\bB_1$ from the Gaussian model. We compute target scores with ridge $0.01$, match the factor means and covariances and align their directions, then solve \eqref{eq:estB-def} with the same ridge and fixed item parameters. Adaptive pooling selects $\gamma$ by \Cref{alg:GL} with the score-bootstrap proxy of \Cref{alg:bootstrap}; target-only estimation and complete pooling use $\gamma=0$ and $\gamma=\infty$ with the same item estimates (\Cref{app:lart-estimation}).}

{For the prediction task, we follow the design of \citet[Section~7.2.1]{xu2025latency}. For $28$ evaluation rows, correctness and CoT lengths on $20$ of the $100$ items are hidden, and the hidden correctness is predicted by
\[
\hat p_{ij}^{\gamma}
=\brac{1+\exp\{-(\hat a_j+\hat\b_{0,j}^{\top}\hat\f_{0,i}^{\gamma})\}}^{-1},
\]
with the factor estimated from the remaining $80$ items. The item parameters of the hidden items are estimated from the other $100$ rows, which are fully observed (\Cref{app:lart-forward-calibration}). Raw mean predicts each hidden response by the proportion of correct answers among the observed items in the same row. We select the rank that minimizes the held-out mean absolute error (MAE) of Adaptive pooling over $r=1,\ldots,10$. At the selected rank $r=5$, Adaptive pooling has the lowest MAE among the four methods (\Cref{tab:app-lart-response-prediction}).}

\begin{table}[!htbp]
\centering\small
\caption{{Held-out MAE at the rank selected by Adaptive pooling on the LaRT benchmark. Each evaluation row has 80 observed and 20 held-out items.} {Entries are means across five random row partitions, with standard errors in parentheses.}}
\label{tab:app-lart-response-prediction}
\begin{tabular}{lcccc}
\toprule
Rank $r$ & Raw mean & Target-only & Complete pooling & Adaptive pooling \\
\midrule
5 & 0.32995 {(0.01037)} & 0.18093 {(0.00631)}
  & 0.17963 {(0.00407)} & \textbf{0.17489} {(0.00544)} \\
\bottomrule
\end{tabular}
\end{table}

\FloatBarrier
\subsection{FRED-MD target-panel imputation}
\label{subsec:fred-md}

We consider the FRED-MD dataset \citep{mccracken2016fred} and follow the empirical design in \citet{duan2024target}. We use the December 2021 archival FRED-MD vintage over January 1960 through December 2020. After applying the preprocessing procedure in \citet{mccracken2016fred}, trimming to the common monthly sample, and standardizing each transformed series, the working panel has $n=732$ months and $120$ variables. {Rows correspond to months and columns to macroeconomic series.} The target {matrix $\bX_0\in\RR^{n\times d_0}$} contains $d_0=19$ interest-rate and exchange-rate variables, and the source {matrix $\bX_1\in\RR^{n\times d_1}$} contains {the other }$d_1=101$ variables.

{The goal is to impute missing target entries using the observed target entries and the source panel. Related macroeconomic series may improve imputation even when the two panels have different underlying factors. Let $\Omega_{\mathrm{mask}}\subset[n]\times[d_0]$ denote the indices of target entries whose true values are withheld from loading and factor estimation after preprocessing and used for evaluation, and the source panel remains fully observed.} We evaluate four masking designs: missing at random {with each target entry masked independently with probability $0.4$}, a block-missing design for seven interest-rate series from January 1980 through December 2009, a low-frequency design that keeps January target observations and masks February through December, and a censoring design that masks target entries with absolute standardized value above $0.6$. The variable list and masking details are given in \Cref{app:fred-md-details}.

The methods compared are Target PCA{ \citep{duan2024target}}, TL-GFM with $\gamma=0$, TL-GFM with $\gamma=\infty$, and TL-GFM with the adaptive Gaussian raw-data bootstrap G--L selector {(\Cref{alg:gaussian-bootstrap}) }at quantile level $q=0.70$. {We compare all methods for factor numbers $r=1,\ldots,5$.} The TL-GFM row update uses a feasible GLS row objective based on a shrinkage estimate of the residual covariance. {The fitting and bootstrap procedures are described in \Cref{app:fred-md-details}.}

\begin{samepage}
{Writing $\widehat X_{0,ij}$ for the imputed target entries, we report the relative MSE
\[
\operatorname{relMSE}
=
\frac{\sum_{(i,j)\in\Omega_{\mathrm{mask}}}(\widehat X_{0,ij}-X_{0,ij})^2}
{\sum_{(i,j)\in\Omega_{\mathrm{mask}}}X_{0,ij}^2}.
\]
}
\end{samepage}

\begin{table}[!tbp]
\centering
{
\caption{Imputation relative MSE on the FRED-MD target panel. Rank is varied from 1 to 5; missing-at-random entries are averaged over 100 repetitions. Boldface indicates the smallest error for each observation pattern and rank.}
\label{tab:fred-md-tpca-style-rmse}
\small
\resizebox{\textwidth}{!}{\begin{tabular}{llrrrrr}
\toprule
Observation pattern & Method & $r=1$ & $r=2$ & $r=3$ & $r=4$ & $r=5$ \\
\midrule
Missing at random (40\%) & Target PCA & 0.984 & 0.783 & 0.543 & 0.498 & 0.476 \\
Missing at random (40\%) & TL-GFM adaptive $\gamma$ & \textbf{0.747} & \textbf{0.445} & \textbf{0.450} & \textbf{0.450} & \textbf{0.463} \\
Missing at random (40\%) & Target-only & 0.749 & 0.452 & 0.560 & 0.662 & 0.844 \\
Missing at random (40\%) & Complete pooling & 1.124 & 0.909 & 1.011 & 1.031 & 1.073 \\
Block missing (18\%) & Target PCA & \textbf{0.966} & 0.982 & 0.980 & 0.967 & 0.776 \\
Block missing (18\%) & TL-GFM adaptive $\gamma$ & 1.019 & \textbf{0.966} & \textbf{0.722} & \textbf{0.729} & \textbf{0.761} \\
Block missing (18\%) & Target-only & 1.019 & 1.451 & 0.762 & 0.776 & 0.830 \\
Block missing (18\%) & Complete pooling & 1.027 & 1.301 & 1.030 & 0.986 & 0.920 \\
Low frequency, anchored (92\%) & Target PCA & 1.004 & \textbf{0.922} & \textbf{1.133} & \textbf{1.132} & \textbf{1.129} \\
Low frequency, anchored (92\%) & TL-GFM adaptive $\gamma$ & \textbf{0.941} & 1.128 & 1.180 & 1.178 & 1.210 \\
Low frequency, anchored (92\%) & Target-only & 0.948 & 1.140 & 1.213 & 1.210 & 1.250 \\
Low frequency, anchored (92\%) & Complete pooling & 1.034 & 1.155 & 1.190 & 1.175 & 1.194 \\
Censoring (40\%) & Target PCA & 0.995 & 0.995 & 0.991 & 0.987 & 0.971 \\
Censoring (40\%) & TL-GFM adaptive $\gamma$ & \textbf{0.949} & \textbf{0.894} & \textbf{0.901} & \textbf{0.869} & \textbf{0.906} \\
Censoring (40\%) & Target-only & 0.954 & 0.921 & 0.989 & 1.117 & 1.278 \\
Censoring (40\%) & Complete pooling & 0.985 & 0.985 & 0.978 & 0.982 & 0.981 \\
\bottomrule
\end{tabular}}%
}
\end{table}

{
In \Cref{tab:fred-md-tpca-style-rmse}, adaptive TL-GFM has lower relative MSE than Target PCA at all ranks under random missingness and censoring, and at ranks $2$--$5$ under block missingness. Target PCA performs better at ranks $2$--$5$ in the low-frequency design. Adaptive TL-GFM has lower error than Target-only in all 20 reported pattern--rank averages.
}

{%
\section{Discussion}\label{sec:discussion}
In this paper, we have proposed an adaptive transfer learning method for generalized latent factor models. The method uses a data-driven pooling strength to borrow information from an auxiliary view while allowing the source and target factors to differ. Our nonasymptotic analysis quantifies the reduction in stochastic error and the bias introduced by pooling.

There are several directions for future research. First, it would be useful to extend the theory to missing data, which changes the amount of information available from each view. The FRED-MD analysis shows that gains from pooling depend on both the missingness pattern and the number of factors. Error bounds that account for these features would help guide the choice of rank and pooling strength.

A second direction is to incorporate multiple source views, with a separate pooling strength for each source. The sources may differ in both the precision of their factor estimates and their discrepancy from the target, and dependence among them may limit the additional information they provide. The main problem is to choose these strengths jointly and characterize when combining several sources improves on using the best single source.
}%
{
\section*{Acknowledgements and use of AI}
Kaizheng Wang's research is supported by an NSF grant DMS-2515679. The authors developed the main result in 2025 and the spring of 2026, when AI tools offered more limited help with mathematics. They used AI tools to generate plots and write code, as well as to check for errors and search for references. The authors wrote the manuscript and take responsibility for its content.
}
{%
\clearpage
\appendix
\section*{Supplementary Material}
\addcontentsline{toc}{section}{Supplementary Material}
The supplement is organized as follows. Section~\ref{sec:roadmap} explains the proof strategy and proves the Gaussian warmup result. Section~\ref{sec:implement-PGD} gives the proximal-gradient implementation. Section~\ref{app:real-data-details} records preprocessing, validation and masking details for the data analyses. Section~\ref{app:loading-details} states the detailed quasi-likelihood initialization result. Sections~\ref{app:notation}, \ref{app:technical-lemmas} and~\ref{app:formal} collect notation and auxiliary results. Section~\ref{app:main-proofs} proves the main general-model results, and Section~\ref{app:lemma-proofs} supplies the remaining proofs.
}

\section{Proof roadmap}\label{sec:roadmap}

The proof of \Cref{thm:main-ind-bound} separates the effect of transfer from the errors introduced by estimating the loadings and approximating the losses. We first replace the estimated loadings by their true values, obtaining $\check\f_{k,i}^{\gamma}$, and then replace each row loss by its quadratic expansion, obtaining $\wt\f_{k,i}^{\gamma}$. Finally, we shift the source quadratic loss so that it is centered at the target factor, while keeping its random score unchanged. The resulting estimator, $\bar\f_{k,i}^{\gamma}$, corresponds to a problem with no source--target factor discrepancy.

For each row $i$, these comparison estimators are defined by
\begin{align}
(\check\f_{0,i}^{\gamma},\check\f_{1,i}^{\gamma})
&\in
\argmin_{\f_0,\f_1\in\RR^r}
\ebrac{\ell_{0,i}(\f_0,\bB_0^\star)+\ell_{1,i}(\f_1,\bB_1^\star)+\gamma\op{\f_0-\f_1}},
\label{eq:oracleB-def}
\\
(\wt\f_{0,i}^{\gamma},\wt\f_{1,i}^{\gamma})
&\in
\argmin_{\f_0,\f_1\in\RR^r}
\ebrac{\wt\ell_{0,i}(\f_0,\bB_0^\star)+\wt\ell_{1,i}(\f_1,\bB_1^\star)+\gamma\op{\f_0-\f_1}},
\label{eq:quad-approx-def}
\\
(\bar\f_{0,i}^{\gamma},\bar\f_{1,i}^{\gamma})
&\in
\argmin_{\f_0,\f_1\in\RR^r}
\ebrac{\wt\ell_{0,i}(\f_0,\bB_0^\star)+\bar\ell_{1,i}(\f_1,\bB_1^\star)+\gamma\op{\f_0-\f_1}},
\label{eq:ideal-quad-approx-def}
\end{align}
where
\[
\wt \ell_{k,i}(\f,\bB_k^\star)
:=
\ell_{k,i}(\f_{k,i}^\star,\bB_k^\star)
+\inp{\f-\f_{k,i}^\star}{\g_{k,i}^\star}
+\tfrac12\inp{\f-\f_{k,i}^\star}{\bH_{k,i}^\star(\f-\f_{k,i}^\star)},
\]
and
\[
\bar \ell_{1,i}(\f,\bB_1^\star)
:=
\ell_{1,i}(\f_{1,i}^\star,\bB_1^\star)
+\inp{\f-\f_{0,i}^\star}{\g_{1,i}^\star}
+\tfrac12\inp{\f-\f_{0,i}^\star}{\bH_{1,i}^\star(\f-\f_{0,i}^\star)}.
\]
Complete pooling in this quadratic problem gives $\bar\f_{0,i}^{\infty}$, whose error relative to $\f_{0,i}^\star$ yields the bound $\Base$. The difference between $\wt\f_{0,i}^{\gamma}$ and $\bar\f_{0,i}^{\gamma}$ accounts for source--target factor discrepancy, while the difference between $\bar\f_{0,i}^{\gamma}$ and $\bar\f_{0,i}^{\infty}$ accounts for the additional stochastic error at pooling strength $\gamma$. Their bounds yield $\Bias_i(\gamma)$ and $\SE_i(\gamma)$, respectively. The quadratic approximation error is absorbed into these bounds under the stated signal conditions, and $\Nuis_i$ accounts for estimation of the loadings.

The adaptive proofs focus on the residual fluctuation
\[
W_{\calI}^{\rm ideal}(\gamma)
:=\frac{\fro{\bar\bF_{0,\calI}^{\gamma}-\bar\bF_{0,\calI}^{\infty}}}{\sqrt{n_*}}.
\]
The goal is to show that the bootstrap provides an upper bound for this quantity that is also close to its size. This allows comparisons between estimates at different pooling strengths to distinguish the effect of source--target factor discrepancy from random variation.

In \Cref{thm:gaussian-adaptive}, the losses are already quadratic and the scores are Gaussian. With known loadings and noise covariances, the Gaussian bootstrap reproduces the distribution of the ideal residual fluctuation. The proof shows that estimating these quantities and using finitely many bootstrap draws introduces only the errors recorded in the theorem. The resulting SE proxy can therefore be used in the Goldenshluger--Lepski comparisons.

For \Cref{thm:adaptive-EF}, we must also justify using Gaussian draws for non-Gaussian data. After the quadratic approximation, the randomness enters through the scores. In a canonical family, each score has covariance equal to the corresponding loss Hessian, which suggests replacing it by a Gaussian vector with that covariance. Write
\[
W_{\calI}^{\rm G}(\gamma)
:=\frac{\fro{\bU_{0,\calI}^{\gamma}-\bU_{0,\calI}^{\infty}}}{\sqrt{n_*}}
\]
for the residual fluctuation of this Gaussian surrogate, defined in \eqref{eq:oracle-gaussian-score-completion}. The main difficulty is that strong pooling can make the remaining variation very small. We therefore compare the second moments of the two residual fluctuations relative to their size, and show that substituting the pilot Hessians preserves this comparison. This keeps the bootstrap calibration accurate even when the two views have very different signal strengths.

Once these bootstrap bounds are established, the Goldenshluger--Lepski comparisons bound the error of the selected estimate by the best bias--SE trade-off on the grid. Adding the oracle pooling rate and the loading-estimation error bound gives the two adaptive guarantees.

\subsection{Proof of the Gaussian warmup}\label{app:warmup-proof}
This section derives the explicit transfer path and proves the finite-sample guarantee in Theorem~\ref{thm:warmup}.

\begin{proof}[Derivation of \eqref{eq:warmup-solution}]
Suppress the row index. For finite $\gamma$, the optimality conditions are
\[
\lambda_0(\hat\f_0^\gamma-\z_0)+\gamma\s=\bzero,
\qquad
\lambda_1(\hat\f_1^\gamma-\z_1)-\gamma\s=\bzero,
\qquad
\s\in\partial\|\hat\f_0^\gamma-\hat\f_1^\gamma\|.
\]
Adding the first two equations gives
\[
\lambda_0\hat\f_0^\gamma+\lambda_1\hat\f_1^\gamma
=\lambda_0\z_0+\lambda_1\z_1.
\]
Subtracting the corresponding expressions for the factors gives
\[
\hat\f_0^\gamma-\hat\f_1^\gamma
=\z_0-\z_1-\gamma(\lambda_0^{-1}+\lambda_1^{-1})\s.
\]
If the factors differ, $\s$ is their normalized difference, so
\[
\hat\f_0^\gamma-\hat\f_1^\gamma
=\left(1-
\frac{\gamma(\lambda_0^{-1}+\lambda_1^{-1})}{\|\z_0-\z_1\|}
\right)_+(\z_0-\z_1).
\]
The factors coincide exactly when
$\|\z_0-\z_1\|\le\gamma(\lambda_0^{-1}+\lambda_1^{-1})$,
because at a zero difference the subgradient can be any vector of norm at most one. Combining these facts with the weighted-sum identity proves \eqref{eq:warmup-solution}; strict convexity gives uniqueness for finite $\gamma$. The constrained problem $\f_0=\f_1$ gives the stated solution at $\gamma=\infty$.
\end{proof}

\begin{proof}[Derivation of \eqref{eq:warmup-exact-risk} and proof of Theorem~\ref{thm:warmup}]
The Gaussian vectors
$\boldsymbol\xi_{0,i}-\boldsymbol\xi_{1,i}$ and
$(\lambda_0\boldsymbol\xi_{0,i}+\lambda_1\boldsymbol\xi_{1,i})/(\lambda_0+\lambda_1)$
are independent because their cross-covariance is
\[
\frac{\lambda_0\lambda_0^{-1}-\lambda_1\lambda_1^{-1}}
{\lambda_0+\lambda_1}\bI_r=\bzero.
\]
Their covariances are
$(\lambda_0^{-1}+\lambda_1^{-1})\bI_r$ and
$(\lambda_0+\lambda_1)^{-1}\bI_r$, respectively, and different rows are independent. To compare the estimators with and without factor discrepancy, use the same noises and replace the source factor by the target factor. Therefore, for each row $i$,
\begin{equation}\label{eq:warmup-error-identity}
\bar\f_{0,i}^\gamma-\f_{0,i}^\star
=\frac{\lambda_0\boldsymbol\xi_{0,i}+\lambda_1\boldsymbol\xi_{1,i}}
{\lambda_0+\lambda_1}+\frac{\lambda_1}{\lambda_0+\lambda_1}
\left(1-
\frac{\gamma(\lambda_0^{-1}+\lambda_1^{-1})}
{\|\boldsymbol\xi_{0,i}-\boldsymbol\xi_{1,i}\|}
\right)_+
(\boldsymbol\xi_{0,i}-\boldsymbol\xi_{1,i}).
\end{equation}
The two terms are independent and the first has mean zero. When there is no factor discrepancy, $\hat\f_{0,i}^\gamma=\bar\f_{0,i}^\gamma$; taking squared norms and expectations therefore proves \eqref{eq:warmup-exact-risk}.
In particular,
\[
\bar\f_{0,i}^\infty
=\f_{0,i}^\star+
\frac{\lambda_0\boldsymbol\xi_{0,i}+\lambda_1\boldsymbol\xi_{1,i}}
{\lambda_0+\lambda_1}.
\]
For finite $\gamma$, the map
\[
\u\longmapsto
\min\left\{1,
\frac{\gamma(\lambda_0^{-1}+\lambda_1^{-1})}{\|\u\|}
\right\}\u
\]
is Euclidean projection onto the closed ball of radius
$\gamma(\lambda_0^{-1}+\lambda_1^{-1})$, with value zero at $\u=\bzero$. It is nonexpansive and its norm is bounded by that radius. Applying these two properties to $\z_{0,i}-\z_{1,i}$ and $\boldsymbol\xi_{0,i}-\boldsymbol\xi_{1,i}$ gives
\[
\|\hat\f_{0,i}^\gamma-\bar\f_{0,i}^\gamma\|
\le\min\left\{
\frac{\lambda_1}{\lambda_0+\lambda_1}
\|\f_{0,i}^\star-\f_{1,i}^\star\|,
\frac{2\gamma}{\lambda_0}\right\}.
\]
At $\gamma=\infty$, the same difference is
$-\frac{\lambda_1}{\lambda_0+\lambda_1}(\f_{0,i}^\star-\f_{1,i}^\star)$.
After summing squared row norms and taking square roots,
\begin{equation}\label{eq:warmup-bias-proof}
\frac{\|\hat\bF_0^\gamma-\bar\bF_0^\gamma\|_{\rm F}}{\sqrt n}
\le\Bias(\gamma)
\quad\text{for every }\gamma\in[0,\infty].
\end{equation}
For a standard Gaussian vector $\g\in\RR^m$, Gaussian concentration and $\EE\|\g\|\le\sqrt m$ yield
$\PP\{\|\g\|>\sqrt m+\sqrt{2t}\}\le e^{-t}$.
Apply this inequality to each
$(\boldsymbol\xi_{0,i}-\boldsymbol\xi_{1,i})/\sqrt{\lambda_0^{-1}+\lambda_1^{-1}}$
with $t=\log(2n/\alpha)$ and to the stacked vector
$\sqrt{\lambda_0+\lambda_1}(\bar\f_{0,i}^\infty-\f_{0,i}^\star)_{i=1}^n$
with $t=\log(2/\alpha)$. A union bound gives an event of probability at least $1-\alpha$ on which
\begin{equation}\label{eq:warmup-event}
\begin{aligned}
\max_{i\in[n]}\|\boldsymbol\xi_{0,i}-\boldsymbol\xi_{1,i}\|
\le\sqrt{\lambda_0^{-1}+\lambda_1^{-1}}
\left(\sqrt r+\sqrt{2\log(2n/\alpha)}\right), \qquad\frac{\|\bar\bF_0^\infty-\bF_0^\star\|_{\rm F}}{\sqrt n}
\le\Base.
\end{aligned}
\end{equation}
Work on this event for the rest of the proof. Soft-thresholding shortens a vector without changing its direction. Thus, for any $\gamma'\le\gamma$, including the endpoint $\infty$,
\begin{align}
\frac{\|\bar\bF_0^\gamma-\bar\bF_0^\infty\|_{\rm F}}{\sqrt n}
&\le\SE(\gamma),\label{eq:warmup-residual-proof}\\
\frac{\|\bar\bF_0^\gamma-\bar\bF_0^{\gamma'}\|_{\rm F}}{\sqrt n}
&\le\frac{\|\bar\bF_0^{\gamma'}-\bar\bF_0^\infty\|_{\rm F}}{\sqrt n}
\le\SE(\gamma').\label{eq:warmup-increment-proof}
\end{align}
At $\gamma=\infty$, the right side of \eqref{eq:warmup-residual-proof} is understood as zero. Combining \eqref{eq:warmup-bias-proof}--\eqref{eq:warmup-residual-proof} proves \eqref{eq:warmup-fixed-bound} simultaneously for every $\gamma$.

For the adaptive statement, since $\Bias$ is nondecreasing, \eqref{eq:warmup-bias-proof} and \eqref{eq:warmup-increment-proof} imply
\[
\begin{aligned}
\frac{\|\hat\bF_0^\gamma-\hat\bF_0^{\gamma'}\|_{\rm F}}{\sqrt n}
&\le\Bias(\gamma)+\Bias(\gamma')+\SE(\gamma')\\
&\le2\Bias(\gamma)+\SE(\gamma'),
\qquad\gamma'<\gamma.
\end{aligned}
\]
Consequently $\widehat{\Bias}(\gamma)\le2\Bias(\gamma)$ on the entire grid. Fix any candidate $\gamma\in\calG$.
If $\hat\gamma\le\gamma$, monotonicity of $\Bias$ gives
\begin{align*}
\frac{\|\hat\bF_0^{\hat\gamma}-\bar\bF_0^\infty\|_{\rm F}}{\sqrt n}
&\le\Bias(\hat\gamma)+\SE(\hat\gamma)\\
&\le\Bias(\gamma)+\widehat{\Bias}(\gamma)+\SE(\gamma)\\
&\le3\Bias(\gamma)+\SE(\gamma).
\end{align*}
If $\hat\gamma>\gamma$, the comparison with $\gamma$ in the definition of $\widehat{\Bias}(\hat\gamma)$ instead yields
\begin{align*}
\frac{\|\hat\bF_0^{\hat\gamma}-\bar\bF_0^\infty\|_{\rm F}}{\sqrt n}
&\le\widehat{\Bias}(\hat\gamma)+\SE(\gamma)
+\Bias(\gamma)+\SE(\gamma)\\
&\le\widehat{\Bias}(\gamma)+\SE(\gamma)
+\Bias(\gamma)+2\SE(\gamma)\\
&\le3\{\Bias(\gamma)+\SE(\gamma)\}.
\end{align*}
Adding
$n^{-1/2}\|\bar\bF_0^\infty-\bF_0^\star\|_{\rm F}\le\Base$
and minimizing over $\gamma$ proves \eqref{eq:warmup-adaptive-bound}.
At $\gamma=0$, the criterion in this oracle bound is
\[
\sqrt{\frac{\lambda_1}{\lambda_0(\lambda_0+\lambda_1)}}
\left(\sqrt r+\sqrt{2\log(2n/\alpha)}\right).
\]
At
$\sqrt{\lambda_0\lambda_1/(\lambda_0+\lambda_1)}
(\sqrt r+\sqrt{2\log(2n/\alpha)})$ or $\infty$, it is at most
\[
\frac{\lambda_1}{\lambda_0+\lambda_1}
\frac{\|\bF_0^\star-\bF_1^\star\|_{\rm F}}{\sqrt n}.
\]
Their minimum proves \eqref{eq:warmup-adaptive-simple}.
\end{proof}

\section{Implementation: Proximal Gradient Descent}\label{sec:implement-PGD}
{This section gives the numerical updates for the row-wise convex problem. The likelihood gradient is followed by an explicit proximal step for the factor difference.}
We consider the implementation of PGD of the following convex optimization problem for $\forall i\in[n]$:
\begin{align*}
\bbrac{\hat\f_{0,i}^{\gamma},\hat\f_{1,i}^{\gamma}}\in &\argmin_{\f_0,\f_1\in \RR^{r}}\ebrac{\ell_{0,i}(\f_0,\hat\bB_0)+\ell_{1,i}(\f_1,\hat\bB_1)+\gamma\op{\f_{0}-\f_{1}}}.
\end{align*}
Denote $\btheta:=(\f_0^\top,\f_1^\top)^\top$ and $\hat\btheta_i^\gamma:=(\hat\f_{0,i}^{\gamma\top},\hat\f_{1,i}^{\gamma\top})^\top$. We can then denote $F_i(\btheta):=\ell_{0,i}(\f_0,\hat\bB_0)+\ell_{1,i}(\f_1,\hat\bB_1)$ and $g(\btheta):=\gamma\op{\f_0-\f_1}$. Let $\text{prox}_{\eta g}(\x):=\argmin_{\u}\ebrac{g(\u )+\frac{1}{2\eta}\op{\u-\x}^2}$ be the proximal mapping of the convex function $g$. Choose $0<\eta\le L_i^{-1}$ when $\nabla F_i$ is $L_i$-Lipschitz, or use backtracking. Our update becomes
\begin{align*}
\btheta^{(t+1)}_i=\text{prox}_{\eta g}\brac{\btheta_i^{(t)}-\eta\nabla F_i\bbrac{\btheta_i^{(t)}}},\qquad t=0, \ldots,T-1 .
\end{align*}
Specifically, let $\bmu_{k,i}(\f):=({\psi_k'}(\f^\top\hat\b_{k,j}))_{j=1}^{d_k}$. Then
\begin{align*}
\nabla F_i(\btheta)=\begin{bmatrix}
\nabla_{\f }\ell_{0,i}(\f_0,\hat\bB_0)\\
\nabla_{\f }\ell_{1,i}(\f_1,\hat\bB_1)
\end{bmatrix}=\begin{bmatrix}
\sum_{j=1}^{d_0}\sqbrac{{\psi_0'}\bbrac{\f_{0}^{\top}\hat\b_{0,j}}-X_{0,ij}}\hat\b_{0,j}\\
\sum_{j=1}^{d_1}\sqbrac{{\psi_1'}\bbrac{\f_{1}^{\top}\hat\b_{1,j}}-X_{1,ij}}\hat\b_{1,j}
\end{bmatrix}=\begin{bmatrix}
-\hat\bB_{0}^\top \sqbrac{\x_{0,i}-\bmu_{0,i}(\f_0)} \\
-\hat\bB_{1}^\top \sqbrac{\x_{1,i}-\bmu_{1,i}(\f_1)}
\end{bmatrix}
\end{align*}
In addition, let $\u:=\brac{\u_0^{\top },\u_1^{\top}}^\top\in\RR^{2r}$ and $\u^\star=\brac{\u_0^{\star\top },\u_1^{\star\top}}^\top:= \text{prox}_{\eta g}(\x)$. Then we have
\begin{align*}
(\u_0^\star,\u_1^\star)\in \argmin_{\u_0,\u_1\in\RR^{r}}\ebrac{\gamma\op{\u_0-\u_1}+\frac{1}{2\eta}\op{\u_0-\x_0}^2+\frac{1}{2\eta}\op{\u_1-\x_1}^2}.
\end{align*}
We do change of variable by letting
\begin{align*}
\bar\x=\frac{\x_0+\x_1}{2},\qquad \d_x:=\x_0-\x_1,\qquad \bar\u:=\frac{\u_0+\u_1}{2},\qquad \d_u:=\u_0-\u_1.
\end{align*}
Note that $\op{\u_0-\x_0}^2+\op{\u_1-\x_1}^2=2\bbrac{\op{\bar\u-\bar\x}^2+\frac{1}{4}\op{\d_u-\d_x}^2}$. Then we have
\begin{align*}
(\bar\u^\star,\d_u^\star)\in\argmin_{\bar\u ,\d_u\in\RR^{r}}\ebrac{\eta\gamma\op{\d_u}+\op{\bar\u-\bar\x}^2+\frac{1}{4}\op{\d_u-\d_x}^2}.
\end{align*}
Note that $\bar\u$ only shows up in $\op{\bar\u-\bar\x}^2$, and hence $\bar\u^\star=\bar\x$ and the problem becomes
\begin{align*}
\d_u^\star\in\argmin_{\d_u\in\RR^{r}}\ebrac{2\gamma\op{\d_u}+\frac{1}{2\eta}\op{\d_u-\d_x}^2}=\text{prox}_{\eta\cdot 2\gamma\op{\cdot}}\brac{\d_x}=\brac{1-\frac{2\gamma\eta}{\op{\d_x}}}_+\d_x.
\end{align*}
The shrinkage term is defined as zero when its vector denominator is zero. Hence we obtain that
\begin{align*}
\u_0^\star&=\bar\u^\star+\frac{1}{2}\d_u^\star=\frac{1}{2}\sqbrac{\x_0+\x_1+\brac{1-\frac{2\gamma\eta}{\op{\x_0-\x_1}}}_+\brac{\x_0-\x_1}},\\
\u_1^\star&=\bar\u^\star-\frac{1}{2}\d_u^\star=\frac{1}{2}\sqbrac{\x_0+\x_1-\brac{1-\frac{2\gamma\eta}{\op{\x_0-\x_1}}}_+\brac{\x_0-\x_1}}.
\end{align*}
We thus conclude that for each $k\in\ebrac{0,1}$ and $t=0,\ldots,T-1$, we update
\begin{align*}
&\f^{(t+0.5)}_{k,i}=\f_{k,i}^{(t)}+\eta\hat\bB_{k}^\top \sqbrac{\x_{k,i}-\bmu_{k,i}(\f_{k,i}^{(t)})},\\
&\f^{(t+1)}_{k,i}=\frac{1}{2}\sqbrac{\f^{(t+0.5)}_{0,i}+\f^{(t+0.5)}_{1,i}+(-1)^k\brac{1-\frac{2\gamma\eta}{\op{\f^{(t+0.5)}_{0,i}-\f^{(t+0.5)}_{1,i}}}}_+\brac{\f^{(t+0.5)}_{0,i}-\f^{(t+0.5)}_{1,i}}}.
\end{align*}

\paragraph{\protect{Loading estimation in the simulations.}}
{For Bernoulli and Poisson views, we estimate loadings by alternating constrained updates of the factors and loadings to minimize a ridge-penalized negative log-likelihood.}

\section{Additional details for the real-data analyses}
\label{app:real-data-details}

\paragraph{\protect{Factor alignment.}}
\label{app:real-data-alignment}
{Both applications use the following alignment after estimating the two
views separately. With the target loading and nuisance parameters fixed,
compute
\[
\hat\f_{0,i}^{0}
=\argmin_{\f\in\RR^r}
\left\{\ell_{0,i}(\f,\hat\bB_0)+\frac{\eta}{2}\op{\f}^2\right\},
\qquad \eta=0.01.
\]
Let $\hat\f_{1,i}$ be the source factors from loading estimation. Write
$\bar\f_0,\bar\f_1$ and $\hat\bC_0,\hat\bC_1$ for the means and centered
sample covariance matrices, with divisor $n$, of
$\{\hat\f_{0,i}^{0}\}$ and $\{\hat\f_{1,i}\}$, respectively.
These are $r\times r$ factor covariances. Define
\begin{align}
\hat\bQ&\in\argmin_{\bQ\in\mathbb O(r)}
\sum_{i=1}^{n}\left\|
\hat\bC_1^{-1/2}(\hat\f_{1,i}-\bar\f_1)
-\bQ\hat\bC_0^{-1/2}(\hat\f_{0,i}^{0}-\bar\f_0)
\right\|_2^2,\notag\\
\hat\bA&=\hat\bC_1^{1/2}\hat\bQ\hat\bC_0^{-1/2},
\qquad
\hat\bc=\bar\f_1-\hat\bA\bar\f_0.
\label{eq:real-data-moment-alignment}
\end{align}
Simultaneously replace
\begin{equation}
 (\hat\bB_1,\x_{1,i})
 \leftarrow
 (\hat\bB_1\hat\bA,\,
  \x_{1,i}-\hat\bB_1\hat\bc),
 \label{eq:real-data-source-alignment}
\end{equation}
using the pre-replacement loading in both expressions. Transfer then uses
these source inputs and the original target inputs, with factor ridge
$\eta=0.01$ in both views. }

\subsection{{LLM benchmark: estimation procedure}}
\label{app:lart-estimation}
{%
Let $\calO_k$ contain the
observed entries of view $k$ in the current fit. Loading estimation and
factor alignment use these entries across all $n=128$ rows; held-out
correctness and CoT lengths are excluded throughout.

\textbf{1. Loading estimation.}
Fit the two views separately. For nonconstant target items,
\texttt{mirt} \citep{chalmers2012mirt} estimates $(\hat a_j,\hat\bB_0)$
by regularized marginal likelihood. For the source, center each
$\log(1+\text{CoT length})$ column over its observed entries and fit a
unit-variance Gaussian factor model.

\textbf{2. Factor alignment.}
Apply \eqref{eq:real-data-moment-alignment}--\eqref{eq:real-data-source-alignment}
with the Bernoulli target loss from \Cref{subsec:real-lart}, summed over
observed nonconstant items, and fixed $(\hat a_j,\hat\bB_0)$.

\textbf{3. Transfer.}
Apply \eqref{eq:estB-def} with the Bernoulli target loss and aligned Gaussian
source loss, adding $\eta\op{\f_{k,i}}^2/2$ to each view's loss and keeping
the item parameters fixed.
Target-only uses $\gamma=0$, Complete pooling uses $\gamma=\infty$, and
Adaptive pooling uses Algorithm~\ref{alg:GL} with the score-bootstrap SE
proxy of Algorithm~\ref{alg:bootstrap}. All three share the target item
estimates, and target-only uses target responses alone to estimate both item
parameters and factors.

\textbf{Numerical settings.}
Target item estimation uses latent distribution $N(\bzero,\bI_r)$ and
zero-mean normal priors with standard deviations $2.5$ for loadings and
$5$ for intercepts. The source fit adds
$10^{-4}\fro{\bF_1\bB_1^\top}^2/(2n)$ to the Gaussian loss, with
$\bF_1^\top\bF_1/n=\bI_r$ and loading singular values in
$[0.20\sqrt{100},2.50\sqrt{100}]$.

The pooling grid contains $0$, $\infty$
and 25 logarithmically spaced values from $0.005$ to $6$, multiplied by
$\sqrt{r d_0d_1/(d_0+d_1)}$, where $d_k$ counts the coordinates entering the
current row loss. In the score bootstrap, the quadratic-loss Hessian is
the likelihood Hessian plus $\eta\bI_r$, while the score covariance is
the likelihood Hessian alone. The SE proxy is the empirical $0.70$ quantile
from $B=200$ draws. Constant target items are omitted from the factor
likelihood and predicted by the observed success rate with one half added
to each outcome count. Solver settings and split seeds are recorded in
\path{codes/real_data_implementation.txt}.
}

\subsection{{LLM benchmark: held-out response prediction}}
\label{app:lart-forward-calibration}
{%
Following the 80/20 question-fold design of \citet[Section~7.2.1]{xu2025latency},
we split the rows into 100 fully observed reference rows
and 28 evaluation rows, indexed by $\calI$. The 100 questions are
split into five folds, and $\calJ_h$ contains the 20 test questions in fold
$h$. For each evaluation row, both views are hidden on $\calJ_h$ and observed
on the other 80 questions. We apply the
procedure in \Cref{app:lart-estimation} to each question fold and rank
$1,\ldots,10$, using five fixed row partitions. Question folds are the same
for every method and rank.
The reference rows are used to estimate the
test-item parameters. Final factor estimation and the G--L criterion use
the 28 evaluation rows.

Raw mean predicts each test response by the mean correctness of the same row
on the 80 observed questions. Suppressing fold indices on fitted quantities,
the prediction error for each row partition is
\[
\operatorname{MAE}
=\frac{1}{2800}\sum_{h=1}^{5}\sum_{i\in\calI}
\sum_{j\in\calJ_h}\left|X_{0,ij}-\hat p_{ij}^{\gamma}\right|.
\]
We average this error over the five row partitions for each method and rank.
{At the selected rank, the standard error for each method is the sample
standard deviation of its five partition-level MAEs divided by $\sqrt{5}$.
It measures variability over row partitions of this benchmark.}
Writing $\overline{\mathrm{MAE}}_{\mathrm{adaptive}}(r)$ for this average
under Adaptive pooling, we select
\[
\hat r=\underset{r\in\{1,\ldots,10\}}{\arg\min}\;
\overline{\mathrm{MAE}}_{\mathrm{adaptive}}(r)=5.
\]
}

\FloatBarrier

\subsection{FRED-MD preprocessing and masking designs}
\label{app:fred-md-details}

We use the December 2021 archival FRED-MD vintage over January 1960 through December 2020. After applying the McCracken--Ng transformation codes and trimming to the common monthly sample, we standardize each series before applying the artificial masks. Masked values therefore enter the preprocessing means and scales, but not the subsequent loading and factor estimates. A one-entry small-gap fill, matching the Target PCA implementation, gives a panel of 732 months and 120 variables. The target block contains
\[
\begin{gathered}
\texttt{FEDFUNDS},\ \texttt{TB3MS},\ \texttt{TB6MS},\ \texttt{GS1},\ \texttt{GS5},\ \texttt{GS10},\ \texttt{AAA},\ \texttt{BAA},\
\texttt{TB3SMFFM},\ \texttt{TB6SMFFM},\ \texttt{T1YFFM},\ \texttt{T5YFFM},\\
\texttt{T10YFFM},\
\texttt{AAAFFM},\ \texttt{BAAFFM},\ \texttt{EXSZUSx},\ \texttt{EXJPUSx},\ \texttt{EXUSUKx},\ \texttt{EXCAUSx}.
\end{gathered}
\]
The other 101 variables form the source panel.

The missing-at-random design masks each target entry independently with probability $0.4$, over 100 repetitions. The block-missing design withholds \texttt{TB3MS}, \texttt{TB6MS}, \texttt{GS1}, \texttt{GS5}, \texttt{GS10}, \texttt{AAA} and \texttt{BAA} from January 1980 through December 2009. The low-frequency design keeps January target observations and masks February through December; following Target PCA, the estimation input carries the January value through the remaining months of that year. The censoring design masks target entries with absolute standardized value above $0.6$, approximately 40\% of the target panel.

{%
\paragraph{Target PCA.}
We use the pairwise-covariance estimator and two-stage weight selection of \citet{duan2024target}. An initial fit with weight $d_1/d_0$ supplies the plug-in estimates for the common-component variance $\widehat V_{ij}(s)$ in their Corollary~1. The final fit uses
\[
\hat s\in\argmin_{10^{-4}\le s\le10^4}
\sum_{i=1}^n\sum_{j=1}^{d_0}\widehat V_{ij}(s),
\qquad
\hat\gamma_{\rm TPCA}=\hat s\,d_1/d_0.
\]
Both stages use all available entries, including the January carry-forward input in the low-frequency design.

\paragraph{Loading estimation.}
Let $\bY_0$ denote the target estimation input and $\bY_1=\bX_1$. Write $\calO_k$ for the entries used in fitting, with $\calO_1=[n]\times[d_1]$. We initialize each view by a rank-$r$ SVD after column-mean filling, then alternate ridge regressions with penalty coefficient $\rho=0.1$. After each iteration, we normalize $\bF_k^\top\bF_k/n=\bI_r$ while preserving $\bF_k\bB_k^\top$. We use at most 12 iterations, with a relative fitted-signal tolerance of $10^{-4}$. Denote the estimates by $(\widetilde\bF_k,\hat\bB_k)$.

\paragraph{Covariance and transfer estimation.}
Let $\bS_k$ be the pairwise sample covariance of the available residuals $Y_{k,ij}-\widetilde\f_{k,i}^{\top}\hat\b_{k,j}$. We form
\[
0.65\bS_k+0.35\diag(S_{k,11},\ldots,S_{k,d_kd_k})
\]
and floor its eigenvalues at $\max\{10^{-4}\operatorname{median}_j S_{k,jj},\epsilon_{\rm mach}\}$ to obtain $\hat\bSigma_k$, where $\epsilon_{\rm mach}$ is machine precision. For $J_{k,i}=\{j:(i,j)\in\calO_k\}$, define
\[
\begin{aligned}
\be_{k,i}(\f)&=\y_{k,i,J_{k,i}}-\hat\bB_{k,J_{k,i}}\f,\\
\ell_{k,i}(\f,\hat\bB_k)
&=\frac12\be_{k,i}(\f)^\top
\bigl[\hat\bSigma_k\bigr]_{J_{k,i},J_{k,i}}^{-1}\be_{k,i}(\f).
\end{aligned}
\]
With these covariances fixed, compute the target-only scores and apply
\eqref{eq:real-data-moment-alignment}--\eqref{eq:real-data-source-alignment},
using $\widetilde\bF_1$ as the source factors and updating $\hat\bB_1$ and
$\bY_1$ together. We use the resulting losses in \eqref{eq:estB-def}, with
fixed loadings and covariances and the factor penalty
$\frac{\eta}{2}\sum_{k=0}^1\|\f_{k,i}\|_2^2$, $\eta=0.01$.
Target-only and Complete pooling correspond to $\gamma=0$ and $\gamma=\infty$.

\paragraph{Selecting the pooling strength.}
The grid contains $0$, $\infty$ and eight logarithmically spaced values from $0.005$ to $6$, multiplied by $\sqrt{r d_0d_1/(d_0+d_1)}$. We generate $B=200$ samples as in \Cref{alg:gaussian-bootstrap}, keeping the estimation index sets, aligned loadings, covariances and factor penalty fixed. The SE proxy is the empirical $0.70$ quantile of the root mean squared target-factor differences between each $\gamma$ and complete pooling. Algorithm~\ref{alg:GL} selects $\hat\gamma$, and the imputations are $\hat X_{0,ij}=(\hat\f_{0,i}^{\hat\gamma})^\top\hat\b_{0,j}$.
}

\section{{Details for end-to-end estimation}}\label{app:loading-details}
\subsection{Penalized quasi-likelihood initialization}\label{subsec:init}
For each $k\in\{0,1\}$, write $L_{k,\calI_{\circ}}(\bF,\bB):=\sum_{i\in\calI_{\circ}}\ell_{k,i}(\f_i,\bB)$
for the quasi-likelihood restricted to rows in $\calI_{\circ}$. {For the end-to-end analysis, we consider} the penalized quasi-likelihood estimator
\begin{align}\label{eq:MLE-def}
(\hat\bF_{k,\calI_{\circ}}^{\rm ML},\hat\bB_k^{\rm ML})
\in
\argmax_{\substack{\bF\in\RR^{n_{\circ}\times r},\,\bB\in\RR^{d_k\times r}\\ \op{\bF}_{\sf max}\le D,\,\op{\bB}_{\sf max}\le D}}
\big\{-L_{k,\calI_{\circ}}(\bF,\bB)+\frakP_\beta(\bF,\bB)\big\},
\end{align}
where the penalty is defined as
\begin{align}\label{eq:MLE-pen-def}
\frakP_\beta(\bF,\bB)
:=
&-\frac{\beta}{8}\,n_{\circ} d_k\,
\fro{\textsf{diag}\brac{\frac{1}{d_k}\bB^\top\bB-\frac{1}{n_{\circ}}\bF^\top\bF}}^2 \notag\\
&-\frac{\beta}{4}n_{\circ} d_k\,\fro{\textsf{ndiag}\brac{\frac{1}{d_k}\bB^\top\bB}}^2
- \frac{\beta}{4}n_{\circ} d_k\,\fro{\textsf{ndiag}\brac{\frac{1}{n_{\circ}}\bF^\top\bF}}^2.
\end{align}
Here $\|\cdot\|_{\sf max}$ denotes the entrywise maximum norm, $\textsf{diag}(\bA)$ denotes the diagonal matrix formed from the diagonal of $\bA$, and $\textsf{ndiag}(\bA):=\bA-\textsf{diag}(\bA)$. This is the quasi-likelihood counterpart of the penalized criterion studied in \cite{wang2022maximum}, used here as a nuisance-estimation device.

\begin{algorithm}[h!]
\footnotesize
\caption{Initialization for loading matrices}\label{alg:init}
\KwData{Data $(\bX_{0,\calI_{\circ}},\bX_{1,\calI_{\circ}})$, tuning parameters $(\beta,D)$, rank $r$}
\For{$k=0,1$}{
Compute $(\hat\bF_{k,\calI_{\circ}}^{\rm ML},\hat\bB_k^{\rm ML})$ from view $k$ by \eqref{eq:MLE-def}.\\
If needed for the Gaussian raw-data selector, estimate $\hat\bSigma_k$ from the residual covariance on $\calI_{\circ}$.
}
\textbf{Output:} $\hat\bB_k=\hat\bB_k^{\rm ML}$ {and}, {when needed}, $\hat\bSigma_k=\hat\bSigma_k^{\rm diag}$ {for }$k=0,1$
\end{algorithm}

For the theoretical analysis we consider the strong-factor regime.
\begin{assumption}[Strong factor]\label{assump:strong-factor}
$\lambda_{k,1}^\star\asymp\lambda_{k,r}^\star\asymp d_k$ for $k\in\{0,1\}$.
\end{assumption}
{To identify the loading coordinates, we impose} the normalization
$n^{-1}_{\circ}\bF_{k,\calI_{\circ}}^{\star\top}\bF_{k,\calI_{\circ}}^\star=d_k^{-1}\bB_k^{\star\top}\bB_k^\star=
d_k^{-1}\bLambda_k^\star$.
Moreover, the diagonal entries of $d_k^{-1}\bLambda_k^\star$ are ordered and distinct,
and the sign of each column of $\bB_k^\star$ is fixed by a deterministic convention.
{Order the estimated columns by decreasing Euclidean norm. For transfer, we assume
that the sign convention, applied using only $\calI_\circ$ and the supplied orientation
information, recovers the aligned signs in both views with probability tending to one.}

\filbreak 
\begin{theorem}[{Loading estimation on $\calI_\circ$}]\label{thm:init-B-MLE}
Suppose {\Cref{assump:compact-second-derivative,assump:loadings-inc,assump:strong-factor} }and the normalization in \Cref{subsec:init} hold. {For each $k\in\{0,1\}$ impose the following conditions.}
\begin{enumerate}[label=(\roman*),leftmargin=*,nosep]
\item $d_k^{-1}\bLambda_k^\star \to \bar\bLambda_k$, where
$\bar\bLambda_k=\diag(\bar\lambda_{k,1},\ldots,\bar\lambda_{k,r})$
has strictly decreasing positive diagonal entries:
$\bar\lambda_{k,1}>\cdots>\bar\lambda_{k,r}>0$.
\item {The entries on $\calI_\circ$ are independent as in the generalized latent factor model of Section~\ref{sec:model}, or the Gaussian model \eqref{eq:linear-model} holds on $\calI_\circ$ with $\op{\bSigma_k}\lesssim1$.}
\item {Fix $\beta\in(0,c)$ independently of the sample size and view dimensions,}
for a sufficiently small fixed constant $c>0$, and {choose} $D>0$ {to be} a sufficiently large fixed constant such that
$\|\bF_{k,\calI_{\circ}}^\star\|_{\max}\vee \|\bB_k^\star\|_{\max}\le D/2$, and
$rD^2\le \theta_k(c_f,c_B)$.
\item $\upsilon_k,r\lesssim1$ and $d_k=o(n_\circ^{1-\epsilon})$ for some
$\epsilon\in(0,1)$.
\end{enumerate}
{Let $\mathcal D_\pm$ be the set of diagonal $r$-by-$r$ sign matrices.
For the ordered columns of any global solution of \eqref{eq:MLE-def},
\[
 \min_{J\in\mathcal D_\pm}
 \frac{\op{\hat\bB_k^{\rm ML}J-\bB_k^\star}}{\sqrt{d_k}}
 =O_p\!\left(n_\circ^{-1/2}+d_k^{-1}\right),\qquad k\in\{0,1\}.
\]
Under the common-coordinate sign convention above, the oriented estimates satisfy
\[
 \delta_k=O_p\!\left(\sqrt{d_k/n_\circ}+d_k^{-1/2}\right),\qquad
 \sum_{k=0}^1\frac{\delta_k}{\sqrt{\mu_k}}
 =O_p\!\left(n_\circ^{-1/2}+d_0^{-1}+d_1^{-1}\right).
\]}
\end{theorem}
{For example, a known sign for one specified loading in each column and view
suffices if its magnitude is bounded away from zero. Indeed, for $d_k\to\infty$
the unnormalized operator error after alignment is $o_p(1)$, which also bounds
the error at each anchor. Under the dimension assumptions of
\Cref{cor:mle-adaptive-strong}, $n_\circ^{-1/2}=o((d_0+d_1)^{-1/2})$.}

\paragraph{\protect{Tuning requirements for Corollary~\ref{cor:mle-adaptive-strong}.}}\label{par:end-to-end-tuning}
{Choose $(\beta,D)$ to satisfy condition (iii) of \Cref{thm:init-B-MLE}, with the bounded-entry condition holding on both splits. Take a deterministic sequence $\alpha=\alpha_N\in(0,1/2)$ such that
\[
\alpha_N\longrightarrow0,\qquad N^{-10}\le c\alpha_N,\qquad
\log(|\calG|/\alpha_N)\lesssim\log N.
\]
In the Gaussian case, choose the bootstrap size and grid as in \Cref{thm:gaussian-adaptive} and condition (v) of \Cref{cor:gaussian-adaptive-signal-abstract}. In the canonical exponential-family case, use the bootstrap size and grid upper bound in \Cref{thm:adaptive-EF}, and let $\calG$ contain}
\[
\gamma_{\rm bal}\asymp\sqrt{\frac{r d_0d_1}{d_0+d_1}},\qquad
\gamma_{\rm sat}=C\sqrt{\frac{d_0d_1}{d_0+d_1}}
\left\{\sqrt r+\sqrt{\log(e+d_1/d_0)}\right\},
\]
where $C>0$ is a sufficiently large fixed constant.

\subsection{{Diagonal covariance }estimation}
For the Gaussian linear model \eqref{eq:linear-model}, the raw-data bootstrap in
\Cref{alg:gaussian-bootstrap} requires a covariance estimator. We use the
diagonal plug-in estimator
\begin{align}\label{eq:diag-cov-est}
\hat\bSigma_{k}^{\mathrm{diag}}
:=
\diag\left(
\left[
\frac1{n_\circ}\sum_{i\in\calI_\circ}X_{k,ij}^2
-
(\hat\b_{k,j}^{\rm ML})^\top\hat\bS_{B,k}\hat\b_{k,j}^{\rm ML}
\right]_+
\right)_{j=1}^{d_k},
\qquad
\hat\bS_{B,k}:=d_k^{-1}\hat\bB_k^{{\rm ML}\top}\hat\bB_k^{\rm ML}.
\end{align}
{Under the normalization in Supplement~\ref{subsec:init}, $(\hat\b_{k,j}^{\rm ML})^\top\hat\bS_{B,k}\hat\b_{k,j}^{\rm ML}$ estimates the signal second moment. Equation~\eqref{eq:diag-cov-est} subtracts this from the empirical second moment to estimate the noise variance, truncating at zero. The error bound is given in \Cref{lem:gaussian-adaptive-diag}.}
\section{Additional Notation and Facts}\label{app:notation}

We introduce the following definition.
\begin{definition}[Regularity]
$\ell(\cdot)$ is $(\mu,R)$-regular in $\calB(\z_0,R^\prime)$ if
\begin{align*}
\op{\nabla\ell(\z_0)} \le \mu R/2,\quad \text{and}\quad \nabla^2_{\z }\ell(\z)\succeq \mu\bI,\qquad \forall\z\in\calB(\z_0,R^\prime).
\end{align*}
\end{definition}
\subsection{Notation in General Case}

\begin{align*}
\g_{k,i}^\star=\sum_{j=1}^{d_k}\sqbrac{\psi^\prime_{k}\bbrac{\f_{k,i}^{\star\top}\b^\star_{k,j}}-X_{k,ij}}\b^\star_{k,j},\quad \bH^\star_{k,i}=\bB_k^{\star\top} \text{diag}\brac{\ebrac{\psi^{\prime\prime}_{k}\bbrac{\b_{k,j}^{\star\top}\f^\star_{k,i}}}_{j=1}^{d_k}}\bB_k^\star.
\end{align*}
For proof-level arguments we also write
\[
C_k^l(\alpha):=\inf_{\ab{x}\le \alpha}\psi_k^{\prime\prime}(x),
\qquad
C_k^u(\alpha):=\sup_{\ab{x}\le \alpha}\psi_k^{\prime\prime}(x),\qquad \Gamma_{\rm tr}:= q_{r,N}
\left\{
\upsilon_0\sqrt{\mu_0}
\wedge
\upsilon_1\sqrt{\mu_1}
\right\},
\]
\[
R_k:=\frac{C_R C_gc_0^{-1}\kappa_k^{1/2}q_{r,N}}{\sqrt{\lambda_{k,r}^\star/\upsilon_k^2}},
\qquad
{\sf Lip}_k(R):= \sqbrac{\sup_{\ab{x}\le \theta_k(R,0)}\ab{\psi_k^{\prime\prime\prime}(x)}}\cdot\fro{\bB^\star_k}^2\infn{\bB^\star_k}.
\]
The theorem-level decomposition in Section~\ref{sec:fixedgamma} already uses the four labels
$\Base$, $\Bias_i(\gamma)$, $\SE_i(\gamma)$, and $\Nuis_i$.
In the appendix we use only one additional shorthand,
\[
\Main_i(\gamma)
:=
\Base
+
\Bias_i(\gamma)
+
\SE_i(\gamma),
\]
which records the leading pointwise rate before the loading-estimation nuisance term is added. Here $C_R>0$ is a fixed constant, chosen once sufficiently large relative to the constant $C_\gamma$ specifying the range of $\gamma$ in \Cref{thm:main-ind-bound}. Define the following event
\begin{align}\label{eq:grad-event}
\calE_g:=\bigcap_{k\in\ebrac{0,1}}\bigcap_{i\in[n]}\ebrac{\op{\g_{k,i}^\star}\le C_gC_0^{-1/2}\upsilon_kq_{r,N} \bar\mu_k^{1/2}},
\end{align}
where $C_g$ is defined in \Cref{lem:oracle-grad-bound}. By that lemma, %
$\PP(\calE_g)\ge 1-CN^{-10}$%
. Under $\calE_g$ the following bounds hold:
\begin{align}\label{eq:ideal-bargamma-bounds}
\op{\bar\f_{0,i}^\infty-\f_{0,i}^\star}&=\op{\brac{\bH_{0,i}^\star+\bH_{1,i}^\star}^{-1}\brac{\g_{0,i}^\star+\g_{1,i}^\star}}\le \frac{C_gC_0^{-1/2}\kappa^{1/2} q_{r,N}(\upsilon_0\sqrt{\mu_0}+\upsilon_1\sqrt{\mu_1})}{\mu_0+\mu_1},\notag\\
\bar\gamma_i& \le C_gC_0^{-1/2}\kappa q_{r,N}\frac{\upsilon_0\sqrt{\bar\mu_0}\bar\mu_1+\upsilon_1\sqrt{\bar\mu_1}\bar\mu_0}{\bar\mu_0+\bar\mu_1}.
\end{align}
\subsection{Notation in Gaussian Case}
We define
\[
R_{{\sf G}, k}:=\frac{2C_{{\sf G}}\kappa_k^{1/2}\sqrt{r+\log N}}{\sqrt{\lambda_{k,r}^\star/\op{\bSigma_k}}},\qquad k\in\ebrac{0,1},
\]
where $C_{{\sf G}}\ge C_{{\sf G},g}$ is a sufficiently large universal constant,and the following event
\begin{align}\label{eq:grad-event-gaussian}
\calE_{{\sf G},g}:=\bigcap_{k\in\ebrac{0,1}}\bigcap_{i\in[n]}\ebrac{\op{\g_{k,i}^\star}\le C_{{\sf G},g}\bop{\bSigma_{k}^{1/2}}\sqrt{r+\log N}\bar\mu_k^{1/2}},
\end{align}
where $C_{{\sf G},g}>0$ is defined \Cref{lem:oracle-grad-bound-gaussian}. For the Gaussian adaptive result, we keep the same four main-text labels
$\Base_{\sf G},\Bias_{\calI,{\sf G}}(\gamma),\SE_{\sf G}(\gamma),\Nuis_{\calI,{\sf G}}$, e.t.c.

\section{Technical Lemmas}\label{app:technical-lemmas}
We collect localization, score and stability bounds used in the analysis at a fixed pooling strength, and then state the approximation and loading-perturbation estimates.%

\begin{lemma}[Coarse bound for $\check\f_{k,i}^\gamma$ and $\wt\f_{k,i}^\gamma$]\label{lem:checkf-coarse}
Suppose \Cref{assump:compact-second-derivative} holds and that $\lambda_{k,r}^\star/\upsilon_k^2\ge C\kappa_kq_{r,N}^2$ for a sufficiently large fixed constant $C$ for $k\in\ebrac{0,1}$. Then with probability at least $1-CN^{-10}$, we have
\[\max\ebrac{\bop{\check\f_{k,i}^\gamma-\f_{k,i}^\star},\bop{\wt\f_{k,i}^\gamma-\f_{k,i}^\star}}\le R_k,\qquad \forall i\in[n],\] with $ \gamma\in[0, {\mu_kR_k}/{2}]$ for and $k\in\ebrac{0,1}$.
\end{lemma}
\begin{proof}
See \Cref{pf-lem:checkf-coarse}.
\end{proof}
\begin{lemma}[Coarse bound for $\hat\f_{k,i}^\gamma$]\label{lem:hatf-coarse}
Fix $\calI\subseteq[n]$ and $k\in\ebrac{0,1}$. Suppose \Cref{assump:compact-second-derivative} holds, and (i) $\lambda_{k,r}^\star/\upsilon_k^2\ge C\kappa_kq_{r,N}^2$ for sufficiently large $C$, (ii) $\hat\bB_k$ is independent of $\x_{k,i}$ for $i\in\calI$, and (iii)
\begin{align*}
\delta_k\le c\min\ebrac{\frac{\upsilon_kq_{r,N}}{\sqrt{\kappa_k}\bbrac{\max_{i\in\calI}\|\f_{k,i}^\star\|+1}},\frac{\sigma_r(\bB_k^\star)}{\sqrt\kappa_k},1},
\end{align*}
for some universal constant $c>0$. Then with probability at least $1-CN^{-10}$, we have
\[\bop{\hat\f_{k,i}^\gamma-\f_{k,i}^\star}\le 3R_k,\qquad \forall i\in\calI,\] with $\gamma\in[0,{\mu_kR_k}]$.
\end{lemma}
\begin{proof}
See \Cref{pf-lem:hatf-coarse}.
\end{proof}
\begin{lemma}[Localization of the Gaussian transfer path]\label{lem:hatf-coarse-gaussian}
Fix a finite grid $\calG\subset[0,\infty)$. Under model \eqref{eq:linear-model}, condition on the nuisance estimates and suppose $\delta_k\le\sigma_r(\bB_k^\star)/2$ for $k\in\{0,1\}$. Then, with conditional probability at least %
$1-CN^{-10}$%
,
\[
\max_{\gamma\in\calG}\max_{i\in\calI}
\op{\hat\f_{k,i}^\gamma-\f_{k,i}^\star}
\le C\left\{
\sqrt{\frac{\op{\bSigma_k}(r+\log N)}{\mu_k}}
+\frac{\delta_k\max_{i\in\calI}\op{\f_{k,i}^\star}}{\sqrt{\mu_k}}
+\frac{\max_{\gamma\in\calG}\gamma}{\mu_k}
\right\},
\qquad k=0,1.
\]
where $C>0$ is universal. Under the corresponding loading, signal and grid assumptions in \Cref{thm:gaussian-adaptive}, the right-hand side is at most $3R_{{\sf G},k}$ and $R_{{\sf G},k}\le c_f/4$.
\end{lemma}
\begin{proof}
See \Cref{pf-lem:hatf-coarse-gaussian}.
\end{proof}
\begin{lemma}[Coarse bound for $\breve\f_{k,i}^\gamma$ and $\bar\f_{k,i}^\gamma$ under Gaussian]\label{lem:brevef-coarse-gaussian}
Fix $\calI\subseteq[n]$. Under model \eqref{eq:linear-model}, suppose that (i) $(\hat\bB_0,\hat\bB_1)$ is independent of $(\e_{0,i},\e_{1,i})$ for $i\in\calI$, (ii) $\delta_k\le c_B\min\big \{1,\kappa_k^{-1/2}\sigma_r(\bB_k^\star)\big \}$ for $k\in\ebrac{0,1}$. Then with probability at least %
$1-CN^{-10}$%
, we have
\[\max\ebrac{\bop{\breve\f_{k,i}^\gamma-\f_{0,i}^\star},\bop{\bar\f_{k,i}^\gamma-\f_{0,i}^\star}}\le R_{{\sf G},k},\qquad \forall i\in\calI,\] with $\gamma\in[0,{\mu_kR_{{\sf G},k}}/2]$, and
$$\max\ebrac{\bop{\breve\f_{k,i}^\infty-\f_{0,i}^\star},\bop{\bar\f_{k,i}^\infty-\f_{0,i}^\star}}\le \max_{k}R_{{\sf G},k},\qquad \forall i\in\calI,$$
for $k\in\ebrac{0,1}$.
\end{lemma}
\begin{proof}
See \Cref{pf-lem:brevef-coarse-gaussian}.
\end{proof}

\begin{lemma}\label{lem:subexp-concen}
Let $\ebrac{Z_i}_{i=1}^n$ be a sequence of independent mean-zero sub-exponential random variables, and $\ebrac{\w_i}_{i=1}^n\subset\RR^{m}$ be a fixed sequence of vectors. Let $K:=\max_{i\in[n]}\op{Z_i}_{\psi_1}$ and $\sigma^2:=\sum_{i=1}^n\EE Z_i^2 \op{\w_i}^2$. %
For any $M\ge n$ and $\zeta\in(0,1)$, with probability at least $1-\zeta-CM^{-10}$,%

\begin{align*}
\op{\sum_{i=1}^nZ_i\w_i}\lesssim\sigma\sqrt{\log(em/\zeta)}+K\max_{i\in[n]}\op{\w_i}\log(eM)\log(em/\zeta).
\end{align*}%

Moreover, we have $\EE\op{\sum_{i=1}^nZ_i\w_i}\le \sigma$ and $\EE\op{\sum_{i=1}^nZ_i\w_i}^p\le \brac{C_p K}^p\brac{\sum_{i=1}^n\op{\w_i}^2}^{p/2}$ for any $p\ge 2$ with $C_p>0$ depending only on $p$.
\end{lemma}
\begin{proof}
This follows by applying Theorem 3.1 in \cite{chen2021spectral}. Let $L:=CKw_{\rm max}{\log(eM)}$ for some sufficiently large universal constant $C>0$ with $w_{\rm max}:=\max_{i\in[n]}\op{\w_i}$. Then for each $i\in[n]$, we have $ \PP\brac{\op{Z_i\w_i}\ge L }\le M^{-20}$.
Let $a_i=L/\op{\w_i}$. The identity
$\EE[|Z_i|\II_{\{|Z_i|>a_i\}}]=a_i\PP(|Z_i|>a_i)+\int_{a_i}^{\infty}\PP(|Z_i|>u)\,du$
gives
\begin{align*}
\op{\EE[Z_i\w_i]-\EE\sqbrac{Z_i\w_i\II_{\ebrac{\op{Z_i\w_i}\le L}}}}
&\le \op{\w_i}\EE\sqbrac{\ab{Z_i}\II_{\ebrac{\ab{Z_i}> L/\op{\w_i}}}}
\\
&\le 2\op{\w_i}\left\{
a_i e^{-ca_i/\op{Z_i}_{\psi_1}}
+\int_{a_i}^{\infty}e^{-cu/\op{Z_i}_{\psi_1}}\,du\right\}\\
&\lesssim \op{\w_i}\bigl(a_i+\op{Z_i}_{\psi_1}\bigr)
e^{-ca_i/\op{Z_i}_{\psi_1}}\lesssim w_{\rm max}KM^{-20}.
\end{align*}
The last bound follows by choosing the constant in $L$ sufficiently large to absorb the logarithmic prefactor. Since $n\le M$, the total truncation bias is at most $Cw_{\rm max}KM^{-19}$, and the probability that any summand is truncated is at most $M^{-19}$. Moreover, we have $ \max\ebrac{\op{\sum_{i=1}^n\EE Z_i^2\w_i\w_i^\top},\op{\sum_{i=1}^n\EE Z_i^2\w_i^\top\w_i}}\le \sigma^2$. The centered truncated summands have norm at most $2L$. Hence for any $t\ge Cw_{\rm max}KM^{-19}$,
\begin{align*}
\PP\brac{\op{\sum_{i=1}^nZ_i\w_i}\ge t}\le (m+1)\exp \brac{-\frac{(t-Cw_{\rm max}KM^{-19})^2/2}{\sigma^2+2L(t-Cw_{\rm max}KM^{-19})/3}} +M^{-19}.
\end{align*}
It suffices to take $t=C\sqbrac{\sigma\sqrt{\log(em/\zeta)}+L\log (em/\zeta)}$ for a sufficiently large constant $C>0$ to conclude the proof of the first part.%
 For the second part, notice that
\begin{align*}
\brac{\EE\op{\sum_{i=1}^nZ_i\w_i}}^2&\le \EE\op{\sum_{i=1}^nZ_i\w_i}^2=\EE\inp{\sum_{i=1}^nZ_i\w_i}{\sum_{i=1}^nZ_i\w_i}\\
&=\sum_{i=1}^n\EE Z_i^2\op{\w_i}^2=\sigma^2.
\end{align*}
By Corollary 1.17 in \cite{dirksen2011noncommutative}, for any fixed $p\ge 2$ there exists a constant $C=C(p)>0$ such that
\begin{align*}
\brac{\EE\op{\sum_{i=1}^nZ_i\w_i}^p}^{1/p}&\le C\max\ebrac{\brac{\sum_{i=1}^n\EE\op{Z_i\w_i}^p}^{1/p},\brac{\sum_{i=1}^n\EE\op{Z_i\w_i}^2}^{1/2}}.
\end{align*}
Notice that $\sum_{i=1}^n\EE\op{Z_i\w_i}^2\le CK^2\sum_{i=1}^n\op{\w_i}^2$, and
\begin{align*}
\sum_{i=1}^n\EE\op{Z_i\w_i}^p\le (CKp)^p\sum_{i=1}^n\op{\w_i}^p\le (CKp)^p\brac{\sum_{i=1}^n\op{\w_i}^2}^{p/2}.
\end{align*}
Hence we obtain
\begin{align*}
\brac{\EE\op{\sum_{i=1}^nZ_i\w_i}^p}^{1/p}&\le CK\brac{\sum_{i=1}^n\op{\w_i}^2}^{1/2}.
\end{align*}
\end{proof}
\begin{lemma}\label{lem:oracle-grad-bound}
We have with probability at least %
$1-CN^{-10}$%
,
\[\op{\g_{k,i}^\star}\le C_g\upsilon_k\sqrt{\lambda_{k,1}^\star }\brac{\sqrt{r\log N}+\log^2N},\quad \forall i\in[n],\quad k\in\ebrac{0,1},\]
for some universal constant $C_g>0$. Moreover, we have
\begin{align*}
\EE\op{\g_{k,i}^\star}\le \upsilon_k\sqrt{\lambda_{k,1}^\star r},\quad \forall i\in[n],\quad k\in\ebrac{0,1}.
\end{align*}
\end{lemma}
\begin{proof}
By \Cref{lem:subexp-concen} with $M=N^2$ and $\zeta=N^{-12}$, followed by a union bound over $[n]$ and the two views,%
 we have with probability at least %
$1-CN^{-10}$%
 for any $i\in[n]$, $\bop{\g_{k,i}^\star}\lesssim \upsilon_k\brac{\sqrt{\lambda_{k,1}^\star r\log N}+\infn{\bB_k^\star}\log^2N}$. The proof of the first part is completed by using $\infn{\bB_k^\star}\le \op{\bB_k^\star}$. In addition, the second part is an direct application of \Cref{lem:subexp-concen}.
\end{proof}
\begin{lemma}\label{lem:gaussian-concen}
Let $\x\sim N_n(\bzero,\bSigma)$ and $\bW\in\RR^{n\times m}$ be a fixed matrix. Then we have with probability at least $1-\zeta$,
\begin{align*}
\op{\bW^\top \x}\lesssim\fro{\bW^\top\bSigma^{1/2}}+\op{\bW^\top\bSigma^{1/2}}\sqrt{\log (1/\zeta)}.
\end{align*}
\end{lemma}
\begin{proof}
Notice that $\x \overset{d}{=}\bSigma^{1/2}\z $ for $\z\sim N_n(\bzero,\bI)$. We thus have $\op{\bW^\top \x}=\op{\bW^\top\bSigma^{1/2} \z}$. By Theorem 6.3.2 in \cite{vershynin2018high}, we have with probability at least $1-\zeta$,
\begin{align*}
&\op{\bW^\top\bSigma^{1/2} \z}\lesssim\fro{\bW^\top\bSigma^{1/2}}+\op{\bW^\top\bSigma^{1/2}}\sqrt{\log (1/\zeta)}.
\end{align*}
This completes the proof.
\end{proof}

\begin{lemma}\label{lem:oracle-grad-bound-gaussian}
Under model \eqref{eq:linear-model}, we have with probability at least %
$1-CN^{-10}$%
,
\begin{align*}
\op{\g_{k,i}^\star}\le C_{{\sf G},g}\op{\bB_k^{\star\top}\bSigma_{k}^{1/2}}\sqrt{r+\log N},\quad \forall i\in[n],\quad k\in\ebrac{0,1},
\end{align*}
for some universal constant $C_{{\sf G},g}>0$.
\end{lemma}
\begin{proof}
Notice that $\g_{k,i}^\star=\bLambda_k^{\star}\f_{k,i}^\star-\bB_{k}^{\star\top }\x_{k,i}=-\bB_{k}^{\star\top }\e_{k,i}$, the proof is completed by using \Cref{lem:gaussian-concen} and a union bound over $[n]$.
\end{proof}

\subsection{Auxiliary lemmas for \Cref{thm:main-ind-bound}}\label{app:fixedgamma-lemmas}
Adopt the notation of Section~\ref{sec:roadmap}. For each $i\in[n]$,
\begin{align*}
\ab{\bop{\hat\f_{0,i}^\gamma-\f_{0,i}^\star}-\bop{\bar\f_{0,i}^\infty-\f_{0,i}^\star}}
&\le
\underbrace{\op{\widetilde{\f}_{0,i}^\gamma - \bar{\f}_{0,i}^\gamma}}_{\text{Bias side}}
+
\underbrace{\op{\bar\f_{0,i}^\gamma-\bar\f_{0,i}^\infty}}_{\text{SE side}}\\
&\qquad+
\underbrace{\op{\check\f_{0,i}^\gamma-\wt\f_{0,i}^\gamma}}_{\text{quadratic remainder}}
+
\underbrace{\op{\hat\f_{0,i}^\gamma-\check\f_{0,i}^\gamma}}_{\text{loading nuisance}}.
\end{align*}

\begin{lemma}[Quadratic estimator]\label{lem:var-bias-bound}
For any $i\in[n]$ and $\gamma\ge 0$,
\begin{align*}
\op{\widetilde{\f}_{0,i}^\gamma - \bar{\f}_{0,i}^\gamma}
&\lesssim
\min\ebrac{
\frac{\gamma}{\mu_0},
\frac{\bar{\mu}_0 \bar{\mu}_1}{\mu_0(\mu_0+\bar{\mu}_{1})}\op{\f_{0,i}^\star-\f_{1,i}^\star}
},\\
\op{\bar\f_{0,i}^\gamma-\bar\f_{0,i}^\infty}
&\lesssim
\frac{\bar\mu_1}{\mu_0+\mu_1}\brac{\frac{1}{\mu_0}+\frac{1}{\mu_1}}
\brac{\bar\gamma_i-\gamma}_+,
\end{align*}
\end{lemma}

\begin{lemma}\label{lem:fused-target-stability}
Let $h_0,h_1:\RR^r\to\RR$ and $\gamma\ge0$. For ${\bdelta}_0,{\bdelta}_1\in\RR^r$, choose
\[
\brac{
\f_0^{({\bdelta}_0,{\bdelta}_1)},
\f_1^{({\bdelta}_0,{\bdelta}_1)}
}
\in
\argmin_{\f_0,\f_1\in\RR^r}
\ebrac{
h_0(\f_0)+h_1(\f_1)
-{\bdelta}_0^\top\f_0
-{\bdelta}_1^\top\f_1
+\gamma\op{\f_0-\f_1}
}.
\]
Suppose $h_k$ is twice continuously differentiable on a neighbourhood of the line segment joining $\f_k^{(\bzero,\bzero)}$ and $\f_k^{({\bdelta}_0,{\bdelta}_1)}$, and
\[
\mu_k\bI_r
\preceq
\nabla^2h_k \bbrac{\f_k^{(\bzero,\bzero)}+t\bbrac{\f_k^{({\bdelta}_0,{\bdelta}_1)}-\f_k^{(\bzero,\bzero)}}}
\preceq
\bar\mu_k\bI_r,
\qquad t\in[0,1],\quad \bar\mu_k/\mu_k\le\kappa,\quad k\in\{0,1\}.
\]
Then
\[
\op{
\f_0^{({\bdelta}_0,{\bdelta}_1)}
-
\f_0^{(\bzero,\bzero)}
}
\le
\frac{\op{{\bdelta}_0}}{\mu_0}
+
\frac{2\sqrt\kappa\op{{\bdelta}_1}}{\mu_0+\mu_1}.
\]
\end{lemma}
\begin{proof}
See \Cref{pf-lem:fused-target-stability}.
\end{proof}

\begin{lemma}[Quadratic approximation]\label{lem:quad-approx-bound}
Suppose \Cref{assump:compact-second-derivative}-(i) holds and
$\check\f_{k,i}^\gamma,\wt\f_{k,i}^\gamma\in\calB(\f_{k,i}^\star,R_k)$ with
$R_k\le c_f$ for all $i\in[n]$ and $k\in\{0,1\}$. Then for any $\gamma\ge0$,
\[
\op{\check\f_{0,i}^\gamma-\wt\f_{0,i}^\gamma}
\lesssim
\frac{{\sf Lip}_0(R_0)}{\mu_0}
\bop{\wt\f_{0,i}^\gamma-\f_{0,i}^\star}^2
+
\frac{\sqrt\kappa\,{\sf Lip}_1(R_1)}{\mu_0+\mu_1}
\bop{\wt\f_{1,i}^\gamma-\f_{1,i}^\star}^2,
\qquad i\in[n].
\]
Moreover, assume \Cref{assump:compact-second-derivative}-(ii) and
\Cref{assump:loadings-inc}, and define
\begin{equation}\label{eq:finite-remainder-coeff}
\varepsilon_{\rm rem}
:=\kappa^{9/2}r^{3/2}q_{r,N}
\max_{k=0,1}\frac{\upsilon_k}{\sqrt{\lambda_{k,r}^\star}}
+\kappa^3r^{3/2}\max_{i\in[n]}
\bop{\f_{0,i}^\star-\f_{1,i}^\star}.
\end{equation}
If $\varepsilon_{\rm rem}\le c$, then for $0\le\gamma\le C_\gamma\Gamma_{\rm tr}$,
with probability at least $1-CN^{-10}$,
\[
\op{\check\f_{0,i}^\gamma-\wt\f_{0,i}^\gamma}
\le C\varepsilon_{\rm rem}\Main_i(\gamma),
\qquad i\in[n].
\]
The finite-sample signal and factor discrepancy conditions of
\Cref{thm:main-ind-bound} make $\varepsilon_{\rm rem}$ as small as any
prescribed fixed positive constant by choosing their constants appropriately.
\end{lemma}

\begin{proof}
See \Cref{pf-lem:quad-approx-bound}.
\end{proof}

\begin{lemma}[Effect of estimated loadings]\label{lem:est-loadings-bound}
Fix $\calI\subseteq[n]$. Suppose \Cref{assump:compact-second-derivative} holds and
\begin{enumerate}
\item[(i)] $\hat\f_{k,i}^\gamma\in\calB(\f_{k,i}^\star,3R_k)$ and $\check\f_{k,i}^\gamma\in\calB(\f_{k,i}^\star,R_k)$ with $R_k\le c_f/4$ for all $i\in\calI$ and $k\in\{0,1\}$;
\item[(ii)] $(\hat\bB_0,\hat\bB_1)$ is independent of $(\x_{0,i},\x_{1,i})$ for $i\in\calI$;
\item[(iii)] $\delta_k\le c_B(1\wedge\op{\bB_k^\star})$ for $k\in\{0,1\}$.
\end{enumerate}
Then for any $\gamma\ge 0$, with probability at least %
$1-CN^{-10}$%
,
\[
\op{\hat\f_{k,i}^\gamma-\check\f_{k,i}^\gamma}
\lesssim
\kappa^{5/2}\brac{\frac{\delta_0(\bop{\f_{0,i}^\star}+1)}{\sqrt{\mu_0}}+\frac{\delta_1(\bop{\f_{1,i}^\star}+1)}{\sqrt{\mu_1}}}
+\epsilon_0,
\]
for all $i\in\calI$ and $k\in\{0,1\}$, where
\[
\epsilon_0:=\frac{\kappa^4r^{3/2}\upsilon^2q_{r,N}^2}{\mu_0+\mu_1}
\]
satisfies $\epsilon_0\le c\Base$ whenever
$\lambda_{k,r}^\star/\upsilon_k^2\ge C\kappa^7r^3q_{r,N}^2$ for
$k\in\{0,1\}$, with $C$ sufficiently large for the chosen $c>0$.%

\end{lemma}
\begin{proof}
See \Cref{pf-lem:est-loadings-bound}.
\end{proof}

\section{Technical lemmas for adaptive selectors}\label{app:formal}
The first part controls the Gaussian bootstrap and estimator comparisons. The second part establishes the relative score and curvature approximations needed for canonical exponential families.%

Throughout the appendix proofs, $C$ and $c$ denote generic positive constants, unrelated to the assumption constants $C_0$, $C_1$, and $c_0$, and may vary from line to line unless explicitly stated otherwise.

\subsection{Technical lemmas for the Gaussian selector}\label{app:gaussian-lemmas}
We retain the Gaussian model \eqref{eq:linear-model} and the source sample and estimator constructed without factor discrepancy introduced in \Cref{subsec:gaussian-specialization} and \Cref{sec:roadmap}.

\begin{lemma}\label{lem:ideal-error-concen-gaussian}
Under model \eqref{eq:linear-model},
\[
\fro{\bar\bF_{0,\calI}^\infty-\bF_{0,\calI}^\star}^2
=
|\calI|\,\textsf{Tr} \left(
\big[\bB_{0}^{\star\top}\bSigma_0\bB_{0}^{\star}+\bB_{1}^{\star\top}\bSigma_1\bB_{1}^{\star}\big]
(\bLambda_0^\star+\bLambda_1^\star)^{-2}
\right)\brac{1+\epsilon_{*}},
\]
where $\ab{\epsilon_{*}}\le C\sqrt{\frac{\log(e|\calI|)}{|\calI|}}$ with probability at least $1-C|\calI|^{-10}$.%

\end{lemma}
\begin{proof}
See \Cref{pf-lem:ideal-error-concen-gaussian}.
\end{proof}

\begin{lemma}[Bias bound for G--L under Gaussian]\label{lem:wt-bar-bound-gaussian}
Under model \eqref{eq:linear-model}, for any $\gamma\ge 0$,
\[
\op{\check{\f}_{0,i}^\gamma - \bar{\f}_{0,i}^\gamma}
\lesssim
\min\left(
\frac{\gamma}{\mu_0},
\frac{\bar{\mu}_0 \bar{\mu}_1}{\mu_0(\bar{\mu}_{1} + \mu_0)}\op{\f_{0,i}^\star - \f_{1,i}^\star}
\right),
\qquad i\in\calI.
\]
\end{lemma}
\begin{proof}
See \Cref{pf-lem:wt-bar-bound-gaussian}.
\end{proof}

\begin{lemma}[SE bound for G--L under Gaussian]\label{lem:bar-gamma-inf-bound-gaussian}
Under model \eqref{eq:linear-model}, for any $\gamma\ge 0$,
\[
\op{\bar\f_{0,i}^\gamma-\bar\f_{0,i}^\infty}
\le
\frac{\bar\mu_{1}}{\mu_0+\mu_1}\brac{\frac{1}{\mu_0}+\frac{1}{\mu_1}}\brac{\bar\gamma_i-\gamma}_+,
\qquad i\in\calI,
\]
Moreover, writing
\[
\bM_\Lambda:=(\bLambda_{0}^\star)^{-1}+(\bLambda_{1}^\star)^{-1}
\]
we have
\[
\brac{\EE\bop{\bar\f_{0,i}^\gamma-\bar\f_{0,i}^\infty}^{2}}^{1/2}
\le
\kappa\,
\frac{\bar\mu_{1}}{\mu_0+\mu_1}\,
\sqrt{\op{\bSigma_V}}\,
\Psi_r \left(
\frac{\gamma\,\lambda_{\min}(\bM_\Lambda)}{\sqrt{\op{\bSigma_V}}}
\right),
\qquad i\in\calI.
\]
\end{lemma}
\begin{proof}
See \Cref{pf-lem:bar-gamma-inf-bound-gaussian}.
\end{proof}

\begin{lemma}[Effect of estimated loadings under Gaussian]\label{lem:est-loadings-bound-gaussian}
Fix $\calI\subseteq[n]$. Under model \eqref{eq:linear-model}, suppose
\begin{enumerate}
\item[(i)] $\hat\f_{k,i}^\gamma\in\calB(\f_{k,i}^\star,3R_{{\sf G},k})$ with $R_{{\sf G},k}\le c_f/4$ for all $i\in\calI$ and $k\in\{0,1\}$;
\item[(ii)] $(\hat\bB_0,\hat\bB_1)$ is independent of $(\e_{0,i},\e_{1,i})$ for $i\in\calI$;
\item[(iii)] $\delta_k\le c_B$ for $k\in\{0,1\}$.
\end{enumerate}
Then for any $\gamma\ge 0$, with probability at least %
$1-CN^{-10}$%
,
\[
\op{\hat\f_{k,i}^\gamma-\check\f_{k,i}^\gamma}
\lesssim
\kappa^{5/2}\brac{\frac{\delta_0(\bop{\f_{0,i}^\star}+1)}{\sqrt{\mu_0}}+\frac{\delta_1(\bop{\f_{1,i}^\star}+1)}{\sqrt{\mu_1}}},
\]
for all $i\in\calI$ and $k\in\{0,1\}$, provided that $\lambda_{k,1}^\star/\bop{\bSigma_k}\gtrsim (r+\log N)/(\bop{\f^\star_{k,i}}^2+1)$.
\end{lemma}
\begin{proof}
See \Cref{pf-lem:est-loadings-bound-gaussian}.
\end{proof}

\begin{lemma}[Oracle inequality for the G--L selector]\label{lem:GL-oracle}
Consider any candidate set $\calG$ and SE proxy $\widehat{\SE}_{\calI}$ on $\calG$, and let $\hat\gamma_{\calI}$ be the output of Algorithm~\ref{alg:GL}. Suppose that, on an event $\calE$, there exists a non-decreasing function $\overline{\Bias}_{\calI}$ on $\calG$ (possibly depending on nuisance quantities fixed by the sample split) such that
\[
\frac{1}{\sqrt{n_*}}\fro{\hat\bF_{0,\calI}^\gamma-\bar\bF_{0,\calI}^\gamma}\le \overline{\Bias}_{\calI}(\gamma),\qquad \forall \gamma\in\calG.
\]
Then, on the same event,
\[
\frac{1}{\sqrt{n_*}}\fro{\hat\bF_{0,\calI}^{\hat\gamma_{\calI}}-\bar\bF_{0,\calI}^\infty}
\le
4\min_{\gamma\in\calG}\ebrac{\overline{\Bias}_{\calI}(\gamma)+\widehat{\SE}_{\calI}(\gamma)}
+
3\max_{\gamma\in\calG}\sqbrac{\frac{1}{\sqrt{n_*}}\fro{\bar\bF_{0,\calI}^\gamma-\bar\bF_{0,\calI}^\infty}-\widehat{\SE}_{\calI}(\gamma)}_+.
\]
\end{lemma}
\begin{proof}
The proof largely follows that of Lemma 2 in \cite{gu2024adaptive}. We omit the details for brevity.
\end{proof}

To connect the oracle inequality to the bootstrap, define
\[
\breve\x_{k,i}:=\hat\bB_k\f^\star_{0,i} + \e_{k,i},
\qquad
\breve\ell_{k,i}(\f,\hat\bB_k):=\sum_{j=1}^{d_k}\sqbrac{\frac12(\f^\top\hat\b_{k,j})^2-(\f^\top\hat\b_{k,j})\breve X_{k,ij}},
\qquad i\in\calI,
\]
and let
\[
(\breve\f_{0,i}^{\gamma},\breve\f_{1,i}^{\gamma})
\in
\argmin_{\f_0,\f_1\in \RR^{r}}
\ebrac{
\breve\ell_{0,i}(\f_0,\hat\bB_0)+\breve\ell_{1,i}(\f_1,\hat\bB_1)+\gamma\op{\f_{0}-\f_{1}}
},
\qquad i\in\calI.
\]
Then $(\breve\f_{0,i}^{\gamma},\breve\f_{1,i}^{\gamma})$ is coupled with $(\bar\f_{0,i}^{\gamma},\bar\f_{1,i}^{\gamma})$.

\begin{lemma}\label{lem:est-loadings-bound-gaussian-GL}
Fix $\calI\subseteq[n]$ and a finite grid $\calG\subset[0,\infty)$. Under model \eqref{eq:linear-model}, suppose
\begin{enumerate}
\item[(i)] $(\hat\bB_0,\hat\bB_1)$ is independent of $(\e_{0,i},\e_{1,i})$ for $i\in\calI$;
\item[(ii)] $\delta_k\le c\{1\wedge\kappa_k^{-1/2}\sigma_r(\bB_k^\star)\}$ for $k\in\{0,1\}$;
\item[(iii)] $\lambda_{k,r}^\star/\bop{\bSigma_k}\ge C\kappa_k(r+\log N)$ for $k\in\{0,1\}$ and $\max_{\gamma\in\calG}\gamma\le\min_k\mu_kR_{{\sf G},k}/2$.
\end{enumerate}
Then, with probability at least %
$1-CN^{-10}$%
, simultaneously for every $\gamma\in\calG\cup\{\infty\}$,
\[
\bop{\breve\f_{k,i}^\gamma-\bar\f^\gamma_{k,i}}
\lesssim
\kappa^{5/2}\brac{\frac{\delta_0}{\sqrt{\mu_0}}+\frac{\delta_1}{\sqrt{\mu_1}}},
\]
for all $i\in\calI$ and $k\in\{0,1\}$, where $c,C>0$ are sufficiently small and large universal constants, respectively.
\end{lemma}
\begin{proof}
See \Cref{pf-lem:est-loadings-bound-gaussian-GL}.
\end{proof}

For later reference, define for $\beta\in(0,1)$ the ideal Gaussian SE quantiles
\[
\begin{aligned}
\SE_{\calI,\beta,{\sf G}}^{\mathrm{ideal}}(\gamma)&:=Q_{1-\beta} \left(\frac{1}{\sqrt{n_*}}\fro{\bar\bF_{0,\calI}^{\gamma}-\bar\bF_{0,\calI}^{\infty}}\right),\\
\SE_{\calI,\beta,{\sf G}}^{\mathrm{plug}}(\gamma)&:=Q_{1-\beta} \left(\frac{1}{\sqrt{n_*}}\fro{\breve\bF_{0,\calI}^{\gamma}-\breve\bF_{0,\calI}^{\infty}}\ \middle|\ \hat\bB_0,\hat\bB_1\right),
\end{aligned}
\]
where for any random variable $X$ and $p\in(0,1)$, $Q_{p}(X)$ denotes the $p$ population quantile of $X$ as $Q_{p}(X):=\inf\ebrac{t: \PP(X\le t)\ge p}$; with a conditioning bar, $Q_p(X\mid\mathcal H)$ denotes the corresponding conditional quantile.

\begin{lemma}\label{lem:G-L-variance-average-gaussian}

Fix $\beta\in\big(0,\alpha\wedge \frac12\big]$ such that $\log(|\calG|/\beta)\lesssim\log(|\calG|/\alpha)$. Then, with probability at least $1-\beta$, uniformly over $\gamma\in\calG$,
\[
\frac{1}{\sqrt{n_*}}\fro{\bar\bF_{0,\calI}^{\gamma}-\bar\bF_{0,\calI}^{\infty}}
\le
\SE_{\calI,\beta,{\sf G}}^{\mathrm{ideal}}(\gamma)
+
C\Nuis_{\calI,{\sf G}},
\]
and moreover,
\[
\SE_{\calI,\beta,{\sf G}}^{\mathrm{ideal}}(\gamma)
\le
\brac{\frac{1}{n_*}\sum_{i\in\calI}\EE\bop{\bar\f_{0,i}^{\gamma}-\bar\f_{0,i}^{\infty}}^2}^{1/2}
+
C\Nuis_{\calI,{\sf G}}.
\]
\end{lemma}
\begin{proof}
See \Cref{pf-lem:G-L-variance-average-gaussian}.
\end{proof}

\begin{lemma}\label{lem:G-L-hatV-overhead-bound}
Suppose the conditions of \Cref{lem:est-loadings-bound-gaussian-GL} hold. %
For a sufficiently large fixed constant $C_\varepsilon>0$, set $\varepsilon_N=C_\varepsilon N^{-10}$. Then, for any%
 $\beta\in(\varepsilon_N,1-\varepsilon_N)$, with probability at least $1-\varepsilon_N$,
\[
\SE_{\calI,\beta+\varepsilon_N,{\sf G}}^{\mathrm{ideal}}(\gamma)
-
C\kappa^{5/2}\brac{\frac{\delta_0}{\sqrt{\mu_0}}+\frac{\delta_1}{\sqrt{\mu_1}}}
\le
\SE_{\calI,\beta,{\sf G}}^{\mathrm{plug}}(\gamma)
\le
\SE_{\calI,\beta-\varepsilon_N,{\sf G}}^{\mathrm{ideal}}(\gamma)
+
C\kappa^{5/2}\brac{\frac{\delta_0}{\sqrt{\mu_0}}+\frac{\delta_1}{\sqrt{\mu_1}}},
\]
uniformly over $\gamma\in\calG$.
\end{lemma}
\begin{proof}
See \Cref{pf-lem:G-L-hatV-overhead-bound}.
\end{proof}

Define the exact conditional bootstrap quantile
\begin{equation}\label{eq:exact-cond-guass-quantile}
\SE_{\calI,\beta,{\sf G}}^{\mathrm{boot}}(\gamma)
:=
Q_{1-\beta}\left(
\frac{1}{\sqrt{n_*}}\fro{\bF_{0,\calI}^{\gamma,\mathrm{boot}}-\bF_{0,\calI}^{\infty,\mathrm{boot}}}
\ \middle|\ 
\hat\bB_0,\hat\bB_1,\hat\bSigma_0,\hat\bSigma_1
\right).
\end{equation}
Here $(\bF_{0,\calI}^{\gamma,\mathrm{boot}},\bF_{1,\calI}^{\gamma,\mathrm{boot}})$ denotes the bootstrap output under the Gaussian resampling law of Algorithm~\ref{alg:gaussian-bootstrap}.

\begin{lemma}[Covariance plug-in for the Gaussian bootstrap]\label{lem:G-L-cov-overhead-bound}
Let
$\SE_{\calI,\beta,{\sf G}}^{\mathrm{boot}}(\gamma)$ be the exact conditional Gaussian-bootstrap quantile defined in \eqref{eq:exact-cond-guass-quantile}. Suppose the conditions of \Cref{lem:est-loadings-bound-gaussian-GL} hold, and in addition $\rho_k\le \lambda_{\min}(\bSigma_k)/2$, $\lambda_{\min}(\bSigma_k)>0$ for $k\in\{0,1\}$ and $n_{*}\gtrsim \log N$. %
For a sufficiently large fixed constant $C_\varepsilon>0$, set $\varepsilon_N=C_\varepsilon N^{-10}$. Then, with probability%
 at least %
$1-CN^{-10}$%
, uniformly over $\gamma\in\calG$ and for every $\beta\in(\varepsilon_N,1-\varepsilon_N)$,
\begin{align*}
\SE_{\calI,\beta,{\sf G}}^{\mathrm{boot}}(\gamma)\le &
\SE_{\calI,\beta-\varepsilon_N,{\sf G}}^{\mathrm{plug}}(\gamma)
+
C\kappa \sum_{k=0}^1\frac{\rho_k\sqrt r}{\sqrt{\mu_k\lambda_{\min}(\bSigma_k)}},\\
\SE_{\calI,\beta,{\sf G}}^{\mathrm{boot}}(\gamma)\ge & \SE_{\calI,\beta+\varepsilon_N,{\sf G}}^{\mathrm{plug}}(\gamma)
-
C\kappa \sum_{k=0}^1\frac{\rho_k\sqrt r}{\sqrt{\mu_k\lambda_{\min}(\bSigma_k)}}.
\end{align*}
\end{lemma}
\begin{proof}
See \Cref{pf-lem:G-L-cov-overhead-bound}.
\end{proof}

\begin{lemma}[Empirical bootstrap quantile bracketing]\label{lem:G-L-emp-quantile}
Consider the output of Algorithm~\ref{alg:gaussian-bootstrap} under Gaussian noise. There exists a universal constant $C>0$ such that, if $B\ge C\alpha^{-1}\log \brac{|\calG|/\alpha}$, then with probability at least $1-\alpha/3$, uniformly over $\gamma\in\calG$,
\[
1.01\SE_{\calI,\alpha/2,{\sf G}}^{\mathrm{boot}}(\gamma)
\le
\widehat{\SE}_{\calI,{\sf G}}(\gamma)
\le
1.01\SE_{\calI,\alpha/6,{\sf G}}^{\mathrm{boot}}(\gamma).
\]
\end{lemma}
\begin{proof}
See \Cref{pf-lem:G-L-emp-quantile}.
\end{proof}

\begin{lemma}[Averaged Gaussian calibration with nuisance remainder]\label{lem:G-L-avg-Err-bound}
Under the conditions of \Cref{lem:G-L-cov-overhead-bound}, set $\varepsilon_N=C_\varepsilon N^{-10}$ for a sufficiently large fixed constant $C_\varepsilon>0$. Then, for any%
 $\beta\in\big(2\varepsilon_N,\alpha\wedge \frac12\big]$ with $\log(|\calG|/(\beta-2\varepsilon_N))\lesssim\log(|\calG|/\alpha)$, with probability at least $1-\beta-\varepsilon_N$, uniformly over $\gamma\in\calG$,
\[
\frac{1}{\sqrt{n_{*}}}\fro{\bar\bF_{0,\calI}^{\gamma}-\bar\bF_{0,\calI}^{\infty}}
\le
\SE_{\calI,\beta-\varepsilon_N,{\sf G}}^{\mathrm{boot}}(\gamma)
+
C\Nuis_{\calI,{\sf G}},
\]
and
\[
\SE_{\calI,\beta-\varepsilon_N,{\sf G}}^{\mathrm{boot}}(\gamma)
\le
\sqrt{1+c}\,\SE_{\sf G}(\gamma)
+
C\Nuis_{\calI,{\sf G}},
\]
for some universal constant $c,C>0$.
\end{lemma}
\begin{proof}
See \Cref{pf-lem:G-L-avg-Err-bound}.
\end{proof}

\subsection{Technical lemmas for the canonical score-bootstrap selector}\label{app:ef-selector}

We retain the notation from Section~\ref{sec:fixedgamma} and Appendix~\ref{app:notation}, and we use the fixed-$\gamma$ ingredients already established in \Cref{thm:main-ind-bound,lem:wt-bar-bound,lem:bar-gamma-inf-bound,lem:quad-approx-bound,lem:est-loadings-bound,lem:checkf-coarse,lem:hatf-coarse}. The present subsection records the technical lemmas needed for the score-bootstrap analysis in Section~\ref{sec:adaptive}. Here $\g_{k,i}^\star$ is the negative-log-likelihood gradient, while the canonical score used in the score surrogate is $-\g_{k,i}^\star$.
By \Cref{assump:compact-second-derivative} and the definitions of $\mu_k,\bar\mu_k$ in Appendix~\ref{app:notation},
\[
\mu_k\,\bI_r\preceq \bH_{k,i}^\star\preceq \bar\mu_k\,\bI_r,
\qquad i\in\calI,\ k\in\{0,1\}.
\]
Denote $\mu_*:=\mu_0\wedge\mu_1$. The ideal local quadratic problem without factor discrepancy is defined in \eqref{eq:ideal-quad-approx-def}. After setting $\u_k=\f_k-\f_{0,i}^\star$, its random part is represented by the score argument $(-\g_{0,i}^\star,-\g_{1,i}^\star)$ in the map $T_\gamma^{\bH}$ defined in \Cref{lem:diff-coordinate-completion}. We use the residual-SE curve $W_{\calI}^{\mathrm{ideal}}$ and the pilot Hessians $\hat\bH_{k,i}$ defined in \Cref{sec:roadmap,subsec:non-gaussian-adaptive}. Throughout this subsection the candidate grid $\calG$ is finite with $\log|\calG|\lesssim \log N$.
The only independence inherited from the main manuscript is the outer sample split used to estimate $(\hat\bB_0,\hat\bB_1)$. The row-wise pilots $\hat\f_{k,i}^0$ are computed on the analysis block $\calI$ and enter the bootstrap only through the plug-in Hessians $\hat\bH_{k,i}$. Accordingly, the bootstrap distribution below is conditional on $(\hat\bB_0,\hat\bB_1,\{\hat\bH_{k,i}\}_{i\in\calI,\,k=0,1})$.

\subsubsection{Basic deterministic facts}

\begin{proposition}\label{prop:JeqH_completion}
Consider the unit-dispersion canonical exponential-family model, we have
\[
\Cov(\g_{k,i}^\star\mid \f_{k,i}^\star)=\bH_{k,i}^\star
=\bB_k^{\star\top}
\diag \Bigl(\psi_{k}''(M_{k,ij}^\star)\Bigr)_{j=1}^{d_k}
\bB_k^\star.
\]
\end{proposition}

\begin{proof}
See \Cref{pf-prop:JeqH_completion}.
\end{proof}

\subsubsection{Oracle Gaussian-score envelope}
For each $i\in\calI$, let
\[
{\boldsymbol{\zeta}}_{k,i}\sim N_r(\bzero,\bH_{k,i}^\star),
\qquad k\in\{0,1\},
\]
independently across $i$ and $k$. The oracle Gaussian-score surrogate is
\begin{equation}\label{eq:oracle-gaussian-score-completion}
(\u_{0,i}^\gamma,\u_{1,i}^\gamma)
\in
\argmin_{\u_0,\u_1\in\RR^r}
\Bigl\{
\tfrac12\u_0^\top\bH_{0,i}^\star \u_0-{\boldsymbol{\zeta}}_{0,i}^\top \u_0+
\tfrac12\u_1^\top\bH_{1,i}^\star \u_1-{\boldsymbol{\zeta}}_{1,i}^\top \u_1+
\gamma\norm{\u_0-\u_1}
\Bigr\}.
\end{equation}
Write
\[
W_{\calI}^{\mathrm G}(\gamma)
:=
\frac{1}{\sqrt{n_*}}\fro{\bU_{0,\calI}^\gamma-\bU_{0,\calI}^\infty}.
\]

\begin{lemma}[Deterministic row-wise SE reduction]\label{lem:row-wise-var-red-completion}
For the oracle Gaussian-score surrogate, define
\[
\v_i:=(\bH_{0,i}^\star)^{-1}{\boldsymbol{\zeta}}_{0,i}-(\bH_{1,i}^\star)^{-1}{\boldsymbol{\zeta}}_{1,i}.
\]
Then, for every $\gamma\ge 0$,
\begin{equation}\label{eq:deterministic-row-wise-bound-completion}
\norm{\u_{0,i}^\gamma-\u_{0,i}^\infty}
\le
C\kappa
\sqrt{\frac{\mu_1}{\mu_0(\mu_0+\mu_1)}}
\Bigl(
X_{r,i}
-
c\kappa^{-1}\gamma\sqrt{\frac{\mu_0+\mu_1}{\mu_0\mu_1}}
\Bigr)_+,
\end{equation}
where $X_{r,i}\stackrel{d}{=}X_r$ and $c,C>0$ are universal constants.
\end{lemma}

\begin{proof}
See \Cref{pf-lem:row-wise-var-red-completion}.
\end{proof}

\subsubsection{Additional ingredients for the adaptive selector}

\begin{lemma}[Localized quadratic remainder]\label{prop:localized-quad-remainder}
Assume the conditions of \Cref{lem:quad-approx-bound,lem:quad-rate-comparison-clean} and suppose $\calG\subset\{\gamma:\gamma\le c\Gamma_{\rm tr}\}$ for some universal constant $c>0$. %
Then, on the same high-probability event as in \Cref{thm:main-ind-bound}, there is a deterministic coefficient $\varepsilon_N\le C\varepsilon_{\rm rem}$, with $\varepsilon_{\rm rem}$ defined in \eqref{eq:finite-remainder-coeff}, such that, uniformly over $\gamma\in\calG$,%

\begin{equation}\label{eq:localized-quad-remainder}
\frac{1}{\sqrt{n_*}}\fro{\check\bF_{0,\calI}^{\gamma}-\wt\bF_{0,\calI}^{\gamma}}
\le
\varepsilon_N
\left\{
\frac{1}{\sqrt{n_*}}
\fro{\bar\bF_{0,\calI}^{\infty}-\bF_{0,\calI}^{\star}}
+
\Bias_{\calI,{\sf EF}}(\gamma)
+
W_{\calI}^{\rm ideal}(\gamma)
\right\}.
\end{equation}
\end{lemma}

\begin{proof}
See \Cref{pf-prop:localized-quad-remainder}.
\end{proof}

\begin{lemma}[Bias inherited from the fixed-$\gamma$ theory]\label{prop:bias-side-completion}
Assume the assumptions of \Cref{lem:wt-bar-bound,lem:est-loadings-bound} hold on $\calI$, and work on the same high-probability event as in \Cref{thm:main-ind-bound}. Define
\[
{\sf Quad}_{\calI}(\gamma)
:=
\frac{1}{\sqrt{n_*}}
\left\|\check\bF_{0,\calI}^{\gamma}-\wt\bF_{0,\calI}^{\gamma}\right\|_{\rm F}.
\]
Then, for every $\gamma\in\calG$,
\begin{align}
\frac{\fro{\hat\bF_{0,\calI}^{\gamma}-\bar\bF_{0,\calI}^{\gamma}}}{\sqrt{n_*}}
\le{}&C\Bias_{\calI,{\sf EF}}(\gamma)
+C\kappa^{5/2}\sum_{k=0}^1\frac{\delta_kM_{k,\calI}}{\sqrt{\mu_k}}
+\frac{C\kappa^4r^{3/2}\upsilon^2q_{r,N}^2}{\mu_0+\mu_1}
+C{\sf Quad}_{\calI}(\gamma).
\label{eq:bias-side-completion}
\end{align}
\end{lemma}
\begin{proof}
See \Cref{pf-prop:bias-side-completion}.
\end{proof}

\begin{lemma}[Pilot Hessian consistency]\label{prop:hessian-consistency-completion}
Fix $k\in\{0,1\}$ and write
\[
E_{k,\calI}^0:=\max_{i\in\calI}\norm{\hat\f_{k,i}^0-\f_{k,i}^\star}.
\]
Assume the pilot factors satisfy $E_{k,\calI}^0\le c_f$, $\lambda_{k,1}^\star\gtrsim1$, and the loading error obeys $\delta_k=\op{\hat\bB_k-\bB_k^\star}\le c_B(1\wedge\op{\bB_k^\star})$. Then
\begin{equation}\label{eq:hessian-consistency-main}
\max_{i\in\calI}\op{\hat\bH_{k,i}-\bH_{k,i}^\star}
\le
C\bar\mu_k\Biggl\{
\delta_k\Bigl(1+\max_{i\in\calI}\norm{\f_{k,i}^\star}\Bigr)
+
\suppnorm{\bB_k^\star}E_{k,\calI}^0
\Biggr\}.
\end{equation}
Consequently, on the coarse pilot event from \Cref{lem:hatf-coarse} at $\gamma=0$, namely $E_{k,\calI}^0\le 3R_k$,
\begin{equation}\label{eq:hessian-consistency-coarse}
\max_{i\in\calI}
\op{(\bH_{k,i}^\star)^{-1/2}(\hat\bH_{k,i}-\bH_{k,i}^\star)(\bH_{k,i}^\star)^{-1/2}}
\le
C\kappa_k\Biggl\{
\delta_k\Bigl(1+\max_{i\in\calI}\norm{\f_{k,i}^\star}\Bigr)
+
3\suppnorm{\bB_k^\star}R_k
\Biggr\}.
\end{equation}
\end{lemma}
\begin{proof}
See \Cref{pf-prop:hessian-consistency-completion}.
\end{proof}

\begin{lemma}[Difference-coordinate representation]\label{lem:diff-coordinate-completion}
Fix positive-definite matrices $\bH_0,\bH_1$ with $\bH_k\succeq \mu_*\bI_r$. For $\g=(\g_0,\g_1)\in\RR^{2r}$ and $\gamma\ge 0$, let
\[
T_\gamma^{\bH}(\g):=(\u_0^\gamma,\u_1^\gamma)
\in
\argmin_{\u_0,\u_1\in\RR^r}
\Bigl\{
\tfrac12\u_0^\top\bH_0\u_0-\g_0^\top \u_0+
\tfrac12\u_1^\top\bH_1\u_1-\g_1^\top \u_1+
\gamma\norm{\u_0-\u_1}
\Bigr\}.
\]
Write $\d^\gamma:=\u_0^\gamma-\u_1^\gamma$, $\bA:=\bH_0^{-1}+\bH_1^{-1}$, $\bC:=(\bH_0+\bH_1)^{-1}\bH_1$ and $\v:=\bH_0^{-1}\g_0-\bH_1^{-1}\g_1$. Then $T_\gamma^{\bH}$ is single-valued and
\[
\d^\gamma
\in
\argmin_{\d\in\RR^r}
\Bigl\{
\tfrac12\norm{\d-\v}_{\bA^{-1}}^2+\gamma\norm{\d}
\Bigr\},
\]
and, with $\u_0^\infty=\u_1^\infty$ denoting the pooling solution,
\[
\u_0^\gamma-\u_0^\infty=\bC\,\d^\gamma.
\]
\end{lemma}

\begin{proof}
See \Cref{pf-lem:diff-coordinate-completion}.
\end{proof}

\begin{lemma}\label{prop:normalized-score-lipschitz-completion}
Let $\bH_0,\bH_1$ satisfy that $\mu_k\bI_r\preceq \bH_k\preceq \bar\mu_k\bI_r$ for $k\in\{0,1\}$. For score pairs $\g=(\g_0,\g_1)$ and $\g'=(\g_0',\g_1')$, let
\[
\tilde\g:=(\bH_0^{-1/2}\g_0,\bH_1^{-1/2}\g_1),
\qquad
\tilde\g':=(\bH_0^{-1/2}\g_0',\bH_1^{-1/2}\g_1').
\]
Then, for every $\gamma\ge 0$,
\begin{equation}\label{eq:normalized-score-lipschitz}
\Bigl|
\norm{\u_0^\gamma(\g)-\u_0^\infty(\g)}
-
\norm{\u_0^\gamma(\g')-\u_0^\infty(\g')}
\Bigr|
\le
C\kappa
\sqrt{\frac{\mu_1}{\mu_0(\mu_0+\mu_1)}}
\norm{\tilde\g-\tilde\g'}.
\end{equation}
\end{lemma}
\begin{proof}
See \Cref{pf-prop:normalized-score-lipschitz-completion}.
\end{proof}
For the Hessian comparison, write
\begin{equation}\label{eq:epsH-def}
\varepsilon_{H,\calI}
:=\max_{k=0,1}\max_{i\in\calI}
\op{(\bH_{k,i}^\star)^{-1/2}(\hat\bH_{k,i}-\bH_{k,i}^\star)
(\bH_{k,i}^\star)^{-1/2}}.
\end{equation}
For one replicate of Algorithm~\ref{alg:bootstrap}, let
\[
W_{\calI}^{\rm plug}(\gamma)
:=\frac{\fro{\hat\bU_{0,\calI}^{\gamma,1}-\hat\bU_{0,\calI}^{\infty,1}}}{\sqrt{n_*}}.
\]
Its distribution is conditional on the observed data and fitted Hessians.
\begin{lemma}[Relative calibration of the score bootstrap]
\label{lem:EF-relative-calibration}
Adopt the unit-dispersion canonical model and
\Cref{assump:compact-second-derivative,assump:loadings-inc}.
Suppose
\begin{equation}\label{eq:EF-cal-conditions}
\kappa^6 r^{5/2}(r+\log N)(\log N)^6\le c(d_0\wedge d_1),
\qquad
\log(|\calG|/\alpha)\lesssim\log N.
\end{equation}%

Use Algorithm~\ref{alg:bootstrap}, with $\alpha\in(0,1/2)$,
$\alpha_0=\alpha/(5|\calG|)$, and
$B\ge C\alpha_0^{-1}\log(|\calG|/\alpha_0)$.
Let $\varepsilon_{H,\calI}$ be defined by \eqref{eq:epsH-def}.
There is an event of probability at least %
$1-CN^{-10}$%
 on which,
whenever
\begin{equation}\label{eq:EF-cal-H-varying}
\varepsilon_{H,\calI}\brac{\kappa^{3/2}+r+\log N}\le c
\end{equation}
for a sufficiently small universal constant $c>0$, the following
inequalities hold simultaneously over $\gamma\in\calG$:
\begin{align}
W_{\calI}^{\rm ideal}(\gamma)
&\le \frac{1}{1.005}\widehat\SE_{\calI,{\sf EF}}(\gamma)
+C\kappa\sqrt{\frac{\mu_1}{\mu_0(\mu_0+\mu_1)}}
\sqrt{\frac{(r+\log N)\log N}{n_*}},
\notag\\
\widehat\SE_{\calI,{\sf EF}}(\gamma)
&\le 1.01\left[C\SE_{\calI,{\sf EF}}(\gamma)
+C\kappa\sqrt{\frac{\mu_1}{\mu_0(\mu_0+\mu_1)}}
\sqrt{\frac{(r+\log N)\log N}{n_*}}\right].
\label{eq:EF-relative-calibration}
\end{align}
The constants are independent of $r$, $\kappa$, $d_1/d_0$, and
$\mu_1/\mu_0$. They may depend on the fixed curvature and incoherence bounds and the
constant in $\log(|\calG|/\alpha)\lesssim\log N$.
\end{lemma}
\begin{proof}
See \Cref{pf-lem:EF-relative-calibration}.
\end{proof}

\begin{lemma}[Averaged oracle baseline for canonical exponential families]
\label{lem:EF-oracle-baseline-average}
Adopt the unit-dispersion canonical model and
\Cref{assump:compact-second-derivative}. Let
$\bar\bF_{0,\calI}^{\infty}$ be the complete-pooling estimator in the
local quadratic problem without factor discrepancy \eqref{eq:ideal-quad-approx-def}. Then
\[
\E\left[
\frac{1}{n_*}
\fro{\bar\bF_{0,\calI}^{\infty}-\bF_{0,\calI}^{\star}}^2
\,\middle|\,
\bF_0^\star,\bF_1^\star,\bB_0^\star,\bB_1^\star
\right]
\le \frac{r}{\mu_0+\mu_1}.
\]
Consequently, for every $\zeta\in(0,1)$, with probability at least $1-\zeta$,
\[
\frac{\fro{\bar\bF_{0,\calI}^{\infty}-\bF_{0,\calI}^{\star}}}{\sqrt{n_*}}
\le\sqrt{\frac{r}{\zeta(\mu_0+\mu_1)}}.
\]%

\end{lemma}
\begin{proof}
See \Cref{pf-lem:EF-oracle-baseline-average}.
\end{proof}

\section{Proofs of the main theorems}\label{app:main-proofs}
We first prove the bound for a fixed pooling strength and its average-error consequence, then the Gaussian and canonical adaptive guarantees. The final proofs combine these bounds with the loading initializer.%

\subsection{Proof of \Cref{thm:main-ind-bound}}\label{pf-thm:main-ind-bound}
\begin{proof}
We work on the intersection of the high-probability events in
\Cref{lem:checkf-coarse,lem:hatf-coarse,lem:quad-approx-bound,lem:est-loadings-bound}
and on the event $\calE_g$ in \eqref{eq:grad-event}. This event has probability at least %
$1-CN^{-10}$%
. Since $\Gamma_{\rm tr}\le q_{r,N}\upsilon_k\sqrt{\mu_k}$ for each $k$,
\[
\frac{\gamma}{\mu_kR_k}
\le
\frac{C_\gamma\sqrt{c_0}}{C_RC_g\sqrt{\kappa_k}}
\le
\frac{C_\gamma\sqrt{c_0}}{C_RC_g}.
\]
Choose the fixed constant $C_R\ge2C_\gamma\sqrt{c_0}/C_g$. Then
\[
\gamma\le \frac12\min_{k=0,1}\mu_kR_k.
\]
Therefore \Cref{lem:checkf-coarse} gives
\[
\check\f_{k,i}^\gamma,\wt\f_{k,i}^\gamma
\in
\calB(\f_{k,i}^\star,R_k),
\qquad i\in\calI,\ k\in\{0,1\}.
\]
Similarly, the assumed loading-estimation accuracy and \Cref{lem:hatf-coarse} give
\[
\hat\f_{k,i}^\gamma
\in
\calB(\f_{k,i}^\star,3R_k),
\qquad i\in\calI,\ k\in\{0,1\}.
\]
On $\calE_g$, \eqref{eq:ideal-bargamma-bounds} yields for every $i\in\calI$
\[
\op{\bar\f_{0,i}^\infty-\f_{0,i}^\star}
\le \Base,
\qquad
\bar\gamma_i\lesssim \kappa q_{r,N}\frac{\upsilon_0\sqrt{\bar\mu_0}\bar\mu_1+\upsilon_1\sqrt{\bar\mu_1}\bar\mu_0}{\bar\mu_0+\bar\mu_1}.
\]
Combining the decomposition summarized in Section~\ref{sec:roadmap} with \Cref{lem:var-bias-bound,lem:quad-approx-bound,lem:est-loadings-bound}, we obtain for every $i\in\calI$
\[
\op{\hat\f_{0,i}^\gamma-\f_{0,i}^\star}
\le
\op{\bar\f_{0,i}^\infty-\f_{0,i}^\star}
+\op{\widetilde{\f}_{0,i}^\gamma-\bar\f_{0,i}^\gamma}
+\op{\bar\f_{0,i}^\gamma-\bar\f_{0,i}^\infty}
+\op{\check\f_{0,i}^\gamma-\wt\f_{0,i}^\gamma}
+\op{\hat\f_{0,i}^\gamma-\check\f_{0,i}^\gamma}.
\]
By \Cref{lem:var-bias-bound},
\[
\op{\widetilde{\f}_{0,i}^\gamma-\bar\f_{0,i}^\gamma}\lesssim \Bias_i(\gamma),
\qquad
\op{\bar\f_{0,i}^\gamma-\bar\f_{0,i}^\infty}\lesssim \SE_i(\gamma).
\]
Moreover, by \Cref{lem:est-loadings-bound},
\[
\op{\hat\f_{0,i}^\gamma-\check\f_{0,i}^\gamma}
\lesssim
\Nuis_i+ \frac{\kappa^4r^{3/2}\upsilon^2q_{r,N}^2}{\mu_0+\mu_1},
\qquad i\in\calI,
\]
where the last term is at most $c\Base$ under the stated finite-sample signal condition. By \Cref{lem:quad-approx-bound}, uniformly over $i\in\calI$,
\[
\op{\check\f_{0,i}^\gamma-\wt\f_{0,i}^\gamma}
\le C\varepsilon_{\rm rem}\Main_i(\gamma).
\]
Choose the constants in the theorem so that $C\varepsilon_{\rm rem}\le1$.
Combining the preceding pieces yields the desired bound.
\end{proof}

\subsection{Proof of \Cref{cor:main-ind-bound-av}}\label{pf-cor:main-ind-bound-av}
\begin{proof}
Under $\kappa,\upsilon_0,\upsilon_1\asymp1$, the baseline term in \Cref{thm:main-ind-bound} satisfies
\[
\Base\lesssim \frac{q_{r,N}}{\sqrt{\mu_0+\mu_1}}.
\]
The event \eqref{eq:ideal-bargamma-bounds} gives, uniformly over $i\in\calI$,
\[
\bar\gamma_i
\lesssim
q_{r,N}\frac{\sqrt{\mu_0}\mu_1+\sqrt{\mu_1}\mu_0}{\mu_0+\mu_1}
\lesssim
q_{r,N}\sqrt{\frac{\mu_0\mu_1}{\mu_0+\mu_1}}.
\]
Choosing the constant in $\gamma=Cq_{r,N}\sqrt{\mu_0\mu_1/(\mu_0+
\mu_1)}$ sufficiently large therefore makes $\SE_i(\gamma)=0$ for all $i\in\calI$. Moreover,
\[
\Bias_i(\gamma)
\lesssim
\min\left\{
\frac{q_{r,N}}{\sqrt{\mu_0+\mu_1}}\sqrt{\frac{\mu_1}{\mu_0}},
\left(\frac{\mu_1}{\mu_0}\wedge1\right)\op{\f_{0,i}^\star-\f_{1,i}^\star}
\right\}.
\]
Taking squared averages over $i\in\calI$, using the deterministic inequality $\sqrt{n_*^{-1}\sum_i \min(a,cx_i)^2}\le \min(a,c\sqrt{n_*^{-1}\sum_i x_i^2})$, and recalling the definitions of $\Delta_{\calI}$ and $M_{k,\calI}$, we obtain
\[
\frac{1}{\sqrt{|\calI|}}\fro{\hat\bF_{0,\calI}^{\gamma}-\bF_{0,\calI}^\star}
\lesssim
\frac{q_{r,N}}{\sqrt{\mu_0+\mu_1}}
+
\min\left\{
\frac{q_{r,N}}{\sqrt{\mu_0+\mu_1}}\sqrt{\frac{\mu_1}{\mu_0}},
\Delta_{\calI}\left(\frac{\mu_1}{\mu_0}\wedge1\right)
\right\}
+
\sum_{k=0}^1\frac{\delta_kM_{k,\calI}}{\sqrt{\mu_k}},
\]
with probability at least %
$1-CN^{-10}$%
, which is the claim.
\end{proof}

\subsection{Proof of \Cref{thm:gaussian-adaptive}}\label{pf-thm:gaussian-adaptive}

\begin{proof}
By sample splitting, quantities $(\hat\bB_0,\hat\bB_1,\hat\bSigma_0,\hat\bSigma_1)$ are independent of rows indexed by $\calI$. By \Cref{lem:hatf-coarse-gaussian}, uniformly over $\gamma\in\calG$,
\[
\max_{i\in\calI}\norm{\hat\f_{k,i}^\gamma-\f_{k,i}^\star}
\le 3R_{{\sf G},k},
\qquad k\in\{0,1\},
\]
with probability at least %
$1-CN^{-10}$%
. Hence the local-ball condition (i) in
\Cref{lem:est-loadings-bound-gaussian} holds uniformly over the grid. For each $\gamma\in\calG$, Minkowski's inequality together with \Cref{lem:wt-bar-bound-gaussian,lem:est-loadings-bound-gaussian} gives
\[
\frac{1}{\sqrt{n_*}}\fro{\hat\bF_{0,\calI}^{\gamma}-\bar\bF_{0,\calI}^{\gamma}}
\le
\Bias_{\calI,{\sf G}}(\gamma)
+
C\kappa^{5/2}\sum_{k=0}^1\frac{\delta_kM_{k,\calI}}{\sqrt{\mu_k}},
\]
with probability at least %
$1-CN^{-10}$%
, uniformly over $\gamma\in\calG$. Since $\Bias_{\calI,{\sf G}}(\gamma)$ is non-decreasing in $\gamma$, \Cref{lem:GL-oracle} applies with
\[
\overline{\Bias}_{\calI, {\sf G}}(\gamma):=\Bias_{\calI,{\sf G}}(\gamma)
+
C\kappa^{5/2}\sum_{k=0}^1\frac{\delta_kM_{k,\calI}}{\sqrt{\mu_k}}.
\]
Therefore,
\[
\frac{1}{\sqrt{n_*}}\fro{\hat\bF_{0,\calI}^{\hat\gamma_{\calI}}-\bar\bF_{0,\calI}^{\infty}}
\le
4\min_{\gamma\in\calG}\ebrac{\overline{\Bias}_{\calI, {\sf G}}(\gamma)+\widehat{\SE}_{\calI,{\sf G}}(\gamma)}
+
3\max_{\gamma\in\calG}\sqbrac{\frac{1}{\sqrt{n_*}}\fro{\bar\bF_{0,\calI}^{\gamma}-\bar\bF_{0,\calI}^{\infty}}-\widehat{\SE}_{\calI,{\sf G}}(\gamma)}_+.
\]
Let $\mathcal E_q$ be the event from \Cref{lem:G-L-emp-quantile}. Then $\PP(\mathcal E_q)\ge 1-\alpha/3$,
and on $\mathcal E_q$,
\[
1.01\SE_{\calI,\alpha/2,{\sf G}}^{\mathrm{boot}}(\gamma)
\le
\widehat{\SE}_{\calI,{\sf G}}(\gamma)
\le
1.01\SE_{\calI,\alpha/6,{\sf G}}^{\mathrm{boot}}(\gamma),
\qquad \forall \gamma\in\calG.
\]
Because $\varepsilon_N\le CN^{-10}$, the condition $N^{-10}\le c\alpha$, with $c$ sufficiently small, ensures that $\alpha/2+\varepsilon_N$ and $\alpha/6+\varepsilon_N$ both lie in the admissible range of \Cref{lem:G-L-avg-Err-bound}.%
 We choose them so that the shifted level $\beta-\varepsilon_N$ matches the empirical brackets $\alpha/2$ and $\alpha/6$ from $\mathcal E_q$.
Let $\mathcal E_{\mathrm{avg}}$ be the event from the first claim of
\Cref{lem:G-L-avg-Err-bound} with $\beta=\alpha/2+\varepsilon_N$. Then %
$\PP(\mathcal E_{\mathrm{avg}})\ge 1-\alpha/2-CN^{-10}$%
,
and on $\mathcal E_{\mathrm{avg}}$,
\[
\frac{1}{\sqrt{n_*}}\fro{\bar\bF_{0,\calI}^{\gamma}-\bar\bF_{0,\calI}^{\infty}}
\le
\SE_{\calI,\alpha/2,{\sf G}}^{\mathrm{boot}}(\gamma)
+
C\Nuis_{\calI,{\sf G}},
\qquad \forall \gamma\in\calG.
\]
Hence, on $\mathcal E_q\cap\mathcal E_{\mathrm{avg}}$,
\[
\max_{\gamma\in\calG}
\sqbrac{
\frac{1}{\sqrt{n_*}}\fro{\bar\bF_{0,\calI}^{\gamma}-\bar\bF_{0,\calI}^{\infty}}
-
\widehat{\SE}_{\calI,{\sf G}}(\gamma)
}_+
\lesssim
\Nuis_{\calI,{\sf G}}.
\]
Let $\mathcal E_{\mathrm{up}}$ be the event from the second claim of
\Cref{lem:G-L-avg-Err-bound} with $\beta=\alpha/6+\varepsilon_N$. Then %
$\PP(\mathcal E_{\mathrm{up}})\ge 1-\alpha/6-CN^{-10}$%
,
and on $\mathcal E_{\mathrm{up}}$,
\[
\SE_{\calI,\alpha/6,{\sf G}}^{\mathrm{boot}}(\gamma)
\le
\sqrt{1+c}\,\SE_{\sf G}(\gamma)
+
C\Nuis_{\calI,{\sf G}},
\qquad \forall \gamma\in\calG.
\]
Combining this with the upper bracket from $\mathcal E_q$, we obtain
\[
\widehat{\SE}_{\calI,{\sf G}}(\gamma)
\le
1.01\sqrt{1+c}\,\SE_{\sf G}(\gamma)
+
C\Nuis_{\calI,{\sf G}},
\qquad \forall \gamma\in\calG.
\]
Substituting these bounds into the oracle inequality gives
\[
\frac{1}{\sqrt{n_*}}\fro{\hat\bF_{0,\calI}^{\hat\gamma_{\calI}}-\bar\bF_{0,\calI}^{\infty}}
\lesssim
\min_{\gamma\in\calG}\ebrac{\Bias_{\calI,{\sf G}}(\gamma)+\SE_{\sf G}(\gamma)}
+
\Nuis_{\calI,{\sf G}},
\]
Finally, add the baseline ideal error term $n^{-1/2}_*\fro{\bar\bF_{0,\calI}^{\infty}-\bF_{0,\calI}^\star}$ and invoke \Cref{lem:ideal-error-concen-gaussian}. Since
\[
\frac{1}{\sqrt{n_*}}\fro{\bar\bF_{0,\calI}^{\infty}-\bF_{0,\calI}^\star}
\le
\sqrt{\textsf{Tr}(\bar\bSigma_\infty)}\brac{1+C\sqrt{\frac{\log N}{n_*}}}
=
\Base_{\sf G}\brac{1+C\sqrt{\frac{\log N}{n_*}}},
\]
with probability at least $1-Cn_*^{-10}$, the stated error bound follows from $n_*\ge C\log N$. The events $\mathcal E_q$, $\mathcal E_{\mathrm{avg}}$, and $\mathcal E_{\mathrm{up}}$ have total failure probability at most $\alpha+CN^{-10}$. Including the localization, loading-estimation, and complete-pooling events gives probability at least $1-\alpha-C(n_*^{-10}+N^{-10})$.%

\end{proof}

\subsection{Proof of \Cref{cor:gaussian-adaptive-signal-abstract}}\label{pf-cor:gaussian-adaptive-signal-abstract}

\begin{proof}

Under assumptions (i)--(ii), we have $\mu_k\asymp \bar\mu_k$, $\kappa\lesssim 1$, and
\[
c\,\bLambda_k^\star \preceq \bB_k^{\star\top}\bSigma_k\bB_k^\star \preceq C\,\bLambda_k^\star,
\qquad k\in\{0,1\},
\]
for universal constants $0<c\le C<\infty$. Consequently,
\[
\Base_{\sf G}
=
\sqrt{\textsf{Tr}(\bar\bSigma_\infty)}
\lesssim
\sqrt{\textsf{Tr} \brac{(\bLambda_0^\star+\bLambda_1^\star)^{-1}}}
\lesssim
\sqrt{\frac{r}{\mu_0+\mu_1}}.
\]

Set
\[
a_{\calI}:=\frac{\mu_1}{\mu_0+\mu_1}\Delta_{\calI},
\qquad
b_r:=\sqrt{\frac{r\mu_1}{\mu_0(\mu_0+\mu_1)}} .
\]
Using $\bar\mu_k\asymp\mu_k$ in \eqref{eq:gaussian-base-maintext}, we obtain
\[
\Bias_{\calI,{\sf G}}(\gamma)
\lesssim
\min\ebrac{\frac{\gamma}{\mu_0},a_{\calI}}.
\]

Also,
\[
\op{\bSigma_V}\lesssim \frac{1}{\mu_0}+\frac{1}{\mu_1},
\qquad
\lambda_{\min}(\bM_\Lambda)\gtrsim \frac{1}{\mu_0}+\frac{1}{\mu_1},
\]
hence
\[
\SE_{\sf G}(\gamma)
\lesssim
\sqrt{\frac{\mu_1}{\mu_0(\mu_0+\mu_1)}} \Psi_r\left(
c\gamma\sqrt{\frac{\mu_0+\mu_1}{\mu_0\mu_1}}
\right)
\]
for some universal constant $c>0$. Since $X_r^2\sim \chi_r^2$, we have
\[
\Psi_r(t)\le \brac{\EE X_r^2}^{1/2}=\sqrt r,
\qquad t\ge 0.
\]
Moreover, $\EE X_r\le \sqrt{\EE X_r^2}=\sqrt r$, and the map $\z\mapsto \op{\z}$ is $1$-Lipschitz, so Gaussian concentration gives
\[
\PP\brac{X_r\ge \sqrt r+u+s}\le \exp \brac{-\frac{(u+s)^2}{2}},
\qquad u,s\ge 0.
\]
Therefore,
\[
\begin{aligned}
\Psi_r(\sqrt r+u)^2
&=
\EE(X_r-\sqrt r-u)_+^2\\
&=
2\int_0^\infty s\,\PP\brac{X_r\ge \sqrt r+u+s}\,ds\\
&\le
2\int_0^\infty s\,\exp \brac{-\frac{(u+s)^2}{2}}\,ds
\lesssim
\exp \brac{-\frac{u^2}{2}},
\end{aligned}
\]
hence
\[
\Psi_r(\sqrt r+u)\lesssim e^{-cu^2},
\qquad u\ge 0,
\]
for some universal constant $c>0$. At $\gamma_{\rm bal}\asymp \sqrt{\frac{r\mu_0\mu_1}{\mu_0+\mu_1}}$, the argument of $\Psi_r$ is of order $\sqrt r$, so
\[
\SE_{\sf G}(\gamma_{\rm bal})
\lesssim
\sqrt{\frac{\mu_1}{\mu_0(\mu_0+\mu_1)}}\sqrt r
=
b_r.
\]
Also,
\[
\Bias_{\calI,{\sf G}}(\gamma_{\rm bal})
\lesssim
\frac{\gamma_{\rm bal}}{\mu_0}
\asymp
b_r.
\]
Thus
\[
\Bias_{\calI,{\sf G}}(\gamma_{\rm bal})
+
\SE_{\sf G}(\gamma_{\rm bal})
\lesssim
b_r.
\]
At $\gamma_{\rm sat}$ from assumption (v), after taking the implied constant in $\gamma_{\rm sat}$ sufficiently large, we have
\[
c\,\gamma_{\rm sat}\sqrt{\frac{\mu_0+\mu_1}{\mu_0\mu_1}}
\ge
\sqrt r + C\sqrt{\log \brac{e+\frac{\mu_1}{\mu_0}}}
\]
for a sufficiently large universal constant $C>0$. Therefore,
\[
\SE_{\sf G}(\gamma_{\rm sat})
\lesssim
\sqrt{\frac{\mu_1}{\mu_0(\mu_0+\mu_1)}}
\exp \brac{
-c\log \brac{e+\frac{\mu_1}{\mu_0}}
}
\lesssim
\frac{1}{\sqrt{\mu_0+\mu_1}}
\lesssim
\sqrt{\frac{r}{\mu_0+\mu_1}}.
\]
Also, $\Bias_{\calI,{\sf G}}(\gamma_{\rm sat})\lesssim a_{\calI}$.
It follows that
\[
\begin{aligned}
\Base_{\sf G}
+
\min_{\gamma\in\calG}\ebrac{\Bias_{\calI,{\sf G}}(\gamma)+\SE_{\sf G}(\gamma)}
\lesssim
\sqrt{\frac{r}{\mu_0+\mu_1}}
+
\brac{a_{\calI}\wedge b_r}.
\end{aligned}
\]
Next, assumption (iii) implies
\[
M_{k,\calI}
=
1+\frac{1}{\sqrt{n_*}}\fro{\bF_{k,\calI}^\star}
=
1+\brac{\frac1{n_*}\sum_{i\in\calI}\op{\f_{k,i}^\star}^{2}}^{1/2}
\lesssim
1,
\qquad k\in\{0,1\}.
\]
Using also $\kappa\lesssim 1$, $\bar\mu_1\asymp \mu_1$, $\op{\bSigma_V}\lesssim \frac{1}{\mu_0}+\frac{1}{\mu_1}$, and assumption (v),
\[
\sqrt{\kappa\op{\bSigma_V}}\,
\frac{\bar\mu_1}{\mu_0+\mu_1}\,
\sqrt{\frac{\log\brac{\ab{\calG}/\alpha}}{n_*}}
\lesssim
\sqrt{\frac{\mu_1\log\brac{\ab{\calG}/\alpha}}{n_*\mu_0(\mu_0+\mu_1)}}.
\]
Therefore
\[
\Nuis_{\calI,{\sf G}}
\lesssim
\sqrt{\frac{\mu_1\log\brac{\ab{\calG}/\alpha}}{n_*\mu_0(\mu_0+\mu_1)}}
+
C\sum_{k=0}^1\frac{\delta_k}{\sqrt{\mu_k}}
+C\sqrt r\sum_{k=0}^1\frac{\rho_k}{\sqrt{\mu_k}}
\]
for some universal constant $C>0$. %
These deterministic bounds hold on the event in \Cref{thm:gaussian-adaptive}, whose probability is at least $1-\alpha-C(n_*^{-10}+N^{-10})$. Substituting them into that theorem proves the corollary.%

\end{proof}

\subsection{Proof of \Cref{thm:adaptive-EF}}\label{pf-thm:adaptive-EF}
{
\begin{proof}
By the finite-sample signal conditions of \Cref{thm:main-ind-bound}, choosing their constant $C$ sufficiently large gives $R_k\le c_f/4$.%
 The grid bound implies
$\max_{\gamma\in\calG}\gamma\le\frac12\min_k\mu_kR_k$
after reducing its constant. By \Cref{lem:hatf-coarse},
\[
\max_{i\in\calI}\|\hat\f_{k,i}^0-\f_{k,i}^\star\|\le3R_k,
\qquad k\in\{0,1\},
\]
with probability at least %
$1-CN^{-10}$%
.
On this event, \Cref{prop:hessian-consistency-completion} gives
$\varepsilon_{H,\calI}\lesssim\textsf{Hess}_{\calI}$.
Thus \Cref{lem:EF-relative-calibration} applies under
\eqref{eq:EF-relative-growth}--\eqref{eq:EF-relative-H-main}.
We intersect its event with the events in
\Cref{lem:wt-bar-bound,lem:est-loadings-bound,prop:localized-quad-remainder}.
Their total failure probability is at most $CN^{-10}$.%
 \Cref{prop:bias-side-completion}
gives, simultaneously over $\gamma\in\calG$,
\begin{align}
\frac{\fro{\hat\bF_{0,\calI}^{\gamma}-\bar\bF_{0,\calI}^{\gamma}}}{\sqrt{n_*}}
\le{}&C\Bias_{\calI,{\sf EF}}(\gamma)
+C\kappa^{5/2}\sum_{k=0}^1\frac{\delta_kM_{k,\calI}}{\sqrt{\mu_k}}
+\frac{C\kappa^4r^{3/2}\upsilon^2q_{r,N}^2}{\mu_0+\mu_1}
+C{\sf Quad}_{\calI}(\gamma).
\label{eq:EF-relative-decomposition}
\end{align}
The quantity ${\sf Quad}_{\calI}(\gamma)$ is defined in
\Cref{prop:bias-side-completion}. By
\Cref{prop:localized-quad-remainder},
\[
C{\sf Quad}_{\calI}(\gamma)\le\varepsilon_N\left\{
\frac{\fro{\bar\bF_{0,\calI}^{\infty}-\bF_{0,\calI}^\star}}{\sqrt{n_*}}
+\Bias_{\calI,{\sf EF}}(\gamma)+W_{\calI}^{\rm ideal}(\gamma)\right\},
\]
where $\varepsilon_N\le C\varepsilon_{\rm rem}$ includes the constant in
\eqref{eq:EF-relative-decomposition}. Choose the constants in
\Cref{thm:main-ind-bound} so that $\varepsilon_N\le0.005$.
Then $(1+\varepsilon_N)/1.005\le1$.%

The lower calibration bound in \Cref{lem:EF-relative-calibration}
therefore yields
\begin{align*}
W_{\calI}^{\rm ideal}(\gamma)+C{\sf Quad}_{\calI}(\gamma)
\le{}&\widehat\SE_{\calI,{\sf EF}}(\gamma)
+\varepsilon_N\left\{
\frac{\fro{\bar\bF_{0,\calI}^{\infty}-\bF_{0,\calI}^\star}}{\sqrt{n_*}}
+\Bias_{\calI,{\sf EF}}(\gamma)\right\}\\
&+C\kappa\sqrt{\frac{\mu_1}{\mu_0(\mu_0+\mu_1)}}
\sqrt{\frac{(r+\log N)\log N}{n_*}}.
\end{align*}
Combining this with \eqref{eq:EF-relative-decomposition} gives
\begin{equation}\label{eq:EF-relative-pointwise}
\frac{\fro{\hat\bF_{0,\calI}^{\gamma}-\bar\bF_{0,\calI}^{\infty}}}{\sqrt{n_*}}
\le C\Bias_{\calI,{\sf EF}}(\gamma)
+\widehat\SE_{\calI,{\sf EF}}(\gamma)+R_{\calI},
\qquad\gamma\in\calG,
\end{equation}
where $R_{\calI}$ is independent of $\gamma$ and satisfies
\begin{align}
R_{\calI}\le{}&C\Nuis_{\calI,{\sf EF}}
+\frac{C\kappa^4r^{3/2}\upsilon^2q_{r,N}^2}{\mu_0+\mu_1}
+\varepsilon_N
\frac{\fro{\bar\bF_{0,\calI}^{\infty}-\bF_{0,\calI}^\star}}{\sqrt{n_*}}.
\label{eq:EF-relative-selector-rem}
\end{align}
For $\gamma'<\gamma$, use
\eqref{eq:EF-relative-pointwise} at both points and the monotonicity of
$\Bias_{\calI,{\sf EF}}$ to obtain
\begin{equation}\label{eq:EF-relative-empirical-bias}
\widehat\Bias_{\calI}(\gamma)
\le2C\Bias_{\calI,{\sf EF}}(\gamma)
+\widehat\SE_{\calI,{\sf EF}}(\gamma)+2R_{\calI}.
\end{equation}
This also holds at the smallest grid point, where the empirical bias is
zero. Fix a comparator $\gamma\in\calG$.
If $\hat\gamma_{\calI}>\gamma$, the definition of the empirical bias and
the minimizing property of $\hat\gamma_{\calI}$ imply
\begin{align*}
\frac{\fro{\hat\bF_{0,\calI}^{\hat\gamma_{\calI}}-
\hat\bF_{0,\calI}^{\gamma}}}{\sqrt{n_*}}
&\le\widehat\Bias_{\calI}(\hat\gamma_{\calI})
+\widehat\SE_{\calI,{\sf EF}}(\gamma)\\
&\le\widehat\Bias_{\calI}(\gamma)
+2\widehat\SE_{\calI,{\sf EF}}(\gamma)
-\widehat\SE_{\calI,{\sf EF}}(\hat\gamma_{\calI}).
\end{align*}
Combining \eqref{eq:EF-relative-pointwise} and
\eqref{eq:EF-relative-empirical-bias} gives
\[
\frac{\fro{\hat\bF_{0,\calI}^{\hat\gamma_{\calI}}-
\bar\bF_{0,\calI}^{\infty}}}{\sqrt{n_*}}
\le3C\Bias_{\calI,{\sf EF}}(\gamma)
+4\widehat\SE_{\calI,{\sf EF}}(\gamma)+3R_{\calI}.
\]
If $\hat\gamma_{\calI}\le\gamma$, monotonicity and selection instead give
\begin{align*}
\frac{\fro{\hat\bF_{0,\calI}^{\hat\gamma_{\calI}}-
\bar\bF_{0,\calI}^{\infty}}}{\sqrt{n_*}}
&\le C\Bias_{\calI,{\sf EF}}(\gamma)
+\widehat\SE_{\calI,{\sf EF}}(\hat\gamma_{\calI})+R_{\calI}\\
&\le C\Bias_{\calI,{\sf EF}}(\gamma)
+\widehat\Bias_{\calI}(\gamma)
+\widehat\SE_{\calI,{\sf EF}}(\gamma)+R_{\calI}\\
&\le3C\Bias_{\calI,{\sf EF}}(\gamma)
+2\widehat\SE_{\calI,{\sf EF}}(\gamma)+3R_{\calI}.
\end{align*}
Taking the minimum over $\gamma$, adding the pooled error, and using the
upper calibration bound in \Cref{lem:EF-relative-calibration} yields
\begin{align}
\frac{\fro{\hat\bF_{0,\calI}^{\hat\gamma_{\calI}}-\bF_{0,\calI}^\star}}{\sqrt{n_*}}
\lesssim{}&
\frac{\fro{\bar\bF_{0,\calI}^{\infty}-\bF_{0,\calI}^\star}}{\sqrt{n_*}}
+\min_{\gamma\in\calG}\{\Bias_{\calI,{\sf EF}}(\gamma)
+\SE_{\calI,{\sf EF}}(\gamma)\}\notag\\
&+\Nuis_{\calI,{\sf EF}}
+\frac{\kappa^4r^{3/2}\upsilon^2q_{r,N}^2}{\mu_0+\mu_1}.
\label{eq:EF-relative-oracle-proof}
\end{align}
The pooled term is at most $\Base$ on the event of
\Cref{thm:main-ind-bound}. Its signal conditions also give
$\kappa^4r^{3/2}\upsilon^2q_{r,N}^2/(\mu_0+\mu_1)\le c\Base$,%

as in the proof of \Cref{prop:bias-side-completion}.
This proves the stated bound.
\end{proof}
}

\subsection{Proof of \Cref{thm:init-B-MLE}}\label{pf-thm:init-B-MLE}
\begin{proof}
\begingroup
Fix $k\in\{0,1\}$ and a global solution of \eqref{eq:MLE-def}. If $d_k=O(1)$,
$\op{\hat\bB_k^{\rm ML}-\bB_k^\star}/\sqrt{d_k}\le 2D\sqrt r=O(d_k^{-1})$.
Suppose $d_k\to\infty$. By conditions (ii) and (iv),
$\op{\Cov(\x_{k,i})}\lesssim1$ and
$\E\op{\x_{k,i}-\E\x_{k,i}}^4\lesssim d_k^2$.
Independence across rows gives
\[
 \E\fro{\frac{(\bX_{k,\calI_\circ}-\E\bX_{k,\calI_\circ})^\top
               (\bX_{k,\calI_\circ}-\E\bX_{k,\calI_\circ})}{n_\circ}
        -\frac{1}{n_\circ}\sum_{i\in\calI_\circ}\Cov(\x_{k,i})}^2
 \lesssim\frac{d_k^2}{n_\circ}.
\]
Thus
\[
 \frac{\op{\bX_{k,\calI_\circ}-\E\bX_{k,\calI_\circ}}^2}{n_\circ d_k}
 \le \frac{1}{n_\circ d_k}\sum_{i\in\calI_\circ}\op{\Cov(\x_{k,i})}
     +O_p(n_\circ^{-1/2})
 =O_p(d_k^{-1}+n_\circ^{-1/2}).
\]
Comparing \eqref{eq:MLE-def} at the estimate and the truth, using
$\frakP_\beta(\bF_{k,\calI_\circ}^\star,\bB_k^\star)=0$, $\psi_k''\ge c_0$
and the rank bound $2r$, gives
\begin{align*}
 &\frac{c_0}{2n_\circ d_k}
 \fro{\hat\bF_{k,\calI_\circ}^{\rm ML}(\hat\bB_k^{\rm ML})^\top
       -\bF_{k,\calI_\circ}^\star\bB_k^{\star\top}}^2
 -\frac{\frakP_\beta(\hat\bF_{k,\calI_\circ}^{\rm ML},\hat\bB_k^{\rm ML})}
       {n_\circ d_k}\\
 &\qquad\le
 \frac{\sqrt{2r}\op{\bX_{k,\calI_\circ}-\E\bX_{k,\calI_\circ}}}{\sqrt{n_\circ d_k}}\,
 \frac{\fro{\hat\bF_{k,\calI_\circ}^{\rm ML}(\hat\bB_k^{\rm ML})^\top
       -\bF_{k,\calI_\circ}^\star\bB_k^{\star\top}}}{\sqrt{n_\circ d_k}} .
\end{align*}
Write $\cdot a$ for column $a$, with $k$ and $\calI_\circ$ suppressed on
individual columns. Since $\beta>0$ is fixed, \eqref{eq:MLE-pen-def} gives
\begin{align*}
 &\frac{\fro{\hat\bF_{k,\calI_\circ}^{\rm ML}(\hat\bB_k^{\rm ML})^\top
             -\bF_{k,\calI_\circ}^\star\bB_k^{\star\top}}}{\sqrt{n_\circ d_k}}=o_p(1),\\
 &\frac{\op{\hat\bF_{\cdot a}^{\rm ML}}^2}{n_\circ}
  -\frac{\op{\hat\bB_{\cdot a}^{\rm ML}}^2}{d_k}=o_p(1)\quad (a\in[r]),\\
 &\frac{\ab{\inp{\hat\bF_{\cdot a}^{\rm ML}}{\hat\bF_{\cdot b}^{\rm ML}}}}{n_\circ}
  +\frac{\ab{\inp{\hat\bB_{\cdot a}^{\rm ML}}{\hat\bB_{\cdot b}^{\rm ML}}}}{d_k}
  =o_p(1)\quad(a\ne b).
\end{align*}
By the product bound, the box constraint and $\sigma_r(\bF_{k,\calI_\circ}^\star\bB_k^{\star\top})
/\sqrt{n_\circ d_k}=\lambda_{k,r}^\star/d_k\gtrsim1$, with probability tending to one,
\[
 c\le \frac{\sigma_r(\hat\bF_{k,\calI_\circ}^{\rm ML})}{\sqrt{n_\circ}}
       \wedge\frac{\sigma_r(\hat\bB_k^{\rm ML})}{\sqrt{d_k}},
 \qquad
 \frac{\op{\hat\bF_{k,\calI_\circ}^{\rm ML}}}{\sqrt{n_\circ}}
       \vee\frac{\op{\hat\bB_k^{\rm ML}}}{\sqrt{d_k}}\le C .
\]
Multiplying the product difference and its transpose by the respective unit columns gives
\begin{align*}
 \frac{\bF_{k,\calI_\circ}^\star\bB_k^{\star\top}}{\sqrt{n_\circ d_k}}\,
 \frac{\hat\bB_{\cdot a}^{\rm ML}}{\op{\hat\bB_{\cdot a}^{\rm ML}}}
 &=\frac{\op{\hat\bB_{\cdot a}^{\rm ML}}^2}{d_k}\,
   \frac{\hat\bF_{\cdot a}^{\rm ML}}{\op{\hat\bF_{\cdot a}^{\rm ML}}}+o_p(1),\\
 \frac{\bB_k^\star\bF_{k,\calI_\circ}^{\star\top}}{\sqrt{n_\circ d_k}}\,
 \frac{\hat\bF_{\cdot a}^{\rm ML}}{\op{\hat\bF_{\cdot a}^{\rm ML}}}
 &=\frac{\op{\hat\bB_{\cdot a}^{\rm ML}}^2}{d_k}\,
   \frac{\hat\bB_{\cdot a}^{\rm ML}}{\op{\hat\bB_{\cdot a}^{\rm ML}}}+o_p(1).
\end{align*}
By the singular value gaps in (i) and the ordering in \Cref{subsec:init},
\begin{align*}
 &\frac{\op{\hat\bB_{\cdot a}^{\rm ML}}^2}{d_k}
 =\frac{\sigma_a(\bF_{k,\calI_\circ}^\star\bB_k^{\star\top})}{\sqrt{n_\circ d_k}}
  +o_p(1)=\frac{\lambda_{k,a}^\star}{d_k}+o_p(1),\qquad a\in[r],\\
 &\min_{J\in\mathcal D_\pm}\left\{
 \frac{\fro{\hat\bF_{k,\calI_\circ}^{\rm ML}J-\bF_{k,\calI_\circ}^\star}}{\sqrt{n_\circ}}
 +\frac{\fro{\hat\bB_k^{\rm ML}J-\bB_k^\star}}{\sqrt{d_k}}\right\}=o_p(1).
\end{align*}
Use the minimizing column signs below.

\paragraph{Lower bound for the Hessian.}
For $\fro{\bH}^2/n_\circ+\fro{\bK}^2/d_k=1$, we first show that
\[
 \frac{c_0\fro{\bH\bB_k^{\star\top}+\bF_{k,\calI_\circ}^\star\bK^\top}^2
       -\partial_{(\bH,\bK)}^2\frakP_\beta(\bF_{k,\calI_\circ}^\star,\bB_k^\star)}
      {n_\circ d_k}\ge c_1>0 .
\]
Otherwise, since $-\partial_{(\bH,\bK)}^2\frakP_\beta\ge0$ at the truth by
\eqref{eq:MLE-pen-def}, along a subsequence both terms are $o(n_\circ d_k)$.
Projecting $\bH\bB_k^{\star\top}+\bF_{k,\calI_\circ}^\star\bK^\top$
orthogonally to the columns of $\bF_{k,\calI_\circ}^\star$ and substituting
back gives, by (i), some $\bA\in\RR^{r\times r}$ with $\op{\bA}=O(1)$ and
\[
 \frac{\fro{\bH-\bF_{k,\calI_\circ}^\star\bA}}{\sqrt{n_\circ}}=o(1),
 \qquad
 \frac{\fro{\bK+\bB_k^\star\bA^\top}}{\sqrt{d_k}}=o(1).
\]
At any limit of $\bA$, the three Gram derivatives in \eqref{eq:MLE-pen-def} give
\[
 A_{aa}=0\quad (a\in[r]),\qquad
 \begin{pmatrix}\bar\lambda_{k,a}&\bar\lambda_{k,b}\\
                 \bar\lambda_{k,b}&\bar\lambda_{k,a}\end{pmatrix}
 \binom{A_{ab}}{A_{ba}}=\binom{0}{0}\quad (a<b).
\]
Since $\bar\lambda_{k,a}^2-\bar\lambda_{k,b}^2>0$ for $a<b$, we obtain
$\bA\to\bzero$ and $1=\fro{\bH}^2/n_\circ+\fro{\bK}^2/d_k=o(1)$, a contradiction.

Now consider feasible $(\bF,\bB)$ satisfying
\[
 \frac{\fro{\bF-\bF_{k,\calI_\circ}^\star}}{\sqrt{n_\circ}}
 +\frac{\fro{\bB-\bB_k^\star}}{\sqrt{d_k}}\le c
\]
for a sufficiently small fixed $c>0$. The first derivatives of the product
and the Gram matrices are linear in $(\bF,\bB)$. Since all three penalized
Gram terms vanish at the truth, \eqref{eq:MLE-pen-def} gives, uniformly,
\[
 \frac{c_0\fro{\bH\bB^\top+\bF\bK^\top}^2
       -\partial_{(\bH,\bK)}^2\frakP_\beta(\bF,\bB)}{n_\circ d_k}
 \ge c_1-Cc .
\]
By $\psi_k''\le C_0$ and $2\fro{\bH}\fro{\bK}\le\sqrt{n_\circ d_k}$,
\begin{align*}
 \frac{2}{n_\circ d_k}
 \ab{\inp{\psi_k'(\bF\bB^\top)-\bX_{k,\calI_\circ}}{\bH\bK^\top}}
 &\le C_0\frac{\fro{\bF\bB^\top-\bF_{k,\calI_\circ}^\star\bB_k^{\star\top}}}
                  {\sqrt{n_\circ d_k}}
       +\frac{\op{\bX_{k,\calI_\circ}-\E\bX_{k,\calI_\circ}}}{\sqrt{n_\circ d_k}}\\
 &\le Cc+o_p(1).
\end{align*}
Hence, uniformly on this neighborhood, with probability tending to one,
\[
 \inf_{\fro{\bH}^2/n_\circ+\fro{\bK}^2/d_k=1}
 \frac{\partial_{(\bH,\bK)}^2(L_{k,\calI_\circ}-\frakP_\beta)(\bF,\bB)}
      {n_\circ d_k}\ge c_1/2 .
\]

\paragraph{Bound for the loading error.}
For $i\in\calI_\circ$, take
\[
 \f_{k,i}^\dagger=\f_{k,i}^\star-(\bH_{k,i}^\star)^{-1}\g_{k,i}^\star\,
 \mathbf1_{\{\op{(\bH_{k,i}^\star)^{-1}\g_{k,i}^\star}\le D/2\}} .
\]
Then $\|\bF_{k,\calI_\circ}^\dagger\|_{\max}
\le\|\bF_{k,\calI_\circ}^\star\|_{\max}+D/2\le D$ by (iii).
For $\g_{k,i}^\star=-\bB_k^{\star\top}(\x_{k,i}-\E\x_{k,i})$, the fourth
moment expansion under (ii) and (iv) gives, for $a\in[r]$,
\[
 \E\ab{(\g_{k,i}^\star)_a}^4\lesssim
 \begin{cases}
  \big(\sum_{j=1}^{d_k}(B_{k,ja}^\star)^2\big)^2,&\text{independent entries},\\
  \big((\bB_{\cdot a}^\star)^\top\bSigma_k\bB_{\cdot a}^\star\big)^2,
    &\text{Gaussian rows}
 \end{cases}
 \ \lesssim d_k^2 .
\]
Thus $\E\g_{k,i}^\star=\bzero$ and $\E\op{\g_{k,i}^\star}^p\lesssim d_k^{p/2}$
for $p=2,4$. Since $\lambda_{\min}(\bH_{k,i}^\star)\asymp d_k$,
\begin{align*}
 \E\op{\f_{k,i}^\dagger-\f_{k,i}^\star}^p
 &\le \E\op{(\bH_{k,i}^\star)^{-1}\g_{k,i}^\star}^p
 \lesssim d_k^{-p/2},\qquad p=2,4,\\
 \E\op{\f_{k,i}^\dagger-\f_{k,i}^\star+(\bH_{k,i}^\star)^{-1}\g_{k,i}^\star}^2
 &\le \frac{4}{D^2}\E\op{(\bH_{k,i}^\star)^{-1}\g_{k,i}^\star}^4
 \lesssim d_k^{-2}.
\end{align*}
In particular, $\op{\E(\f_{k,i}^\dagger-\f_{k,i}^\star)}\lesssim d_k^{-1}$.

Evaluate all gradients below at $(\bF_{k,\calI_\circ}^\dagger,\bB_k^\star)$.
Taylor expansion of the row score gives
\begin{align*}
 \frac{\op{\nabla_\f\ell_{k,i}(\f_{k,i}^\dagger,\bB_k^\star)}}{d_k}
 &\lesssim
 \op{\f_{k,i}^\dagger-\f_{k,i}^\star+(\bH_{k,i}^\star)^{-1}\g_{k,i}^\star}
 +\op{\f_{k,i}^\dagger-\f_{k,i}^\star}^2,\\
 \frac{\E\fro{\nabla_{\bF}L_{k,\calI_\circ}}^2}{n_\circ d_k^2}
 &=\frac{1}{n_\circ d_k^2}\sum_{i\in\calI_\circ}
 \E\op{\nabla_\f\ell_{k,i}(\f_{k,i}^\dagger,\bB_k^\star)}^2\lesssim d_k^{-2}.
\end{align*}
For the loading gradient, independence across rows gives
\[
 \E\fro{\nabla_{\bB}L_{k,\calI_\circ}-\E\nabla_{\bB}L_{k,\calI_\circ}}^2
 \le \sum_{i\in\calI_\circ}
 \E\!\left[\op{\psi_k'(\bB_k^\star\f_{k,i}^\dagger)-\x_{k,i}}^2
           \op{\f_{k,i}^\dagger}^2\right]\lesssim n_\circ d_k.
\]
By Cauchy--Schwarz and Taylor expansion at $\bB_k^\star\f_{k,i}^\star$,
\begin{align*}
 &\frac{\fro{\E[(\x_{k,i}-\E\x_{k,i})(\f_{k,i}^\dagger-\f_{k,i}^\star)^\top]}}{\sqrt{d_k}}
 \le \frac{\fro{\Cov(\x_{k,i})\bB_k^\star(\bH_{k,i}^\star)^{-1}}}{\sqrt{d_k}}
       +O(d_k^{-1})\lesssim d_k^{-1},\\
 &\frac{\fro{\E[\{\psi_k'(\bB_k^\star\f_{k,i}^\dagger)-
                   \psi_k'(\bB_k^\star\f_{k,i}^\star)\}\f_{k,i}^{\dagger\top}]}}{\sqrt{d_k}}
 \lesssim \op{\E(\f_{k,i}^\dagger-\f_{k,i}^\star)}
          +\E\op{\f_{k,i}^\dagger-\f_{k,i}^\star}^2
 \lesssim d_k^{-1}.
\end{align*}
Hence $\fro{\E\nabla_{\bB}L_{k,\calI_\circ}}/(n_\circ\sqrt{d_k})\lesssim d_k^{-1}$.

For the penalty, row independence gives
\[
 \E\fro{\frac{\bF_{k,\calI_\circ}^{\star\top}
  (\bF_{k,\calI_\circ}^\dagger-\E\bF_{k,\calI_\circ}^\dagger)}{n_\circ}}^2
 \lesssim \frac{1}{n_\circ d_k}.
\]
Using $\op{\E(\f_{k,i}^\dagger-\f_{k,i}^\star)}\lesssim d_k^{-1}$ yields
\begin{align*}
 &\fro{\frac{(\bF_{k,\calI_\circ}^\dagger)^\top\bF_{k,\calI_\circ}^\dagger}{n_\circ}
                 -\frac{\bLambda_k^\star}{d_k}}\\
 &\quad\le
 \frac{2\fro{\bF_{k,\calI_\circ}^{\star\top}
                 (\bF_{k,\calI_\circ}^\dagger-\bF_{k,\calI_\circ}^\star)}}{n_\circ}
 +\frac{\fro{\bF_{k,\calI_\circ}^\dagger-\bF_{k,\calI_\circ}^\star}^2}{n_\circ}
 =O_p\!\left(\frac{1}{d_k}+\frac{1}{\sqrt{n_\circ d_k}}\right).
\end{align*}
Differentiating \eqref{eq:MLE-pen-def} and combining the bounds gives
\[
 \frac{\fro{\nabla_{\bF}(L_{k,\calI_\circ}-\frakP_\beta)}}{\sqrt{n_\circ}\,d_k}
 +\frac{\fro{\nabla_{\bB}(L_{k,\calI_\circ}-\frakP_\beta)}}{n_\circ\sqrt{d_k}}
 =O_p(n_\circ^{-1/2}+d_k^{-1}).
\]

Since $\fro{\bF_{k,\calI_\circ}^\dagger-\bF_{k,\calI_\circ}^\star}/\sqrt{n_\circ}
=O_p(d_k^{-1/2})$, joint consistency places the comparison point and the
aligned minimizer in the preceding convex neighborhood with probability tending to one.
By \eqref{eq:MLE-def}, Taylor's inequality and Cauchy--Schwarz,
\begin{align*}
 &\left\{\frac{\fro{\hat\bF_{k,\calI_\circ}^{\rm ML}-\bF_{k,\calI_\circ}^\dagger}^2}{n_\circ}
 +\frac{\fro{\hat\bB_k^{\rm ML}-\bB_k^\star}^2}{d_k}\right\}^{1/2}\\
 &\qquad\lesssim
 \frac{\fro{\nabla_{\bF}(L_{k,\calI_\circ}-\frakP_\beta)}}{\sqrt{n_\circ}\,d_k}
 +\frac{\fro{\nabla_{\bB}(L_{k,\calI_\circ}-\frakP_\beta)}}{n_\circ\sqrt{d_k}}
 =O_p(n_\circ^{-1/2}+d_k^{-1}).
\end{align*}
Hence
\[
 \min_{J\in\mathcal D_\pm}\frac{\op{\hat\bB_k^{\rm ML}J-\bB_k^\star}}{\sqrt{d_k}}
 \le \min_{J\in\mathcal D_\pm}\frac{\fro{\hat\bB_k^{\rm ML}J-\bB_k^\star}}{\sqrt{d_k}}
 =O_p(n_\circ^{-1/2}+d_k^{-1}).
\]
By the sign convention in \Cref{subsec:init} and $\mu_k\asymp d_k$,
\[
 \delta_k=O_p\!\left(\sqrt{d_k/n_\circ}+d_k^{-1/2}\right),\qquad
 \sum_{k=0}^1\frac{\delta_k}{\sqrt{\mu_k}}
 =O_p(n_\circ^{-1/2}+d_0^{-1}+d_1^{-1}).
\]
\par\endgroup
\end{proof}

\subsection{Proof of \Cref{cor:mle-adaptive-strong}}
\label{pf-cor:mle-adaptive-strong}
\label{pf-cor:gaussian-adaptive-strong}
\label{pf-cor:adaptive-EF-strong}

\begin{proof}
{In the Gaussian case, bounded diagonal covariance gives condition (ii) of
\Cref{thm:init-B-MLE}. In the canonical model the entries are independent.
In both settings the Gram normalization, bounded rank and bounded factor entries give
$\mu_k\asymp\bar\mu_k\asymp d_k$, $\kappa\lesssim1$ and
$M_{k,\calI}\lesssim1$. By the sign convention in the corollary,
\Cref{thm:init-B-MLE} gives in the common coordinates
\[
 \delta_k=O_p\!\left(\sqrt{d_k/n_\circ}+d_k^{-1/2}\right),\qquad
 \sum_{k=0}^1\frac{\delta_k}{\sqrt{\mu_k}}
 =O_p\!\left(n_\circ^{-1/2}+d_0^{-1}+d_1^{-1}\right).
\]
The signal conditions imply $d_0\wedge d_1\to\infty$. Since
$d_k=o(n_\circ^{1-\epsilon})$, we have $\delta_k=o_p(1)$ and
$n_\circ^{-1/2}=o((d_0+d_1)^{-1/2})$. Also
$N\asymp n_\circ\asymp n_*$ by the sample split.}

\begingroup
In this proof, use the quadratic estimators $\wt\f_{k,i}^\gamma$ and
$\bar\f_{k,i}^\gamma$ in \eqref{eq:quad-approx-def} and
\eqref{eq:ideal-quad-approx-def} with $\g_{k,i}^\star$ replaced by
$\nabla_\f\ell_{k,i}(\f_{k,i}^\star,\hat\bB_k)$ in both problems.
In the Gaussian case also replace $\bH_{k,i}^\star$ by $\hat\bLambda_k$.
In the canonical case use $\bH_{k,i}^\star$ as in \eqref{eq:quad-approx-def}.
The first problem centers the two losses at their respective true factors.
The second centers both at $\f_{0,i}^\star$ and uses the same gradients
and Hessians as the first. Since the eigenvalues of each Hessian are of order $d_k$,
the argument for \Cref{lem:wt-bar-bound} gives, for every $\gamma\in\calG$,
\begin{equation}\label{eq:cor3-fitted-bias}
 \frac{\fro{\wt\bF_{0,\calI}^\gamma-\bar\bF_{0,\calI}^\gamma}}{\sqrt{n_*}}
 \lesssim
 \min\left\{\frac{\gamma}{d_0},\,\frac{d_1}{d_0+d_1}\Delta_{\calI}\right\}.
\end{equation}
Indeed, subtracting the target optimality conditions gives the first bound,
and monotonicity of the norm subgradient gives the second.

Conditional on the data in $\calI_\circ$, the fitted gradient has mean
\[
 \hat\bB_k^\top\{\psi_k'(\hat\bB_k\f_{k,i}^\star)
                  -\psi_k'(\bB_k^\star\f_{k,i}^\star)\}.
\]
Its norm is at most $C\sqrt{d_k}\delta_k$ by the curvature bound and
the bounded factor rows. The centered gradient is
$-\hat\bB_k^\top(\x_{k,i}-\E\x_{k,i})$ and its conditional expected
squared norm is at most $Cd_k$. At complete pooling, the sum of the two
Hessians times $\bar\f_{0,i}^\infty-\f_{0,i}^\star$ equals
$-\sum_{k=0}^1\nabla_\f\ell_{k,i}(\f_{k,i}^\star,\hat\bB_k)$.
The inverse of this sum of Hessians has norm at most $C/(d_0+d_1)$.
Averaging the conditional second moments over $\calI$ gives
\begin{equation}\label{eq:cor3-fitted-pooling}
 \frac{\fro{\bar\bF_{0,\calI}^\infty-\bF_{0,\calI}^\star}}{\sqrt{n_*}}
 \le O_p\!\left(\frac{1}{\sqrt{d_0+d_1}}\right)
    +C\frac{\sqrt{d_0}\delta_0+\sqrt{d_1}\delta_1}{d_0+d_1}
 = O_p\!\left(\frac{1}{\sqrt{d_0+d_1}}\right).
\end{equation}
The last step uses \Cref{thm:init-B-MLE}, which bounds the loading contribution by
$O_p(n_\circ^{-1/2}+(d_0+d_1)^{-1})$.

We next show that the proxy $\widehat\SE_{\calI}$ used in
Algorithm~\ref{alg:GL} satisfies, uniformly over $\gamma\in\calG$,
\begin{align}
 \frac{\fro{\bar\bF_{0,\calI}^\gamma-\bar\bF_{0,\calI}^\infty}}{\sqrt{n_*}}
 &\le \frac{1+o_p(1)}{1.01}\widehat\SE_{\calI}(\gamma)
 +O_p\!\left(\sqrt{\frac{d_1\log N}{n_*d_0(d_0+d_1)}}\right),
 \label{eq:cor3-fitted-residual}\\
 \widehat\SE_{\calI}(\gamma)
 &\le C\sqrt{\frac{d_1}{d_0(d_0+d_1)}}
   \Psi_r\!\left(c\gamma\sqrt{\frac{d_0+d_1}{d_0d_1}}\right)
 +O_p\!\left(\sqrt{\frac{d_1\log N}{n_*d_0(d_0+d_1)}}\right).
 \label{eq:cor3-fitted-proxy}
\end{align}
\par\endgroup

\begingroup
\paragraph{Gaussian linear model.}
Here $\wt\f_{k,i}^\gamma=\hat\f_{k,i}^\gamma$ since the two losses are quadratic.
By the difference-coordinate representation in Supplement~\ref{pf-lem:G-L-variance-average-gaussian}, the norm of
$\bar\f_{0,i}^\gamma-\bar\f_{0,i}^\infty$ is given by
$h_\gamma$ in that proof, with $\bLambda_k^\star$ replaced by $\hat\bLambda_k$,
evaluated at
\[
 \hat\bLambda_0^{-1}\hat\bB_0^\top(\x_{0,i}-\hat\bB_0\f_{0,i}^\star)
 -\hat\bLambda_1^{-1}\hat\bB_1^\top(\x_{1,i}-\hat\bB_1\f_{1,i}^\star).
\]
Conditional on the loading split, this vector is Gaussian with mean and covariance
\[
 \sum_{k=0}^1(-1)^k\hat\bLambda_k^{-1}\hat\bB_k^\top
       (\bB_k^\star-\hat\bB_k)\f_{k,i}^\star,
 \qquad
 \sum_{k=0}^1\hat\bLambda_k^{-1}\hat\bB_k^\top\bSigma_k
       \hat\bB_k\hat\bLambda_k^{-1},
\]
respectively. Algorithm~\ref{alg:gaussian-bootstrap} applies the same $h_\gamma$
to a centered Gaussian vector with $\hat\bSigma_k$ in place of $\bSigma_k$.
The eigenvalues of the conditional covariance are of order $d_0^{-1}+d_1^{-1}$.
The conditional mean has norm at most $C\sum_{k=0}^1\delta_k/\sqrt{d_k}$ uniformly in $i$.
It follows from \Cref{thm:init-B-MLE} and $\log N=o(d_0\wedge d_1)$ that
\[
 \sqrt{\frac{\log N}{d_0^{-1}+d_1^{-1}}}
 \sum_{k=0}^1\frac{\delta_k}{\sqrt{d_k}}
 =
 O_p\!\left(\sqrt{\frac{d_0d_1\log N}{(d_0+d_1)n_\circ}}
        +\sqrt{(d_0^{-1}+d_1^{-1})\log N}\right)=o_p(1).
\]

To compare the two covariances, the row-wise bound in the proof of
\Cref{lem:gaussian-adaptive-diag}, before taking the maximum over $j$, gives
\[
 |\hat\sigma_{k,j}^2-\sigma_{k,j}^2|
 \lesssim \sqrt{\frac{\log N}{n_\circ}}+
 \op{\hat\b_{k,j}-\b_{k,j}^\star}
 +\frac{\delta_k}{\sqrt{d_k}}+\frac{\delta_k^2}{d_k}
\]
simultaneously over $j$ with probability tending to one. By Cauchy--Schwarz,
the average of $\op{\hat\b_{k,j}-\b_{k,j}^\star}$ over $j$ is at most
$\fro{\hat\bB_k-\bB_k^\star}/\sqrt{d_k}\le\sqrt{r/d_k}\,\delta_k$.
The fitted loading rows are bounded, so \Cref{thm:init-B-MLE} gives
\[
 \frac{\op{\hat\bB_k^\top(\hat\bSigma_k-\bSigma_k)\hat\bB_k}}{d_k}
 =O_p\!\left(\sqrt{\frac{\log N}{n_\circ}}+\frac{1}{d_k}\right).
\]
Multiplication on both sides by $\hat\bLambda_k^{-1}$ and summation over $k$
give an operator error of order
\[
 O_p\!\left((d_0^{-1}+d_1^{-1})
    \left\{\sqrt{\frac{\log N}{n_\circ}}+\frac{1}{d_0\wedge d_1}\right\}\right)
 =o_p\!\left(\frac{d_0^{-1}+d_1^{-1}}{\log N}\right)
\]
for the conditional covariance of the Gaussian vector above.

For any fixed $K>0$, the Gaussian density formula now gives a ratio of
$1+o_p(1)$ between the two densities uniformly over $i$ and
$\op{\v}\le K\sqrt{(d_0^{-1}+d_1^{-1})\log N}$.
Indeed, after dividing both vectors by $\sqrt{d_0^{-1}+d_1^{-1}}$, the
covariances have eigenvalues bounded above and away from zero, their
difference is $o_p(1/\log N)$, and the means differ by $o_p(1/\sqrt{\log N})$.
As shown in Supplement~\ref{pf-lem:G-L-variance-average-gaussian}, $h_\gamma(\bzero)=0$ and
$h_\gamma$ is $Cd_1/(d_0+d_1)$-Lipschitz uniformly in $\gamma$.
Taking $K$ sufficiently large, Gaussian tails bound the contribution from the
complement of this ball to either conditional second moment of $h_\gamma$ by
$C N^{-20}d_1/\{d_0(d_0+d_1)\}$. Integrating over the ball and averaging over
$i$ shows that the square root of the conditional mean of
$n_*^{-1}\fro{\bar\bF_{0,\calI}^\gamma-\bar\bF_{0,\calI}^\infty}^2$
is at most $1+o_p(1)$ times its bootstrap counterpart plus
$C N^{-10}\sqrt{d_1/\{d_0(d_0+d_1)\}}$, uniformly over $\gamma$.

Conditional Gaussian concentration and the Gaussian Poincar\'e inequality,
as in Supplement~\ref{pf-lem:G-L-variance-average-gaussian}, show that the observed
block norm divided by $\sqrt{n_*}$ differs from this square root by
$O_p(\sqrt{d_1\log N/\{n_*d_0(d_0+d_1)\}})$ uniformly over $\calG$.
Indeed, the Lipschitz constant as a function of the independent standard
Gaussian vectors is $C\sqrt{d_1/\{n_*d_0(d_0+d_1)\}}$. The same argument
applies conditionally to the bootstrap norm. Since
$\log(|\calG|/\alpha_N)\lesssim\log N$, both bootstrap quantiles in
\Cref{lem:G-L-emp-quantile} differ from the square root of the conditional
bootstrap second moment by at most the same order. Finally,
\Cref{lem:bar-gamma-inf-bound-gaussian}, applied with the fitted loadings
and covariance matrices, bounds this square root by
$C\sqrt{d_1/\{d_0(d_0+d_1)\}}\,
 \Psi_r(c\gamma\sqrt{(d_0+d_1)/(d_0d_1)})$. By the empirical quantile bounds in \Cref{lem:G-L-emp-quantile}
and the factor $1.01$ in Algorithm~\ref{alg:gaussian-bootstrap}, this proves
\eqref{eq:cor3-fitted-residual} and \eqref{eq:cor3-fitted-proxy} in the Gaussian case.
\par\endgroup

\begingroup
\paragraph{Unit-dispersion canonical exponential family.}
We first compare the quadratic estimators with common center
$\f_{0,i}^\star$ to the Gaussian scores in
\eqref{eq:oracle-gaussian-score-completion}. Conditional on the data in
$\calI_\circ$, the score difference
$\nabla_\f\ell_{k,i}(\f_{k,i}^\star,\hat\bB_k)-\g_{k,i}^\star$
has the same mean as the fitted gradient above. Its centered part equals
$-(\hat\bB_k-\bB_k^\star)^\top(\x_{k,i}-\E\x_{k,i})$.
Each column of $\hat\bB_k-\bB_k^\star$ has Euclidean norm at most $\delta_k$.
Bernstein's inequality for the independent sub-exponential coordinates
and $r\lesssim1$ therefore give, with conditional probability at least
$1-CN^{-90}$ for each $i$ and $k$,
\[
 \norm{(\bH_{k,i}^\star)^{-1/2}
 \{\nabla_\f\ell_{k,i}(\f_{k,i}^\star,\hat\bB_k)-\g_{k,i}^\star\}}
 \lesssim \delta_k\left(1+\frac{\log N}{\sqrt{d_k}}\right).
\]
Apply the coupling in \eqref{eq:EF-cal-score-coupling} independently across
rows and views, retaining the conditional law of each data row given its
true score. For the standard Gaussian vectors $\z_{k,i}$ in that coupling,
\begin{equation}\label{eq:cor3-fitted-score-coupling}
 \begin{aligned}
 &\max_{k=0,1}\max_{i\in\calI}
 \norm{-(\bH_{k,i}^\star)^{-1/2}
 \nabla_\f\ell_{k,i}(\f_{k,i}^\star,\hat\bB_k)-\z_{k,i}}\\
 &\qquad\le C\left\{\frac{(\log N)^3}{\sqrt{d_0\wedge d_1}}+
 \max_{k=0,1}\delta_k\left(1+\frac{\log N}{\sqrt{d_k}}\right)\right\}
 =o_p\bigl((\log N)^{-1/2}\bigr)
 \end{aligned}
\end{equation}
with probability tending to one. By \eqref{eq:EF-cal-effective-score-map},
the same bound, up to a constant factor, holds for the standardized
linear coefficient in the difference-coordinate problem. The last estimate uses
$(\log N)^7=o(d_0\wedge d_1)$,
$d_0\vee d_1=o(n_\circ^{1-\epsilon})$, and \Cref{thm:init-B-MLE}.

For each $\gamma$, the target residual is zero when the norm of the linear
coefficient in the difference-coordinate problem is at most $\gamma$, by
\Cref{lem:diff-coordinate-completion}. Hence the bound in
\eqref{eq:EF-cal-residual-difference-threshold} applies with the
right-hand side of \eqref{eq:cor3-fitted-score-coupling} in place of the
standardized score error there. For
$\gamma\sqrt{(d_0+d_1)/(d_0d_1)}\le K\sqrt{\log N}$, the probability of
the event in that indicator is bounded by
\eqref{eq:EF-cal-threshold-crossing-prob} and
\eqref{eq:EF-cal-excess-by-residual}. In particular, after taking the
root mean square over the rows, the contribution of the indicator is
bounded by the root second moment of the Gaussian residual multiplied
by a constant times
\[
 \left(1+\gamma\sqrt{\frac{d_0+d_1}{d_0d_1}}\right)
 \left\{\frac{(\log N)^3}{\sqrt{d_0\wedge d_1}}+
 \max_{k=0,1}\delta_k\left(1+\frac{\log N}{\sqrt{d_k}}\right)\right\}
 =o_p(1),
\]
up to a fluctuation of order
$O_p(\sqrt{d_1\log N/\{n_*d_0(d_0+d_1)\}})$.
Indeed, conditional on the data in $\calI_\circ$, Bernstein's inequality bounds
the square root of the average of the independent indicators by the
square root of its expectation plus $C\sqrt{\log N/n_*}$, uniformly on
$\calG$. Multiplying by the Lipschitz bound in
\eqref{eq:EF-cal-residual-difference-threshold} gives the stated
fluctuation. For larger $\gamma$, the Gaussian tail bound and
\eqref{eq:cor3-fitted-score-coupling} imply that both residuals vanish
for every row with probability tending to one if $K$ is sufficiently
large. Gaussian concentration applied to $W_{\calI}^{\rm G}(\gamma)$
gives the same fluctuation bound about its root second moment, by
\eqref{eq:normalized-score-lipschitz} and a union bound over $\calG$.
\par\endgroup

{The bounded entries and bounded rank give
$\max_{i\in\calI}\norm{\f_{k,i}^\star}+\suppnorm{\bB_k^\star}\lesssim1$.
Apply \eqref{eq:EF-Hess-maintext} and \Cref{prop:hessian-consistency-completion}
on the pilot localization event of \Cref{lem:hatf-coarse} to obtain
\begin{equation}\label{eq:cor3-local-hessian}
\begin{aligned}
 \textsf{Hess}_{\calI}
 &=O_p\!\left\{
 \max_{k=0,1}\left(\sqrt{\frac{d_k}{n_\circ}}+\frac{1}{\sqrt{d_k}}\right)
 +\frac{q_{r,N}}{\sqrt{d_0\wedge d_1}}
 \right\},\\
 \varepsilon_{H,\calI}&\lesssim\textsf{Hess}_{\calI},
 \qquad \textsf{Hess}_{\calI}\log N=o_p(1).
\end{aligned}
\end{equation}
Indeed, $(d_0\vee d_1)(\log N)^2/n_\circ=o(1)$, and
$q_{r,N}^2(\log N)^3=o(d_0\wedge d_1)$ controls both inverse-dimension
terms in \eqref{eq:cor3-local-hessian} after multiplication by $\log N$.
Since $q_{r,N}\ge(\log N)^2$, it also gives $(\log N)^7=o(d_0\wedge d_1)$.}

\begingroup
By \eqref{eq:EF-cal-averaged-hessian-second-moment}, the relative error in
comparing the Gaussian and bootstrap second moments is
$O_p(\varepsilon_{H,\calI}(1+\log N))=o_p(1)$, up to the additive term in
that display. Equation~\eqref{eq:EF-cal-empirical-quantile-root} bounds the
empirical quantile error conditional on the fitted Hessians. Together with
the factor $1.01$ in Algorithm~\ref{alg:bootstrap}, these bounds give
\eqref{eq:cor3-fitted-residual}. Applying
\Cref{lem:row-wise-var-red-completion} to the Gaussian quadratic problem
with the fitted Hessians gives \eqref{eq:cor3-fitted-proxy}.

It remains to compare the canonical likelihood with its quadratic approximation.
The optimality conditions and \eqref{eq:cor3-fitted-score-coupling} give
\[
 \max_{\gamma\in\calG,\,i\in\calI}
 \norm{\wt\f_{k,i}^\gamma-\f_{k,i}^\star}
 \lesssim \frac{\max_{i\in\calI}
       \norm{\nabla_\f\ell_{k,i}(\f_{k,i}^\star,\hat\bB_k)}
           +\max_{\gamma\in\calG}\gamma}{d_k}=o_p(1),
 \qquad k\in\{0,1\},
\]
since $\max_{k,i}\norm{\z_{k,i}}=O_p(\sqrt{\log N})$ and
$q_{r,N}/\sqrt{d_0\wedge d_1}=o(1)$. The fitted likelihood estimators
also lie in the curvature neighborhood by \Cref{lem:hatf-coarse}.
For $\f$ in that neighborhood, the Hessian comparison in
\Cref{prop:hessian-consistency-completion} at $\f_{k,i}^\star$ and a
Taylor expansion give
\begin{align*}
 &\norm{\nabla_\f\ell_{k,i}(\f,\hat\bB_k)
       -\nabla_\f\ell_{k,i}(\f_{k,i}^\star,\hat\bB_k)
       -\bH_{k,i}^\star(\f-\f_{k,i}^\star)}\\
 &\qquad\lesssim d_k\bigl(\delta_k+\norm{\f-\f_{k,i}^\star}\bigr)
                           \norm{\f-\f_{k,i}^\star}.
\end{align*}
Here the local Hessian increment is bounded by $C d_k\norm{\f-\f_{k,i}^\star}$
since the loading rows and $\psi_k^{\prime\prime\prime}$ are bounded. Applying
\Cref{lem:fused-target-stability} with these gradient differences at
$\wt\f_{k,i}^\gamma$, and taking root mean squares, yields
\begin{align*}
 \frac{\fro{\hat\bF_{0,\calI}^\gamma-\wt\bF_{0,\calI}^\gamma}}{\sqrt{n_*}}
 \le o_p(1)\left\{
 \frac{\fro{\wt\bF_{0,\calI}^\gamma-\bF_{0,\calI}^\star}}{\sqrt{n_*}}
 +\frac{d_1}{d_0+d_1}
  \frac{\fro{\wt\bF_{1,\calI}^\gamma-\bF_{1,\calI}^\star}}{\sqrt{n_*}}
 \right\}
\end{align*}
uniformly over $\calG$. Adding the two quadratic optimality conditions and
using the pooled optimality condition gives
\[
 \bH_{1,i}^\star(\wt\f_{1,i}^\gamma-\f_{1,i}^\star)
 =(\bH_{0,i}^\star+\bH_{1,i}^\star)(\bar\f_{0,i}^\infty-\f_{0,i}^\star)
  -\bH_{0,i}^\star(\wt\f_{0,i}^\gamma-\f_{0,i}^\star).
\]
Consequently, the weighted source error in the preceding bound is at most
a constant times the sum of the pooled and target errors. By
\eqref{eq:cor3-fitted-bias} and \eqref{eq:cor3-fitted-pooling}, the quadratic
approximation thus adds at most $o_p(1)$ times
\[
 \frac{\fro{\bar\bF_{0,\calI}^\gamma-\bar\bF_{0,\calI}^\infty}}{\sqrt{n_*}}
 +\min\left\{\frac{\gamma}{d_0},\,\frac{d_1}{d_0+d_1}\Delta_{\calI}\right\}
 +\frac{1}{\sqrt{d_0+d_1}}.
\]

Combining the two cases, the factor $1.01$ in \eqref{eq:cor3-fitted-residual}
absorbs the $1+o_p(1)$ multiplier with probability tending to one.
Also, $d_1\log N/(n_*d_0)=o(1)$, so the fluctuation in
\eqref{eq:cor3-fitted-residual} is $o_p((d_0+d_1)^{-1/2})$. It follows
uniformly over $\gamma\in\calG$ that
\[
 \frac{\fro{\hat\bF_{0,\calI}^\gamma-\bF_{0,\calI}^\star}}{\sqrt{n_*}}
 \le C\min\left\{\frac{\gamma}{d_0},\,\frac{d_1}{d_0+d_1}\Delta_{\calI}\right\}
    +\widehat\SE_{\calI}(\gamma)+O_p\!\left(\frac{1}{\sqrt{d_0+d_1}}\right).
\]
The minimum on the right is nondecreasing in $\gamma$. Applying the
comparisons in the proof of \Cref{thm:adaptive-EF}, from
\eqref{eq:EF-relative-pointwise} to \eqref{eq:EF-relative-oracle-proof},
with $\bF_{0,\calI}^\star$ as the common reference gives
\begin{align*}
 &\frac{\fro{\hat\bF_{0,\calI}^{\hat\gamma_{\calI}}-\bF_{0,\calI}^\star}}{\sqrt{n_*}}\\
 &\quad\le C\min_{\gamma\in\calG}
 \left\{\min\left(\frac{\gamma}{d_0},\frac{d_1}{d_0+d_1}\Delta_{\calI}\right)
    +\widehat\SE_{\calI}(\gamma)\right\}
    +O_p\!\left(\frac{1}{\sqrt{d_0+d_1}}\right).
\end{align*}
At $\gamma_{\rm bal}$, the terms inside the braces are both
$O_p(\sqrt{d_1/\{d_0(d_0+d_1)\}})$ by \eqref{eq:cor3-fitted-proxy}.
At $\gamma_{\rm sat}$, the first term is at most
$d_1\Delta_{\calI}/(d_0+d_1)$. For the second term, the bound
$\Psi_r(\sqrt r+u)\le C\exp(-cu^2)$ from the proof of
\Cref{cor:gaussian-adaptive-signal-abstract} gives
\[
 \sqrt{\frac{d_1}{d_0(d_0+d_1)}}
 \Psi_r\!\left(c\gamma_{\rm sat}\sqrt{\frac{d_0+d_1}{d_0d_1}}\right)
 \lesssim \sqrt{\frac{d_1}{d_0(d_0+d_1)}}(e+d_1/d_0)^{-1}
 \lesssim \frac{1}{\sqrt{d_0+d_1}} .
\]
Taking the smaller of the two bounds proves the corollary.
\par\endgroup

\end{proof}

\begin{lemma}\label{lem:gaussian-adaptive-diag}
Adopt the Gaussian model and the sample split in \Cref{thm:gaussian-adaptive},
but do not assume an a priori bound on
$\rho_k=\op{\hat\bSigma_k-\bSigma_k}$. %
Suppose the factor--loading normalization identity%

\[
\bS_{B,k}^\star:=\frac1{d_k}\bB_k^{\star\top}\bB_k^\star
=\frac1{n_\circ}\bF_{k,\calI_\circ}^{\star\top}\bF_{k,\calI_\circ}^\star
\]
holds, $\hat\bB_k=\hat\bB_k^{\rm ML}$, and
$\hat\bS_{B,k}=d_k^{-1}\hat\bB_k^\top\hat\bB_k$. Assume that each
$\bSigma_k$ is diagonal with diagonal entries bounded between positive
constants, that the bounded-entry and strong-factor conditions in
\Cref{thm:init-B-MLE} hold, and that $n_*\asymp n_\circ$ with
$n_\circ\gtrsim\log N$. Then, with probability at least %
$1-CN^{-10}$%
,
\[
\rho_k
\lesssim
\sqrt{\frac{\log N}{n_\circ}}
+
\sqrt{\frac{\lambda_{k,1}^\star r}{d_k}}\,\delta_k
+
\delta_k^2,
\qquad k\in\{0,1\}.
\]
Consequently, on the same event and whenever the right-hand side is smaller
than $\lambda_{\min}(\bSigma_k)/2$, the covariance condition in
\Cref{thm:gaussian-adaptive} holds.
\end{lemma}

\begin{proof}
Fix $k\in\{0,1\}$. The unclipped diagonal moment estimator is
\[
\tilde\sigma_{k,j}^2
:=
\frac1{n_\circ}\sum_{i\in\calI_\circ}X_{k,ij}^2-
\hat\b_{k,j}^\top\hat\bS_{B,k}\hat\b_{k,j} .
\]
Because $\sigma_{k,j}^2\ge0$, the projection $x\mapsto[x]_+$ onto
$[0,\infty)$ is a contraction at $\sigma_{k,j}^2$:
\[
\ab{\hat\sigma_{k,j}^2-\sigma_{k,j}^2}
\le
\ab{\tilde\sigma_{k,j}^2-\sigma_{k,j}^2}.
\]
By the  factor--loading normalization identity,%

\[
\EE\left(\frac1{n_\circ}\sum_{i\in\calI_\circ}X_{k,ij}^2
\,\middle|\,\bF_{k,\calI_\circ}^\star\right)
=
\b_{k,j}^{\star\top} \bS_{B,k}^\star \b_{k,j}^{\star}+\sigma_{k,j}^2.
\]
Hence
\[
\tilde\sigma_{k,j}^2-\sigma_{k,j}^2=A_{k,j}+D_{k,j},
\]
where
\[
A_{k,j}:=\frac1{n_\circ}\sum_{i\in\calI_\circ}
\left\{X_{k,ij}^2-
\EE\left(X_{k,ij}^2\mid \bF_{k,\calI_\circ}^\star\right)\right\},
\qquad
D_{k,j}:= \b_{k,j}^{\star\top} \bS_{B,k}^\star \b_{k,j}^{\star}-\hat\b_{k,j}^\top\hat\bS_{B,k}\hat\b_{k,j}.
\]
The bounded-entry condition in \Cref{thm:init-B-MLE} and $r\lesssim1$ imply
$\max_{i,j}|\f_{k,i}^{\star\top}\b_{k,j}^{\star}|\lesssim1$. Since the diagonal entries of
$\bSigma_k$ are also bounded, the centered noncentral Gaussian squares in
$A_{k,j}$ have uniformly bounded sub-exponential norms. Bernstein's
inequality and a union bound over $j\in[d_k]$ therefore give
\[
\max_{j\in[d_k]}\ab{A_{k,j}}
\lesssim
\sqrt{\frac{\log N}{n_\circ}}
\]
with probability at least %
$1-CN^{-10}$%
. It remains to control $D_{k,j}$. Since
$\bS_{B,k}^\star=d_k^{-1}\bB_k^{\star\top}\bB_k^\star$, we have
$\op{\bS_{B,k}^\star}=\lambda_{k,1}^\star/d_k$, and
\[
\op{\hat\bS_{B,k}-\bS_{B,k}^\star}
\le
\frac{2\op{\bB_k^\star}\op{\hat\bB_k-\bB_k^\star}
+\op{\hat\bB_k-\bB_k^\star}^2}{d_k}
=
\frac{2\sqrt{\lambda_{k,1}^\star}\,\delta_k+\delta_k^2}{d_k}.
\]
The compact constraint in \eqref{eq:MLE-def} gives
$\op{\hat\b_{k,j}}\le\sqrt r D\lesssim1$, and incoherence gives
$\op{\b_{k,j}^{\star}}\lesssim\sqrt{\lambda_{k,1}^\star r/d_k}$.
Using these bounds, $\lambda_{k,1}^\star/d_k\asymp1$, and $r\lesssim1$,
we obtain uniformly in $j$%

\[
\begin{aligned}
\ab{D_{k,j}}
&\le
\ab{\b_{k,j}^{\star\top} \bS_{B,k}^\star \b_{k,j}^{\star}-\hat\b_{k,j}^\top \bS_{B,k}^\star \hat\b_{k,j}}
+
\ab{\hat\b_{k,j}^\top(\bS_{B,k}^\star-\hat\bS_{B,k})\hat\b_{k,j}} \\
&\le
\op{\bS_{B,k}^\star}\,(\op{\b_{k,j}^{\star}}+\op{\hat\b_{k,j}})\op{\hat\b_{k,j}-\b_{k,j}^{\star}}
+
\op{\hat\b_{k,j}}^2\op{\hat\bS_{B,k}-\bS_{B,k}^\star} \\
&\lesssim
\sqrt{\frac{\lambda_{k,1}^\star r}{d_k}}\,\delta_k+\delta_k^2 .
\end{aligned}
\]
Taking the maximum over $j$ and using that $\bSigma_k$ and
$\hat\bSigma_k$ are diagonal proves the lemma.
\end{proof}

\section{Proofs of Lemmas}\label{app:lemma-proofs}
The proofs follow the order of the auxiliary statements, from localization and optimization stability to the Gaussian and canonical bootstrap comparisons.%

\subsection{Proof of \Cref{lem:checkf-coarse}}\label{pf-lem:checkf-coarse}
\begin{proof}
Without loss of generality we fix $k\in\ebrac{0,1}$. We start by presuming the following claim being true, and we will verify that it holds with high probability later.
\begin{claim}\label{claim:1}
$\ell_{k,i}(\cdot,\bB_k^\star)$ is $(\mu_k,R_k)$-regular in $\calB\bbrac{\f_{k,i}^\star,4R_k}$ for each $i\in[n]$ and $k\in\ebrac{0,1}.$
\end{claim}
\begin{lemma}\label{lem:checkf-coarse-deterministic}
Suppose \Cref{assump:compact-second-derivative} holds and $\ell_{k,i}(\cdot,\bB_k^\star)$ is $(\mu_k,R_k)$-regular in $\calB\bbrac{\f_{k,i}^\star,4R_k}$ for each $i\in[n]$ and $k\in\ebrac{0,1}$. We then have
\[\bop{\check\f_{k,i}^\gamma-\f_{k,i}^\star}\le R_k\] with $ \gamma\le {\mu_kR_k}/{2}$ for $\forall i\in[n]$ and $k\in\ebrac{0,1}$.
\end{lemma}
\begin{proof}
Note that $\check\f_{k,i}^0\in \argmin_{\f\in\RR^r}\ell_{k,i}(\f,\bB_k^\star)$ by definition. By Lemma F.1 in \cite{duan2023adaptive}, the following result holds under the assumption that $\ell_{k,i}(\cdot,\bB_k^\star)$ being $(\mu_k,R_k)$-regular in $\calB\bbrac{\f_{k,i}^\star,4R_k}$:
\begin{align*}
\op{\check\f_{k,i}^0-\f_{k,i}^\star}\le {R_k}/2.
\end{align*}
Together with $\nabla_{\f}^2\ell_{k,i}(\f,\bB_k^\star)\succeq \mu_k\bI_r$ for $\forall\f\in\calB\bbrac{\f_{k,i}^\star,4R_k}$, we get
\begin{align}\label{eq:check-strongly-cvx}
\nabla_{\f}^2\ell_{k,i}(\f,\bB_k^\star)\succeq \mu_k\bI_r,\qquad \forall\f\in\calB\brac{\check\f_{k,i}^0,R_k/2}.
\end{align}
Denote $\bar k:=\II\ebrac{k=0}$ for simplicity. Note that the map $\f_k\mapsto \gamma\op{\f_k-\f_{\bar k}}$ is convex and $\gamma$-Lipschitz, and $\check \f_{k,i}^\gamma\in\argmin_{\f_k\in\RR^r}\ebrac{\ell_{k,i}(\f_k,\bB_k^\star)+\gamma\op{\f_k-\check\f_{\bar k,i}^\gamma}}$ by definition. By Lemma F.2 in \cite{duan2023adaptive} and \eqref{eq:check-strongly-cvx}, we can obtain if $\gamma<\mu_kR_k/2$, then $\op{\check\f_{k,i}^\gamma-\check\f_{k,i}^0}\le \gamma/\mu_k\le R_k/2$. Hence we can conclude that $\op{\check\f_{k,i}^\gamma -\f_{k,i}^\star}\le {R_k}$.
\end{proof}
Our result follows by combining \Cref{lem:checkf-coarse-deterministic} and \Cref{claim:1}.

\paragraph{Proof of \Cref{claim:1}{.}}
Note that $R_k\le c_f/4$ (defined in \Cref{assump:compact-second-derivative}) by our SNR condition
$\lambda_{k,r}^\star/\upsilon_k^2\ge C\kappa_k(r\log N+\log^4N)$, with $C$ sufficiently large.%

We then can conclude that
\begin{align*}
\nabla_{\f}^2\ell_{k,i}(\f,\bB_k^\star)\succeq \mu_k\bI_r,\qquad \forall\f\in\calB\brac{\f_{k,i}^\star,4R_k},\quad \forall i\in[n], \quad k\in\ebrac{0,1}.
\end{align*}
by definition of $\nabla_{\f}^2\ell_{k,i}(\f,\bB_k^\star)$ and \Cref{assump:compact-second-derivative}. In addition, by \Cref{lem:oracle-grad-bound} we have under $\calE_g$,
\[\op{\nabla_{\f}\ell_{k,i}(\f_{k,i}^\star,\bB_k^\star)}\le \mu_kR_k/2,\qquad \forall i\in[n], \quad k\in\ebrac{0,1}.\]

\paragraph{Bound for $\bop{\wt\f_{k,i}^\gamma-\f_{k,i}^\star}${.}}
Since $\wt\ell_{k,i}(\cdot,\bB_k^\star)$ is the quadratic approximation to $\ell_{k,i}(\cdot,\bB_k^\star)$ at $\f_{k,i}^\star$, its Hessian is $\bH_{k,i}^\star$ and is bounded below by $\mu_k\bI_r$ on the same ball. Its gradient at $\f_{k,i}^\star$ is the same score $\g_{k,i}^\star$, so the event $\calE_g$ also gives $\op{\nabla\wt\ell_{k,i}(\f_{k,i}^\star,\bB_k^\star)}\le \mu_kR_k/2$. Hence $\wt\ell_{k,i}(\cdot,\bB_k^\star)$ is $(\mu_k,R_k)$-regular in $\calB\bbrac{\f_{k,i}^\star,4R_k}$. Applying the deterministic argument in \Cref{lem:checkf-coarse-deterministic} with $\ell_{k,i}$ replaced by $\wt\ell_{k,i}$ gives $\bop{\wt\f_{k,i}^\gamma-\f_{k,i}^\star}\le R_k$ whenever $\gamma\le \mu_kR_k/2$.
\end{proof}

\subsection{Proof of \Cref{lem:hatf-coarse}}\label{pf-lem:hatf-coarse}
Similar to the proof of \Cref{lem:checkf-coarse}, we are going to invoke Lemma F.2 in \cite{duan2023adaptive}. To that end, we first show that $\ell_{k,i}(\cdot,\hat\bB_k)$ is $(\mu_k/2,2R_k)$-regular in $\calB\bbrac{\f_{k,i}^\star,4R_k}$. We first note that the condition in \Cref{lem:hatf-coarse} can be recasted as
\begin{align*}
\delta_k\le c\min\ebrac{\frac{\mu_kR_k}{\op{\bB_k^\star}\|\f_{k,i}^\star\|+\upsilon_kq_{r,N}},\kappa_k^{-1/2}\sigma_r(\bB_k^\star),1},\quad R_k\le c,
\end{align*}
for some universal constant $c>0$.
\paragraph{Upper bound for gradient{.}}
By Taylor expansion, we have
\begin{align*}
\op{\psi^\prime_k\bbrac{\hat\bB_{k}\f_{k,i}^\star}-\psi^\prime_k\bbrac{\bB_{k}^\star\f_{k,i}^\star }}&\le \max_{j\in[d_k]}\sqbrac{\psi_k^{\prime\prime}\brac{\xi_j}}\op{ \bbrac{\hat\bB_k-\bB_k^\star}\f_{k,i}^\star}\le C_k^u(\theta_k(0,\delta_k))\delta_k\op{\f_{k,i}^\star},
\end{align*}
where $\xi_j\in\sqbrac{\f_{k,i}^{\star\top}\hat\b_{k,j}\wedge\f_{k,i}^{\star\top}\b_{k,j}^\star,\f_{k,i}^{\star\top}\hat\b_{k,j}\vee \f_{k,i}^{\star\top}\b_{k,j}^\star}$ for $j\in[d_k]$. %
By \Cref{lem:subexp-concen} with $M=N^2$ and $\zeta=N^{-12}$, followed by a union bound over $[n]$ and the two views,%
 there is an event $\calE_0$ with %
$\PP(\calE_0)\ge 1-CN^{-10}$%
 such that on $\calE_0$, for any $i\in\calI$ we have
\begin{align*}
&\op{\sqbrac{\psi^\prime_k\bbrac{\bB^\star_{k}\f_{k,i}^\star}-\x_{k,i}}^\top\bbrac{\hat\bB_{k}-\bB_k^\star}}\\
&\lesssim \upsilon_k\brac{\fro{\hat\bB_{k}-\bB_k^\star}\sqrt{\log(Nr)}+\infn{\hat\bB_{k}-\bB_k^\star}{\log(Nr)\log (N)}}\\
&\lesssim \delta_k\upsilon_k\bbrac{\sqrt{r\log N}+\log^2N}.
\end{align*}
We proceed on $\calE_0$ and can arrive at
\begin{align*}
&\op{\nabla_{\f}\ell_{k,i}(\f_{k,i}^\star,\hat\bB_k)-\nabla_{\f}\ell_{k,i}(\f_{k,i}^\star,\bB_k^\star)}\\
&\le \op{\sqbrac{\psi^\prime_k\bbrac{\hat\bB_{k}\f_{k,i}^\star}-\psi^\prime_k\bbrac{\bB^\star_{k}\f_{k,i}^\star}}^\top\hat\bB_{k}}+\op{\sqbrac{\psi^\prime_k\bbrac{\bB^\star_{k}\f_{k,i}^\star}-\x_{k,i}}^\top\bbrac{\hat\bB_{k}-\bB_k^\star}}\\
&\le C_k^u(\theta_k(0,\delta_k))\brac{\op{\bB_k^\star}+\delta_k}\delta_k\op{\f_{k,i}^\star}+\delta_k\upsilon_kq_{r,N}.
\end{align*}
The loading condition gives $\delta_k\le c\,\sigma_r(\bB_k^\star)/\sqrt{\kappa_k}\le c\op{\bB_k^\star}$. For sufficiently small $c$, we have
\begin{align*}
\op{\nabla_{\f}\ell_{k,i}(\f_{k,i}^\star,\hat\bB_k)}&\le \op{\nabla_{\f}\ell_{k,i}(\f_{k,i}^\star,\bB_k^\star)}+\op{\nabla_{\f}\ell_{k,i}(\f_{k,i}^\star,\hat\bB_k)-\nabla_{\f}\ell_{k,i}(\f_{k,i}^\star,\bB_k^\star)}\\
&\le \frac{\mu_kR_k}{4}+\delta_k\op{\bB_k^\star}\op{\f_{k,i}^\star}+C\delta_k\upsilon_kq_{r,N}\le \frac{\mu_kR_k}{2},
\end{align*}
provided that the universal constant $c>0$ in the loading-error condition is sufficiently small.
\paragraph{Lower bound for Hessian{.}}
For any $\f\in\calB\bbrac{\f_{k,i}^\star,4R_k}$, we have
\begin{align*}
\nabla_{\f}^2\ell_{k,i}(\f,\hat\bB_k)&=\hat\bB_k^{\top} \text{diag}\brac{\psi^{\prime\prime}_k\bbrac{\hat\bB_{k}\f}}\hat\bB_k \succeq\sqbrac{\inf_{\ab{x}\le \theta_{k}(4R_k,\delta_k)}\psi_k^{\prime\prime}\brac{x}}\cdot \lambda_{r}\brac{\hat\bB^{\top }_{k}\hat\bB_{k}}\\
&\succeq\sqbrac{\inf_{\ab{x}\le \theta_{k}(4R_k,\delta_k)}\psi_k^{\prime\prime}\brac{x}}\cdot \sqbrac{\lambda_{r}\brac{\bB^{\star\top }_{k}\bB^\star_{k}}-3\delta_k\op{\bB_k^\star}}\succeq \frac{\mu_k}{2}\bI_r,
\end{align*}
provided that $\delta_k\le c\min\ebrac{\kappa_k^{-1/2}\sigma_r(\bB_k^\star),1}$ and $R_k\le c$ for some universal constant $c>0$.
\paragraph{Conclusion{.}} Combining two pieces we know that $\ell_{k,i}(\cdot,\hat\bB_k)$ is $(\mu_k/2,2R_k)$-regular in $\calB\bbrac{\f_{k,i}^\star,4R_k}$. Since $\hat\f_{k,i}^0\in \argmin_{\f\in\RR^r}\ell_{k,i}(\f,\hat\bB_k)$, we use Lemma F.1 in \cite{duan2023adaptive} to conclude that $\op{\hat\f_{k,i}^0-\f_{k,i}^\star}\le 2R_k$. Hence we arrive at
\begin{align*}
\nabla_{\f}^2\ell_{k,i}(\f,\hat\bB_k)&\succeq \frac{\mu_k}{2}\bI_r,\qquad \forall \f\in\calB\bbrac{\hat\f_{k,i}^0,2R_k}
\end{align*}
By Lemma F.2 in \cite{duan2023adaptive}, we can obtain if $\gamma<\mu_kR_k$, then $\op{\hat\f_{k,i}^\gamma-\hat\f_{k,i}^0}\le \gamma/\mu_k\le R_k$, and hence the conclusion follows by triangluar inequality.

\subsection{Proof of \Cref{lem:hatf-coarse-gaussian}}\label{pf-lem:hatf-coarse-gaussian}
\begin{proof}
Weyl's inequality gives $\lambda_{\min}(\hat\bLambda_k)\ge\mu_k/4$. At $\gamma=0$,
\[
\hat\f_{k,i}^0-\f_{k,i}^\star
=(\hat\bB_k^\top\hat\bB_k)^{-1}\hat\bB_k^\top\e_{k,i}
+(\hat\bB_k^\top\hat\bB_k)^{-1}\hat\bB_k^\top
(\bB_k^\star-\hat\bB_k)\f_{k,i}^\star.
\]
Conditionally on the nuisance estimates, Gaussian concentration and a union bound over $i\in\calI$ and $k\in\{0,1\}$ imply
\[
\max_{i\in\calI}\op{\hat\f_{k,i}^0-\f_{k,i}^\star}
\le C\left\{
\sqrt{\frac{\op{\bSigma_k}(r+\log N)}{\mu_k}}
+\frac{\delta_k\max_{i\in\calI}\op{\f_{k,i}^\star}}{\sqrt{\mu_k}}
\right\}
\]
with probability at least %
$1-CN^{-10}$%
. For finite $\gamma$, subtracting the row-wise optimality equation at $\gamma=0$ from that at $\gamma$ gives
\[
\hat\bLambda_k(\hat\f_{k,i}^\gamma-\hat\f_{k,i}^0)
=-(-1)^k\gamma\hat\s_i^\gamma,
\qquad \op{\hat\s_i^\gamma}\le1,
\]
and hence $\op{\hat\f_{k,i}^\gamma-\hat\f_{k,i}^0}\le4\gamma/\mu_k$. This proves the displayed bound uniformly over $\calG$. Finally,
\[
R_{{\sf G},k}\asymp
\sqrt{\frac{\kappa_k\op{\bSigma_k}(r+\log N)}{\mu_k}},
\]
so the remaining claim follows from the loading, signal and grid assumptions of \Cref{thm:gaussian-adaptive}, after choosing their universal constants sufficiently small or large.
\end{proof}

\subsection{Proof of \Cref{lem:brevef-coarse-gaussian}}\label{pf-lem:brevef-coarse-gaussian}
We first prove the result for $\gamma=\infty$. From the proof of \Cref{lem:ideal-error-concen-gaussian} we get $\bar\f_{0,i}^\infty-\f_{0,i}^\star\overset{d}{=}\bar\bSigma^{1/2}\bz_i$ where $\ebrac{\z_i}_{i=1}^n$ are i.i.d. $N_r(\bzero,\bI_r)$ and $\bar\bSigma=(\bLambda_0^\star+\bLambda_1^\star)^{-1}\bbrac{\bB_{0}^{\star\top}\bSigma_0\bB_{0}^{\star}+\bB_{1}^{\star\top}\bSigma_1\bB_{1}^{\star}}(\bLambda_0^\star+\bLambda_1^\star)^{-1}$. We thus arrive at with probability at least %
$1-CN^{-10}$%
,
\begin{align*}
\bop{\bar\f_{k,i}^\infty-\f_{0,i}^\star}\lesssim \bop{\bar\bSigma^{1/2}}\sqrt{r+\log N}.
\end{align*}
where
$$\bop{\bar\bSigma^{1/2}}\le \frac{\kappa_0^{1/2}\sqrt{\lambda_{0,r}^\star\op{\bSigma_0}}+\kappa_1^{1/2}\sqrt{\lambda_{1,r}^\star\op{\bSigma_1}}}{\lambda_{0,r}^\star+\lambda_{1,r}^\star}.$$
Hence we can conclude that $\bop{\bar\f_{k,i}^\infty-\f_{0,i}^\star}\le R_{{\sf G},0}\vee R_{{\sf G},1}$. For the estimated-loading endpoint,
the pooled closed form gives
\(
\breve\f_{0,i}^\infty-\f_{0,i}^\star
=\bbrac{\hat\bLambda_0+\hat\bLambda_1}^{-1}\sum_{k=0}^1\hat\bB_k^\top\e_{k,i}
\), and the same identity holds for the source coordinate. If
$\delta_k\le c_B\sigma_r(\bB_k^\star)$ with $c_B$ sufficiently small, then
\[
\lambda_{\min}(\hat\bLambda_0+\hat\bLambda_1)\gtrsim\lambda_{0,r}^\star+\lambda_{1,r}^\star,
\qquad
\bop{\sum_{k=0}^1\hat\bB_k^\top\bSigma_k\hat\bB_k}^{1/2}
\lesssim
\sum_{k=0}^1\sqrt{\lambda_{k,1}^\star\bop{\bSigma_k}}.
\]
Conditional Gaussian concentration and a union bound over $i\in\calI$ therefore give
\[
\max_{i\in\calI}\bop{\breve\f_{k,i}^\infty-\f_{0,i}^\star}
\lesssim
\frac{\sum_{j=0}^1\sqrt{\lambda_{j,1}^\star\bop{\bSigma_j}}}
{\lambda_{0,r}^\star+\lambda_{1,r}^\star}\sqrt{r+\log N}
\le \max_jR_{{\sf G},j}.
\]

It remains to prove the result for $\gamma\in[0,\mu_kR_{{\sf G},k}/2]$, which follows directly from \Cref{lem:checkf-coarse-deterministic} together with the following claims:
\begin{enumerate}
\item[(1)]$\ell_{0,i}(\cdot,\bB_0^\star)$ is $(\mu_0,R_{{\sf G},0})$-regular in $\calB\bbrac{\f_{0,i}^\star,4R_{{\sf G},0}}$ for each $i\in\calI$.
\item[(2)] $\bar\ell_{1,i}(\cdot,\bB_1^\star)$ is $(\mu_1,R_{{\sf G},1})$-regular in $\calB\bbrac{\f_{0,i}^\star,4R_{{\sf G},1}}$ for each $i\in\calI$.
\item[(3)] $\breve\ell_{k,i}(\cdot,\hat\bB_k)$ is $(\mu_k,R_{{\sf G},k})$-regular in $\calB\bbrac{\f_{0,i}^\star,4R_{{\sf G},k}}$ for each $i\in\calI$ and $k\in\ebrac{0,1}$.
\end{enumerate}
To see (1) and (2), notice that
\begin{align*}
\nabla_{\f}^2\ell_{0,i}(\f,\bB_0^\star)\succeq \mu_0\bI_r,\qquad \nabla_{\f}^2\bar\ell_{1,i}(\f,\bB_1^\star)\succeq \mu_1\bI_r,\qquad \forall\f\in\RR^{r},\quad \forall i\in[n],
\end{align*}
and by \Cref{lem:oracle-grad-bound-gaussian} we have under $\calE_{{\sf G},g}$,
\begin{align*}
\op{\nabla_{\f}\ell_{0,i}(\f_{0,i}^\star,\bB_0^\star)}\le \mu_0R_{{\sf G},0}/2,\quad \op{\nabla_{\f}\bar\ell_{1,i}(\f_{0,i}^\star,\bB_1^\star)}\le \mu_1R_{{\sf G},1}/2,\qquad \forall i\in[n].
\end{align*}
To see (3), write $\hat\bLambda_k:=\hat\bB_k^\top\hat\bB_k$. In the Gaussian model the lower-curvature constant $c_0$ may be chosen with fixed slack. Taking that slack and $c_B$ sufficiently small gives
\[
\nabla_{\f}^2\breve\ell_{k,i}(\f,\hat\bB_k)
=\hat\bLambda_k\succeq\mu_k\bI_r,
\qquad \f\in\RR^r.
\]
Moreover, the construction without factor discrepancy gives the exact identity
\[
\nabla_{\f}\breve\ell_{k,i}(\f_{0,i}^\star,\hat\bB_k)
=-\hat\bB_k^\top\e_{k,i}.
\]
Conditional on the nuisance estimates, Gaussian concentration and the definition of $R_{{\sf G},k}$ yield, after choosing the fixed $C_{{\sf G}}\ge C_{{\sf G},g}$ sufficiently large,
\[
\max_{i\in\calI}
\op{\nabla_{\f}\breve\ell_{k,i}(\f_{0,i}^\star,\hat\bB_k)}
\le \frac12\mu_kR_{{\sf G},k}.
\]
This proves (3). Applying \Cref{lem:checkf-coarse-deterministic} to (1)--(3) gives the claimed radius for every
$\gamma\le\mu_kR_{{\sf G},k}/2$.

\subsection{Proof of \Cref{lem:var-bias-bound}}\label{pf-lem:var-bias-bound}
\begin{proof}
It suffices to bound the two terms $\bop{\widetilde{\f}_{0,i}^\gamma - \bar{\f}_{0,i}^\gamma}$ and $\bop{\bar\f_{0,i}^\gamma-\bar\f_{0,i}^\infty}$ separately using the following two lemmas, where we denote $\bar k:=\II\ebrac{k=0}$ for notational simplicity.
\begin{lemma}[Bias bound]\label{lem:wt-bar-bound}
The following bound holds for any $\gamma\ge 0$:
\begin{align*}
\|\widetilde{\f}_{k,i}^\gamma - \bar{\f}_{k,i}^\gamma\| \lesssim \min\left( \frac{\gamma}{\mu_k}, \frac{\bar{\mu}_0 \bar{\mu}_1}{\mu_k \brac{\bar{\mu}_{\bar k} + \mu_k}} \|\f_{0,i}^\star - \f_{1,i}^\star\|\right), \qquad \forall i\in[n]
\end{align*}
for $k\in\ebrac{0,1}$.
\end{lemma}
\begin{proof}
See Section \Cref{pf-lem:wt-bar-bound}.
\end{proof}

\begin{lemma}[SE bound]\label{lem:bar-gamma-inf-bound}
The following bound holds for any $\gamma\ge 0$:
\begin{align*}
&\op{\bar\f_{k,i}^\gamma-\bar\f_{k,i}^\infty}
\le \frac{\bar\mu_{\bar k}}{\mu_0+\mu_1}\brac{\frac{1}{\mu_0}+\frac{1}{\mu_1}}\brac{\bar\gamma_i-\gamma}_+,\qquad \forall i\in[n],
\end{align*}
for $k\in\ebrac{0,1}$, where $\bar\gamma_i:=\lambda^{-1}_{\rm min}\brac{\bbrac{\bH_{0,i}^\star}^{-1}+\bbrac{\bH_{1,i}^\star}^{-1}}{\bop{\bbrac{\bH_{1,i}^\star}^{-1}\g_{1,i}^\star-\bbrac{\bH_{0,i}^\star}^{-1}\g_{0,i}^\star}}$.
\end{lemma}
\begin{proof}
See Section \Cref{pf-lem:bar-gamma-inf-bound}.
\end{proof}

The proof is completed by combining \Cref{lem:wt-bar-bound} and \Cref{lem:bar-gamma-inf-bound}.
\end{proof}

\subsection{Proof of \Cref{lem:wt-bar-bound}}\label{pf-lem:wt-bar-bound}
Define $\meta = \f_{0,i}^\star - \f_{1,i}^\star$ and let $\w_k = \widetilde{\f}_{k,i}^\gamma - \bar{\f}_{k,i}^\gamma$ for $k\in\ebrac{0,1}$. By symmetry, we shall focus on the bound for $\op{\w_0}$. The optimality condition of \eqref{eq:quad-approx-def} yields
\begin{align}\label{eq:opt-cond}
\begin{cases}
\g_{0,i}^\star+\bH_{0,i}^\star\brac{\wt\f_{0,i}^\gamma-\f_{0,i}^\star}+\gamma\wt \s^\gamma =0\\
\g_{1,i}^\star+\bH_{1,i}^\star\brac{\wt\f_{1,i}^\gamma-\f_{1,i}^\star}-\gamma\wt \s^\gamma =0
\end{cases},\qquad \wt \s^\gamma\in \begin{cases}
\ebrac{\frac{\wt\f_{0,i}^\gamma-\wt\f_{1,i}^\gamma}{\op{\wt\f_{0,i}^\gamma-\wt\f_{1,i}^\gamma}}}, & \wt\f_{0,i}^\gamma-\wt\f_{1,i}^\gamma\ne 0\\
\ebrac{\z\in\RR^r:\op{\z}\le 1}, & \wt\f_{0,i}^\gamma-\wt\f_{1,i}^\gamma=0
\end{cases}.
\end{align}
The optimality condition of \eqref{eq:ideal-quad-approx-def} yields
\begin{align}\label{eq:ideal-opt-cond}
\begin{cases}
\g_{0,i}^\star+\bH_{0,i}^\star\brac{\bar\f_{0,i}^\gamma-\f_{0,i}^\star}+\gamma\bar \s^\gamma =0\\
\g_{1,i}^\star+\bH_{1,i}^\star\brac{\bar\f_{1,i}^\gamma-\f_{0,i}^\star}-\gamma\bar \s^\gamma =0
\end{cases},\qquad \bar \s^\gamma\in \begin{cases}
\ebrac{\frac{\bar\f_{0,i}^\gamma-\bar\f_{1,i}^\gamma}{\op{\bar\f_{0,i}^\gamma-\bar\f_{1,i}^\gamma}}}, & \bar\f_{0,i}^\gamma-\bar\f_{1,i}^\gamma\ne 0\\
\ebrac{\z\in\RR^r:\op{\z}\le 1}, & \bar\f_{0,i}^\gamma-\bar\f_{1,i}^\gamma=0
\end{cases}.
\end{align}

From the target factor equations in \eqref{eq:opt-cond} and \eqref{eq:ideal-opt-cond}, we can obtain that $\bH_{0,i}^\star \w_0 + \gamma \v = 0$, and hence
\begin{align}\label{eq:w0-exp}
\w_0 &= -\gamma (\bH_{0,i}^\star)^{-1} \v,
\end{align}
where $\v := \widetilde{\s}^\gamma - \bar{\s}^\gamma$ with $\|\v\| \leq 2$. Since $\bH_{0,i}^\star \succeq \mu_0 \bI$, we get that
\begin{align}\label{eq:w-bound-gamma}
\|\w_0\| \leq \gamma \|(\bH_{0,i}^\star)^{-1}\| \cdot \|\v\| \leq \frac{2\gamma}{\mu_0}.
\end{align}
Consider the source factor equations in \eqref{eq:opt-cond} and \eqref{eq:ideal-opt-cond}. Substituting $\f_{1,i}^\star = \f_{0,i}^\star - \meta$ in the first equation and subtracting we get that
\begin{align}\label{eq:source-diff}
\bH_{1,i}^\star \w_1 + \bH_{1,i}^\star \meta - \gamma \v = 0.
\end{align}
From (\ref{eq:w0-exp}) and (\ref{eq:source-diff}) we obtain $\w_1 = -(\bH_{1,i}^\star )^{-1}\bbrac{\bH_{1,i}^\star \meta + \bH_{0,i}^\star \w_0}$.
Define $\u:= (\widetilde{\f}_{0,i}^\gamma - \widetilde{\f}_{1,i}^\gamma) - (\bar{\f}_{0,i}^\gamma - \bar{\f}_{1,i}^\gamma) = \w_0 - \w_1$. Then we have
\begin{align}\label{eq:u-expansion}
\u &= \w_0 + (\bH_{1,i}^\star)^{-1}(\bH_{1,i}^\star \meta + \bH_{0,i}^\star \w_0)= \w_0 + \meta + (\bH_{1,i}^\star)^{-1} \bH_{0,i}^\star \w_0.
\end{align}
Notice that the subgradient difference satisfies $\v^\top \u \geq 0$ as
\begin{align*}
\v^\top\u &=\inp{\wt\s^\gamma-\bar\s^\gamma}{\bbrac{\wt\f_{0,i}^\gamma-\wt\f_{1,i}^\gamma}-\bbrac{\bar\f_{0,i}^\gamma-\bar\f_{1,i}^\gamma}}\\
&=\inp{\wt\s^\gamma}{\wt\f_{0,i}^\gamma-\wt\f_{1,i}^\gamma}+\inp{\bar\s^\gamma}{\bar\f_{0,i}^\gamma-\bar\f_{1,i}^\gamma}-\inp{\wt\s^\gamma}{\bar\f_{0,i}^\gamma-\bar\f_{1,i}^\gamma}-\inp{\bar\s^\gamma}{\wt\f_{0,i}^\gamma-\wt\f_{1,i}^\gamma}\ge 0.
\end{align*}
Substituting $\v = -\frac{1}{\gamma} \bH_{0,i}^\star \w_0$ we obtain that $\w^\top_0 \bH_{0,i}^\star \u \leq 0 $. Combined with \eqref{eq:u-expansion}, we thereby get $\w^\top_0 \bH_{0,i}^\star \left[ \meta + \w_0 + (\bH_{1,i}^\star)^{-1} \bH_{0,i}^\star \w_0 \right] \leq 0$.
This implies that
\begin{align*}
\left( \mu_0 + \frac{\mu_0^2}{\bar{\mu}_1} \right) \|\w_0\|^2 \leq \w^\top_0 \left( \bH_{0,i}^\star + \bH_{0,i}^\star (\bH_{1,i}^\star)^{-1} \bH_{0,i}^\star \right) \w_0\leq -\w^\top_0 \bH_{0,i}^\star \meta \le \bar\mu_0\|\w_0\| \|\meta\| .
\end{align*}
We thus get
\begin{align}\label{eq:w-bound-eta}
\|\w_0\| \leq \frac{\bar{\mu}_0 \bar{\mu}_1}{\mu_0 \bar{\mu}_1 + \mu_0^2} \|\meta\|.
\end{align}
Combining (\ref{eq:w-bound-gamma}) and (\ref{eq:w-bound-eta}) we arrive at the desired result.

\subsection{Proof of \Cref{lem:bar-gamma-inf-bound}}\label{pf-lem:bar-gamma-inf-bound}
By symmetry, we shall focus on the bound for $\bop{\bar\f_{0,i}^\gamma-\bar\f_{0,i}^\infty}$.
Consider $\gamma$ such that $\bar\f_{0,i}^\gamma=\bar\f_{1,i}^\gamma= \bar\f_{0,i}^\infty$. From \eqref{eq:ideal-opt-cond}, we get
\begin{align*}
2\gamma\bar\s^\gamma&=\g_{1,i}^\star-\g_{0,i}^\star+\bH_{1,i}^\star\brac{\bar\f_{0,i}^\infty-\f_{0,i}^\star}-\bH_{0,i}^\star\brac{\bar\f_{0,i}^\infty-\f_{0,i}^\star}\\
&=\g_{1,i}^\star-\g_{0,i}^\star+\brac{\bH_{0,i}^\star-\bH_{1,i}^\star}\brac{\bH_{0,i}^\star+\bH_{1,i}^\star}^{-1}\brac{\g_{0,i}^\star+\g_{1,i}^\star}\\
&=\sqbrac{\bH_{0,i}^\star\brac{\bH_{0,i}^\star+\bH_{1,i}^\star}^{-1}-\bH_{1,i}^\star\brac{\bH_{0,i}^\star+\bH_{1,i}^\star}^{-1}-\bI}\g_{0,i}^\star\\
&+\sqbrac{\bH_{0,i}^\star\brac{\bH_{0,i}^\star+\bH_{1,i}^\star}^{-1}-\bH_{1,i}^\star\brac{\bH_{0,i}^\star+\bH_{1,i}^\star}^{-1}+\bI}\g_{1,i}^\star.
\end{align*}
We get that $\bar\s^\gamma ={ \gamma}^{-1}\sqbrac{-\bH_{1,i}^\star\bbrac{\bH_{0,i}^\star+\bH_{1,i}^\star}^{-1}\g_{0,i}^\star+\bH_{0,i}^\star\bbrac{\bH_{0,i}^\star+\bH_{1,i}^\star}^{-1}\g_{1,i}^\star}$.
Define the threshold
\begin{align*}
\gamma^\star:=\op{\bH_{1,i}^\star\brac{\bH_{0,i}^\star+\bH_{1,i}^\star}^{-1}\g_{0,i}^\star-\bH_{0,i}^\star\brac{\bH_{0,i}^\star+\bH_{1,i}^\star}^{-1}\g_{1,i}^\star}.
\end{align*}
We conclude that $\bar\f_{0,i}^\gamma-\bar\f_{1,i}^\gamma=0$ if $\gamma\ge \gamma^\star$. Next we consider $\gamma$ such that $\bar\f_{0,i}^\gamma-\bar\f_{1,i}^\gamma\ne 0$.
From \eqref{eq:ideal-opt-cond} we obtain that
\begin{align*}
\bar\f_{0,i}^\gamma-\bar\f_{1,i}^\gamma=\bbrac{\bH_{1,i}^\star}^{-1}\g_{1,i}^\star-\bbrac{\bH_{0,i}^\star}^{-1}\g_{0,i}^\star-\gamma\sqbrac{\bbrac{\bH_{0,i}^\star}^{-1}+\bbrac{\bH_{1,i}^\star}^{-1}}\frac{\bar\f_{0,i}^\gamma-\bar\f_{1,i}^\gamma}{\op{\bar\f_{0,i}^\gamma-\bar\f_{1,i}^\gamma}}.
\end{align*}
Taking inner product with $\bbrac{\bar\f_{0,i}^\gamma-\bar\f_{1,i}^\gamma}/ \op{\bar\f_{0,i}^\gamma-\bar\f_{1,i}^\gamma}$ on both sides, we obtain that
\begin{align*}
\op{\bar\f_{0,i}^\gamma-\bar\f_{1,i}^\gamma}&=\inp{\frac{\bar\f_{0,i}^\gamma-\bar\f_{1,i}^\gamma}{\op{\bar\f_{0,i}^\gamma-\bar\f_{1,i}^\gamma}}}{\bbrac{\bH_{1,i}^\star}^{-1}\g_{1,i}^\star-\bbrac{\bH_{0,i}^\star}^{-1}\g_{0,i}^\star}\\
&-\gamma\inp{\frac{\bar\f_{0,i}^\gamma-\bar\f_{1,i}^\gamma}{\op{\bar\f_{0,i}^\gamma-\bar\f_{1,i}^\gamma}}}{\sqbrac{\bbrac{\bH_{0,i}^\star}^{-1}+\bbrac{\bH_{1,i}^\star}^{-1}}\frac{\bar\f_{0,i}^\gamma-\bar\f_{1,i}^\gamma}{\op{\bar\f_{0,i}^\gamma-\bar\f_{1,i}^\gamma}}}\\
&\le \op{\bbrac{\bH_{1,i}^\star}^{-1}\g_{1,i}^\star-\bbrac{\bH_{0,i}^\star}^{-1}\g_{0,i}^\star}-\gamma\lambda_{\rm min}\brac{\bbrac{\bH_{0,i}^\star}^{-1}+\bbrac{\bH_{1,i}^\star}^{-1}}.
\end{align*}
Since $\op{\bar\f_{0,i}^\gamma-\bar\f_{1,i}^\gamma}\ge 0$, we conclude that
\begin{align*}
\op{\bar\f_{0,i}^\gamma-\bar\f_{1,i}^\gamma}
&\le \sqbrac{\op{\bbrac{\bH_{1,i}^\star}^{-1}\g_{1,i}^\star-\bbrac{\bH_{0,i}^\star}^{-1}\g_{0,i}^\star}-\gamma\lambda_{\rm min}\brac{\bbrac{\bH_{0,i}^\star}^{-1}+\bbrac{\bH_{1,i}^\star}^{-1}}}_+.
\end{align*}
On the other hand, we have $\bar\f_{0,i}^\infty=\f_{0,i}^\star-\brac{\bH_{0,i}^\star+\bH_{1,i}^\star}^{-1}\brac{\g_{0,i}^\star+\g_{1,i}^\star}$. Hence we have
\begin{align*}
\bar\f_{0,i}^\gamma-\bar\f_{0,i}^\infty=-\brac{\bH_{0,i}^\star+\bH_{1,i}^\star}^{-1}\bH_{1,i}^\star\bbrac{\bar\f_{1,i}^\gamma-\bar\f_{0,i}^\gamma}.
\end{align*}
Hence we obtain that
\begin{align*}
&\op{\bar\f_{0,i}^\gamma-\bar\f_{0,i}^\infty}
\le \brac{\bar\gamma_i-\gamma}_+\cdot \lambda_{\rm min}\brac{\bbrac{\bH_{0,i}^\star}^{-1}+\bbrac{\bH_{1,i}^\star}^{-1}}\op{\brac{\bH_{0,i}^\star+\bH_{1,i}^\star}^{-1}\bH_{1,i}^\star},
\end{align*}
It is not hard to see that
\begin{align*}
\gamma^\star&=\op{\bH_{0,i}^\star\brac{\bH_{0,i}^\star+\bH_{1,i}^\star}^{-1}\g_{1,i}^\star-\bH_{1,i}^\star\brac{\bH_{0,i}^\star+\bH_{1,i}^\star}^{-1}\g_{0,i}^\star}\\
&=\op{\bH_{0,i}^\star\bbrac{\bH_{0,i}^\star+\bH_{1,i}^\star}^{-1}\bH_{1,i}^\star(\bH_{1,i}^\star)^{-1}\g_{1,i}^\star-\bH_{1,i}^\star\brac{\bH_{0,i}^\star+\bH_{1,i}^\star}^{-1}\bH_{0,i}^\star(\bH_{0,i}^\star)^{-1}\g_{0,i}^\star}\\
&\le \op{\sqbrac{\bbrac{\bH_{0,i}^\star}^{-1}+\bbrac{\bH_{1,i}^\star}^{-1}}^{-1}}\op{\bbrac{\bH_{1,i}^\star}^{-1}\g_{1,i}^\star-\bbrac{\bH_{0,i}^\star}^{-1}\g_{0,i}^\star}\\
&=\frac{\op{\bbrac{\bH_{1,i}^\star}^{-1}\g_{1,i}^\star-\bbrac{\bH_{0,i}^\star}^{-1}\g_{0,i}^\star}}{\lambda_{\rm min}\brac{\bbrac{\bH_{0,i}^\star}^{-1}+\bbrac{\bH_{1,i}^\star}^{-1}}}=\bar\gamma_i,
\end{align*}
where we have used that $\sqbrac{\bbrac{\bH_{0,i}^\star}^{-1}+\bbrac{\bH_{1,i}^\star}^{-1}}^{-1}=\bH_{0,i}^\star\bbrac{\bH_{0,i}^\star+\bH_{1,i}^\star}^{-1}\bH_{1,i}^\star$. The proof is thus complete by using the fact that
$$\lambda_{\rm min}\brac{\bbrac{\bH_{0,i}^\star}^{-1}+\bbrac{\bH_{1,i}^\star}^{-1}}\op{\brac{\bH_{0,i}^\star+\bH_{1,i}^\star}^{-1}\bH_{1,i}^\star}\le \frac{\bar\mu_1}{\mu_0+\mu_1}\brac{\frac{1}{\mu_0}+\frac{1}{\mu_1}}.$$

\subsection{Proof of \Cref{lem:fused-target-stability}}\label{pf-lem:fused-target-stability}
\begin{proof}
Write $\bar\f_k:=\f_k^{(\bzero,\bzero)}$ and $\f_k:=\f_k^{({\bdelta}_0,{\bdelta}_1)}$. Set
\[
\bd_k:=\f_k-\bar\f_k,
\qquad
\bA_k:=\int_0^1\nabla^2h_k(\bar\f_k+t\bd_k)\,dt,
\qquad k\in\{0,1\}.
\]
Then $\mu_k\bI_r\preceq\bA_k\preceq\bar\mu_k\bI_r$.
First-order optimality gives
\[
\bA_0\bd_0+\gamma\bv={\bdelta}_0,
\qquad
\bA_1\bd_1-\gamma\bv={\bdelta}_1,
\tag{S.1}\label{eq:localized-fused-secant-system}
\]
where
$\bv=\bs-\bar\bs$ for some
$\bs\in\partial\op{\f_0-\f_1}$ and
$\bar\bs\in\partial\op{\bar\f_0-\bar\f_1}$.

Let $\bu=\bd_0-\bd_1$. Monotonicity of the Euclidean-norm
subdifferential gives $\bv^\top\bu\ge0$. If $\bu\ne\bzero$ and
$\bv^\top\bu=0$, equality in the two subgradient inequalities forces
$\bs\in\partial\op{\bar\f_0-\bar\f_1}$ and
$\bar\bs\in\partial\op{\f_0-\f_1}$. Since at least one difference is
nonzero, uniqueness of the Euclidean-norm subgradient away from the origin then
gives $\bv=\bzero$. Consequently, whenever $\bu\ne\bzero$, there exists a
symmetric positive semidefinite matrix $\bG$ such that
\[
\bG\bu=\gamma\bv.
\]
Take $\bG=\bzero$ if $\gamma\bv=\bzero$; otherwise
$\bv^\top\bu>0$ and one may take
$\bG=\gamma\bv\bv^\top/(\bv^\top\bu)$.

If $\bu=\bzero$, then $\bd_0=\bd_1$ and adding the equations in
\eqref{eq:localized-fused-secant-system} gives
\[
(\bA_0+\bA_1)\bd_0={\bdelta}_0+{\bdelta}_1.
\]
The claimed bound follows immediately. Suppose henceforth that
$\bu\ne\bzero$. The system becomes
\[
\begin{pmatrix}
\bA_0+\bG&-\bG\\
-\bG&\bA_1+\bG
\end{pmatrix}
\begin{pmatrix}\bd_0\\\bd_1\end{pmatrix}
=
\begin{pmatrix}{\bdelta}_0\\{\bdelta}_1\end{pmatrix}.
\]
Define
\[
\bP:=\bG-\bG(\bA_1+\bG)^{-1}\bG.
\]
For $\bx\in\RR^r$,
\[
\bx^\top\bP\bx
=
\min_{\by\in\RR^r}
\{(\bx-\by)^\top\bG(\bx-\by)+\by^\top\bA_1\by\},
\]
so $\bzero\preceq\bP\preceq\bA_1$. Eliminating $\bd_1$ and using
$\bP=\bG(\bA_1+\bG)^{-1}\bA_1$ yields
\[
\bd_0
=
(\bA_0+\bP)^{-1}{\bdelta}_0
+
(\bA_0+\bP)^{-1}\bP\bA_1^{-1}{\bdelta}_1.
\]
The first operator has norm at most $\mu_0^{-1}$. It remains to bound
$\bT:=(\bA_0+\bP)^{-1}\bP\bA_1^{-1}$.

If $\mu_0\le\mu_1$, set
$\bS=\bA_0^{-1/2}\bP\bA_0^{-1/2}\succeq\bzero$. Then
\[
(\bA_0+\bP)^{-1}\bP
=
\bA_0^{-1/2}(\bI_r+\bS)^{-1}\bS\bA_0^{1/2},
\]
and hence
\[
\op{\bT}
\le
\sqrt{\frac{\bar\mu_0}{\mu_0}}\frac1{\mu_1}
\le
\frac{2\sqrt\kappa}{\mu_0+\mu_1}.
\]
If $\mu_0>\mu_1$, let
$\bR=\bA_1^{-1/2}\bP\bA_1^{-1/2}$. Since
$\bzero\preceq\bR\preceq\bI_r$,
\[
\op{\bT}
\le
\frac1{\mu_0}\sqrt{\frac{\bar\mu_1}{\mu_1}}
\le
\frac{2\sqrt\kappa}{\mu_0+\mu_1}.
\]
Combining the two perturbation terms proves the lemma.
\end{proof}

\subsection{Proof of \Cref{lem:quad-approx-bound}}\label{pf-lem:quad-approx-bound}
In the proof, we introduce the symmetric source-side bounds:
\begin{align*}
\Bias_{1,i}^{\rm sym}(\gamma)
&:=
\min\left\{
\frac{\gamma}{\mu_1},
\kappa\op{\f_{0,i}^\star-\f_{1,i}^\star},
\kappa^2\frac{\mu_0}{\mu_1}\op{\f_{0,i}^\star-\f_{1,i}^\star}
\right\},\\
\SE_{1,i}^{\rm sym}(\gamma)
&:=
\frac{\kappa\mu_0}{\mu_0+\mu_1}
\brac{\frac{1}{\mu_0}+\frac{1}{\mu_1}}
(\bar\gamma_i-\gamma)_+,\\
\Main_{1,i}^{\rm sym}(\gamma)
&:=
\Base
+
\Bias_{1,i}^{\rm sym}(\gamma)
+
\SE_{1,i}^{\rm sym}(\gamma).
\end{align*}
\paragraph{Deterministic bound{.}}

Define $\btheta:=(\f_0^\top,\f_1^\top)^\top$, $\check\btheta:=(\check\f_{0,i}^{\gamma\top},\check\f_{1,i}^{\gamma\top})^\top$ and $\wt\btheta:=(\wt\f_{0,i}^{\gamma\top},\wt\f_{1,i}^{\gamma\top})^\top$. Denote by $h(\btheta)=\ell_{0,i}(\f_{0},\bB_0^\star)+\ell_{1,i}(\f_{1},\bB_1^\star)$ the exact smooth part, $\widetilde h(\btheta)=\widetilde\ell_{0,i}(\f_{0},\bB_0^\star)+\widetilde\ell_{1,i}(\f_{1},\bB_1^\star)$ the quadratic surrogate, and $g_\gamma(\btheta)=\gamma\lVert\f_{0}-\f_{1}\rVert$ the the penalty part.
For $k\in\{0,1\}$, set
\[
{\bdelta}_k
:=
\nabla_{\f_k}\ell_{k,i}(\wt\f_{k,i}^\gamma,\bB_k^\star)
-
\nabla_{\f_k}\wt\ell_{k,i}(\wt\f_{k,i}^\gamma,\bB_k^\star).
\]
By definition, $\check\btheta$ is the minimizer of
$h(\btheta)+g_\gamma(\btheta)$. We also claim that $\wt\btheta$ is the minimizer of
$h(\btheta)
-
\inp{{\bdelta}_0}{\f_0}
-
\inp{{\bdelta}_1}{\f_1}
+
g_\gamma(\btheta)$.
To see this, recall that $\wt\btheta$ is defined by
\[
\wt\btheta\in\argmin_{\btheta}\{\wt h(\btheta)+g_\gamma(\btheta)\}.
\]
The first-order optimality condition is
\begin{align}
\nabla_{\f}\wt\ell_{0,i}(\wt\f_{0,i}^{\gamma},\bB_0^\star)
+
\gamma\wt\bs_i^\gamma
&=
\bzero,
\label{eq:wt-quad-foc-0}
\\
\nabla_{\f}\wt\ell_{1,i}(\wt\f_{1,i}^{\gamma},\bB_1^\star)
-
\gamma\wt\bs_i^\gamma
&=
\bzero,
\label{eq:wt-quad-foc-1}
\end{align}
where $\wt\bs_i^\gamma
\in
\partial\op{\wt\f_{0,i}^{\gamma}-\wt\f_{1,i}^{\gamma}}$.
Substituting the defintions of ${\bdelta}_k$ into \eqref{eq:wt-quad-foc-0}--\eqref{eq:wt-quad-foc-1} gives
\begin{align}
\nabla_{\f}\ell_{0,i}(\wt\f_{0,i}^{\gamma},\bB_0^\star)
-
{\bdelta}_0
+
\gamma\wt\bs_i^\gamma
&=
\bzero,
\label{eq:wt-pert-exact-foc-0}
\\
\nabla_{\f}\ell_{1,i}(\wt\f_{1,i}^{\gamma},\bB_1^\star)
-
{\bdelta}_1
-
\gamma\wt\bs_i^\gamma
&=
\bzero.
\label{eq:wt-pert-exact-foc-1}
\end{align}
Consider the linearly perturbed exact objective
\[
\calQ_{{\bdelta}}(\f_0,\f_1)
:=
\ell_{0,i}(\f_0,\bB_0^\star)
+
\ell_{1,i}(\f_1,\bB_1^\star)
-
\inp{{\bdelta}_0}{\f_0}
-
\inp{{\bdelta}_1}{\f_1}
+
\gamma\op{\f_0-\f_1}.
\]
Its first-order optimality condition at a point $(\f_0,\f_1)$ is
\begin{align*}
\nabla_{\f}\ell_{0,i}(\f_0,\bB_0^\star)
-
{\bdelta}_0
+
\gamma\bs
&=
\bzero,
\\
\nabla_{\f}\ell_{1,i}(\f_1,\bB_1^\star)
-
{\bdelta}_1
-
\gamma\bs
&=
\bzero,
\end{align*}
where $\bs\in\partial\op{\f_0-\f_1}$.
Equations \eqref{eq:wt-pert-exact-foc-0}--\eqref{eq:wt-pert-exact-foc-1} show that this condition holds at
\[
(\f_0,\f_1)
=
(\wt\f_{0,i}^{\gamma},\wt\f_{1,i}^{\gamma})
\]
with $\bs=\wt\bs_i^\gamma$. Since $\calQ_{{\bdelta}}$ is convex in $(\f_0,\f_1)$, this first-order condition is sufficient for global optimality. Therefore
\[
\wt\btheta
\in
\argmin_{\f_0,\f_1}
\ebrac{
h(\btheta)
-
\inp{{\bdelta}_0}{\f_0}
-
\inp{{\bdelta}_1}{\f_1}
+
g_\gamma(\btheta)
}.
\]
We can then apply \Cref{lem:fused-target-stability} to obtain,
\[
\|\wt\f_{0,i}^\gamma-\check\f_{0,i}^\gamma\|
\lesssim
\frac{\|{\bdelta}_0\|}{\mu_0}
+
\frac{\sqrt\kappa\|{\bdelta}_1\|}{\mu_0+\mu_1}.
\]
Next, we will use the following lemma.
\begin{lemma}[Gradient--level Taylor expansion]\label{eq:taylor-grad}
For a thrice continuously differentiable $\ell:\RR^{r}\rightarrow\RR$ and any $\f_{0}^{\star},\f\in\RR^{r}$, let $\h:=\f-\f_{0}^{\star}$. Then
\begin{align}
\nabla\ell(\f)=\nabla\ell(\f_{0}^{\star})+\nabla^{2}\ell(\f_{0}^{\star})\h+\int_{0}^{1}(1-t)\nabla^{3}\ell(\f_{0}^{\star}+t \h)[\h,\h]dt,
\end{align}
where the 3rd-order tensor contraction
$ \nabla^{3}\ell(\x)[\h,\h]\in\RR^{r}$
has components
$\sum_{k,\ell}\partial^{3}_{j k \ell}\ell(\x)\,h_{k}h_{\ell}$.
\end{lemma}
\begin{proof}
Define $g(t):=\nabla\ell(\f_{0}^{\star}+t\h)\in\RR^{r}$, $t\in[0,1]$.
By the chain rule
$g^\prime(t)=\nabla^{2}\ell(\f_{0}^{\star}+t\h)\h\in\RR^r$ and
$g^{\prime\prime}(t)=\nabla^{3}\ell(\f_{0}^{\star}+t\h)[\h,\h]\in\RR^r$.
Apply the one-dimensional second-order Taylor formula with integral
remainder component-wise to $g$ we obtain
$g(1)=g(0)+g^\prime(0)+\int_{0}^{1}(1-s)g^{\prime\prime}(s)\,ds$.
Substitute the expressions for $g(1),g(0),g^\prime(0),g^{\prime\prime}(s)$ to obtain the desired result.
\end{proof}

Recall that $\wt\ell_{k,i}$ is the quadratic expansion of $\ell_{k,i}$ at $\f_{k,i}^{\star}$.
In addition, for every $\f$ in the local ball $\calB(\f_{k,i}^{\star},R_{k})$ with $\h:=\f-\f_{k,i}^\star$ one has $\op{\nabla^{3}_\f \ell_{k,i}(\f_{k,i}^\star+t(\f-\f_{k,i}^\star),\bB_k^\star)[\h,\h]}\le {\sf Lip}_k(R_k)\|\h\|^{2}.$
By \Cref{eq:taylor-grad} we obtain that
\[
\|{\bdelta}_k\|
\le
{\sf Lip}_k(R_k)
\|\wt\f_{k,i}^\gamma-\f_{k,i}^\star\|^2,
\qquad k\in\{0,1\}.
\]
Therefore
\[
\op{\check\f_{0,i}^\gamma-\wt\f_{0,i}^\gamma}
\lesssim
\frac{{\sf Lip}_0(R_0)}{\mu_0}
\bop{\wt\f_{0,i}^\gamma-\f_{0,i}^\star}^2
+
\frac{\sqrt\kappa\,{\sf Lip}_1(R_1)}{\mu_0+\mu_1}
\bop{\wt\f_{1,i}^\gamma-\f_{1,i}^\star}^2.
\]
\paragraph{Negligibility of the high-order term{.}}
We work on the event $\calE_g$ in \eqref{eq:grad-event}. Under
\Cref{assump:compact-second-derivative}-(ii) and \Cref{assump:loadings-inc},
\[
{\sf Lip}_k(R_k)\lesssim \bar\mu_kr^{3/2},
\qquad k\in\{0,1\}.
\]
Thus the deterministic bound above yields
\[
\op{\check\f_{0,i}^\gamma-\wt\f_{0,i}^\gamma}
\lesssim
r^{3/2}
\left\{
\kappa
\bop{\wt\f_{0,i}^\gamma-\f_{0,i}^\star}^2
+
\kappa^2
\frac{\mu_1}{\mu_0+\mu_1}
\bop{\wt\f_{1,i}^\gamma-\f_{1,i}^\star}^2
\right\}.
\]
On $\calE_g$, \eqref{eq:ideal-bargamma-bounds} and
\Cref{lem:var-bias-bound} imply
\[
\bop{\wt\f_{0,i}^\gamma-\f_{0,i}^\star}
\lesssim
\Main_i(\gamma).
\]
Applying the same argument with the target and source roles interchanged gives
\[
\bop{\wt\f_{1,i}^\gamma-\f_{1,i}^\star}
\lesssim
\Main_{1,i}^{\rm sym}(\gamma).
\]
Consequently,
\[
\op{\check\f_{0,i}^\gamma-\wt\f_{0,i}^\gamma}
\lesssim
r^{3/2}
\left\{
\kappa
\bbrac{\Main_i(\gamma)}^2
+
\kappa^2
\frac{\mu_1}{\mu_0+\mu_1}
\bbrac{\Main_{1,i}^{\rm sym}(\gamma)}^2
\right\}.
\]
The following finite-sample comparison bounds the quadratic remainder by a small multiple of the leading error.
\begin{lemma}[Rate comparison for the quadratic remainder]\label{lem:quad-rate-comparison-clean}
Let $\varepsilon_{\rm rem}$ be defined by \eqref{eq:finite-remainder-coeff}, and suppose $\varepsilon_{\rm rem}\le c$. On the event $\calE_g$, uniformly over $i\in[n]$ and $0\le\gamma\le C_\gamma\Gamma_{\rm tr}$,
\[
\Main_i(\gamma)\le C\varepsilon_{\rm rem}\kappa^{-2}r^{-3/2},
\]
and
\[
r^{3/2}\left\{\kappa\Main_i(\gamma)^2+
\kappa^2\frac{\mu_1}{\mu_0+\mu_1}
\Main_{1,i}^{\rm sym}(\gamma)^2\right\}
\le C\varepsilon_{\rm rem}\Main_i(\gamma).
\]
\end{lemma}
\begin{proof}
Write $s_k:=\upsilon_kq_{r,N}/\sqrt{\mu_k}$. Since $\mu_k=c_0\lambda_{k,r}^\star$, the definition of $\varepsilon_{\rm rem}$ gives
\[
s_k\le C\varepsilon_{\rm rem}\kappa^{-9/2}r^{-3/2},
\qquad
\kappa\max_i\|\f_{0,i}^\star-\f_{1,i}^\star\|
\le\varepsilon_{\rm rem}\kappa^{-2}r^{-3/2}.
\]
On $\calE_g$, $\Base\lesssim\sqrt\kappa(s_0+s_1)$. The definition of $\bar\gamma_i$ and the lower bound
$\lambda_{\min}\{(\bH_{0,i}^\star)^{-1}+(\bH_{1,i}^\star)^{-1}\}
\ge\bar\mu_0^{-1}+\bar\mu_1^{-1}$ imply
\[
\frac{\bar\gamma_i}{\mu_k}\lesssim\kappa^{3/2}(s_0+s_1),
\qquad k\in\{0,1\}.
\]
Consequently both $\SE_i(\gamma)$ and $\SE_{1,i}^{\rm sym}(\gamma)$ are at most
$C\kappa^{5/2}(s_0+s_1)\le C\varepsilon_{\rm rem}\kappa^{-2}r^{-3/2}$.
The same bound applies to both bias terms because each is bounded by
$\kappa\max_i\|\f_{0,i}^\star-\f_{1,i}^\star\|$.
This proves the first assertion and its source-side counterpart.

Directly from the definitions,
$\Bias_{1,i}^{\rm sym}(\gamma)\cdot\mu_1/(\mu_0+\mu_1)\lesssim\Bias_i(\gamma)$ and
$\SE_{1,i}^{\rm sym}(\gamma)\cdot \mu_1/(\mu_0+\mu_1)\le\SE_i(\gamma)$.
As $\Base\mu_1/(\mu_0+\mu_1)\le\Base$, it follows that
\[
\frac{\mu_1}{\mu_0+\mu_1}\Main_{1,i}^{\rm sym}(\gamma)^2
\lesssim\Main_i(\gamma)
\{\Base+\Bias_{1,i}^{\rm sym}(\gamma)+\SE_{1,i}^{\rm sym}(\gamma)\}.
\]
The expression in braces is at most
$C\varepsilon_{\rm rem}\kappa^{-2}r^{-3/2}$.
Multiplying by $\kappa^2r^{3/2}$ bounds the source-side term by
$C\varepsilon_{\rm rem}\Main_i(\gamma)$. The first assertion likewise gives
$\kappa r^{3/2}\Main_i(\gamma)^2
\le C\varepsilon_{\rm rem}\Main_i(\gamma)$, since $\kappa\ge1$.
\end{proof}

\subsection{Proof of \Cref{lem:est-loadings-bound}}\label{pf-lem:est-loadings-bound}
From optimality condition of \eqref{eq:oracleB-def} and \eqref{eq:estB-def}, we obtain that
\begin{align}\label{eq:hat-check-opt-cond}
\nabla_{\f}\ell_{k,i}(\hat\f_{k,i}^{\gamma},\hat\bB_k)+(-1)^{k}\gamma\hat\s^\gamma=0,\qquad \forall k\in\ebrac{0,1},\notag\\
\nabla_{\f}\ell_{k,i}(\check\f_{k,i}^{\gamma},\bB_k^\star)+(-1)^{k}\gamma\check\s^\gamma=0,\qquad \forall k\in\ebrac{0,1}.
\end{align}
where $\hat\s^{\gamma}$ is defined by replacing $(\check\f_{0,i}^\gamma,\check\f_{1,i}^\gamma)$ with $(\hat\f_{0,i}^\gamma,\hat\f_{1,i}^\gamma)$ in the definition of $\check\s^\gamma$. We decompose
\begin{align*}
\nabla_{\f}\ell_{k,i}(\hat\f^{\gamma}_{k,i},\hat\bB_k)-\nabla_{\f}\ell_{k,i}(\check\f^{\gamma}_{k,i},\bB_k^\star)=\hat{\bdelta}_{k}+{\bdelta}_{k},
\end{align*}
where $\hat{\bdelta}_{k}:=\nabla_{\f}\ell_{k,i}(\hat\f^{\gamma}_{k,i},\hat\bB_k)-\nabla_{\f}\ell_{k,i}(\hat\f^{\gamma}_{k,i},\bB_k^\star)$ and ${\bdelta}_k:=\nabla_{\f}\ell_{k,i}(\hat\f^{\gamma}_{k,i},\bB_k^\star)-\nabla_{\f}\ell_{k,i}(\check\f^{\gamma}_{k,i},\bB_k^\star).$
Denote $\hat\w_k:=\hat\f^{\gamma}_{k,i}-\check\f^{\gamma}_{k,i}$. Notice that a crude bound can be obtained as follows:
\begin{align}\label{eq:hatw-crude-bound}
\op{\hat\w_k}\le \op{\hat\f^{\gamma}_{k,i}-\f_{k,i}^\star}+\op{\check\f^{\gamma}_{k,i}-\f_{k,i}^\star}\le 4R_k.
\end{align}
By Taylor expansion we get
\begin{align*}
{\bdelta}_k=\nabla_{\f}\ell_{k,i}(\hat\f_{k,i}^{\gamma},\bB_k^\star)-\nabla_{\f}\ell_{k,i}(\check\f_{k,i}^{\gamma},\bB_k^\star)=\check\bH_{k,i}\hat\w_k+\r _k,
\end{align*}
where $\check\bH_{k,i}:=\nabla_\f^2\ell_{k,i}(\check\f_{k,i}^{\gamma},\bB_k^\star)\in\RR^{r\times r}$ and $\r_k\in\RR^{r}$ with $\|\r_k\|\le {\sf Lip}_k(4R_k)\op{\hat\w_k}^2$.

Without loss of generality, we focus on the bound for $\op{\hat\w_0}$, and the bound for $\op{\hat\w_1}$ can be obtained by switching the role of $\hat\f_{0,i}^\gamma$ and $\hat\f_{1,i}^\gamma$.
Let $\hat\v:=\hat\s^\gamma-\check\s$, then from target equations in \eqref{eq:hat-check-opt-cond} we have $\gamma\hat\v=-\bbrac{\check\bH_{0,i}\hat\w_0+\hat{\bdelta}_0+\r_0}$. From source equations in \eqref{eq:hat-check-opt-cond} we obtain that $\hat\w_1=-(\check\bH_{1,i})^{-1}\bbrac{-\gamma\hat\v+\hat{\bdelta}_1+\r_1}$. Hence we have
\begin{align*}
\hat\w_0-\hat\w_1=\hat\w_0+(\check\bH_{1,i})^{-1}\bbrac{-\gamma\hat\v+\hat{\bdelta}_1+\r_1}=\hat\w_0+(\check\bH_{1,i})^{-1}\bbrac{\check\bH_{0,i}\hat\w_0+\hat{\bdelta}_0+\hat{\bdelta}_1+\r_0+\r_1}.
\end{align*}
By the property of subgradient we have $\hat\v^\top (\hat\w_0-\hat\w_1)\ge 0$, which implies that
\begin{align*}
\bbrac{\check\bH_{0,i}\hat\w_0+\hat{\bdelta}_0+\r_0}^\top\sqbrac{\hat\w_0+(\check\bH_{1,i})^{-1}\bbrac{\check\bH_{0,i}\hat\w_0+\hat{\bdelta}_0+\hat{\bdelta}_1+\r_0+\r_1}}\le 0.
\end{align*}
Since $\check\f_{k,i}^\gamma\in\calB\bbrac{\f_{k,i}^\star,R_k}$ and $R_k\le c_f$, by \Cref{assump:compact-second-derivative} we have $\mu_k\bI_r\preceq\check\bH_{k,i}\preceq\bar\mu_k\bI_r$. Hence
\begin{align*}
\bbrac{\check\bH_{0,i}\hat\w_0}^\top\sqbrac{\hat\w_0+(\check\bH_{1,i})^{-1}\bbrac{\check\bH_{0,i}\hat\w_0}}\ge \brac{\mu_0+\frac{\mu_0^2}{\bar\mu_1}}\op{\hat\w_0}^2.
\end{align*}
We thus arrive at
\begin{align*}
\brac{\mu_0+\frac{\mu_0^2}{\bar\mu_1}}\op{\hat\w_0}^2+\frac{1}{\bar\mu_1}\op{\hat{\bdelta}_0+\r_0}^2&\le \frac{\bar\mu_0}{\mu_1}\op{\hat\w_0}\op{\hat{\bdelta}_0+\hat{\bdelta}_1+\r_0+\r_1}+\brac{1+\frac{\bar\mu_0}{\mu_1}}\op{\hat\w_0}\op{\hat{\bdelta}_0+\r_0}\\
&+\frac{1}{\mu_1}\op{\hat{\bdelta}_0+\r_0}\op{\hat{\bdelta}_1+\r_1}.
\end{align*}
Rearranging terms, we obtain that
\begin{align}\label{eq:hatw-int-bound}
\op{\hat\w_0}\le \sqrt{\frac{\bop{\hat{\bdelta}_0+\r_0}\bop{\hat{\bdelta}_1+\r_1}}{\mu_0\mu_1\brac{1+\mu_0/\bar\mu_1}}}+2\brac{\frac{1+\bar\mu_0/\mu_1}{1+\mu_0/\bar\mu_1}}\frac{\bop{\hat{\bdelta}_0+\r_0}}{\mu_0}+\frac{\bar\mu_0}{\mu_0(1+\mu_0/\bar\mu_1)}\frac{\bop{\hat{\bdelta}_1+\r_1}}{\mu_1}.
\end{align}
The following lemma is needed to bound $\bop{\hat{\bdelta}_k}$.
\begin{lemma}\label{lem:est-B-grad-diff-bound}
Let $\hat\bB_k$ be an estimate of $\bB_k^\star$. For any $\f\in\calB\bbrac{\f_{k,i}^\star,R}$ (possibly depend on $\bX$), there exists some universal constant $C>0$ such that with probability at least %
$1-CN^{-10}$%
,
\begin{align*}
&\op{\nabla_{\f}\ell_{k,i}(\f,\hat\bB_k)-\nabla_{\f}\ell_{k,i}(\f,\bB_k^\star)}\\
&\le C\delta_k\sqbrac{\upsilon_kq_{r,N}+C_k^u(\theta_k(R,\delta_k))(\op{\bB_k^\star}+\delta_k)\op{\f} +C_k^u(\theta_k(R,0))\op{\bB_k^\star}\op{\f-\f_{k,i}^\star}}.
\end{align*}
\end{lemma}
\begin{proof}
Fix any $\f\in\calB\bbrac{\f_{k,i}^\star,R}$, we have
\begin{align*}
&\sqbrac{\nabla_{\f}\ell_{k,i}(\f,\hat\bB_k)-\nabla_{\f}\ell_{k,i}(\f,\bB_k^\star)}^\top\\
&=\sqbrac{\psi^\prime_k\bbrac{\hat\bB_{k}\f}}^\top\bbrac{\hat\bB_{k}-\bB_k^\star}+\sqbrac{\psi^\prime_k\bbrac{\hat\bB_{k}\f}-\psi^\prime_k\bbrac{\bB_{k}^\star\f }}^\top\bB_k^\star+\x_{k,i}^\top\bbrac{\bB_k^\star-\hat\bB_k}\\
&=\sqbrac{\psi^\prime_k\bbrac{\hat\bB_{k}\f}-\psi^\prime_k\bbrac{\bB^\star_{k}\f}}^\top\bbrac{\hat\bB_{k}-\bB_k^\star}+\sqbrac{\psi^\prime_k\bbrac{\hat\bB_{k}\f}-\psi^\prime_k\bbrac{\bB_{k}^\star\f }}^\top\bB_k^\star\\
&+\sqbrac{\psi^\prime_k\bbrac{\bB^\star_{k}\f}-\psi^\prime_k\bbrac{\bB^\star_{k}\f_{k,i}^\star}}^\top\bbrac{\hat\bB_{k}-\bB_k^\star}+\sqbrac{\psi^\prime_k\bbrac{\bB^\star_{k}\f_{k,i}^\star}-\x_{k,i}}^\top\bbrac{\hat\bB_{k}-\bB_k^\star}.
\end{align*}
We are going to bound each term separately.
Notice that for each $j\in[d_k]$, we have
\begin{align*}
\psi^\prime_k\bbrac{\f^\top\hat\b_{k,j}}-\psi^\prime_k\bbrac{\f^\top\b_{k,j}^\star }=\psi_k^{\prime\prime}\brac{\xi_j}\f^\top(\hat\b_{k,j}-\b_{k,j}^\star),
\end{align*}
for some $\xi_j$ between $\f^\top\hat\b_{k,j}$ and $\f^\top\b_{k,j}^\star$. Then we have
\begin{align*}
\op{\psi^\prime_k\bbrac{\hat\bB_{k}\f}-\psi^\prime_k\bbrac{\bB_{k}^\star\f }}^2&=\sum_{j=1}^{d_k}\sqbrac{\psi_k^{\prime\prime}\brac{\xi_j}\f^\top(\hat\b_{k,j}-\b_{k,j}^\star)}^2\le \max_{j\in[d_k]}\sqbrac{\psi_k^{\prime\prime}\brac{\xi_j}}^2\sum_{j=1}^{d_k}\sqbrac{\f^\top(\hat\b_{k,j}-\b_{k,j}^\star)}^2\\
&\le \max_{j\in[d_k]}\sqbrac{\psi_k^{\prime\prime}\brac{\xi_j}}^2\op{ \bbrac{\hat\bB_k-\bB_k^\star}\f}^2\le \sqbrac{C_k^u(\theta_k(R,\delta_k))}^2\delta_k^2\op{\f}^2.
\end{align*}
Hence we arrive at $\op{\sqbrac{\psi^\prime_k\bbrac{\hat\bB_{k}\f}-\psi^\prime_k\bbrac{\bB^\star_{k}\f}}^\top\bbrac{\hat\bB_{k}-\bB_k^\star}}\le\delta_k^2 C_k^u(\theta_k(R,\delta_k))\op{\f}$.
Similarly, we have $\op{\psi^\prime_k\bbrac{\bB^\star_{k}\f}-\psi^\prime_k\bbrac{\bB^\star_{k}\f_{k,i}^\star}}\le C_k^u(\theta_k(R,0))\op{\bB_k^\star}\|\f-\f_{k,i}^\star\|$.
We thus get that
\begin{align*}
\op{\sqbrac{\psi^\prime_k\bbrac{\bB^\star_{k}\f}-\psi^\prime_k\bbrac{\bB^\star_{k}\f_{k,i}^\star}}^\top\bbrac{\hat\bB_{k}-\bB_k^\star}}\le \delta_kC_k^u(\theta_k(R,0))\op{\bB_k^\star}\op{\f-\f_{k,i}^\star}.
\end{align*}
In addition, we have
\begin{align*}
\op{\sqbrac{\psi^\prime_k\bbrac{\hat\bB_{k}\f}-\psi^\prime_k\bbrac{\bB_{k}^\star\f }}^\top\bB_k^\star}\le\op{\bB_k^\star}\delta_kC_k^u(\theta_k(R,\delta_k))\op{\f} .
\end{align*}
Since $\hat\bB_k$ is independent of $\x_{k,i}$, %
the leading term can be bounded by \Cref{lem:subexp-concen} with $M=N^2$ and $\zeta=N^{-12}$ as%

\begin{align*}
&\op{\sqbrac{\psi^\prime_k\bbrac{\bB^\star_{k}\f_{k,i}^\star}-\x_{k,i}}^\top\bbrac{\hat\bB_{k}-\bB_k^\star}}=\op{\sum_{j=1}^{d_k}\sqbrac{\psi^\prime_k\bbrac{\f_{k,i}^{\star\top}\b^\star_{k,j}}-X_{k,ij}}\bbrac{\hat\b_{k,j}-\b^\star_{k,j}}}\\
&\lesssim\upsilon_k\fro{\hat\bB_{k}-\bB^\star_{k}}\sqrt{\log N}+\upsilon_k\infn{\hat\bB_{k}-\bB^\star_{k}}\log^2 N\lesssim \delta_k\upsilon_kq_{r,N},
\end{align*}
with probability at least %
$1-CN^{-10}$%
. Collecting all pieces, we arrive at the desired result.
\end{proof}
We can invoke \Cref{lem:est-B-grad-diff-bound} to obtain that
\begin{align*}
\op{\hat{\bdelta}_k}&\le C\delta_k\sqbrac{\upsilon_kq_{r,N}+C_k^u(\theta_k(3R_k,\delta_k))(\op{\bB_k^\star}+\delta_k)\bop{\hat\f^{\gamma}_{k,i}} +C_k^u(\theta_k(3R_k,0))\op{\bB_k^\star}\bop{\hat\f^{\gamma}_{k,i}-\f_{k,i}^\star}}\\
&\lesssim\delta_k\sqbrac{\upsilon_kq_{r,N}+\op{\bB_k^\star}\brac{\op{\f^\star_{k,i}}+1}}\lesssim\delta_k\brac{\op{\f^\star_{k,i}}+1}\sqrt{\bar \mu_k}.
\end{align*}
where in the second inequality we have used \Cref{assump:compact-second-derivative}, $\delta_k\le c_B(1\wedge\op{\bB_k^\star})$, $R_k\le c_f/4$ and $\lambda_{k,1}^\star/\upsilon_k^2\gtrsim q^2_{r,N}/\bbrac{\bop{\f^\star_{k,i}}^2+1}$.
In addition, we have $\op{\r_k}\lesssim {\sf Lip}_k(4R_k)\op{\hat\w_k}^2\lesssim r^{3/2}\bar \mu_k\op{\hat\w_k}^2$ under \Cref{assump:loadings-inc}.
Combined with the crude bound in \eqref{eq:hatw-crude-bound} we obtain
\begin{align*}
\op{\r_k}\lesssim
\min\ebrac{(\kappa_kr)^{3/2}\upsilon_kq_{r,N}\sqrt{\mu_k}\op{\hat \w_k},\kappa_k^2 r^{3/2}\upsilon_k^2q_{r,N}^2}.
\end{align*}
This implies that
$\bop{\hat{\bdelta}_k+\r_k}\lesssim \kappa_k\delta_k\bop{\f_{k,i}^\star}\sqrt{\mu_k}+(\kappa_kr)^{3/2}\upsilon_kq_{r,N}\op{\hat\w_k}\sqrt{\mu_k}$.
Therefore, the first term in \eqref{eq:hatw-int-bound} can be bounded as
\begin{align*}
\sqrt{\frac{\bop{\hat{\bdelta}_0+\r_0}\bop{\hat{\bdelta}_1+\r_1}}{\mu_0\mu_1\brac{1+\mu_0/\bar\mu_1}}}\lesssim \frac{\bop{\hat{\bdelta}_0+\r_0}}{\mu_0}+\frac{\bop{\hat{\bdelta}_1+\r_1}}{\brac{1+\mu_0/\bar\mu_1}\mu_1}.
\end{align*}
Thus it suffices to bound the last two terms in \eqref{eq:hatw-int-bound}. For the second term in \eqref{eq:hatw-int-bound}, we have
\begin{align*}
\brac{\frac{1+\bar\mu_0/\mu_1}{1+\mu_0/\bar\mu_1}}\frac{\bop{\hat{\bdelta}_0+\r_0}}{\mu_0}\lesssim \kappa_0\brac{\frac{\delta_0\kappa_0^{1/2}\bbrac{\bop{\f_{0,i}^\star}+1}}{\sqrt{\mu_0}}+\frac{(\kappa_0r)^{3/2}\upsilon_0q_{r,N}}{\sqrt{\mu_0}}\op{\hat\w_0}}.
\end{align*}
Using the theorem signal condition $\lambda_{0,r}^\star/\upsilon_0^2\ge C\kappa^9r^3q_{r,N}^2$, with $C$ sufficiently large, the coefficient of $\|\hat\w_0\|$ in the second term is at most $1/2$ and can be absorbed into the left-hand side of \eqref{eq:hatw-int-bound}. For the final term, first suppose $\mu_1\ge\mu_0$. Then%

\begin{align*}
\frac{\bar\mu_0}{\mu_0(1+\mu_0/\bar\mu_1)}\frac{\bop{\hat{\bdelta}_1+\r_1}}{\mu_1}\lesssim \kappa_0\brac{\frac{\delta_1\kappa_1^{1/2}\bbrac{\bop{\f_{1,i}^\star}+1}}{\sqrt{\mu_1}}+\frac{\kappa_1^2 r^{3/2}\upsilon_1^2q_{r,N}^2}{\mu_1}}.
\end{align*}
If $\mu_1<\mu_0$, then%

\begin{align*}
\frac{\bar\mu_0}{\mu_0(1+\mu_0/\bar\mu_1)}\frac{\bop{\hat{\bdelta}_1+\r_1}}{\mu_1}\lesssim\kappa_0\kappa_1\brac{\frac{\delta_1\kappa_1^{1/2}\bbrac{\bop{\f_{1,i}^\star}+1}\sqrt{\mu_1}}{\mu_0}+\frac{\kappa_1^2 r^{3/2}\upsilon_1^2q_{r,N}^2}{\mu_0}}.
\end{align*}
We thus obtain the following bound:
\begin{align*}\op{\hat\w_0}\lesssim\kappa^{5/2}\brac{\frac{\delta_0\bbrac{\bop{\f_{0,i}^\star}+1}}{\sqrt{\mu_0}}+\frac{\delta_1\bbrac{\bop{\f_{1,i}^\star}+1}}{\sqrt{\mu_1}}}+ \underbrace{\frac{\kappa^4r^{3/2}\upsilon^2q_{r,N}^2}{\mu_0+\mu_1}}_{\epsilon_0}.
\end{align*}
On the other hand, recall that
\begin{align*}
\Base=\kappa^{1/2}q_{r,N}\frac{(\upsilon_0\sqrt{\mu_0}+\upsilon_1\sqrt{\mu_1})}{\mu_0+\mu_1}.
\end{align*}
Let $j\in\argmax_{k\in\{0,1\}}\upsilon_k$. The SNR for view $j$ implies
\[
\frac{\kappa^4r^{3/2}\upsilon^2q_{r,N}^2/(\mu_0+\mu_1)}{\Base}
\lesssim
\frac{\kappa^{7/2}r^{3/2}\upsilon_jq_{r,N}}{\sqrt{\mu_j}}
\le C\varepsilon_{\rm rem},
\]
so the last term is at most $C\varepsilon_{\rm rem}\Base$.%

\subsection{Proof of \Cref{lem:ideal-error-concen-gaussian}}\label{pf-lem:ideal-error-concen-gaussian}
\begin{proof}
For each $i\in\calI$,
\[
\bar\f_{0,i}^\infty-\f_{0,i}^\star
=
(\bLambda_0^\star+\bLambda_1^\star)^{-1}\bbrac{\bB_{0}^{\star\top}\e_{0,i}+\bB_{1}^{\star\top}\e_{1,i}}.
\]
Hence $\bar\f_{0,i}^\infty-\f_{0,i}^\star$ is Gaussian with covariance
\[
\bar\bSigma:=
(\bLambda_0^\star+\bLambda_1^\star)^{-1}\bbrac{\bB_{0}^{\star\top}\bSigma_0\bB_{0}^{\star}+\bB_{1}^{\star\top}\bSigma_1\bB_{1}^{\star}}(\bLambda_0^\star+\bLambda_1^\star)^{-1}.
\]
Writing $\bar\f_{0,i}^\infty-\f_{0,i}^\star=\bar\bSigma^{1/2}\z_i$ with $\z_i\stackrel{\mathrm{i.i.d.}}{\sim}N_r({\bzero},\bI_r)$, we obtain
\[
\EE\fro{\bar\bF_{0,\calI}^\infty-\bF_{0,\calI}^\star}^2
=
|\calI|\,\textsf{Tr}(\bar\bSigma).
\]
Moreover, each centered quadratic form $\z_i^\top\bar\bSigma\z_i-\textsf{Tr}(\bar\bSigma)$ is sub-exponential with $\psi_1$ norm of order $\fro{\bar\bSigma}$ by Hanson--Wright inequality. %
Applying Bernstein's inequality to the sum over $i\in\calI$ yields
\[
\ab{\frac{1}{|\calI|}\fro{\bar\bF_{0,\calI}^\infty-\bF_{0,\calI}^\star}^2-\textsf{Tr}(\bar\bSigma)}
\le C\fro{\bar\bSigma}\left\{
\sqrt{\frac{\log(e|\calI|)}{|\calI|}}
+\frac{\log(e|\calI|)}{|\calI|}\right\}
\]
with probability at least $1-C|\calI|^{-10}$. Since $\log(e|\calI|)/|\calI|\le1$, the second term can be absorbed into the first. Also, $\bar\bSigma$ is positive semidefinite, so $\fro{\bar\bSigma}\le\textsf{Tr}(\bar\bSigma)$, giving the claimed multiplicative bound.%

\end{proof}

\subsection{Proof of \Cref{lem:wt-bar-bound-gaussian}}\label{pf-lem:wt-bar-bound-gaussian}
\begin{proof}
We follow the proof of \Cref{lem:wt-bar-bound} with necessary modifications.
The optimality condition of $\bbrac{\check\f_{0,i}^{\gamma},\check\f_{1,i}^{\gamma}}$ yields that
\begin{align}\label{eq:opt-cond-gaussian}
\begin{cases}
\bLambda_{0}^\star\check\f_{0,i}^\gamma-\bB_0^{\star\top}\x_{0,i}+\gamma\check \s^\gamma =0\\
\bLambda_{1}^\star\check\f_{1,i}^\gamma-\bB_1^{\star\top}\x_{1,i}-\gamma\check \s^\gamma =0
\end{cases},\qquad \check \s^\gamma\in \begin{cases}
\ebrac{\frac{\check\f_{0,i}^\gamma-\check\f_{1,i}^\gamma}{\op{\check\f_{0,i}^\gamma-\check\f_{1,i}^\gamma}}}, & \check\f_{0,i}^\gamma-\check\f_{1,i}^\gamma\ne 0\\
\ebrac{\z\in\RR^r:\op{\z}\le 1}, & \check\f_{0,i}^\gamma-\check\f_{1,i}^\gamma=0
\end{cases}.
\end{align}
The optimality condition of $\bbrac{\bar\f_{0,i}^{\gamma},\bar\f_{1,i}^{\gamma}}$ yields that
\begin{align}\label{eq:ideal-opt-cond-gaussian}
\begin{cases}
\bLambda_{0}^\star\bar\f_{0,i}^\gamma-\bB_0^{\star\top}\x_{0,i}+\gamma\bar \s^\gamma =0\\
\bLambda_{1}^\star\bar\f_{1,i}^\gamma-\bB_1^{\star\top}\bar\x_{1,i}-\gamma\bar \s^\gamma =0
\end{cases},\qquad \bar \s^\gamma\in \begin{cases}
\ebrac{\frac{\bar\f_{0,i}^\gamma-\bar\f_{1,i}^\gamma}{\op{\bar\f_{0,i}^\gamma-\bar\f_{1,i}^\gamma}}}, & \bar\f_{0,i}^\gamma-\bar\f_{1,i}^\gamma\ne 0\\
\ebrac{\z\in\RR^r:\op{\z}\le 1}, & \bar\f_{0,i}^\gamma-\bar\f_{1,i}^\gamma=0
\end{cases}.
\end{align}
Define $\meta = \f_{0,i}^\star - \f_{1,i}^\star$ and let $\w_k = \check{\f}_{k,i}^\gamma - \bar{\f}_{k,i}^\gamma$ for $k\in\ebrac{0,1}$. By symmetry, we shall focus on the bound for $\op{\w_0}$.
From the target factor equations in \eqref{eq:opt-cond-gaussian} and \eqref{eq:ideal-opt-cond-gaussian}, we can obtain that
\begin{align}\label{eq:w0-exp-gaussian}
\w_0 &= -\gamma (\bLambda_{0}^\star)^{-1} \v,
\end{align}
where $\v := \check{\s}^\gamma - \bar{\s}^\gamma$ with $\|\v\| \leq 2$. We thereby get that
\begin{align}\label{eq:w-bound-gamma-gaussian}
\|\w_0\| \leq \gamma \|(\bLambda_{0}^\star)^{-1}\|\|\v\| \leq \frac{2\gamma}{\mu_0}.
\end{align}
Consider the source factor equations in \eqref{eq:opt-cond-gaussian} and \eqref{eq:ideal-opt-cond-gaussian}, from which we arrive at
\begin{align}\label{eq:source-diff-gaussian}
\bLambda_{1}^\star \w_1 -\bB_1^{\star\top}(\x_{1,i}-\bar\x_{1,i})- \gamma \v= 0.
\end{align}
From (\ref{eq:w0-exp-gaussian}) and (\ref{eq:source-diff-gaussian}) we obtain $\w_1 = -(\bLambda_{1}^\star )^{-1}\sqbrac{\bLambda_{0}^\star \w_0-\bB_1^{\star\top}(\x_{1,i}-\bar\x_{1,i})}$.
Define $\u:= (\check{\f}_{0,i}^\gamma - \check{\f}_{1,i}^\gamma) - (\bar{\f}_{0,i}^\gamma - \bar{\f}_{1,i}^\gamma) = \w_0 - \w_1$. Then we have
\begin{align}\label{eq:u-expansion-gaussian}
\u &= \w_0 + (\bLambda_{1}^\star )^{-1}\sqbrac{\bLambda_{0}^\star \w_0-\bB_1^{\star\top}(\x_{1,i}-\bar\x_{1,i})}\notag\\
&= \w_0 + (\bLambda_{1}^\star )^{-1}\sqbrac{\bLambda_{0}^\star \w_0-\bLambda_{1}^\star(\f_{1,i}^\star-\f_{0,i}^\star)}.
\end{align}
Notice that the sub-gradient difference satisfies $\v^\top \u \geq 0$. Substituting $\v = -\frac{1}{\gamma} \bLambda_{0}^\star \w_0$ we obtain that $\w^\top_0 \bLambda_{0}^\star \u \leq 0 $. Combined with \eqref{eq:u-expansion-gaussian}, we thereby get $\w^\top_0 \bLambda_{0}^\star \left[\w_0 + (\bLambda_{1}^\star)^{-1} \bLambda_{0}^\star \w_0 + \meta \right] \leq 0$.
This implies that
\begin{align*}
\left( \mu_0 + \frac{\mu_0^2}{\bar{\mu}_1} \right) \|\w_0\|^2 \leq \w^\top_0 \left( \bLambda_{0}^\star + \bLambda_{0}^\star (\bLambda_{1}^\star)^{-1} \bLambda_{0}^\star \right) \w_0\leq -\w^\top_0 \bLambda_{0}^\star \meta \le \bar\mu_0\|\w_0\| \|\meta\| .
\end{align*}
We thus get
\begin{align}\label{eq:w-bound-eta-gaussian}
\|\w_0\| \leq \frac{\bar{\mu}_0 \bar{\mu}_1}{\mu_0 \bar{\mu}_1 + \mu_0^2} \|\meta\|.
\end{align}
Combining (\ref{eq:w-bound-gamma-gaussian}) and (\ref{eq:w-bound-eta-gaussian}) we arrive at the desired result.
\end{proof}

\subsection{Proof of \Cref{lem:bar-gamma-inf-bound-gaussian}}\label{pf-lem:bar-gamma-inf-bound-gaussian}
\begin{proof}
Consider $\gamma\ge 0$ such that $\bar\f_{0,i}^\gamma=\bar\f_{1,i}^\gamma= \bar\f_{0,i}^\infty=(\bLambda_0^\star+\bLambda_1^\star)^{-1}\brac{\bB_{0}^{\star\top}\x_{0,i}+\bB_{1}^{\star\top}\bar\x_{1,i}}$. From \eqref{eq:ideal-opt-cond-gaussian}, we get
\begin{align*}
2\gamma\bar\s^\gamma&=\bB_{0}^{\star\top}\x_{0,i}-\bB_{1}^{\star\top}\bar\x_{1,i}+\bLambda_{1}^\star\bar\f_{0,i}^\infty-\bLambda_{0}^\star\bar\f_{0,i}^\infty\\
&=\bB_{0}^{\star\top}\x_{0,i}-\bB_{1}^{\star\top}\bar\x_{1,i}+(\bLambda_{1}^\star-\bLambda_{0}^\star)(\bLambda_0^\star+\bLambda_1^\star)^{-1}\bbrac{\bB_{0}^{\star\top}\x_{0,i}+\bB_{1}^{\star\top}\bar\x_{1,i}}\\
&=\sqbrac{(\bLambda_{1}^\star-\bLambda_{0}^\star)(\bLambda_0^\star+\bLambda_1^\star)^{-1}+\bI}\bB_{0}^{\star\top}\x_{0,i}
+\sqbrac{(\bLambda_{1}^\star-\bLambda_{0}^\star)(\bLambda_0^\star+\bLambda_1^\star)^{-1}-\bI}\bB_{1}^{\star\top}\bar\x_{1,i}.
\end{align*}
We get that $\bar\s^\gamma ={ \gamma}^{-1}\sqbrac{\bLambda_{1}^\star\bbrac{\bLambda_{0}^\star+\bLambda_{1}^\star}^{-1}\bB_{0}^{\star\top}\x_{0,i}-\bLambda_{0}^\star\bbrac{\bLambda_{0}^\star+\bLambda_{1}^\star}^{-1}\bB_{1}^{\star\top}\bar\x_{1,i}}$.
Define the threshold
\[
\gamma^\star:=\op{\bLambda_{1}^\star\bbrac{\bLambda_{0}^\star+\bLambda_{1}^\star}^{-1}\bB_{0}^{\star\top}\x_{0,i}-\bLambda_{0}^\star\bbrac{\bLambda_{0}^\star+\bLambda_{1}^\star}^{-1}\bB_{1}^{\star\top}\bar\x_{1,i}}.
\]
We conclude that $\bar\f_{0,i}^\gamma-\bar\f_{1,i}^\gamma=0$ if $\gamma\ge \gamma^\star$. Next we consider $\gamma$ such that $\bar\f_{0,i}^\gamma-\bar\f_{1,i}^\gamma\ne 0$.
From \eqref{eq:ideal-opt-cond-gaussian} we obtain that
\[
\bar\f_{0,i}^\gamma-\bar\f_{1,i}^\gamma=\bbrac{\bLambda_{1}^\star}^{-1}\bB_{1}^{\star\top}\bar\x_{1,i}-\bbrac{\bLambda_{0}^\star}^{-1}\bB_{0}^{\star\top}\x_{0,i}-\gamma\sqbrac{\bbrac{\bLambda_{0}^\star}^{-1}+\bbrac{\bLambda_{1}^\star}^{-1}}\frac{\bar\f_{0,i}^\gamma-\bar\f_{1,i}^\gamma}{\op{\bar\f_{0,i}^\gamma-\bar\f_{1,i}^\gamma}}.
\]
The same deterministic argument as in the proof of \Cref{lem:bar-gamma-inf-bound} therefore yields
\[
\op{\bar\f_{0,i}^\gamma-\bar\f_{0,i}^\infty}
\le
\frac{\bar\mu_{1}}{\mu_0+\mu_1}\brac{\frac{1}{\mu_0}+\frac{1}{\mu_1}}\brac{\bar\gamma_i-\gamma}_+.
\]

It remains to prove the $X_r$-tail bound. Write
\[
a_\gamma:=\gamma\,\lambda_{\min}(\bM_\Lambda).
\]
Notice that
\[
\bar\gamma_i
\overset{d}{=}
\lambda_{\min}^{-1}(\bM_\Lambda)\op{\bSigma_V^{1/2}\z_i},
\qquad
\z_i\sim N_r({\bzero},\bI_r).
\]
Therefore,
\[
\brac{\EE\bop{\bar\f_{0,i}^\gamma-\bar\f_{0,i}^\infty}^{2}}^{1/2}
\le
\frac{\bar\mu_{1}}{\mu_0+\mu_1}\brac{\frac{1}{\mu_0}+\frac{1}{\mu_1}}
\lambda_{\min}^{-1}(\bM_\Lambda)
\brac{\EE\brac{\op{\bSigma_V^{1/2}\z_i}-a_\gamma}_+^2}^{1/2}.
\]
Since
\[
\op{\bSigma_V^{1/2}\z_i}\le \sqrt{\op{\bSigma_V}}\,X_r
\]
almost surely, we obtain
\[
\brac{\EE\brac{\op{\bSigma_V^{1/2}\z_i}-a_\gamma}_+^2}^{1/2}
\le
\sqrt{\op{\bSigma_V}}\,
\Psi_r \left(\frac{a_\gamma}{\sqrt{\op{\bSigma_V}}}\right).
\]
Hence
\[
\brac{\EE\bop{\bar\f_{0,i}^\gamma-\bar\f_{0,i}^\infty}^{2}}^{1/2}
\le
\frac{\bar\mu_{1}}{\mu_0+\mu_1}\brac{\frac{1}{\mu_0}+\frac{1}{\mu_1}}
\frac{\sqrt{\op{\bSigma_V}}}{\lambda_{\min}(\bM_\Lambda)}
\Psi_r \left(
\frac{\gamma\,\lambda_{\min}(\bM_\Lambda)}{\sqrt{\op{\bSigma_V}}}
\right).
\]
Finally,
\[
\lambda_{\min}(\bM_\Lambda)
\ge
\frac{1}{\bar\mu_0}+\frac{1}{\bar\mu_1}
\ge
\kappa^{-1}\brac{\frac{1}{\mu_0}+\frac{1}{\mu_1}},
\]
so
\[
\brac{\frac{1}{\mu_0}+\frac{1}{\mu_1}}\lambda_{\min}^{-1}(\bM_\Lambda)\le \kappa.
\]
Substituting this into the previous result yields
\[
\brac{\EE\bop{\bar\f_{0,i}^\gamma-\bar\f_{0,i}^\infty}^{2}}^{1/2}
\le
\kappa\,
\frac{\bar\mu_{1}}{\mu_0+\mu_1}\,
\sqrt{\op{\bSigma_V}}\,
\Psi_r \left(
\frac{\gamma\,\lambda_{\min}(\bM_\Lambda)}{\sqrt{\op{\bSigma_V}}}
\right),
\]
as claimed.
\end{proof}

\subsection{Proof of \Cref{lem:est-loadings-bound-gaussian}}\label{pf-lem:est-loadings-bound-gaussian}
\begin{proof}
For each fixed $i\in\calI$, the optimality conditions of $(\hat\f_{0,i}^{\gamma},\hat\f_{1,i}^{\gamma})$ and $(\check\f_{0,i}^{\gamma},\check\f_{1,i}^{\gamma})$ are
\begin{align}\label{eq:hat-check-opt-cond-gaussian}
\hat\bLambda_{k}\hat\f_{k,i}^\gamma-\hat\bB_k^{\top}\x_{k,i}+(-1)^k\gamma\hat \s^\gamma=0,\qquad \forall k\in\ebrac{0,1},\notag\\
\bLambda_{k}^\star\check\f_{k,i}^\gamma-\bB_k^{\star\top}\x_{k,i}+(-1)^k\gamma\check \s^\gamma=0,\qquad \forall k\in\ebrac{0,1}.
\end{align}
Set $\hat\w_k:=\hat\f_{k,i}^{\gamma}-\check\f_{k,i}^{\gamma}$ and
\[
\hat{\bdelta}_{k}:=\bbrac{\hat\bLambda_{k}-\bLambda_{k}^\star}\hat\f_{k,i}^\gamma-\bbrac{\hat\bB_k^{\top}-\bB_k^{\star\top}}\x_{k,i}.
\]
Repeating the algebra from the proof of \Cref{lem:est-loadings-bound} gives
\begin{align}\label{eq:hatw-int-bound-gaussian}
\op{\hat\w_0}\le \sqrt{\frac{\bop{\hat{\bdelta}_0}\bop{\hat{\bdelta}_1}}{\mu_0\mu_1\brac{1+\mu_0/\bar\mu_1}}}+2\brac{\frac{1+\bar\mu_0/\mu_1}{1+\mu_0/\bar\mu_1}}\frac{\bop{\hat{\bdelta}_0}}{\mu_0}+\frac{\bar\mu_0}{\mu_0(1+\mu_0/\bar\mu_1)}\frac{\bop{\hat{\bdelta}_1}}{\mu_1}.
\end{align}
We therefore only need a high-probability bound on $\hat{\bdelta}_k$. As in the original appendix, define the auxiliary lemma below.

\begin{lemma}\label{lem:est-B-grad-diff-bound-gaussian}
Under model \eqref{eq:linear-model}, let $\hat\bB_k$ be an estimate of $\bB_k^\star$. For any $\f\in\RR^{r}$ (possibly depend on $\bX$), there exists some universal constant $C>0$ such that with probability at least %
$1-CN^{-10}$%
,
\begin{align*}
&\op{\bbrac{\hat\bLambda_{k}-\bLambda_{k}^\star}\f-\bbrac{\hat\bB_k^{\top}-\bB_k^{\star\top}}\x_{k,i}}\\
&\le C\delta_k\sqbrac{\bop{\bSigma_{k}^{1/2}}\sqrt{r+\log N}+(\op{\bB_k^\star}+\delta_k)\op{\f} +\op{\bB_k^\star}\op{\f-\f_{k,i}^\star}}.
\end{align*}
\end{lemma}
\begin{proof}
The proof is similar to that of \Cref{lem:est-B-grad-diff-bound}. We start with the decomposition
\begin{align*}
&{\bbrac{\hat\bLambda_{k}-\bLambda_{k}^\star}\f-\bbrac{\hat\bB_k^{\top}-\bB_k^{\star\top}}\x_{k,i}}\\
&=\bbrac{\hat\bB_{k}-\bB_{k}^\star}^\top\bbrac{\hat\bB_{k}-\bB_{k}^\star}\f+\bB_{k}^{\star\top}\bbrac{\hat\bB_{k}-\bB_{k}^\star}\f\\
&\quad+\bbrac{\hat\bB_{k}-\bB_k^\star}^\top \bB_{k}^\star\brac{\f-\f_{k,i}^\star}+\bbrac{\hat\bB_{k}-\bB_k^\star}^\top \bbrac{\bB_{k}^\star\f_{k,i}^\star-\x_{k,i}}.
\end{align*}
The first three terms are bounded deterministically by
\[
\delta_k^2\op{\f},\qquad
\delta_k\op{\bB_k^\star}\op{\f},\qquad
\delta_k\op{\bB_k^\star}\op{\f-\f_{k,i}^\star}.
\]
For the last term, write $\e_{k,i}=\x_{k,i}-\bB^\star_{k}\f_{k,i}^\star\overset{d}{=}\bSigma_k^{1/2}\z_{k,i}$ with $\z_{k,i}\sim N_{d_k}({\bzero},\bI_{d_k})$. Since $\hat\bB_k$ is independent of $\x_{k,i}$ on $\calI$,
\[
\bbrac{\hat\bB_{k}-\bB_k^\star}^\top\bbrac{\bB^\star_{k}\f_{k,i}^\star-\x_{k,i}}
\sim
N_r \brac{{\bzero},\bbrac{\hat\bB_{k}-\bB_k^\star}^\top\bSigma_{k}\bbrac{\hat\bB_{k}-\bB_k^\star}}.
\]
Gaussian concentration therefore yields
\[
\op{\bbrac{\hat\bB_{k}-\bB_k^\star}^\top\bbrac{\bB^\star_{k}\f_{k,i}^\star-\x_{k,i}}}
\lesssim
\delta_k\op{\bSigma_{k}^{1/2}}\sqrt{r+\log N}
\]
with probability at least %
$1-CN^{-10}$%
. Collecting the pieces proves the claim.
\end{proof}

Apply \Cref{lem:est-B-grad-diff-bound-gaussian} with $\f=\hat\f_{k,i}^{\gamma}$. On the event of that lemma and the event in assumption (i),
\begin{align*}
\op{\hat{\bdelta}_k}
&\le C\delta_k\sqbrac{\op{\bSigma_{k}^{1/2}}\sqrt{r+\log N}+(\op{\bB_k^\star}+\delta_k)\bop{\hat\f^{\gamma}_{k,i}} +\op{\bB_k^\star}\bop{\hat\f^{\gamma}_{k,i}-\f_{k,i}^\star}}\\
&\lesssim \delta_k\sqbrac{\op{\bSigma_{k}^{1/2}}\sqrt{r+\log N}+\op{\bB_k^\star}\bbrac{\bop{\f_{k,i}^\star}+1}}
\lesssim
\delta_k\brac{\bop{\f_{k,i}^\star}+1}\sqrt{\bar\mu_k},
\end{align*}
where in the last step we used $\delta_k\le c_B$, $\op{\bB_k^\star}\asymp\sqrt{\bar\mu_k}$, and the signal-to-noise condition $\lambda_{k,1}^\star/\bop{\bSigma_k}\gtrsim (r+\log N)/(\bop{\f^\star_{k,i}}^2+1)$. Substituting this into \eqref{eq:hatw-int-bound-gaussian}, using $\sqrt{ab}\le a+b$, and bounding the deterministic coefficients by powers of $\kappa$ through
\[
\frac{\bar\mu_k}{\mu_k}\lesssim \kappa,
\qquad
\frac{1+\bar\mu_0/\mu_1}{1+\mu_0/\bar\mu_1}\lesssim \kappa^2,
\qquad
\frac{\bar\mu_0}{\mu_0(1+\mu_0/\bar\mu_1)}\lesssim \kappa,
\]
we obtain
\[
\op{\hat\w_0}
\lesssim
\kappa^{5/2}\brac{\frac{\delta_0(\bop{\f_{0,i}^\star}+1)}{\sqrt{\mu_0}}+\frac{\delta_1(\bop{\f_{1,i}^\star}+1)}{\sqrt{\mu_1}}}.
\]
The same argument with the roles of the two studies exchanged yields the identical bound for $\hat\w_1$, which proves the lemma.
\end{proof}

\subsection{Proof of \Cref{lem:est-loadings-bound-gaussian-GL}}\label{pf-lem:est-loadings-bound-gaussian-GL}
\begin{proof}
The SNR assumption implies $\max_kR_{{\sf G},k}\le c$. By \Cref{lem:brevef-coarse-gaussian}, with probability at least %
$1-CN^{-10}$%
,
\[
\max_{\gamma\in\calG\cup\{\infty\}}\max_{i\in\calI}\max_{k=0,1}
\op{\breve\f_{k,i}^{\gamma}-\f_{0,i}^\star}
\le \max_kR_{{\sf G},k}.
\]
Fix $i\in\calI$ and finite $\gamma\in\calG$. The optimality conditions of $(\breve\f_{0,i}^{\gamma},\breve\f_{1,i}^{\gamma})$ and $(\bar \f_{0,i}^{\gamma},\bar\f_{1,i}^{\gamma})$ yield
\begin{align}\label{eq:hat-check-opt-cond-gaussian-GL}
\hat\bLambda_{k}\breve\f_{k,i}^\gamma-\hat\bB_k^{\top}\breve\x_{k,i}+(-1)^k\gamma\breve \s^\gamma=0,\qquad \forall k\in\ebrac{0,1},\notag\\
\bLambda_{k}^\star\bar\f_{k,i}^\gamma-\bB_k^{\star\top}\bar\x_{k,i}+(-1)^k\gamma\bar \s^\gamma=0,\qquad \forall k\in\ebrac{0,1}.
\end{align}
Set $\breve\w_k:=\breve\f_{k,i}^{\gamma}-\bar\f_{k,i}^{\gamma}$ and
\[
\breve{\bdelta}_{k}:=\bbrac{\hat\bLambda_{k}-\bLambda_{k}^\star}\bbrac{\breve\f_{k,i}^\gamma-\f_{0,i}^\star}-\bbrac{\hat\bB_k^{\top}-\bB_k^{\star\top}}\e_{k,i}.
\]
Repeating the algebra in the proof of \Cref{lem:est-loadings-bound-gaussian} but with no Taylor remainder term gives
\begin{align}\label{eq:hatw-int-bound-gaussian-GL}
\op{\breve\w_0}\le \sqrt{\frac{\bop{\breve{\bdelta}_0}\bop{\breve{\bdelta}_1}}{\mu_0\mu_1\brac{1+\mu_0/\bar\mu_1}}}+2\brac{\frac{1+\bar\mu_0/\mu_1}{1+\mu_0/\bar\mu_1}}\frac{\bop{\breve{\bdelta}_0}}{\mu_0}+\frac{\bar\mu_0}{\mu_0(1+\mu_0/\bar\mu_1)}\frac{\bop{\breve{\bdelta}_1}}{\mu_1}.
\end{align}
On the same event,
\begin{align*}
\op{\breve{\bdelta}_k}
&\le \op{\hat\bLambda_k-\bLambda_k^\star}\,\op{\breve\f_{k,i}^{\gamma}-\f_{0,i}^\star}
+\op{\bbrac{\hat\bB_k-\bB_k^\star}^{\top}\e_{k,i}}\\
&\le \brac{2\op{\bB_k^\star}\delta_k+\delta_k^2}R_{{\sf G},k}
+\op{\bbrac{\hat\bB_k-\bB_k^\star}^{\top}\e_{k,i}}.
\end{align*}
Because $(\hat\bB_0,\hat\bB_1)$ is independent of $\e_{k,i}$ on $\calI$ and $\e_{k,i}\sim N_{d_k}({\bzero},\bSigma_k)$, Gaussian concentration gives
\[
\op{\bbrac{\hat\bB_k-\bB_k^\star}^{\top}\e_{k,i}}
\lesssim
\delta_k\op{\bSigma_k^{1/2}}\sqrt{r+\log N}
\]
with probability at least %
$1-CN^{-10}$%
. Using $\op{\bB_k^\star}\asymp\sqrt{\bar\mu_k}$, $\delta_k\le c_B(1\wedge\op{\bB_k^\star})$, and $\lambda_{k,1}^\star/\bop{\bSigma_k}\gtrsim r+\log N$, we obtain
\[
\op{\breve{\bdelta}_k}\lesssim \delta_k\sqrt{\bar\mu_k},
\qquad k\in\ebrac{0,1}.
\]
Substituting this bound into \eqref{eq:hatw-int-bound-gaussian-GL} and using $\bar\mu_k/\mu_k\lesssim \kappa$ and $\sqrt{ab}\le a+b$ yields
\[
\op{\breve\w_0}
\lesssim
\kappa^{5/2}\brac{\frac{\delta_0}{\sqrt{\mu_0}}+\frac{\delta_1}{\sqrt{\mu_1}}}.
\]
The same argument with the roles of the two studies exchanged gives the identical bound for $\breve\w_1$, uniformly over the finite grid. For $\gamma=\infty$, set
\[
\bA:=\bLambda_0^\star+\bLambda_1^\star,
\qquad
\hat\bA:=\hat\bLambda_0+\hat\bLambda_1,
\qquad
\bD_k:=\hat\bB_k-\bB_k^\star,
\]
and, for $i\in\calI$,
\[
\s_i:=\sum_{k=0}^1\bB_k^{\star\top}\e_{k,i},
\qquad
\Delta\s_i:=\sum_{k=0}^1\bD_k^\top\e_{k,i}.
\]
The pooled closed forms and the resolvent identity give the exact decomposition
\[
\breve\f_{0,i}^\infty-\bar\f_{0,i}^\infty
=
\hat\bA^{-1}\Delta\s_i
-\hat\bA^{-1}(\hat\bA-\bA)\bA^{-1}\s_i.
\]
The left-hand side is also
$\breve\f_{1,i}^\infty-\bar\f_{1,i}^\infty$. Assumption (ii) implies
\[
\bop{\bA^{-1}}\lesssim(\mu_0+\mu_1)^{-1},
\qquad
\bop{\hat\bA^{-1}}\lesssim(\mu_0+\mu_1)^{-1},
\qquad
\bop{\hat\bA-\bA}
\lesssim\sum_{k=0}^1\sqrt{\bar\mu_k}\,\delta_k.
\]
Conditionally on the nuisance estimates, Gaussian concentration and a union bound over $i\in\calI$ yield
\[
\max_i\bop{\bD_k^\top\e_{k,i}}
\lesssim\delta_k\bop{\bSigma_k^{1/2}}\sqrt{r+\log N},
\qquad
\max_i\bop{\bB_k^{\star\top}\e_{k,i}}
\lesssim\sqrt{\bar\mu_k}\bop{\bSigma_k^{1/2}}\sqrt{r+\log N}.
\]
By assumption (iii),
\(\bop{\bSigma_k^{1/2}}\sqrt{r+\log N}
\lesssim\sqrt{\mu_k/\kappa_k}\). Hence
\[
\max_i\bop{\Delta\s_i}
\lesssim\sum_{k=0}^1\delta_k\sqrt{\mu_k/\kappa_k},
\qquad
\max_i\bop{\s_i}\lesssim\mu_0+\mu_1.
\]
Substitution into the exact decomposition gives
\[
\max_{i\in\calI}
\bop{\breve\f_{k,i}^\infty-\bar\f_{k,i}^\infty}
\lesssim
\sqrt\kappa\sum_{j=0}^1\frac{\delta_j}{\sqrt{\mu_j}}
\le
\kappa^{5/2}\sum_{j=0}^1\frac{\delta_j}{\sqrt{\mu_j}},
\qquad k\in\{0,1\}.
\]
\end{proof}

\subsection{Proof of \Cref{lem:G-L-variance-average-gaussian}}\label{pf-lem:G-L-variance-average-gaussian}
\begin{proof}
For each $i\in\calI$, set
\[
\u_{0,i}:=(\bLambda_0^\star)^{-1}\bB_0^{\star\top}\x_{0,i},
\qquad
\u_{1,i}:=(\bLambda_1^\star)^{-1}\bB_1^{\star\top}\bar\x_{1,i},
\qquad
\v_i:=\u_{0,i}-\u_{1,i},
\]
and define
\[
\bM:=(\bLambda_0^\star)^{-1}+(\bLambda_1^\star)^{-1},
\qquad
\bA:=(\bLambda_0^\star+\bLambda_1^\star)^{-1}\bLambda_1^\star.
\]
Define the map $T_\gamma:\RR^r\to\RR^r$ by
\[
T_\gamma(\v_i)
:=\d_i^\gamma=\bar\f_{0,i}^\gamma-\bar\f_{1,i}^\gamma
=
\arg\min_{\d\in\RR^r}\ebrac{\frac12(\d-\v_i)^\top\bM^{-1}(\d-\v_i)+\gamma\op{\d}},
\]
we have
\[
\bar\f_{0,i}^\gamma-\bar\f_{0,i}^\infty
=
\bA\d_i^\gamma.
\]
We first show that $T_\gamma$ is nonexpansive in the $\bM^{-1}$-norm. Let $\v,\v'\in\RR^r$. By the optimality condition, there exist $\s\in\partial\op{T_\gamma(\v)}$ and $\s'\in\partial\op{T_\gamma(\v')}$ such that
\[
\bM^{-1}\brac{\v-T_\gamma(\v)}=\gamma\s,
\qquad
\bM^{-1}\brac{\v'-T_\gamma(\v')}=\gamma\s'.
\]
Subtracting the two equations and using monotonicity of $\partial\op{\cdot}$, we obtain
\[
0\le \left\langle T_\gamma(\v)-T_\gamma(\v'),\,\s-\s'\right\rangle
=\gamma^{-1}\left\langle T_\gamma(\v)-T_\gamma(\v'),\,\bM^{-1}\brac{\v-\v'}-\bM^{-1}\brac{T_\gamma(\v)-T_\gamma(\v')}\right\rangle.
\]
Hence
\[
\op{T_\gamma(\v)-T_\gamma(\v')}_{\bM^{-1}}
\le
\op{\v-\v'}_{\bM^{-1}}.
\]
Now define $h_\gamma(\v):=\op{\bA T_\gamma(\v)}$. Then
\[
\ab{h_\gamma(\v)-h_\gamma(\v')}
\le
\op{\bA\brac{T_\gamma(\v)-T_\gamma(\v')}}
\le
\op{\bA\bM^{1/2}}\,\op{\v-\v'}_{\bM^{-1}}.
\]
Write $\v_i=\v_i^\star+\bSigma_V^{1/2}\z_i$, where $\z_i\stackrel{\mathrm{i.i.d.}}{\sim}N_r({\bzero},\bI_r)$. Therefore the map $\z\mapsto h_\gamma(\v_i^\star+\bSigma_V^{1/2}\z)$ is Lipschitz with constant
\[
\tau_{{\sf G}}
:=
\op{\bA\bM^{1/2}}\,\op{\bM^{-1/2}\bSigma_V^{1/2}}.
\]
Since
\[
\op{\bA}\le \frac{\bar\mu_1}{\mu_0+\mu_1},
\qquad
\lambda_{\max}(\bM)\le \frac1{\mu_0}+\frac1{\mu_1},
\qquad
\lambda_{\min}(\bM)\ge \frac1{\bar\mu_0}+\frac1{\bar\mu_1},
\]
we get
\[
\tau_{{\sf G}}
\le
\frac{\bar\mu_1}{\mu_0+\mu_1}
\sqrt{\frac{1/\mu_0+1/\mu_1}{1/\bar\mu_0+1/\bar\mu_1}}
\sqrt{\op{\bSigma_V}}
\lesssim
\sqrt{\kappa}\,\frac{\bar\mu_1}{\mu_0+\mu_1}\sqrt{\op{\bSigma_V}}.
\]
Consequently
\[
\textsf{Avg}_{\calI}
:=
\sqrt{\kappa\,\op{\bSigma_V}}\,
\frac{\bar\mu_1}{\mu_0+\mu_1}\,
\sqrt{\frac{\log\brac{\ab{\calG}/\alpha}}{n_{*}}}
\]
is an upper bound for $\tau_{{\sf G}}\sqrt{\frac{\log\brac{\ab{\calG}/\beta}}{n_{*}}}$ up to a universal multiplicative constant, and
\[
G_\gamma\equiv G_\gamma(\z_1,\ldots,\z_{n_{*}}):=
\brac{\frac{1}{n_{*}}\sum_{i\in\calI}h_\gamma(\v_i^\star+\bSigma_V^{1/2}\z_i)^2}^{1/2}=
\frac{1}{\sqrt{n_{*}}}\fro{\bar\bF_{0,\calI}^{\gamma}-\bar\bF_{0,\calI}^{\infty}}
\]
is $C\tau_{{\sf G}}/\sqrt{n_{*}}$-Lipschitz on $\RR^{n_{*}r}$. By Gaussian concentration, for every $t>0$,
\[
\PP\brac{G_\gamma\ge \EE G_\gamma+C\tau_{{\sf G}}\sqrt{\frac{t}{n_{*}}}}\le e^{-t},
\qquad
\PP\brac{G_\gamma\le \EE G_\gamma-C\tau_{{\sf G}}\sqrt{\frac{t}{n_{*}}}}\le e^{-t}.
\]
Integrating the two-sided tail bound gives
\begin{align*}
\EE\ab{G_\gamma-\EE G_\gamma}=\int_0^\infty \PP\brac{\ab{G_\gamma-\EE G_\gamma}\ge t}dt\lesssim \tau_{{\sf G}}n_{*}^{-1/2}.
\end{align*}
Let $m_\gamma$ be any median of $G_\gamma$, then by property of medians, $\EE\ab{G_\gamma-m_\gamma}\le \EE\ab{G_\gamma-\EE G_\gamma}$. Thus,
\[
\ab{\EE G_\gamma-m_\gamma}
\le \EE\ab{G_\gamma-m_\gamma}\le \EE\ab{G_\gamma-\EE G_\gamma}\lesssim
\tau_{{\sf G}} n_{*}^{-1/2}
\lesssim
\textsf{Avg}_{\calI}.
\]
Because $\beta<1/2$, the upper quantile satisfies $\SE_{\calI,\beta,{\sf G}}^{\mathrm{ideal}}(\gamma)\ge m_\gamma$, so
\[
\EE G_\gamma
\le
\SE_{\calI,\beta,{\sf G}}^{\mathrm{ideal}}(\gamma)
+
C\textsf{Avg}_{\calI}.
\]
Taking $t=\log\brac{\ab{\calG}/\beta}$ and combining the last two inequalities gives
\[
\frac{1}{\sqrt{n_{*}}}\fro{\bar\bF_{0,\calI}^{\gamma}-\bar\bF_{0,\calI}^{\infty}}
\le
\SE_{\calI,\beta,{\sf G}}^{\mathrm{ideal}}(\gamma)
+
C\textsf{Avg}_{\calI},
\qquad \forall \gamma\in\calG,
\]
with probability at least $1-\beta$. Finally, by Jensen's inequality,
\[
\EE G_\gamma
\le
\brac{\EE G_\gamma^2}^{1/2}
=
\brac{\frac{1}{n_*}\sum_{i\in\calI}\EE\bop{\bar\f_{0,i}^{\gamma}-\bar\f_{0,i}^{\infty}}^2}^{1/2},
\]
and the same quantile-to-mean comparison yields
\[
\SE_{\calI,\beta,{\sf G}}^{\mathrm{ideal}}(\gamma)
\le
\brac{\frac{1}{n_*}\sum_{i\in\calI}\EE\bop{\bar\f_{0,i}^{\gamma}-\bar\f_{0,i}^{\infty}}^2}^{1/2}
+
C\textsf{Avg}_{\calI}.
\]

\end{proof}

\subsection{Proof of \Cref{lem:G-L-hatV-overhead-bound}}\label{pf-lem:G-L-hatV-overhead-bound}
\begin{proof}
Define
\[
Z_{\gamma}:=\frac{1}{\sqrt{n_*}}\fro{\bar\bF_{0,\calI}^{\gamma}-\bar\bF_{0,\calI}^{\infty}},
\qquad
\breve Z_{\gamma}:=\frac{1}{\sqrt{n_*}}\fro{\breve\bF_{0,\calI}^{\gamma}-\breve\bF_{0,\calI}^{\infty}}.
\]
By triangle inequality,
\[
\ab{\breve Z_{\gamma}-Z_{\gamma}}
\le
\frac{1}{\sqrt{n_*}}\fro{\breve\bF_{0,\calI}^{\gamma}-\bar\bF_{0,\calI}^{\gamma}}
+
\frac{1}{\sqrt{n_*}}\fro{\breve\bF_{0,\calI}^{\infty}-\bar\bF_{0,\calI}^{\infty}}
\le
2\max_{\eta\in\{\gamma,\infty\}}\max_{i\in\calI}\bop{\breve\f_{0,i}^{\eta}-\bar\f_{0,i}^{\eta}}.
\]
By \Cref{lem:est-loadings-bound-gaussian-GL} with probability at least %
$1-CN^{-10}$%
,
\[
\sup_{\gamma\in\calG}\ab{\breve Z_{\gamma}-Z_{\gamma}}
\lesssim
\kappa^{5/2}\brac{\frac{\delta_0}{\sqrt{\mu_0}}+\frac{\delta_1}{\sqrt{\mu_1}}}.
\]
We need the following lemma to transfer the uniform bound on the random variable differences into that on the quantile differences.
\begin{lemma}[Approximate quantile stability]\label{lem:approx-quantile-stability}
Suppose random variables $X$ and $Y$ satisfy
\[
\PP\brac{\ab{X-Y}>\eta}\le \varepsilon
\]
for some $\eta\ge 0$ and $\varepsilon\in(0,1)$. Then for every $p\in(\varepsilon,1-\varepsilon)$,
\[
Q_{p-\varepsilon}(Y)-\eta
\le
Q_p(X)
\le
Q_{p+\varepsilon}(Y)+\eta.
\]
\end{lemma}

\begin{proof}
For every $t\in\RR$,
\[
\ebrac{Y\le t-\eta}\subseteq \ebrac{X\le t}\cup \ebrac{\ab{X-Y}>\eta},
\qquad
\ebrac{X\le t}\subseteq \ebrac{Y\le t+\eta}\cup \ebrac{\ab{X-Y}>\eta}.
\]
Hence
\[
F_Y(t-\eta)-\varepsilon
\le
F_X(t)
\le
F_Y(t+\eta)+\varepsilon,
\qquad \forall t\in\RR,
\]
where $F_X,F_Y$ are the distribution functions of $X,Y$. For the upper bound, set $t=Q_{p+\varepsilon}(Y)+\eta$. Then
\[
F_X(t)\ge F_Y \brac{Q_{p+\varepsilon}(Y)}-\varepsilon\ge p,
\]
so by the definition of $Q_p(X)$,
\[
Q_p(X)\le Q_{p+\varepsilon}(Y)+\eta.
\]
For the lower bound, if $t<Q_{p-\varepsilon}(Y)-\eta$, then $t+\eta<Q_{p-\varepsilon}(Y)$, and therefore
\[
F_Y(t+\eta)<p-\varepsilon.
\]
Thus
\[
F_X(t)\le F_Y(t+\eta)+\varepsilon<p.
\]
Since this holds for every $t<Q_{p-\varepsilon}(Y)-\eta$, we conclude that
\[
Q_p(X)\ge Q_{p-\varepsilon}(Y)-\eta.
\]
This proves the claim.
\end{proof}
Applying \Cref{lem:approx-quantile-stability} %
with the above uniform bound and a tail-error bound of $CN^{-10}$ absorbed into $\varepsilon_N$%
 yields the stated comparison for $\beta\in(\varepsilon_N,1-\varepsilon_N)$.
\end{proof}

\subsection{Proof of \Cref{lem:G-L-cov-overhead-bound}}\label{pf-lem:G-L-cov-overhead-bound}
\begin{proof}
For $k\in\ebrac{0,1}$, define
\[
\bA_k:=\bbrac{\hat\bB_k^\top\bSigma_k\hat\bB_k}^{1/2},
\qquad
\hat\bA_k:=\bbrac{\hat\bB_k^\top\hat\bSigma_k\hat\bB_k}^{1/2}.
\]
Since $\rho_k\le \lambda_{\min}(\bSigma_k)/2$,
\[
\lambda_{\min}(\hat\bSigma_k)
\ge
\lambda_{\min}(\bSigma_k)-\rho_k
\ge
\lambda_{\min}(\bSigma_k)/2.
\]
Moreover, by Weyl's inequality and
$\delta_k\le c_B\brac{1\wedge \sigma_r(\bB_k^\star)}$,
\[
\sigma_r(\hat\bB_k)\ge \sigma_r(\bB_k^\star)-\delta_k \gtrsim \sigma_r(\bB_k^\star),
\]
hence
\[
\lambda_{\min}(\hat\bLambda_k)=\sigma_r(\hat\bB_k)^2\gtrsim \lambda_{k,r}^\star\asymp \mu_k,
\qquad
\lambda_{\min}(\bA_k),\ \lambda_{\min}(\hat\bA_k)
\gtrsim \sqrt{\lambda_{\min}(\bSigma_k)\mu_k}.
\]
Also,
\[
\op{\hat\bB_k^\top(\hat\bSigma_k-\bSigma_k)\hat\bB_k}
\le \op{\hat\bB_k}^2\rho_k
\lesssim \bar\mu_k\rho_k.
\]
Using the standard square-root perturbation inequality for positive definite matrices,
\[
\op{\hat\bA_k-\bA_k}
\lesssim
\frac{\op{\hat\bB_k^\top(\hat\bSigma_k-\bSigma_k)\hat\bB_k}}
{\lambda_{\min}(\bA_k)+\lambda_{\min}(\hat\bA_k)}
\lesssim
\frac{\bar\mu_k\rho_k}{\sqrt{\lambda_{\min}(\bSigma_k)\mu_k}}
\lesssim
\kappa\sqrt{\frac{\mu_k}{\lambda_{\min}(\bSigma_k)}}\rho_k.
\]
Recall the sample $\breve\x_{k,i}$ constructed without factor discrepancy before \Cref{lem:est-loadings-bound-gaussian-GL} and the bootstrap sample $\x_{k,i}^t$ from Algorithm~\ref{alg:gaussian-bootstrap}. Define the projected noise terms
\[
\breve\u_{k,i}:=\hat\bB_k^\top\e_{k,i},
\qquad
\u_{k,i}^t:=\hat\bB_k^\top\e_{k,i}^t,
\]
then
\[
\hat\bB_k^\top\breve\x_{k,i}
=
\hat\bLambda_k\f_{0,i}^\star+\breve\u_{k,i},
\qquad
\hat\bB_k^\top\x_{k,i}^t
=
\hat\bLambda_k\f_{0,i}^t+\u_{k,i}^t.
\]
For fixed $\gamma\ge0$ and $(\u_0,\u_1)\in\RR^r\times\RR^r$, let
\[
(\f_0^\gamma(\u_0,\u_1),\f_1^\gamma(\u_0,\u_1))
\in
\argmin_{\f_0,\f_1\in\RR^r}
\ebrac{
\frac12\f_0^\top\hat\bLambda_0\f_0-\u_0^\top\f_0
+
\frac12\f_1^\top\hat\bLambda_1\f_1-\u_1^\top\f_1
+
\gamma\op{\f_0-\f_1}
}.
\]
Define the complete-pooling target block
\[
\f_0^\infty(\u_0,\u_1)
:=
(\hat\bLambda_0+\hat\bLambda_1)^{-1}(\u_0+\u_1),
\]
and the target-block contrast
\[
{\bdelta}_\gamma(\u_0,\u_1)
:=
\f_0^\gamma(\u_0,\u_1)-\f_0^\infty(\u_0,\u_1).
\]
By the change of variables $\g_k=\f_k-\f_{0,i}^\star$ in the plug-in law and
$\g_k=\f_k-\f_{0,i}^t$ in the bootstrap law, we have
\[
\breve\f_{0,i}^\gamma-\breve\f_{0,i}^\infty
=
{\bdelta}_\gamma(\breve\u_{0,i},\breve\u_{1,i}),
\qquad
\f_{0,i}^{\gamma,t,\mathrm{boot}}-\f_{0,i}^{\infty,t,\mathrm{boot}}
=
{\bdelta}_\gamma(\u_{0,i}^t,\u_{1,i}^t).
\]
Since $\lambda_{\min}(\hat\bLambda_k)\gtrsim \mu_k$, the quadratic part is
$C\mu_k$-strongly convex on each coordinate block. Therefore the map
$(\u_0,\u_1)\mapsto {\bdelta}_\gamma(\u_0,\u_1)$ is Lipschitz, and
\[
\op{{\bdelta}_\gamma(\u_0,\u_1)-{\bdelta}_\gamma(\v_0,\v_1)}
\lesssim
\frac{\op{\u_0-\v_0}}{\mu_0}
+
\frac{\op{\u_1-\v_1}}{\mu_1},
\qquad
\forall (\u_0,\u_1),(\v_0,\v_1)\in\RR^r\times\RR^r.
\]
Now, we may realize the two projected noise on a common probability space by introducing i.i.d.\
$\z_{k,i}\sim N_r({\bzero},\bI_r)$ and setting
\[
\breve\u_{k,i}\overset{d}{=}\bA_k\z_{k,i},
\qquad
\u_{k,i}^t\overset{d}{=}\hat\bA_k\z_{k,i}.
\]
Note that this coupling preserves the two marginal distributions and hence does
not change the exact conditional quantiles appearing in the lemma.
Hence, we can have
\begin{align*}
&\op{
\brac{\f_{0,i}^{\gamma,t,\mathrm{boot}}-\f_{0,i}^{\infty,t,\mathrm{boot}}}
-
\brac{\breve\f_{0,i}^{\gamma}-\breve\f_{0,i}^{\infty}}
}\\
&\qquad=
\op{{\bdelta}_\gamma(\u_{0,i}^t,\u_{1,i}^t)-{\bdelta}_\gamma(\breve\u_{0,i},\breve\u_{1,i})}\\
&\qquad\lesssim
\frac{\op{(\hat\bA_0-\bA_0)\z_{0,i}}}{\mu_0}
+
\frac{\op{(\hat\bA_1-\bA_1)\z_{1,i}}}{\mu_1}\\
&\qquad\lesssim
\kappa \sum_{k=0}^1\frac{\rho_k}{\sqrt{\mu_k\lambda_{\min}(\bSigma_k)}}\op{\z_{k,i}}.
\end{align*}
Define
\[
Z_\gamma^{\mathrm{boot}}
:=
\frac{1}{\sqrt{n_*}}\fro{\bF_{0,\calI}^{\gamma,\mathrm{boot}}-\bF_{0,\calI}^{\infty,\mathrm{boot}}},
\qquad
\breve Z_\gamma
:=
\frac{1}{\sqrt{n_*}}\fro{\breve\bF_{0,\calI}^{\gamma}-\breve\bF_{0,\calI}^{\infty}},
\]
and
\[
W_{\calI}
:=
\brac{
\frac1{n_*}\sum_{i\in\calI}
\brac{\op{\z_{0,i}}+\op{\z_{1,i}}}^2
}^{1/2}.
\]
By the Frobenius norm bound,
\[
\ab{Z_\gamma^{\mathrm{boot}}-\breve Z_\gamma}
\le
\brac{
\frac1{n_*}\sum_{i\in\calI}
\op{
\brac{\f_{0,i}^{\gamma,t,\mathrm{boot}}-\f_{0,i}^{\infty,t,\mathrm{boot}}}
-
\brac{\breve\f_{0,i}^{\gamma}-\breve\f_{0,i}^{\infty}}
}^2
}^{1/2}
\lesssim
\kappa \sum_{k=0}^1\frac{\rho_k}{\sqrt{\mu_k\lambda_{\min}(\bSigma_k)}}W_{\calI}.
\]
Since $(a,b)\mapsto \op{a}+\op{b}$ is $\sqrt2$-Lipschitz, the map
$\{(\z_{0,i},\z_{1,i})\}_{i\in\calI}\mapsto W_{\calI}$
is $\sqrt{2/n_{*}}$-Lipschitz on $\RR^{2n_{*}r}$. Moreover,
\[
\EE W_{\calI}
\le
\brac{\EE W_{\calI}^2}^{1/2}
=
\brac{\EE\brac{\op{\z_{0,1}}+\op{\z_{1,1}}}^2}^{1/2}
\le 2\sqrt r.
\]
For any $\xi\in(0,\beta)$, Gaussian concentration gives
\[
Q_{1-\xi}(W_{\calI})
\lesssim
\sqrt r+\sqrt{\frac{\log(1/\xi)}{n_{*}}}.
\]
Therefore,
\[
\PP \brac{
\ab{Z_\gamma^{\mathrm{boot}}-\breve Z_\gamma}
>
C\kappa^{3/2}\sum_{k=0}^1\frac{\rho_k}{\sqrt{\mu_k\lambda_{\min}(\bSigma_k)}}Q_{1-\xi}(W_{\calI})
\ \middle|\
\hat\bB_0,\hat\bB_1,\hat\bSigma_0,\hat\bSigma_1
}
\le \xi.
\]
Choose $\xi=\varepsilon_N/2=(C_\varepsilon/2)N^{-10}$.%
 Since $\beta\in(\varepsilon_N,1-\varepsilon_N)$, this choice is admissible. Applying \Cref{lem:approx-quantile-stability} then gives the stated comparison.
\end{proof}

\subsection{Proof of \Cref{lem:G-L-emp-quantile}}\label{pf-lem:G-L-emp-quantile}
\begin{proof}
For a fixed $\gamma\in\calG$, let
\[
T_{\gamma}^{(t)}
:=
\frac{1}{\sqrt{n_*}}\fro{\bF_{0}^{\gamma,t,\mathrm{boot}}-\bF_{0}^{\infty,t,\mathrm{boot}}},
\qquad t=1,\ldots,B,
\]
be the i.i.d. bootstrap draws generated by Algorithm~\ref{alg:gaussian-bootstrap}, and write $q_{\gamma,\beta}:=\SE_{\calI,\beta,{\sf G}}^{\mathrm{boot}}(\gamma)$ for the exact conditional $(1-\beta)$-quantile. By the definition of the lower and upper exact quantiles,
\[
\PP\brac{T_{\gamma}^{(1)}\ge q_{\gamma,\alpha/2}\mid \calI_{\circ}}
\ge \alpha/2,
\qquad
\PP\brac{T_{\gamma}^{(1)}>q_{\gamma,\alpha/6}\mid \calI_{\circ}}
\le \alpha/6.
\]
Let $\hat q_{1-\alpha/3,\calI}^{\gamma}$ be the empirical $(1-\alpha/3)$-quantile from $\{T_{\gamma}^{(t)}\}_{t=1}^B$. If $\hat q_{1-\alpha/3,\calI}^{\gamma}<q_{\gamma,\alpha/2}$, then at most $\alpha B/3$ of the draws are at least $q_{\gamma,\alpha/2}$. Thus, with
\[
S_{\gamma}^-:=\sum_{t=1}^B\mathbf{1}\brac{T_{\gamma}^{(t)}\ge q_{\gamma,\alpha/2}},
\]
the lower-tail Chernoff bound gives
\[
\PP\brac{\hat q_{1-\alpha/3,\calI}^{\gamma}<q_{\gamma,\alpha/2}\mid \calI_{\circ}}
\le
\PP\brac{S_{\gamma}^-\le \alpha B/3\mid \calI_{\circ}}
\le e^{-c\alpha B}.
\]
Likewise, if $\hat q_{1-\alpha/3,\calI}^{\gamma}>q_{\gamma,\alpha/6}$, then more than $\alpha B/3$ of the draws exceed $q_{\gamma,\alpha/6}$. With
\[
S_{\gamma}^+:=\sum_{t=1}^B\mathbf{1}\brac{T_{\gamma}^{(t)}>q_{\gamma,\alpha/6}},
\]
the upper-tail Chernoff bound gives
\[
\PP\brac{\hat q_{1-\alpha/3,\calI}^{\gamma}>q_{\gamma,\alpha/6}\mid \calI_{\circ}}
\le
\PP\brac{S_{\gamma}^+\ge \alpha B/3\mid \calI_{\circ}}
\le e^{-c\alpha B}.
\]
A union bound over $\gamma\in\calG$ and the assumption $B\ge C\alpha^{-1}\log(|\calG|/\alpha)$ imply that
\[
q_{\gamma,\alpha/2}\le \hat q_{1-\alpha/3,\calI}^{\gamma}\le q_{\gamma,\alpha/6},
\qquad \forall\gamma\in\calG,
\]
with probability at least $1-\alpha/3$. Since Algorithm~\ref{alg:gaussian-bootstrap} sets
$\widehat{\SE}_{\calI,{\sf G}}(\gamma)=1.01\hat q_{1-\alpha/3,\calI}^\gamma$, the conclusion in the lemma follows.

\end{proof}

\subsection{Proof of \Cref{lem:G-L-avg-Err-bound}}\label{pf-lem:G-L-avg-Err-bound}
\begin{proof}
Choose a fixed constant $\widetilde C_\varepsilon>0$ so that $\tilde\varepsilon_N:=\widetilde C_\varepsilon N^{-10}$ bounds both the shift parameters and the exceptional-event probabilities in \Cref{lem:G-L-hatV-overhead-bound,lem:G-L-cov-overhead-bound}.%
 By monotonicity of the map
$\beta\mapsto \SE_{\calI,\beta,{\sf G}}^{\mathrm{ideal}/\mathrm{plug}/\mathrm{boot}}(\gamma)$, enlarging these shifts only weakens the corresponding inequalities. Set $\varepsilon_N:=2\tilde\varepsilon_N$, and fix an admissible $\beta$.
On the intersection of the relevant events from \Cref{lem:G-L-variance-average-gaussian,lem:G-L-hatV-overhead-bound,lem:G-L-cov-overhead-bound}, %
which has probability at least $1-\beta-2\tilde\varepsilon_N=1-\beta-\varepsilon_N$%
, we have uniformly over $\gamma\in\calG$,
\begin{align*}
\frac{1}{\sqrt{n_{*}}}&\fro{\bar\bF_{0,\calI}^{\gamma}-\bar\bF_{0,\calI}^{\infty}}
\\
&\le
\SE_{\calI,\beta,{\sf G}}^{\mathrm{ideal}}(\gamma)+C\Nuis_{\calI,{\sf G}}
\le
\SE_{\calI,\beta-\tilde\varepsilon_N,{\sf G}}^{\mathrm{plug}}(\gamma)+C\Nuis_{\calI,{\sf G}}
\le
\SE_{\calI,\beta-\varepsilon_N,{\sf G}}^{\mathrm{boot}}(\gamma)+C\Nuis_{\calI,{\sf G}}.
\end{align*}
This proves the first claim. Moreover,
\[
\begin{aligned}
\SE_{\calI,\beta-\varepsilon_N,{\sf G}}^{\mathrm{boot}}(\gamma)
&\le
\SE_{\calI,\beta-3\tilde\varepsilon_N,{\sf G}}^{\mathrm{plug}}(\gamma)
+
C\kappa \sum_{k=0}^1\frac{\rho_k\sqrt{r}}{\sqrt{\mu_k\lambda_{\min}(\bSigma_k)}}\\
&\le
\SE_{\calI,\beta-2\varepsilon_N,{\sf G}}^{\mathrm{ideal}}(\gamma)
+
C\kappa^{5/2}\sum_{k=0}^1\frac{\delta_k}{\sqrt{\mu_k}}
+
C\kappa \sum_{k=0}^1\frac{\rho_k\sqrt{r}}{\sqrt{\mu_k\lambda_{\min}(\bSigma_k)}}.
\end{aligned}
\]
The admissibility condition on $\beta$ ensures that $\beta-2\varepsilon_N$ is in the range of \Cref{lem:G-L-variance-average-gaussian}. Applying \Cref{lem:bar-gamma-inf-bound-gaussian} together with the second claim of \Cref{lem:G-L-variance-average-gaussian} at level $\beta-2\varepsilon_N$ gives
\[
\SE_{\calI,\beta-2\varepsilon_N,{\sf G}}^{\mathrm{ideal}}(\gamma)
\le
\SE_{\sf G}(\gamma)+C\Nuis_{\calI,{\sf G}}.
\]
Since $M_{k,\calI}\ge 1$, the definition of $\Nuis_{\calI,{\sf G}}$ absorbs the two additional nuisance sums. Therefore
\[
\SE_{\calI,\beta-\varepsilon_N,{\sf G}}^{\mathrm{boot}}(\gamma)
\le
\SE_{\sf G}(\gamma)+C\Nuis_{\calI,{\sf G}}.
\]
Finally, applying $(u+v)^2\le (1+c)u^2+Cv^2$ with $u=\SE_{\sf G}(\gamma)$ and $v=C\Nuis_{\calI,{\sf G}}$ yields the desired result.
\end{proof}

\subsection{Proof of \Cref{prop:JeqH_completion}}\label{pf-prop:JeqH_completion}
\begin{proof}
The negative-log-likelihood gradient is
\[
\g_{k,i}^\star
=
\sum_{j=1}^{d_k}
\bigl\{\psi_{k}'(M_{k,ij}^\star)-X_{k,ij}\bigr\}\b_{k,j}^\star.
\]
Conditionally on $\f_{k,i}^\star$, the summands are independent and centered, with
\[
\operatorname{Var}(X_{k,ij}\mid \f_{k,i}^\star)=\psi_{k}''(M_{k,ij}^\star).
\]
Therefore
\[
\Cov(\g_{k,i}^\star\mid \f_{k,i}^\star)
=
\sum_{j=1}^{d_k}
\psi_{k}''(M_{k,ij}^\star)
\b_{k,j}^\star\b_{k,j}^{\star\top}
=
\bB_k^{\star\top}
\diag \Bigl(\psi_{k}''(M_{k,ij}^\star)\Bigr)_{j=1}^{d_k}
\bB_k^\star,
\]
which is exactly the Hessian of $\ell_{k,i}(\cdot,\bB_k^\star)$ at $\f_{k,i}^\star$.
\end{proof}

\subsection{Proof of \Cref{lem:row-wise-var-red-completion}}\label{pf-lem:row-wise-var-red-completion}
\begin{proof}
The optimality conditions of \eqref{eq:oracle-gaussian-score-completion} give
\[
\u_{0,i}^\gamma-\u_{1,i}^\gamma
=
\v_i-\gamma\Bigl\{(\bH_{0,i}^\star)^{-1}+(\bH_{1,i}^\star)^{-1}\Bigr\}\s_i^\gamma,
\qquad
\s_i^\gamma\in\partial\norm{\u_{0,i}^\gamma-\u_{1,i}^\gamma}.
\]
Taking the inner product with $(\u_{0,i}^\gamma-\u_{1,i}^\gamma)/\norm{\u_{0,i}^\gamma-\u_{1,i}^\gamma}$ whenever the difference is nonzero gives
\[
\norm{\u_{0,i}^\gamma-\u_{1,i}^\gamma}
\le
\Biggl(
\norm{\v_i}
-
\gamma\,\lambda_{\min}\Bigl\{(\bH_{0,i}^\star)^{-1}+(\bH_{1,i}^\star)^{-1}\Bigr\}
\Biggr)_+.
\]
Since complete-pooling satisfies $\u_{0,i}^\infty=\u_{1,i}^\infty$,
\[
\u_{0,i}^\gamma-\u_{0,i}^\infty
=
-(\bH_{0,i}^\star+\bH_{1,i}^\star)^{-1}\bH_{1,i}^\star\,(\u_{1,i}^\gamma-\u_{0,i}^\gamma).
\]
Therefore
\[
\norm{\u_{0,i}^\gamma-\u_{0,i}^\infty}
\le
\op{(\bH_{0,i}^\star+\bH_{1,i}^\star)^{-1}\bH_{1,i}^\star}
\,\norm{\u_{0,i}^\gamma-\u_{1,i}^\gamma}.
\]
By $\mu_k\bI_r\preceq \bH_{k,i}^\star\preceq \bar\mu_k\bI_r$ and $\bar\mu_k/\mu_k\lesssim \kappa$,
\[
\op{(\bH_{0,i}^\star+\bH_{1,i}^\star)^{-1}\bH_{1,i}^\star}
\le
\frac{\bar\mu_1}{\mu_0+\mu_1}
\lesssim
\kappa\,\frac{\mu_1}{\mu_0+\mu_1},
\]
and
\[
\lambda_{\min}\Bigl\{(\bH_{0,i}^\star)^{-1}+(\bH_{1,i}^\star)^{-1}\Bigr\}
\ge
\frac{1}{\bar\mu_0}+\frac{1}{\bar\mu_1}
\gtrsim
\kappa^{-1}\left(\frac{1}{\mu_0}+\frac{1}{\mu_1}\right).
\]
In the canonical case, \Cref{prop:JeqH_completion} gives
\[
\Cov(\v_i)=
(\bH_{0,i}^\star)^{-1}+(\bH_{1,i}^\star)^{-1}.
\]
Hence we may write
\[
\v_i=
\Bigl\{(\bH_{0,i}^\star)^{-1}+(\bH_{1,i}^\star)^{-1}\Bigr\}^{1/2}\z_i,
\qquad
\z_i\sim N_r(\bzero,\bI_r),
\]
so that
\[
\norm{\v_i}
\le
\sqrt{\frac{1}{\mu_0}+\frac{1}{\mu_1}}\,
X_{r,i}.
\]
Combining the preceding pieces and using $(ax-b)_+=a(x-b/a)_+$ proves \eqref{eq:deterministic-row-wise-bound-completion}.
\end{proof}

\subsection{Proof of \Cref{prop:localized-quad-remainder}}\label{pf-prop:localized-quad-remainder}
\begin{proof}
By \Cref{lem:quad-approx-bound}, row-wise,
\[
\norm{\check\f_{0,i}^\gamma-\wt\f_{0,i}^\gamma}
\lesssim
\frac{{\sf Lip}_0(R_0)}{\mu_0}
\norm{\wt\f_{0,i}^\gamma-\f_{0,i}^\star}^2
+
\frac{\sqrt{\kappa}\,{\sf Lip}_1(R_1)}{\mu_0+\mu_1}
\norm{\wt\f_{1,i}^\gamma-\f_{1,i}^\star}^2.
\]
Under \Cref{assump:loadings-inc},
${\sf Lip}_k(R_k)\lesssim \bar\mu_k r^{3/2}$. Therefore,
\[
\norm{\check\f_{0,i}^\gamma-\wt\f_{0,i}^\gamma}
\lesssim
r^{3/2}
\left\{
\kappa_0\norm{\wt\f_{0,i}^\gamma-\f_{0,i}^\star}^2
+
\sqrt{\kappa}\,\kappa_1
\frac{\mu_1}{\mu_0+\mu_1}
\norm{\wt\f_{1,i}^\gamma-\f_{1,i}^\star}^2
\right\}.
\]
For the target coordinate,
\[
\left\|\wt\f_{0,i}^{\gamma}-\f_{0,i}^{\star}\right\|
\le
\left\|\bar\f_{0,i}^{\infty}-\f_{0,i}^{\star}\right\|
+
\left\|\wt\f_{0,i}^{\gamma}-\bar\f_{0,i}^{\gamma}\right\|
+
\left\|\bar\f_{0,i}^{\gamma}-\bar\f_{0,i}^{\infty}\right\|.
\]
The middle term can be bounded by \Cref{lem:wt-bar-bound}. Taking root mean squares in the target decomposition and using
\Cref{lem:wt-bar-bound} gives
\[
\frac{1}{\sqrt{n_*}}
\left\|\wt\bF_{0,\calI}^{\gamma}-\bF_{0,\calI}^{\star}\right\|_{\rm F}
\le
C\left\{
\frac{1}{\sqrt{n_*}}
\left\|\bar\bF_{0,\calI}^{\infty}-\bF_{0,\calI}^{\star}\right\|_{\rm F}
+\Bias_{\calI,{\sf EF}}(\gamma)+W_{\calI}^{\rm ideal}(\gamma)
\right\},
\]
where we used
$\|(\min\{a,cz_i\})_{i\in\calI}\|_2/\sqrt{n_*}
\le\min\{a,c\|(z_i)_{i\in\calI}\|_2/\sqrt{n_*}\}$.

For the source coordinate, \eqref{eq:w0-exp}, \eqref{eq:source-diff},
and the optimality equations for the quadratic problem without factor discrepancy, at finite $\gamma$ and under complete pooling, give
\[
\begin{aligned}
\bH_{1,i}^\star
\left\{(\wt\f_{1,i}^\gamma-\f_{1,i}^\star)
-(\bar\f_{1,i}^\gamma-\f_{0,i}^\star)\right\}
&=-\bH_{0,i}^\star(\wt\f_{0,i}^\gamma-\bar\f_{0,i}^\gamma),\\
\bH_{1,i}^\star(\bar\f_{1,i}^\gamma-\bar\f_{1,i}^\infty)
&=-\bH_{0,i}^\star(\bar\f_{0,i}^\gamma-\bar\f_{0,i}^\infty).
\end{aligned}
\]
Since $\bar\f_{0,i}^\infty=\bar\f_{1,i}^\infty$ and
$\op{(\bH_{1,i}^\star)^{-1}\bH_{0,i}^\star}\le\bar\mu_0/\mu_1$,
\[
\frac{\mu_1}{\mu_0+\mu_1}
\frac{1}{\sqrt{n_*}}
\left\|\wt\bF_{1,\calI}^{\gamma}-\bF_{1,\calI}^{\star}\right\|_{\rm F}
\le
C\kappa_0
\left\{
\frac{1}{\sqrt{n_*}}
\left\|\bar\bF_{0,\calI}^{\infty}-\bF_{0,\calI}^{\star}\right\|_{\rm F}
+\Bias_{\calI,{\sf EF}}(\gamma)+W_{\calI}^{\rm ideal}(\gamma)
\right\}.
\]
Finally, the localization assumed in \Cref{lem:quad-approx-bound}, which
holds uniformly on the present event by \Cref{lem:checkf-coarse}, yields
\[
\left\{\frac{1}{n_*}\sum_{i\in\calI}
\norm{\wt\f_{k,i}^\gamma-\f_{k,i}^\star}^{4}\right\}^{1/2}
\le
R_k\frac{1}{\sqrt{n_*}}
\left\|\wt\bF_{k,\calI}^\gamma-\bF_{k,\calI}^\star\right\|_{\rm F}.
\]
Combining the preceding three displays with the row-wise bound proves
\eqref{eq:localized-quad-remainder} with the deterministic sequence
\[
\varepsilon_N
=
Cr^{3/2}\left\{\kappa_0R_0+
\sqrt{\kappa}\,\kappa_0\kappa_1R_1\right\}.
\]
By the definition of $R_k$ and \eqref{eq:finite-remainder-coeff},
$R_k\le C\varepsilon_{\rm rem}\kappa^{-4}r^{-3/2}$.
Substitution into the preceding display gives
$\varepsilon_N\le C\varepsilon_{\rm rem}$, uniformly over $\gamma\in\calG$.
Thus any fixed small upper bound needed for $\varepsilon_N$ follows by
choosing the constants in the signal and factor discrepancy conditions of the theorem accordingly.%

\end{proof}

\subsection{Proof of \Cref{prop:bias-side-completion}}\label{pf-prop:bias-side-completion}
\begin{proof}
Decompose
\[
\hat\bF_{0,\calI}^{\gamma}-\bar\bF_{0,\calI}^{\gamma}
=
(\hat\bF_{0,\calI}^{\gamma}-\check\bF_{0,\calI}^{\gamma})
+(\check\bF_{0,\calI}^{\gamma}-\wt\bF_{0,\calI}^{\gamma})
+(\wt\bF_{0,\calI}^{\gamma}-\bar\bF_{0,\calI}^{\gamma}).
\]
The last term is the bias term from \Cref{lem:wt-bar-bound}, which gives
\[
\frac{1}{\sqrt{n_*}}
\left\|\wt\bF_{0,\calI}^{\gamma}-\bar\bF_{0,\calI}^{\gamma}\right\|_{\rm F}
\lesssim
\Bias_{\calI,{\sf EF}}(\gamma).
\]
The middle term is ${\sf Quad}_{\calI}(\gamma)$ by definition. The first term is controlled by \Cref{lem:est-loadings-bound}. Averaging over $i\in\calI$,
\[
\frac{1}{\sqrt{n_*}}
\left\|\hat\bF_{0,\calI}^{\gamma}-\check\bF_{0,\calI}^{\gamma}\right\|_{\rm F}
\lesssim
\kappa^{5/2}\sum_{k=0}^1\frac{\delta_k M_{k,\calI}}{\sqrt{\mu_k}}
+\frac{\kappa^4r^{3/2}\upsilon^2q_{r,N}^2}{\mu_0+\mu_1}.
\]
Combining the three pieces proves \eqref{eq:bias-side-completion}.
\end{proof}

\subsection{Proof of \Cref{prop:hessian-consistency-completion}}\label{pf-prop:hessian-consistency-completion}
\begin{proof}
Write
\[
\bD_{k,i}^\star:=\diag\Bigl(\psi_{k}''(M_{k,ij}^\star)\Bigr)_{j=1}^{d_k},
\qquad
\hat\bD_{k,i}:=\diag\Bigl(\psi_{k}''(\hat\eta_{k,ij})\Bigr)_{j=1}^{d_k},
\]
where $\hat\eta_{k,ij}=\hat\b_{k,j}^\top\hat\f_{k,i}^0$. Then
\begin{align*}
\hat\bH_{k,i}-\bH_{k,i}^\star
&=(\hat\bB_k-\bB_k^\star)^\top\bD^\star_{k,i}\hat\bB_k
+
\bB_k^{\star\top}(\hat\bD_{k,i}-\bD_{k,i}^\star)\hat\bB_k
+
\bB_k^{\star\top}\bD_{k,i}^\star(\hat\bB_k-\bB_k^\star)\\
&+(\hat\bB_k-\bB_k^\star)^\top(\hat\bD_{k,i}-\bD_{k,i}^\star)\hat\bB_k
\end{align*}
Note that $\op{\hat\bB_k}\asymp \op{\bB_k^\star}$ due to $\delta_k\le c_B$. \Cref{assump:compact-second-derivative}-(i) gives $\sup |\psi^{\prime\prime}|\le C_0$ locally around the oracle parameters, then the first and third terms are bounded by
\[
\op{(\hat\bB_k-\bB_k^\star)^\top\bD_{k,i}^\star\hat\bB_k}
+
\op{\bB_k^{\star\top}\bD_{k,i}^\star(\hat\bB_k-\bB_k^\star)}
\le
C\op{\bB_k^\star}\,\delta_k
\le C\sqrt{\lambda_{k,1}^\star}\,\delta_k
\le C\lambda_{k,1}^\star\delta_k
\lesssim C\bar\mu_k\delta_k,
\]
The second and fourth terms combine to $\hat\bB_k^\top(\hat\bD_{k,i}-\bD_{k,i}^\star)\hat\bB_k$, and hence
\[
\op{\hat\bB_k^\top(\hat\bD_{k,i}-\bD_{k,i}^\star)\hat\bB_k}
\le
\op{\hat\bB_k}^2\max_{j\le d_k}\bigl|\psi_{k}''(\hat\eta_{k,ij})-\psi_{k}''(M_{k,ij}^\star)\bigr|.
\]
Note that $|\eta|\le \theta_k(c_f,c_B)$ for any $\eta$ between $M_{k,ij}^\star$ and $\hat\eta_{k,ij}$ , then by \Cref{assump:compact-second-derivative}-(ii),
\[
\max_{j\le d_k}\bigl|\psi_{k}''(\hat\eta_{k,ij})-\psi_{k}''(M_{k,ij}^\star)\bigr|
\lesssim \max_{j\le d_k}|\hat\eta_{k,ij}-M_{k,ij}^\star|.
\]
Also
\begin{align*}
|\hat\eta_{k,ij}-M_{k,ij}^\star|
&\le
\norm{\hat\b_{k,j}-\b_{k,j}^\star}\,\norm{\hat\f_{k,i}^0}
+
\norm{\b_{k,j}^\star}\,\norm{\hat\f_{k,i}^0-\f_{k,i}^\star}\\
&\lesssim
\delta_k\Bigl(\max_{i\in\calI}\norm{\f_{k,i}^\star}+E_{k,\calI}^0\Bigr)+\suppnorm{\bB_k^\star}E_{k,\calI}^0
\end{align*}
Since $\op{\hat\bB_k}^2\lesssim \lambda_{k,1}^\star\asymp \bar\mu_k$, we conclude that these two terms are bounded by
\[
C\bar\mu_k\Bigl\{\delta_k\bigl(1+\max_{i\in\calI}\norm{\f_{k,i}^\star}\bigr)+\suppnorm{\bB_k^\star}E_{k,\calI}^0\Bigr\}.
\]
Collecting the pieces gives \eqref{eq:hessian-consistency-main}. Since $\bH_{k,i}^\star\succeq\mu_k\bI_r$, dividing the bound by $\mu_k$ and substituting $E_{k,\calI}^0\le 3R_k$ gives \eqref{eq:hessian-consistency-coarse}.
\end{proof}

\subsection{Proof of \Cref{lem:diff-coordinate-completion}}\label{pf-lem:diff-coordinate-completion}
\begin{proof}
First note that the objective is $\mu_*$-strongly convex in $(\u_0,\u_1)$, so the minimizer is unique. The optimality conditions of the local quadratic program are
\[
\bH_0\u_0^\gamma-\g_0+\s^\gamma=0,
\qquad
\bH_1\u_1^\gamma-\g_1-\s^\gamma=0,
\qquad
\s^\gamma\in\gamma\partial\norm{\u_0^\gamma-\u_1^\gamma}.
\]
Subtracting the two equations gives
\[
\d^\gamma
=
\bH_0^{-1}\g_0-\bH_1^{-1}\g_1-
\bigl(\bH_0^{-1}+\bH_1^{-1}\bigr)\s^\gamma
=
\v-\bA\s^\gamma.
\]
Therefore
\[
\bA^{-1}(\d^\gamma-\v)+\s^\gamma=0,
\qquad
\s^\gamma\in\gamma\partial\norm{\d^\gamma},
\]
which is exactly the optimality system of
\[
\min_{\d\in\RR^r}
\Bigl\{
\tfrac12\norm{\d-\v}_{\bA^{-1}}^2+\gamma\norm{\d}
\Bigr\}.
\]
For the second claim, add the two row-wise optimality relations to obtain
\[
(\bH_0+\bH_1)\u_0^\infty=\g_0+\g_1.
\]
Subtracting this equation from $\bH_0\u_0^\gamma-\g_0+\s^\gamma=0$ and using
$\s^\gamma=\bA^{-1}(\v-\d^\gamma)$ yields
\[
(\bH_0+\bH_1)(\u_0^\gamma-\u_0^\infty)=\bH_1\d^\gamma,
\]
that is, $\u_0^\gamma-\u_0^\infty=\bC\,\d^\gamma$.
\end{proof}

\subsection{Proof of \Cref{prop:normalized-score-lipschitz-completion}}\label{pf-prop:normalized-score-lipschitz-completion}
\begin{proof}
Let $\d^\gamma,\d^{\gamma\prime}$ denote the difference-coordinate minimizers from \Cref{lem:diff-coordinate-completion}, with the same matrices $\bA=\bH_0^{-1}+\bH_1^{-1}$ and $\bC=(\bH_0+\bH_1)^{-1}\bH_1$, and with
\[
\v=\bH_0^{-1}\g_0-\bH_1^{-1}\g_1,
\qquad
\v'=\bH_0^{-1}\g_0'-\bH_1^{-1}\g_1'.
\]
The optimality conditions give that
\[
\bA^{-1}(\d^\gamma-\v)+\gamma\q=0,
\qquad
\bA^{-1}(\d^{\gamma\prime}-\v')+\gamma\q'=0,
\qquad
\q\in\partial\norm{\d^\gamma},\ 
\q'\in\partial\norm{\d^{\gamma\prime}}.
\]
Subtracting and taking the inner product with $\d^\gamma-\d^{\gamma\prime}$ gives, by monotonicity of $\partial\norm{\cdot}$,
\[
\norm{\d^\gamma-\d^{\gamma\prime}}_{\bA^{-1}}^2
\le
\inp{\bA^{-1}(\v-\v')}{\d^\gamma-\d^{\gamma\prime}}
\le
\norm{\v-\v'}_{\bA^{-1}}\norm{\d^\gamma-\d^{\gamma\prime}}_{\bA^{-1}}.
\]
Hence
\[
\norm{\d^\gamma-\d^{\gamma\prime}}_{\bA^{-1}}
\le
\norm{\v-\v'}_{\bA^{-1}}.
\]
Now write
\[
\v-\v'=\bM(\tilde\g-\tilde\g'),
\qquad
\bM:=\begin{bmatrix}\bH_0^{-1/2}&-\bH_1^{-1/2}\end{bmatrix}.
\]
Because $\bM\bM^\top=\bA$, we have $\op{\bA^{-1/2}\bM}\le 1$, so
\[
\norm{\v-\v'}_{\bA^{-1}}
\le
\norm{\tilde\g-\tilde\g'}.
\]
Finally, by \Cref{lem:diff-coordinate-completion},
\[
\u_0^\gamma-\u_0^\infty=\bC\,\d^\gamma,
\qquad
\u_0^{\gamma\prime}-\u_0^{\infty\prime}=\bC\,\d^{\gamma\prime},
\]
so
\[
\Bigl|
\norm{\u_0^\gamma-\u_0^\infty}
-
\norm{\u_0^{\gamma\prime}-\u_0^{\infty\prime}}
\Bigr|
\le
\op{\bC}\,\norm{\d^\gamma-\d^{\gamma\prime}}.
\]
Using $\norm{\d^\gamma-\d^{\gamma\prime}}\le \sqrt{\op{\bA}}\,\norm{\d^\gamma-\d^{\gamma\prime}}_{\bA^{-1}}$, together with
\[
\op{\bC}
\le
\frac{\bar\mu_1}{\mu_0+\mu_1}
\lesssim
\kappa\frac{\mu_1}{\mu_0+\mu_1},
\qquad
\op{\bA}
\le
\frac{1}{\mu_0}+\frac{1}{\mu_1},
\]
proves \eqref{eq:normalized-score-lipschitz}.
\end{proof}

\subsection{Proof of \Cref{lem:EF-relative-calibration}}
\label{pf-lem:EF-relative-calibration}
\begin{proof}
Throughout the proof, bootstrap probabilities and
expectations condition on the observed data and the fitted Hessians. Recall the notation from \Cref{lem:diff-coordinate-completion}:
\[
\bA_i=(\bH_{0,i}^\star)^{-1}+(\bH_{1,i}^\star)^{-1},\qquad
\bC_i=(\bH_{0,i}^\star+\bH_{1,i}^\star)^{-1}\bH_{1,i}^\star.
\]
Write
\[
\d_i^\gamma(\s)=\arg\min_\d
\left\{\tfrac12\d^\top\bA_i^{-1}\d-\s^\top \d+\gamma\|\d\|\right\}.
\]
The canonical and Gaussian linear coefficients are
\begin{align*}
\s_i&=\bA_i^{-1}\left\{
-(\bH_{0,i}^\star)^{-1}\g_{0,i}^\star
+(\bH_{1,i}^\star)^{-1}\g_{1,i}^\star\right\},\\
\s_i^{\rm G}&=\bA_i^{-1}\left\{
(\bH_{0,i}^\star)^{-1}\boldsymbol{\zeta}_{0,i}
-(\bH_{1,i}^\star)^{-1}\boldsymbol{\zeta}_{1,i}\right\},
\end{align*}
where $\boldsymbol{\zeta}_{k,i}\sim N_r(\bzero,\bH_{k,i}^\star)$ are independent.
By \Cref{prop:JeqH_completion,lem:diff-coordinate-completion},
\[
\operatorname{Cov}(\s_i)=\bA_i^{-1},\qquad
\s_i^{\rm G}\sim N_r(\bzero,\bA_i^{-1}),
\]
and the two row residuals are
$\bC_i\d_i^\gamma(\s_i)$ and
$\bC_i\d_i^\gamma(\s_i^{\rm G})$.
The curvature bounds imply
\begin{equation}\label{eq:EF-cal-spectrum-varying}
\frac{\mu_0\mu_1}{\mu_0+\mu_1}\bI_r
\preceq\bA_i^{-1}
\preceq C\kappa\frac{\mu_0\mu_1}{\mu_0+\mu_1}\bI_r.
\end{equation}
Also,
\begin{equation}\label{eq:EF-cal-CA-varying}
\bC_i=(\bH_{0,i}^\star)^{-1}\bA_i^{-1}.
\end{equation}
The optimality condition is
$\bA_i^{-1}\d_i^\gamma(\s)+\gamma\u=\s$ with
$\u\in\partial\|\d_i^\gamma(\s)\|$.
It gives $\d_i^\gamma(\s)=0$ exactly when $\|\s\|\le\gamma$.
Together with \eqref{eq:EF-cal-CA-varying}, it also gives
\begin{equation}\label{eq:EF-cal-radial}
\|\bC_i\d_i^\gamma(\s)\|
\ge \frac{1}{\bar\mu_0}(\|\s\|-\gamma)_+
\ge \frac{c}{\kappa\mu_0}(\|\s\|-\gamma)_+.
\end{equation}
Indeed, for a nonzero solution,
$\|\bA_i^{-1}\d_i^\gamma(\s)\|=\|\s-\gamma\u\|
\ge\|\s\|-\gamma$.
We use \Cref{prop:normalized-score-lipschitz-completion} for the upper
and Lipschitz bounds. Its Lipschitz constant is
$C\kappa\sqrt{\mu_1/\{\mu_0(\mu_0+\mu_1)\}}$ in standardized score
coordinates.

\paragraph{A high-probability bound for $\|\s_i-\s_i^{\rm G}\|$ via Gaussian coupling.}
We use $\|\z\|_{L^p}:=(\E\|\z\|^p)^{1/p}$ for random vectors and
$\|\bZ\|_{L^p}:=(\E\|\bZ\|_{\rm F}^p)^{1/p}$ for random matrices.
The distance $\mathcal W_p$ is the infimum of
$(\E\|\z-\z'\|^p)^{1/p}$ over couplings with the specified marginal laws.
By \Cref{assump:compact-second-derivative}, for $|u|\le c_fc_B/2$, the canonical moment-generating
function satisfies
\[
\log\E\exp\{u(X_{k,ij}-\E X_{k,ij})\}
=\psi_k(M_{k,ij}^\star+u)-\psi_k(M_{k,ij}^\star)
-u\psi_k'(M_{k,ij}^\star)
\le C_0u^2/2.
\]
Consequently $\upsilon\lesssim1$, with a constant depending only on
\Cref{assump:compact-second-derivative}.
Fix a view $k$ and a row $i$ and denote
\[
\v_j=(\bH_{k,i}^\star)^{-1/2}\b_{k,j}^\star,\qquad
\bxi_j=\v_j\{X_{k,ij}-\E X_{k,ij}\},\qquad
\w=\sum_{j=1}^{d_k}\bxi_j=-(\bH_{k,i}^\star)^{-1/2}\g_{k,i}^\star.
\]
The covariance identity and curvature bounds give
\[
\sum_j\operatorname{Cov}(\bxi_j)=\bI_r,\qquad
\sum_j\|\v_j\|^2\le Cr,\qquad
\max_j\|\v_j\|^2\le\frac{C\kappa r}{d_k}.
\]
Since $\upsilon\lesssim1$,
\begin{equation}\label{eq:EF-cal-score-moments}
\|\bxi_j\|_{L^p}\le Cp\|\v_j\|,\qquad p\ge2.
\end{equation}
In particular,
$\sum_j\|\v_j\|^4\le C\kappa r^2/d_k$. Choose $J$ uniformly from $[d_k]$, independently of the summands and
independent copies $\bxi_j'$, and let $\w'=\w-\bxi_J+\bxi_J'$,
$\y=\w'-\w$, and $\mathcal H=\sigma(\bxi_1,\ldots,\bxi_{d_k})$.
Then $(\w,\w')$ is exchangeable and
\[
\E(\y\mid\mathcal H)=-\w/d_k,\qquad
\frac{d_k}{2}\E(\y\y^\top\mid\mathcal H)-\bI_r
=\frac12\sum_j\{\bxi_j\bxi_j^\top-\E(\bxi_j\bxi_j^\top)\}.
\]
By \citet[Theorem~2.1, inequality (2.3)]{fangkoike2022wp},
\begin{align}
\mathcal W_p(\w,N_r(\bzero,\bI_r))\le C\Bigg[&
\int_0^\infty e^{-t}\|\r_t\|_{L^p}\,dt
+\sqrt p\left\|\frac12\sum_j
\{\bxi_j\bxi_j^\top-\E(\bxi_j\bxi_j^\top)\}\right\|_{L^p}
\notag\\
&+p r^{1/4}\left\{
d_k\left\|\E(\y\y^\top\|\y\|^2\mid\mathcal H)\right\|_{L^p}
\right\}^{1/2}\Bigg],
\label{eq:EF-cal-exchangeable-bound}
\end{align}
where $\r_t=d_k\E\left[
\y\mathbf1\left\{\|\y\|>\sqrt{(e^{2t}-1)/p}\right\}
\,\middle|\,\mathcal H\right]$. We then give an upper bound of \eqref{eq:EF-cal-exchangeable-bound}.
By standard symmetrization and the Hilbert-space Khintchine inequality, we obtain
\begin{align}\label{eq:sym-hilbert-khintchine}
\left\|\sum_j(\z_j-\E \z_j)\right\|_{L^p}
\le C\sqrt p\left(\sum_j\|\z_j\|_{L^p}^2\right)^{1/2}
\end{align}
for independent random vectors $\z_j$, which also holds
for independent matrices with the Frobenius norm. Therefore, we arrive at
\begin{align*}
\left\|\frac12\sum_j
\{\bxi_j\bxi_j^\top-\E(\bxi_j\bxi_j^\top)\}\right\|_{L^p}
&\le\frac{C\sqrt\kappa\,r p^{5/2}}{\sqrt{d_k}},\\
d_k\left\|\E(\y\y^\top\|\y\|^2\mid\mathcal H)\right\|_{L^p}
&\le\sum_j\|\bxi_j'-\bxi_j\|_{L^{4p}}^4
\le\frac{C\kappa r^2p^4}{d_k}.
\end{align*}
For $u>0$, define
\[
\h_j(u)
=
\E\left[
(\bxi_j'-\bxi_j)
\mathbf1\{\|\bxi_j'-\bxi_j\|>u\}
\,\middle|\,\bxi_j
\right].
\]
Since $\bxi_j'$ is an independent copy of $\bxi_j$,
$\{\h_j(u)\}_{j=1}^{d_k}$ are independent. Moreover,
the joint distribution of $(\bxi_j,\bxi_j')$ is invariant under
interchanging $\bxi_j$ and $\bxi_j'$. It follows that
$\E\h_j(u)=\bzero$. We next bound the $L^p$ norm of $\h_j(u)$. By Jensen's
inequality,
\begin{align}
\|\h_j(u)\|_{L^p}
&\le
\left\|
\E\left[
\|\bxi_j'-\bxi_j\|
\mathbf1\{\|\bxi_j'-\bxi_j\|>u\}
\,\middle|\,\bxi_j
\right]
\right\|_{L^p}
\notag\\
&\le
\left\|
\|\bxi_j'-\bxi_j\|
\mathbf1\{\|\bxi_j'-\bxi_j\|>u\}
\right\|_{L^p}.
\label{eq:EF-cal-hj-jensen}
\end{align}
Dropping the indicator and using Minkowski's inequality gives
\begin{align}
\|\h_j(u)\|_{L^p}
&\le
\|\bxi_j'-\bxi_j\|_{L^p}\le
\|\bxi_j'\|_{L^p}+\|\bxi_j\|_{L^p}\le
Cp\|\v_j\|,
\label{eq:EF-cal-hj-first}
\end{align}
where the last inequality follows from
\eqref{eq:EF-cal-score-moments}. In addition, on the event
$\{\|\bxi_j'-\bxi_j\|>u\}$, applying Jensen again gives
\begin{align}
\|\h_j(u)\|_{L^p}
&\le
\frac{1}{u^3}
\left\|
\E\left[
\|\bxi_j'-\bxi_j\|^4
\,\middle|\,\bxi_j
\right]
\right\|_{L^p}\le
\frac{1}{u^3}
\|\bxi_j'-\bxi_j\|_{L^{4p}}^4.
\label{eq:EF-cal-hj-trunc}
\end{align}
By Minkowski's inequality and
\eqref{eq:EF-cal-score-moments}, $\|\bxi_j'-\bxi_j\|_{L^{4p}}
\le
\|\bxi_j'\|_{L^{4p}}
+
\|\bxi_j\|_{L^{4p}}
\le
Cp\|\v_j\|$.
Therefore,
\begin{equation}
\|\h_j(u)\|_{L^p}
\le
C\frac{p^4\|\v_j\|^4}{u^3}.
\label{eq:EF-cal-hj-second}
\end{equation}
Combining \eqref{eq:EF-cal-hj-first} and
\eqref{eq:EF-cal-hj-second} yields
\begin{equation}
\|\h_j(u)\|_{L^p}
\le
C\min\left\{
p\|\v_j\|,
\frac{p^4\|\v_j\|^4}{u^3}
\right\}.
\label{eq:EF-cal-hj-bound}
\end{equation}
Since the $\h_j(u)$ are independent and centered, \eqref{eq:sym-hilbert-khintchine} gives
\begin{equation}
\left\|\sum_j\h_j(u)\right\|_{L^p}
\le
C\sqrt p
\left\{
\sum_j\|\h_j(u)\|_{L^p}^2
\right\}^{1/2}.
\label{eq:EF-cal-hj-sum}
\end{equation}
Using the first bound in \eqref{eq:EF-cal-hj-bound}, together with
$\sum_j\|\v_j\|^2\le Cr$, we obtain
\begin{align}
\left\|\sum_j\h_j(u)\right\|_{L^p}
&\le
C\sqrt p
\left\{
p^2\sum_j\|\v_j\|^2
\right\}^{1/2}\le
C\sqrt r\,p^{3/2}.
\label{eq:EF-cal-hj-sum-first}
\end{align}
Using the second bound in \eqref{eq:EF-cal-hj-bound}, we obtain
\begin{align}
\left\|\sum_j\h_j(u)\right\|_{L^p}
&\le
C\sqrt p
\left\{
\frac{p^8}{u^6}
\sum_j\|\v_j\|^8
\right\}^{1/2}.
\label{eq:EF-cal-hj-sum-second-a}
\end{align}
Note that
\begin{align}
\sum_j\|\v_j\|^8
&=
\sum_j
\|\v_j\|^6\|\v_j\|^2\le
\left(\max_j\|\v_j\|\right)^6
\sum_j\|\v_j\|^2\le
C
\left(\frac{\kappa r}{d_k}\right)^3 r.
\label{eq:EF-cal-v-eight-bound}
\end{align}
where we have used $\sum_j\|\v_j\|^2\le Cr$ and
$\max_j\|\v_j\|^2
\le
\brac{C\kappa r}/{d_k}$. Substituting \eqref{eq:EF-cal-v-eight-bound} into
\eqref{eq:EF-cal-hj-sum-second-a} gives
\begin{align}
\left\|\sum_j\h_j(u)\right\|_{L^p}
\le
C\sqrt r\,
\frac{p^{9/2}}{u^3}
\left(\frac{\kappa r}{d_k}\right)^{3/2}.
\label{eq:EF-cal-hj-sum-second}
\end{align}
Combining
\eqref{eq:EF-cal-hj-sum-first} and
\eqref{eq:EF-cal-hj-sum-second}, we obtain, for every $u>0$,
\begin{equation}
\left\|\sum_j\h_j(u)\right\|_{L^p}
\le
C\sqrt r
\min\left\{
p^{3/2},
\frac{p^{9/2}}{u^3}
\left(\frac{\kappa r}{d_k}\right)^{3/2}
\right\}.
\label{eq:EF-cal-hj-sum-final}
\end{equation}
Since $J$ is uniform on $[d_k]$ and
$\y=\bxi_J'-\bxi_J$, we have
\begin{equation}
\r_t
=
\sum_{j=1}^{d_k}
\h_j\left(\sqrt{\frac{e^{2t}-1}{p}}\right).
\label{eq:EF-cal-rt-hj}
\end{equation}
Combining \eqref{eq:EF-cal-hj-sum-final} and \eqref{eq:EF-cal-rt-hj},
we obtain
\begin{equation}
\|\r_t\|_{L^p}
\le
C\sqrt r
\min\left\{
p^{3/2},
\frac{
p^6(\kappa r/d_k)^{3/2}
}{
(e^{2t}-1)^{3/2}
}
\right\}.
\label{eq:EF-cal-rt-bound}
\end{equation}
It remains to integrate this bound. Set $v=e^{2t}-1$.
Then
\[
dt=\frac{dv}{2(1+v)},
\qquad
e^{-t}=(1+v)^{-1/2},\qquad
e^{-t}\,dt
=
\frac{dv}{2(1+v)^{3/2}}
\le
\frac{dv}{2}.
\]
Using \eqref{eq:EF-cal-rt-bound},
\begin{align}
\int_0^\infty e^{-t}\|\r_t\|_{L^p}\,dt
&\le
C\sqrt r
\int_0^\infty
\min\left\{
p^{3/2},
p^6
\left(\frac{\kappa r}{d_k}\right)^{3/2}
v^{-3/2}
\right\}
\,dv.
\label{eq:EF-cal-rt-integral}
\end{align}
The two terms inside the minimum are equal when $v=\frac{\kappa r p^3}{d_k}$. Hence, splitting the integral at this point gives
\begin{align*}
\int_0^\infty e^{-t}\|\r_t\|_{L^p}\,dt
&\le
C\sqrt r
\int_0^{\kappa r p^3/d_k}
p^{3/2}\,dv +
C\sqrt r\,
p^6
\left(\frac{\kappa r}{d_k}\right)^{3/2}
\int_{\kappa r p^3/d_k}^{\infty}
v^{-3/2}\,dv\le
\frac{C\kappa r^{3/2}p^{9/2}}{d_k}.
\end{align*}
Substitution into \eqref{eq:EF-cal-exchangeable-bound} proves
\begin{equation}\label{eq:EF-cal-wp-full-varying}
\mathcal W_p(\w,N_r(\bzero,\bI_r))
\le C\left\{
\frac{\sqrt\kappa\,r^{5/4}p^3}{\sqrt{d_k}}
+\frac{\kappa r^{3/2}p^{9/2}}{d_k}\right\}.
\end{equation}
For $p=100\log N$, the ratio of the second term to the first is
$\sqrt\kappa\,r^{1/4}p^{3/2}/\sqrt{d_k}$.
Condition~\eqref{eq:EF-cal-conditions}, with its constant sufficiently small,
bounds this ratio by one.%

An optimal $\mathcal W_p$ coupling followed by Markov's inequality
therefore gives
\begin{equation}\label{eq:EF-cal-score-coupling}
\PP\left\{
\|-(\bH_{k,i}^\star)^{-1/2}\g_{k,i}^\star-\z_{k,i}\|
>\frac{C\sqrt\kappa\,r^{5/4}(\log N)^3}{\sqrt{d_k}}
\right\}\le N^{-100}.
\end{equation}
Write $\tilde\g_{k,i}^\star
:=
-(\bH_{k,i}^\star)^{-1/2}\g_{k,i}^\star$. Under the coupling in \eqref{eq:EF-cal-score-coupling}, let
$\z_{k,i}\sim N_r(\bzero,\bI_r)$ with $\boldsymbol{\zeta}_{k,i}
=
(\bH_{k,i}^\star)^{1/2}\z_{k,i}$. Define the $r\times 2r$ matrix
\[
\bL_i
:=
\bA_i^{-1/2}
\begin{bmatrix}
(\bH_{0,i}^\star)^{-1/2}
&
-(\bH_{1,i}^\star)^{-1/2}
\end{bmatrix}.
\]
Then
\begin{align}
\bA_i^{1/2}\s_i
&=
\bL_i
\begin{bmatrix}
\tilde\g_{0,i}^\star\\
\tilde\g_{1,i}^\star
\end{bmatrix},
\qquad
\bA_i^{1/2}\s_i^{\rm G}
=
\bL_i
\begin{bmatrix}
\z_{0,i}\\
\z_{1,i}
\end{bmatrix}.
\label{eq:EF-cal-effective-score-map}
\end{align}
It is easy to see that $\bL_i\bL_i^\top=\bI_r$. Fix any $\s\in\RR^r$ and consider the
paired standardized score
\begin{align}
\tilde\g_i(\s)
:=
\bL_i^\top\bA_i^{1/2}\s=
\begin{bmatrix}
(\bH_{0,i}^\star)^{-1/2}\\
-(\bH_{1,i}^\star)^{-1/2}
\end{bmatrix}
\s.
\label{eq:EF-cal-score-representation-s}
\end{align}
For this pair, the difference coordinate in
\Cref{lem:diff-coordinate-completion} is
\begin{align*}
\v
&=
(\bH_{0,i}^\star)^{-1}\s
-
(\bH_{1,i}^\star)^{-1}(-\s)=
\left\{
(\bH_{0,i}^\star)^{-1}
+
(\bH_{1,i}^\star)^{-1}
\right\}\s
=
\bA_i\s.
\end{align*}
Consequently, after expanding
$\frac12\|\d-\v\|_{\bA_i^{-1}}^2$
and dropping the term independent of $\d$, the resulting
difference-coordinate problem is exactly
\[
\d_i^\gamma(\s)
=
\arg\min_{\d\in\RR^r}
\left\{
\frac12\d^\top\bA_i^{-1}\d
-\s^\top\d
+\gamma\|\d\|
\right\}.
\]
We thus can apply
\Cref{prop:normalized-score-lipschitz-completion}
and obtain
\begin{align}
\|\bC_i\d_i^\gamma(\s)\|
&\le
C\kappa
\sqrt{\frac{\mu_1}{\mu_0(\mu_0+\mu_1)}}
\|\tilde\g_i(\s)\|=
C\kappa
\sqrt{\frac{\mu_1}{\mu_0(\mu_0+\mu_1)}}
\|\bA_i^{1/2}\s\|.
\label{eq:EF-cal-residual-upper-effective-score}
\end{align}
Set $h:={C\sqrt\kappa\,r^{5/4}(\log N)^3}/
{\sqrt{d_0\wedge d_1}}$. By \eqref{eq:EF-cal-score-coupling}, with probability at least $1-2N^{-100}$,
\begin{align}
\left\|
\begin{bmatrix}
\tilde\g_{0,i}^\star-\z_{0,i}\\
\tilde\g_{1,i}^\star-\z_{1,i}
\end{bmatrix}
\right\|
&\le \sqrt{2}h
\label{eq:EF-cal-paired-score-coupling}
\end{align}
On this event, subtracting the two identities in
\eqref{eq:EF-cal-effective-score-map} yields
\begin{align}
\|\bA_i^{1/2}(\s_i-\s_i^{\rm G})\|
&=
\left\|
\bL_i
\begin{bmatrix}
\tilde\g_{0,i}^\star-\z_{0,i}\\
\tilde\g_{1,i}^\star-\z_{1,i}
\end{bmatrix}
\right\|\le
\left\|
\begin{bmatrix}
\tilde\g_{0,i}^\star-\z_{0,i}\\
\tilde\g_{1,i}^\star-\z_{1,i}
\end{bmatrix}
\right\|
\le Ch.
\label{eq:EF-cal-effective-coupling-A}
\end{align}
We conclude from
\eqref{eq:EF-cal-effective-coupling-A} and \eqref{eq:EF-cal-spectrum-varying} that
\begin{equation}\label{eq:EF-cal-effective-coupling}
\|\s_i-\s_i^{\rm G}\|\le \op{
\bA_i^{-1/2}}\op{
\bA_i^{1/2}(\s_i-\s_i^{\rm G})}
\le
C
\sqrt{
\frac{\kappa\mu_0\mu_1}{\mu_0+\mu_1}
}\,h
\end{equation}
with probability at least $1-2N^{-100}$.
\paragraph{Bounds for the standardized score $\tilde\g_{k,i}^\star$.}
Bernstein's inequality
on a $1/2$-net of the unit sphere, with cardinality at most $5^r$, gives
\begin{equation}\label{eq:EF-cal-score-tail}
\PP\left\{\|\tilde\g_{k,i}^\star\|
>C\left[\sqrt{r+t}
+\sqrt{\frac{\kappa r}{d_k}}(r+t)\right]\right\}
\le2e^{-t},\qquad t\ge0.
\end{equation}
Note that
$\kappa r(r+\log N)\le c(d_0\wedge d_1)$ follows from the conditions in \Cref{lem:EF-relative-calibration}.%

Thus a truncation at $K\sqrt{r+\log N}$, with sufficiently large fixed
$K$, has arbitrarily small polynomial tail probability and tail moments.
For example, integration of \eqref{eq:EF-cal-score-tail}, using
$r\le d_k\le N$, gives
\begin{equation}\label{eq:EF-cal-tail-moment-varying}
\left\|\tilde\g_{k,i}^\star
\mathbf1\{\|\tilde\g_{k,i}^\star\|>K\sqrt{r+\log N}\}\right\|_{L^4}
\le C N^{-20}.
\end{equation}
The same conclusion holds for standard Gaussian
vectors.

\paragraph{Relative comparison near the fusion threshold.}
The remaining issue is the threshold at $\|\s\|=\gamma$. Recall from the
optimality condition that
\[
\d_i^\gamma(\s)=\bzero
\quad\Longleftrightarrow\quad
\|\s\|\le\gamma.
\]
Thus a small perturbation of the score can change the residual only when the
Gaussian score lies sufficiently close to, or outside, this threshold. We
first establish a Gaussian tail bound that controls the probability of this
event by the corresponding excess second moment. Let $\boldsymbol Z$ be a centered Gaussian vector whose covariance matrix
has smallest eigenvalue at least one, and let $U=\|\boldsymbol Z\|$. Write $f$ for the density of $U$ on $(0,\infty)$ and
\[
T(u):=\PP(U>u)=\int_u^\infty f(v)\,dv.
\]
We claim that, uniformly in the dimension of $\boldsymbol Z$ and in the
largest eigenvalue of its covariance matrix,
\begin{equation}
\label{eq:EF-cal-tail-excess}
\PP(U>t-h_0)=T((t-h_0)_+)
\le
C(1+t)^2\E(U-t)_+^2
\end{equation}
whenever $t,h_0\ge0$ and $h_0(1+t)\le c$.
To prove this claim, let $\boldsymbol\Sigma$ be the covariance matrix of
$\boldsymbol Z$. Using polar coordinates, the radial density can be written as
\[
f(u)
=
c_{\boldsymbol\Sigma}
u^{r-1}
\int_{\mathbb S^{r-1}}
\exp\left\{
-\frac{u^2}{2}
\boldsymbol\theta^\top
\boldsymbol\Sigma^{-1}
\boldsymbol\theta
\right\}
\,d\boldsymbol\theta,
\qquad u>0.
\]
For $u>0$ and $v\ge0$,
\begin{align*}
&(u+v)^{r-1}
\exp\left\{
-\frac{(u+v)^2}{2}\boldsymbol\theta^\top
\boldsymbol\Sigma^{-1}
\boldsymbol\theta
\right\}
\\
&\qquad=
u^{r-1}
\exp\left\{
-\frac{ u^2}{2}\boldsymbol\theta^\top
\boldsymbol\Sigma^{-1}
\boldsymbol\theta
\right\}
\left(1+\frac vu\right)^{r-1}
\exp\left\{
-
\left(uv+\frac{v^2}{2}\boldsymbol\theta^\top
\boldsymbol\Sigma^{-1}
\boldsymbol\theta\right)
\right\}
\\
&\qquad\ge
u^{r-1}
\exp\left\{
-\frac{ u^2}{2}\boldsymbol\theta^\top
\boldsymbol\Sigma^{-1}
\boldsymbol\theta
\right\}
\exp\left\{
-uv-\frac{v^2}{2}
\right\}.
\end{align*}
After integrating over $\boldsymbol\theta$, this gives
\begin{equation}
\label{eq:EF-cal-radial-density-comparison}
f(u+v)
\ge
\exp\left\{-uv-\frac{v^2}{2}\right\}f(u).
\end{equation}
Take $0\le v\le {1}/\brac{1+u}$, then $uv+{v^2}/{2} \le 3/2$, and \eqref{eq:EF-cal-radial-density-comparison} implies $f(u+v)\ge c f(u)$ throughout this interval. Therefore
\begin{align*}
T(u)=
\int_u^\infty f(w)\,dw\ge
\int_0^{1/(1+u)}f(u+v)\,dv\ge
\frac{c}{1+u}f(u).
\end{align*}
Thus we obtain that
\begin{align*}
\log
\frac{T((t-h_0)_+)}{T(t)}
&=\int_{(t-h_0)_+}^{t}-\frac{d}{du}\log T(u)
=
\int_{(t-h_0)_+}^{t}
\frac{f(u)}{T(u)}\,du
\\
&\le
C
\int_{(t-h_0)_+}^{t}(1+u)\,du\le
C h_0(1+t).
\end{align*}
Using $h_0(1+t)\le c$, the right-hand side is bounded by a universal
constant. Hence
\begin{equation}
\label{eq:EF-cal-tail-left-shift}
T((t-h_0)_+)
\le
C T(t).
\end{equation}
On the other hand,
\begin{align*}
\log
\frac{T(t)}{
T\left(t+\frac{2}{1+t}\right)}
&=
\int_t^{t+2/(1+t)}
\frac{f(u)}{T(u)}\,du\le
C\int_t^{t+2/(1+t)}(1+u)\,du\le C.
\end{align*}
Therefore
\begin{equation}
\label{eq:EF-cal-tail-right-shift}
T\left(t+\frac{2}{1+t}\right)
\ge
cT(t).
\end{equation}
Using \eqref{eq:EF-cal-tail-right-shift}, we then can arrive at
\begin{align*}
\E(U-t)_+^2
&=
2\int_0^\infty v\PP(U>t+v)\,dv
=
2\int_0^\infty vT(t+v)\,dv\\
&\ge
2
T\left(t+\frac{2}{1+t}\right)
\int_0^{2/(1+t)}v\,dv\ge
\frac{c}{(1+t)^2}T(t).
\end{align*}
Thus
\begin{equation}
\label{eq:EF-cal-tail-by-excess}
T(t)
\le
C(1+t)^2\E(U-t)_+^2.
\end{equation}
Combining
\eqref{eq:EF-cal-tail-left-shift} and
\eqref{eq:EF-cal-tail-by-excess}
proves \eqref{eq:EF-cal-tail-excess}.

Now for each row $i$, define the coupling event
\begin{align}
\mathcal E_i^{\rm cpl}
:=
\bigcap_{k=0}^1
\left\{
\left\|
\tilde\g_{k,i}^\star-\z_{k,i}
\right\|
\le
\frac{
C\sqrt\kappa\,r^{5/4}(\log N)^3
}{
\sqrt{d_k}
}
\right\}.
\label{eq:EF-cal-coupling-event}
\end{align}
Note that $\PP(\mathcal E_i^{\rm cpl})\ge 1-2N^{-100}$, and \eqref{eq:EF-cal-effective-coupling}
holds on $\mathcal E_i^{\rm cpl}$. Set
\[
U_i
=
\|\s_i^{\rm G}\|
\sqrt{
\frac{\mu_0+\mu_1}{\mu_0\mu_1}
},
\qquad
t_\gamma
=
\gamma
\sqrt{
\frac{\mu_0+\mu_1}{\mu_0\mu_1}
},\qquad
h_0=C\sqrt\kappa\,h.
\]
It is readily verified that $U_i$ is the norm of a Gaussian vector whose covariance matrix has smallest eigenvalue at least one. We next identify when the coupling can affect the residual.
Suppose that both $\mathcal E_i^{\rm cpl}$ occurs and
$U_i\le t_\gamma-h_0$, then $\|\s_i^{\rm G}\|
\le\gamma$. Moreover, by defintions and \eqref{eq:EF-cal-effective-coupling},
\begin{align*}
\sqrt{
\frac{\mu_0+\mu_1}{\mu_0\mu_1}
}
\|\s_i\| \le
\sqrt{
\frac{\mu_0+\mu_1}{\mu_0\mu_1}
}
\|\s_i^{\rm G}\|
+
\sqrt{
\frac{\mu_0+\mu_1}{\mu_0\mu_1}
}
\|\s_i-\s_i^{\rm G}\| \le
U_i+h_0\le
t_\gamma.
\end{align*}
Hence $\|\s_i\|\le\gamma$.
The threshold characterization of the proximal solution therefore gives $\d_i^\gamma(\s_i)
=
\d_i^\gamma(\s_i^{\rm G})
=
\bzero$. Consequently,
\[
\bC_i\d_i^\gamma(\s_i)
=
\bC_i\d_i^\gamma(\s_i^{\rm G})
=
\bzero.
\]
Thus, on $\mathcal E_i^{\rm cpl}$, the two residuals can differ only when
\[
U_i>t_\gamma-h_0.
\]
By \Cref{prop:normalized-score-lipschitz-completion},
the residual map is Lipschitz in the paired standardized score coordinates.
On $\mathcal E_i^{\rm cpl}$ this gives
\begin{align}
&
\left|
\|\bC_i\d_i^\gamma(\s_i)\|
-
\|\bC_i\d_i^\gamma(\s_i^{\rm G})\|
\right|\le
C\kappa
\sqrt{
\frac{\mu_1}{
\mu_0(\mu_0+\mu_1)
}
}
h
\mathbf1\{U_i>t_\gamma-h_0\}.
\label{eq:EF-cal-residual-difference-threshold}
\end{align}
Therefore
\begin{align}
\E\left[
\left|
\|\bC_i\d_i^\gamma(\s_i)\|
-
\|\bC_i\d_i^\gamma(\s_i^{\rm G})\|
\right|^2
\mathbf1\{\mathcal E_i^{\rm cpl}\}
\right]\le
C\kappa^2
\frac{\mu_1}{
\mu_0(\mu_0+\mu_1)
}
h^2
\PP(U_i>t_\gamma-h_0).
\label{eq:EF-cal-residual-difference-prob}
\end{align}
We first consider $t_\gamma
\le
K\sqrt{\kappa(r+\log N)}$. Under this range of $\gamma$, the condition
\eqref{eq:EF-cal-conditions}, with its constant sufficiently small, implies $h_0(1+t_\gamma)\le c$.%

Hence
\eqref{eq:EF-cal-tail-excess} applies and gives
\begin{align}
\PP(U_i>t_\gamma-h_0)
&\le
C(1+t_\gamma)^2
\E(U_i-t_\gamma)_+^2.
\label{eq:EF-cal-threshold-crossing-prob}
\end{align}
It remains to express the excess moment on the right in terms of the
Gaussian residual itself. By \eqref{eq:EF-cal-radial}, we get
\begin{align*}
(U_i-t_\gamma)_+
&=
\sqrt{
\frac{\mu_0+\mu_1}{\mu_0\mu_1}
}
\left(
\|\s_i^{\rm G}\|-\gamma
\right)_+\le
C\sqrt{
\frac{\mu_0+\mu_1}{\mu_0\mu_1}
}\kappa\mu_0
\|\bC_i\d_i^\gamma(\s_i^{\rm G})\|.
\end{align*}
Therefore
\begin{align}
\E(U_i-t_\gamma)_+^2
&\le
C\kappa^2
\frac{
\mu_0(\mu_0+\mu_1)
}{
\mu_1
}
\E
\|\bC_i\d_i^\gamma(\s_i^{\rm G})\|^2.
\label{eq:EF-cal-excess-by-residual}
\end{align}
Substituting
\eqref{eq:EF-cal-threshold-crossing-prob}
and
\eqref{eq:EF-cal-excess-by-residual}
into
\eqref{eq:EF-cal-residual-difference-prob},
we obtain
\begin{align}
&
\E\left[
\left|
\|\bC_i\d_i^\gamma(\s_i)\|
-
\|\bC_i\d_i^\gamma(\s_i^{\rm G})\|
\right|^2
\mathbf1\{\mathcal E_i^{\rm cpl}\}
\right]\le
C\kappa^4h^2(1+t_\gamma)^2
\E
\|\bC_i\d_i^\gamma(\s_i^{\rm G})\|^2.
\label{eq:EF-cal-relative-row-second-moment}
\end{align}
We next control the contribution from the complement of the coupling
event $\mathcal E_i^{\rm cpl}$. A standard fourth-moment inequality for sums of independent centered
random vectors gives
\begin{align}
\E\|\tilde\g_{k,i}^\star\|^4
&\le
C\left\{
\left(
\sum_{j=1}^{d_k}
\E\|\bxi_{k,ij}\|^2
\right)^2
+
\sum_{j=1}^{d_k}
\E\|\bxi_{k,ij}\|^4
\right\}.
\label{eq:EF-cal-score-fourth-start}
\end{align}
Combined with \eqref{eq:EF-cal-score-moments} and
\eqref{eq:EF-cal-conditions}, we get
\begin{equation}
\E\|\tilde\g_{k,i}^\star\|^4
\le Cr^2,
\qquad
\|\tilde\g_{k,i}^\star\|_{L^4}
\le C\sqrt r.
\label{eq:EF-cal-score-fourth}
\end{equation}
The same bound holds for the standard Gaussian vector $\z_{k,i}$. Combining \eqref{eq:EF-cal-residual-upper-effective-score} and \eqref{eq:EF-cal-score-fourth} yields
\begin{align}
\|\|\bC_i\d_i^\gamma(\s_i)\|\|_{L^4}
&\le
C\kappa
\sqrt{
\frac{\mu_1}{\mu_0(\mu_0+\mu_1)}
}
\left\|
\left\|
\begin{bmatrix}
\tilde\g_{0,i}^\star\\
\tilde\g_{1,i}^\star
\end{bmatrix}
\right\|
\right\|_{L^4}\le
C\kappa
\sqrt{
\frac{r\mu_1}{\mu_0(\mu_0+\mu_1)}
}.
\label{eq:EF-cal-residual-L4}
\end{align}
Exactly the same argument, with
$(\z_{0,i},\z_{1,i})$ in place of
$(\tilde\g_{0,i}^\star,\tilde\g_{1,i}^\star)$, gives the same bound for $\|\|\bC_i\d_i^\gamma(\s_i^{\rm G})\|\|_{L^4}$. These fourth-moment bounds control the exceptional event on which the
coupling fails. Thus, we have
\begin{align}
&
\left\|
\brac{\|\bC_i\d_i^\gamma(\s_i)\|-\|\bC_i\d_i^\gamma(\s_i^{\rm G})\|}
\mathbf1\{(\mathcal E_i^{\rm cpl})^c\}
\right\|_{L^2}
\notag\\
&\quad\le
\left\|
\|\bC_i\d_i^\gamma(\s_i)\|
\mathbf1\{(\mathcal E_i^{\rm cpl})^c\}
\right\|_{L^2}
+
\left\|
\|\bC_i\d_i^\gamma(\s_i^{\rm G})\|
\mathbf1\{(\mathcal E_i^{\rm cpl})^c\}
\right\|_{L^2}
\notag\\
&\quad\le
\brac{\|\|\bC_i\d_i^\gamma(\s_i)\|\|_{L^4}
+
\|\|\bC_i\d_i^\gamma(\s_i^{\rm G})\|\|_{L^4}}
\PP\{(\mathcal E_i^{\rm cpl})^c\}^{1/4}
\le
C\kappa
\sqrt{
\frac{\mu_1}{\mu_0(\mu_0+\mu_1)}
}
N^{-20}.
\label{eq:EF-cal-bad-coupling-L2}
\end{align}
Recall that \eqref{eq:EF-cal-threshold-crossing-prob} is obtained for $t_\gamma\le K\sqrt{\kappa(r+\log N)}$. We now consider $t_\gamma>K\sqrt{\kappa(r+\log N)}$. By \eqref{eq:EF-cal-spectrum-varying}, we get
\begin{align}
\|\bA_i^{1/2}\s_i\|
&\ge
c\kappa^{-1/2}
\sqrt{
\frac{\mu_0+\mu_1}{\mu_0\mu_1}
}
\|\s_i\|.
\label{eq:EF-cal-large-gamma-A-lower}
\end{align}
Recall that $\|\bC_i\d_i^\gamma(\s_i)\|>0$ implies $\|\s_i\|>\gamma$. Therefore, if $\|\bC_i\d_i^\gamma(\s_i)\|>0$, then
\begin{align}
\|\bA_i^{1/2}\s_i\|
&>
c\kappa^{-1/2}t_\gamma.
\label{eq:EF-cal-large-gamma-effective-score}
\end{align}
After choosing $K$
sufficiently large, we get
\[
c\kappa^{-1/2}t_\gamma
>
K_0\sqrt{r+\log N}
\]
for an arbitrarily large fixed constant $K_0$. Hence we have
\[
\|\bC_i\d_i^\gamma(\s_i)\|>0
\quad\Longrightarrow\quad
\left\|
\begin{bmatrix}
\tilde\g_{0,i}^\star\\
\tilde\g_{1,i}^\star
\end{bmatrix}
\right\|
>
K_0\sqrt{r+\log N}.
\]
The Lipschitz bound at the zero score therefore gives
\begin{align}
\|\bC_i\d_i^\gamma(\s_i)\|
&\le
C\kappa
\sqrt{
\frac{\mu_1}{\mu_0(\mu_0+\mu_1)}
}
\left\|
\begin{bmatrix}
\tilde\g_{0,i}^\star\\
\tilde\g_{1,i}^\star
\end{bmatrix}
\right\|\times
\mathbf1
\left\{
\left\|
\begin{bmatrix}
\tilde\g_{0,i}^\star\\
\tilde\g_{1,i}^\star
\end{bmatrix}
\right\|
>
K_0\sqrt{r+\log N}
\right\}.
\label{eq:EF-cal-large-gamma-residual}
\end{align}
Using \eqref{eq:EF-cal-tail-moment-varying} separately for the two
views, and increasing $K_0$ if necessary, we obtain
\begin{equation}
\|\|\bC_i\d_i^\gamma(\s_i)\|\|_{L^2}
\le
C\kappa
\sqrt{
\frac{\mu_1}{\mu_0(\mu_0+\mu_1)}
}
N^{-10}.
\label{eq:EF-cal-large-gamma-ideal}
\end{equation}
The same reasoning applies to the Gaussian score pair
$(\z_{0,i},\z_{1,i})$, since the same tail-moment bound holds for
standard Gaussian vectors. Hence
\begin{equation}
\|\|\bC_i\d_i^\gamma(\s_i^{\rm G})\|\|_{L^2}
\le
C\kappa
\sqrt{
\frac{\mu_1}{\mu_0(\mu_0+\mu_1)}
}
N^{-10}.
\label{eq:EF-cal-large-gamma-gaussian}
\end{equation}
We can now combine the two ranges of $\gamma$. In the moderate range $t_\gamma
\le
K\sqrt{\kappa(r+\log N)}$,
the relative comparison on $\mathcal E_i^{\rm cpl}$, together with
\eqref{eq:EF-cal-bad-coupling-L2}, gives
\begin{align}
\|\|\bC_i\d_i^\gamma(\s_i)\|-\|\bC_i\d_i^\gamma(\s_i^{\rm G})\|\|_{L^2}
&\le
C\kappa^2h(1+t_\gamma)
\|\|\bC_i\d_i^\gamma(\s_i^{\rm G})\|\|_{L^2} +
C\kappa
\sqrt{
\frac{\mu_1}{\mu_0(\mu_0+\mu_1)}
}
N^{-20}.
\label{eq:EF-cal-row-relative-L2}
\end{align}
Note that in this range for $\gamma$, we have
\begin{equation}
\kappa^2h(1+t_\gamma)
\le
\frac{
C\kappa^3r^{5/4}\sqrt{r+\log N}(\log N)^3
}{
\sqrt{d_0\wedge d_1}
}.
\label{eq:EF-cal-relative-factor-final}
\end{equation}
By definitions, we have
\begin{align*}
\E W_{\calI}^{\rm ideal}(\gamma)^2
=
\frac1{n_*}\sum_{i\in\calI}
\E \|\bC_i\d_i^\gamma(\s_i)\|^2,\qquad \E W_{\calI}^{\rm G}(\gamma)^2
=
\frac1{n_*}\sum_{i\in\calI}
\E \|\bC_i\d_i^\gamma(\s_i^{\rm G})\|^2.
\end{align*}
By the triangle inequality in the Hilbert space,
\begin{align}
\left|
\sqbrac{\E W_{\calI}^{\rm ideal}(\gamma)^2}^{1/2}
-
\sqbrac{\E W_{\calI}^{\rm G}(\gamma)^2}^{1/2}
\right|\le
\sqbrac{
\frac1{n_*}
\sum_{i\in\calI}
\E
|\|\bC_i\d_i^\gamma(\s_i)\|-\|\bC_i\d_i^\gamma(\s_i^{\rm G})\||^2
}^{1/2}.
\label{eq:EF-cal-row-to-curve}
\end{align}
Applying
\eqref{eq:EF-cal-row-relative-L2} and
\eqref{eq:EF-cal-relative-factor-final} in the moderate range gives
\begin{align*}
\left|
\sqbrac{\E W_{\calI}^{\rm ideal}(\gamma)^2}^{1/2}
-
\sqbrac{\E W_{\calI}^{\rm G}(\gamma)^2}^{1/2}
\right|&\le
\frac{
C\kappa^3r^{5/4}\sqrt{r+\log N}(\log N)^3
}{
\sqrt{d_0\wedge d_1}
}
\sqbrac{\E W_{\calI}^{\rm G}(\gamma)^2}^{1/2}\\
&+
C\kappa
\sqrt{
\frac{\mu_1}{\mu_0(\mu_0+\mu_1)}
}
N^{-20}.
\end{align*}
In the large range, \eqref{eq:EF-cal-large-gamma-ideal} and
\eqref{eq:EF-cal-large-gamma-gaussian} imply directly that the
left-hand side is bounded by
\[
C\kappa
\sqrt{
\frac{\mu_1}{\mu_0(\mu_0+\mu_1)}
}
N^{-10}.
\]
Combining the two ranges gives,
uniformly over $\gamma\ge0$,
\begin{align}
&\left|
\sqbrac{\E W_{\calI}^{\rm ideal}(\gamma)^2}^{1/2}
-
\sqbrac{\E W_{\calI}^{\rm G}(\gamma)^2}^{1/2}
\right|
\notag\\
&\quad\le
\frac{
C\kappa^3r^{5/4}\sqrt{r+\log N}(\log N)^3
}{
\sqrt{d_0\wedge d_1}
}
\sqbrac{\E W_{\calI}^{\rm G}(\gamma)^2}^{1/2}
+
C\kappa
\sqrt{
\frac{\mu_1}{\mu_0(\mu_0+\mu_1)}
}
N^{-10}.
\label{eq:EF-cal-relative-score-moments}
\end{align}

\paragraph{Hessian substitution.}
Put hats on $\bA_i$, $\bC_i$, and $\d_i^\gamma$ when the pilot
Hessians are used. The relative Hessian bound gives
\[
(1-\varepsilon_{H,\calI})\bH_{k,i}^\star
\preceq\hat\bH_{k,i}\preceq
(1+\varepsilon_{H,\calI})\bH_{k,i}^\star,
\qquad
(1-\varepsilon_{H,\calI})\bA_i^{-1}
\preceq\hat\bA_i^{-1}\preceq
(1+\varepsilon_{H,\calI})\bA_i^{-1}.
\]
Fix the linear coefficient $\s$ in the two optimization problems.
Subtracting their optimality conditions and using monotonicity gives
\begin{align*}
&\|\hat\d_i^\gamma(\s)-\d_i^\gamma(\s)\|_{\hat\bA_i^{-1}}^2\le
\left|\sqbrac{\hat\d_i^\gamma(\s)-\d_i^\gamma(\s)}^\top
(\bA_i^{-1}-\hat\bA_i^{-1})\d_i^\gamma(\s)\right|.
\end{align*}
Consequently,
\begin{align*}
\|\hat\d_i^\gamma(\s)-\d_i^\gamma(\s)\|_{\bA_i^{-1}}
&\le C\varepsilon_{H,\calI}\|\d_i^\gamma(\s)\|_{\bA_i^{-1}},\\
\|\bA_i^{1/2}\{\hat\bA_i^{-1}\hat\d_i^\gamma(\s)
-\bA_i^{-1}\d_i^\gamma(\s)\}\|
&\le C\varepsilon_{H,\calI}\|\d_i^\gamma(\s)\|_{\bA_i^{-1}}.
\end{align*}
By \eqref{eq:EF-cal-CA-varying}, the residual difference is
\begin{align*}
\hat\bC_i\hat\d_i^\gamma(\s)-\bC_i\d_i^\gamma(\s)
={}&\sqbrac{\hat\bH_{0,i}^{-1}-(\bH_{0,i}^\star)^{-1}}
\bA_i^{-1}\d_i^\gamma(\s)+\hat\bH_{0,i}^{-1}
\sqbrac{\hat\bA_i^{-1}\hat\d_i^\gamma(\s)
-\bA_i^{-1}\d_i^\gamma(\s)}.
\end{align*}
For the first term, the relative inverse identity gives
\[
\op{\sqbrac{\hat\bH_{0,i}^{-1}-(\bH_{0,i}^\star)^{-1}}
\bH_{0,i}^\star}
\le C\sqrt\kappa\varepsilon_{H,\calI}.
\]
For the second, \eqref{eq:EF-cal-spectrum-varying} gives
\begin{align*}
\op{\hat\bH_{0,i}^{-1}\bA_i^{-1/2}}
&\le\frac{C\sqrt\kappa}{\mu_0}
\sqrt{\frac{\mu_0\mu_1}{\mu_0+\mu_1}},\qquad
\|\bC_i\d_i^\gamma(\s)\|
\ge\frac{c}{\kappa\mu_0}
\sqrt{\frac{\mu_0\mu_1}{\mu_0+\mu_1}}
\|\d_i^\gamma(\s)\|_{\bA_i^{-1}}.
\end{align*}
We conclude that
\begin{equation}\label{eq:EF-cal-fixed-score-hessian}
\left|\|\hat\bC_i\hat\d_i^\gamma(\s)\|
-\|\bC_i\d_i^\gamma(\s)\|\right|
\le C\kappa^{3/2}\varepsilon_{H,\calI}\|\bC_i\d_i^\gamma(\s)\|.
\end{equation}
The plug-in Gaussian linear coefficient has covariance
$\hat\bA_i^{-1}$, whereas the oracle Gaussian linear coefficient has
covariance $\bA_i^{-1}$. We compare the corresponding residual second
moments directly. The relative Hessian bound implies for $\varepsilon_{H,\calI}$ sufficiently small,
\[
(1+\varepsilon_{H,\calI})^{-1}\bA_i
\preceq
\hat\bA_i
\preceq
(1-\varepsilon_{H,\calI})^{-1}\bA_i.
\]
Consequently,
\begin{equation}
\label{eq:EF-cal-relative-A}
\left\|
\bA_i^{-1/2}
(\hat\bA_i-\bA_i)
\bA_i^{-1/2}
\right\|_{\rm op}
\le
C\varepsilon_{H,\calI}.
\end{equation}
The log-density ratio of the centered Gaussian densities with covariances
$\hat\bA_i^{-1}$ and $\bA_i^{-1}$ is given by
\begin{align}
&
\frac12
\log\det
\left(
\bA_i^{-1/2}
\hat\bA_i
\bA_i^{-1/2}
\right)
-
\frac12
(\bA_i^{1/2}\s)^\top
\sqbrac{
\bA_i^{-1/2}
(\hat\bA_i-\bA_i)
\bA_i^{-1/2}}
(\bA_i^{1/2}\s).
\label{eq:EF-cal-density-ratio-exact}
\end{align}
By \eqref{eq:EF-cal-relative-A}, all eigenvalues of
$\bA_i^{-1/2}\hat\bA_i\bA_i^{-1/2}$ lie in $[1-C\varepsilon_{H,\calI},
1+C\varepsilon_{H,\calI}]$. Therefore
\[
\left|
\log\det
\left(
\bA_i^{-1/2}
\hat\bA_i
\bA_i^{-1/2}
\right)
\right|
\le
Cr\varepsilon_{H,\calI},
\]
while the second term in \eqref{eq:EF-cal-density-ratio-exact} is at most $C\varepsilon_{H,\calI}
\|\bA_i^{1/2}\s\|^2$. It follows that
\begin{equation}
\label{eq:EF-cal-density-comparison}
\left|
\log
\frac{
\det(\hat\bA_i)^{1/2}
\exp\{-\s^\top\hat\bA_i\s/2\}
}{
\det(\bA_i)^{1/2}
\exp\{-\s^\top\bA_i\s/2\}
}
\right|
\le
C\varepsilon_{H,\calI}
\brac{
r+\|\bA_i^{1/2}\s\|^2}.
\end{equation}
Consider first $\|\bA_i^{1/2}\s\|\le K\sqrt{r+\log N}$. On this region, combining \eqref{eq:EF-cal-density-comparison}, \eqref{eq:EF-cal-H-varying}, and $|e^x-1|\le C|x|$ for $|x|\le c$, we therefore obtain
\begin{align}
&
\left|
\frac{
\det(\hat\bA_i)^{1/2}
\exp\{-\s^\top\hat\bA_i\s/2\}
}{
\det(\bA_i)^{1/2}
\exp\{-\s^\top\bA_i\s/2\}
}
-1
\right|\le
C\varepsilon_{H,\calI}(r+\log N).
\label{eq:EF-cal-density-central}
\end{align}
Combining \eqref{eq:EF-cal-fixed-score-hessian} and
\eqref{eq:EF-cal-density-central} gives
\begin{align}
&
\Bigg|
\E_{\s\sim N_r(\bzero,\hat\bA_i^{-1})}
\left[
\|\hat\bC_i\hat\d_i^\gamma(\s)\|^2
\mathbf1
\left\{
\|\bA_i^{1/2}\s\|
\le
K\sqrt{r+\log N}
\right\}
\right]
\notag\\
&\qquad-
\E_{\s\sim N_r(\bzero,\bA_i^{-1})}
\left[
\|\bC_i\d_i^\gamma(\s)\|^2
\mathbf1
\left\{
\|\bA_i^{1/2}\s\|
\le
K\sqrt{r+\log N}
\right\}
\right]
\Bigg|
\notag\\
&\quad\le
C\varepsilon_{H,\calI}
\brac{\kappa^{3/2}+r+\log N}
\E_{\s\sim N_r(\bzero,\bA_i^{-1})}
\|\bC_i\d_i^\gamma(\s)\|^2.
\label{eq:EF-cal-central-second-moment}
\end{align}

It remains to consider the region $\|\bA_i^{1/2}\s\|> K\sqrt{r+\log N}$. By Cauchy--Schwarz, for $K$ sufficiently large we have
\begin{align}
&
\E_{\s\sim N_r(\bzero,\bA_i^{-1})}
\left[
\|\bA_i^{1/2}\s\|^2
\mathbf1
\left\{
\|\bA_i^{1/2}\s\|
>
K\sqrt{r+\log N}
\right\}
\right]
\le
CN^{-20}.
\label{eq:EF-cal-oracle-Gaussian-tail}
\end{align}
Similarly, the same Gaussian tail argument yields
\begin{align}
&
\E_{\s\sim N_r(\bzero,\hat\bA_i^{-1})}
\left[
\|\bA_i^{1/2}\s\|^2
\mathbf1
\left\{
\|\bA_i^{1/2}\s\|
>
K\sqrt{r+\log N}
\right\}
\right]
\le
CN^{-20}.
\label{eq:EF-cal-plugin-Gaussian-tail}
\end{align}
using the the relative covariance bound
$(1-\varepsilon_{H,\calI})\bI_r
\preceq
\bA_i^{1/2}
\hat\bA_i^{-1}
\bA_i^{1/2}
\preceq
(1+\varepsilon_{H,\calI})\bI_r$. Using
\eqref{eq:EF-cal-residual-upper-effective-score} and
\eqref{eq:EF-cal-oracle-Gaussian-tail}, we obtain
\begin{align}
&
\E_{\s\sim N_r(\bzero,\bA_i^{-1})}
\left[
\|\bC_i\d_i^\gamma(\s)\|^2
\mathbf1
\left\{
\|\bA_i^{1/2}\s\|
>
K\sqrt{r+\log N}
\right\}
\right]
\le
C\kappa^2
\frac{\mu_1}
{\mu_0(\mu_0+\mu_1)}
N^{-20}.
\label{eq:EF-cal-oracle-residual-tail}
\end{align}
Moreover,
\eqref{eq:EF-cal-fixed-score-hessian} and
\eqref{eq:EF-cal-H-varying} imply $\|\hat\bC_i\hat\d_i^\gamma(\s)\|
\le
2\|\bC_i\d_i^\gamma(\s)\|$. Combining this inequality with
\eqref{eq:EF-cal-residual-upper-effective-score} and
\eqref{eq:EF-cal-plugin-Gaussian-tail} gives
\begin{align}
&
\E_{\s\sim N_r(\bzero,\hat\bA_i^{-1})}
\left[
\|\hat\bC_i\hat\d_i^\gamma(\s)\|^2
\mathbf1
\left\{
\|\bA_i^{1/2}\s\|
>
K\sqrt{r+\log N}
\right\}
\right]
\le
C\kappa^2
\frac{\mu_1}
{\mu_0(\mu_0+\mu_1)}
N^{-20}.
\label{eq:EF-cal-plugin-residual-tail}
\end{align}

Combining
\eqref{eq:EF-cal-central-second-moment},
\eqref{eq:EF-cal-oracle-residual-tail}, and
\eqref{eq:EF-cal-plugin-residual-tail}, the definitions of
$W_{\calI}^{\rm plug}(\gamma)$ and
$W_{\calI}^{\rm G}(\gamma)$ yields
\begin{align}
&
\left|
\E_{\rm boot}W_{\calI}^{\rm plug}(\gamma)^2
-
\E W_{\calI}^{\rm G}(\gamma)^2
\right|\le
C\varepsilon_{H,\calI}
\brac{\kappa^{3/2}+r+\log N}
\E W_{\calI}^{\rm G}(\gamma)^2 +
C\kappa^2
\frac{\mu_1}
{\mu_0(\mu_0+\mu_1)}
N^{-20}.
\label{eq:EF-cal-averaged-hessian-second-moment}
\end{align}
By \eqref{eq:EF-cal-H-varying}, taking square roots in
\eqref{eq:EF-cal-averaged-hessian-second-moment} gives
\begin{align}
&\left|
\sqbrac{\E_{\rm boot}W_{\calI}^{\rm plug}(\gamma)^2}^{1/2}
-
\sqbrac{\E W_{\calI}^{\rm G}(\gamma)^2}^{1/2}
\right|
\notag\\
&\quad\le
C\varepsilon_{H,\calI}
\brac{\kappa^{3/2}+r+\log N}
\E \sqbrac{W_{\calI}^{\rm G}(\gamma)^2}^{1/2} +
C\kappa
\sqrt{
\frac{\mu_1}
{\mu_0(\mu_0+\mu_1)}
}
N^{-10},
\label{eq:EF-cal-relative-hessian-moments}
\end{align}
uniformly in $\gamma\ge0$.

\paragraph{Row averaging and the empirical bootstrap quantile.}
By \eqref{eq:EF-cal-residual-upper-effective-score} for each fixed $\gamma\in\calG$ and $i\in\calI$, we have
\[
\|\bC_i\d_i^\gamma(\s_i)\|^2\mathbf1\left\{
\|(\tilde\g_{0,i}^\star,\tilde\g_{1,i}^\star)\|
\le
K\sqrt{r+\log N}
\right\}
\le
\frac{
C\kappa^2\mu_1(r+\log N)
}{
\mu_0(\mu_0+\mu_1)
}.
\]
Since a nonnegative random variable bounded by a constant $M$ satisfies
$\operatorname{Var}(X)\le \E X^2\le M\E X$, it follows that
\begin{align*}
&
\operatorname{Var}\left[
\|\bC_i\d_i^\gamma(\s_i)\|^2
\mathbf1\left\{
\|(\tilde\g_{0,i}^\star,\tilde\g_{1,i}^\star)\|
\le K\sqrt{r+\log N}
\right\}
\right]
\\
&\qquad\le
\frac{
C\kappa^2\mu_1(r+\log N)
}{
\mu_0(\mu_0+\mu_1)
}
\E\left[
\|\bC_i\d_i^\gamma(\s_i)\|^2
\mathbf1\left\{
\|(\tilde\g_{0,i}^\star,\tilde\g_{1,i}^\star)\|
\le K\sqrt{r+\log N}
\right\}
\right].
\end{align*}
Bernstein's inequality therefore gives, for every fixed
$\gamma\in\calG$, with probability at least $1-2N^{-C_1}$,
\begin{align}
&
\left|
\frac1{n_*}
\sum_{i\in\calI}
\left[
\|\bC_i\d_i^\gamma(\s_i)\|^2
\mathbf1\left\{
\|(\tilde\g_{0,i}^\star,\tilde\g_{1,i}^\star)\|
\le K\sqrt{r+\log N}
\right\}
\right.\right.
\notag\\[-1mm]
&\hspace{42mm}\left.\left.
-
\E\left\{
\|\bC_i\d_i^\gamma(\s_i)\|^2
\mathbf1\left\{
\|(\tilde\g_{0,i}^\star,\tilde\g_{1,i}^\star)\|
\le K\sqrt{r+\log N}
\right\}
\right\}
\right]
\right|
\notag\\
&\quad\le C\kappa\sqrt{\frac{\mu_1(r+\log N)\log N}{\mu_0(\mu_0+\mu_1)n_*}}
\left[
\frac1{n_*}
\sum_{i\in\calI}
\E\left\{
\|\bC_i\d_i^\gamma(\s_i)\|^2
\mathbf1\left\{
\|(\tilde\g_{0,i}^\star,\tilde\g_{1,i}^\star)\|
\le K\sqrt{r+\log N}
\right\}
\right\}
\right]^{1/2}
\notag\\
&\qquad+\frac{C\kappa^2\mu_1(r+\log N)\log N}{\mu_0(\mu_0+\mu_1)n_*}.
\label{eq:EF-cal-average-Bernstein-detailed}
\end{align}
Because $\log|\calG|\lesssim\log N$, the constant $C_1$ may be chosen
large enough that a union bound makes
\eqref{eq:EF-cal-average-Bernstein-detailed} hold simultaneously for
all $\gamma\in\calG$ with probability at least %
$1-CN^{-12}$%
. Let the two square roots in
\eqref{eq:EF-cal-average-Bernstein-detailed} be denoted only within
this argument by $x$ and $y$, respectively, and let
\[
a=
C\kappa\sqrt{\frac{\mu_1(r+\log N)\log N}{\mu_0(\mu_0+\mu_1)n_*}}.
\]
Then \eqref{eq:EF-cal-average-Bernstein-detailed} has the form $|x^2-y^2|\le Cay+Ca^2$. If $y\ge a$, then $a^2\le ay$, and hence
\[
|x-y|
=
\frac{|x^2-y^2|}{x+y}
\le
\frac{2Cay}{x+y}
\le 2Ca.
\]
If $y<a$, then
\[
x^2
\le
y^2+Cay+Ca^2
\le (2C+1)a^2,
\]
so that $|x-y|\le x+y\le 2(C+1)a$. Thus, in both cases, $|x-y|\lesssim a$. We thus arrive at
\begin{align}
&
\left|
\left[
\frac1{n_*}
\sum_{i\in\calI}
\|\bC_i\d_i^\gamma(\s_i)\|^2
\mathbf1\left\{
\|(\tilde\g_{0,i}^\star,\tilde\g_{1,i}^\star)\|
\le K\sqrt{r+\log N}
\right\}
\right]^{1/2}
\right.
\notag\\
&\qquad\left.
-
\left[
\frac1{n_*}
\sum_{i\in\calI}
\E\left\{
\|\bC_i\d_i^\gamma(\s_i)\|^2
\mathbf1\left\{
\|(\tilde\g_{0,i}^\star,\tilde\g_{1,i}^\star)\|
\le K\sqrt{r+\log N}
\right\}
\right\}
\right]^{1/2}
\right|
\notag\\
&\qquad\le
C\kappa
\sqrt{\frac{\mu_1}{\mu_0(\mu_0+\mu_1)}}
\sqrt{\frac{(r+\log N)\log N}{n_*}}.
\label{eq:EF-cal-average-truncated-root}
\end{align}
We now remove the truncation in \eqref{eq:EF-cal-average-truncated-root}. By
\eqref{eq:EF-cal-tail-moment-varying} and the normalized-score Lipschitz bound, we get
\begin{align*}
&
\E\left[
\|\bC_i\d_i^\gamma(\s_i)\|^2
\mathbf1\left\{
\|(\tilde\g_{0,i}^\star,\tilde\g_{1,i}^\star)\|
>K\sqrt{r+\log N}
\right\}
\right]\le
C\kappa^2
\frac{\mu_1}{\mu_0(\mu_0+\mu_1)}
N^{-20}
\end{align*}
uniformly in $i$ and $\gamma$. The same tail bound, followed by a union bound over
$i\in\calI$ and $k\in\{0,1\}$, gives
\[
\max_{i\in\calI}
\|(\tilde\g_{0,i}^\star,\tilde\g_{1,i}^\star)\|
\le K\sqrt{r+\log N}
\]
on an event of probability at least %
$1-CN^{-12}$%
. On this event every truncation indicator equals one, so
\[
W_{\calI}^{\rm ideal}(\gamma)
=
\left[
\frac1{n_*}\sum_{i\in\calI}
\|\bC_i\d_i^\gamma(\s_i)\|^2
\right]^{1/2}.
\]
using the fact $\bar\f_{0,i}^{\gamma}-\bar\f_{0,i}^{\infty} = \bC_i\d_i^\gamma(\s_i)$ from \Cref{lem:diff-coordinate-completion}.
Hence
\begin{align*}
&
\left|
\left[
\frac1{n_*}\sum_{i\in\calI}
\E\left\{
\|\bC_i\d_i^\gamma(\s_i)\|^2
\mathbf1\left\{
\|(\tilde\g_{0,i}^\star,\tilde\g_{1,i}^\star)\|
\le K\sqrt{r+\log N}
\right\}
\right\}
\right]^{1/2}
-
\sqbrac{\E W_{\calI}^{\rm ideal}(\gamma)^2}^{1/2}
\right|
\\
&\qquad\le
C\kappa
\sqrt{\frac{\mu_1}{\mu_0(\mu_0+\mu_1)}}N^{-10},
\end{align*}
where we used
$|\sqrt{x}-\sqrt{y}|\le\sqrt{|x-y|}$ for $x,y\ge0$.
Combining this inequality with
\eqref{eq:EF-cal-average-truncated-root} yields
\begin{align}
\sup_{\gamma\in\calG}
\left|
W_{\calI}^{\rm ideal}(\gamma)
-
\sqbrac{\E W_{\calI}^{\rm ideal}(\gamma)^2}^{1/2}
\right|
\le
C\kappa
\sqrt{\frac{\mu_1}{\mu_0(\mu_0+\mu_1)}}
\left\{
\sqrt{\frac{(r+\log N)\log N}{n_*}}
+
N^{-10}
\right\},
\label{eq:EF-cal-average}
\end{align}
on an event of probability at least %
$1-CN^{-12}$%
.

We next control the empirical bootstrap quantile. Conditional on the
observed fitted Hessians satisfying \eqref{eq:EF-cal-H-varying}, the
curvature bounds for $\hat\bH_{0,i}$ and $\hat\bH_{1,i}$ agree with those
for $\bH_{0,i}^\star$ and $\bH_{1,i}^\star$ up to universal constant
factors. Consider two collections of standard Gaussian bootstrap seeds
$\{\bxi_{k,i}\}$ and $\{\bxi_{k,i}'\}$, applying
\Cref{prop:normalized-score-lipschitz-completion} gives
\begin{align*}
&
\left|
W_{\calI}^{\rm plug}(\gamma;\{\bxi_{k,i}\})
-
W_{\calI}^{\rm plug}(\gamma;\{\bxi_{k,i}'\})
\right|\le
C\kappa
\sqrt{
\frac{\mu_1}
{\mu_0(\mu_0+\mu_1)n_*}
}
\brac{
\sum_{i\in\calI}
\sum_{k=0}^1
\|\bxi_{k,i}-\bxi_{k,i}'\|^2
}^{1/2}.
\end{align*}
Thus $W_{\calI}^{\rm plug}(\gamma)$ is a Lipschitz function of all
standard Gaussian bootstrap seeds with Lipschitz constant
\[
C\kappa
\sqrt{
\frac{\mu_1}
{\mu_0(\mu_0+\mu_1)n_*}
}.
\]
Gaussian concentration therefore gives,
Hessians,
\begin{align}
&
\PP_{\rm boot}
\brac{
\left|
W_{\calI}^{\rm plug}(\gamma)
-
\E_{\rm boot}W_{\calI}^{\rm plug}(\gamma)
\right|
>
C\kappa
\sqrt{
\frac{\mu_1 t}
{\mu_0(\mu_0+\mu_1)n_*}
}}
\le 2e^{-t},
\qquad t\ge0.
\label{eq:EF-cal-bootstrap-concentration}
\end{align}
The Gaussian Poincar\'e inequality also gives
\[
\operatorname{Var}_{\rm boot}
\brac{
W_{\calI}^{\rm plug}(\gamma)}
\le
\frac{
C\kappa^2\mu_1
}{
\mu_0(\mu_0+\mu_1)n_*
}.
\]
Since
\begin{align*}
\sqbrac{\E_{\rm boot}W_{\calI}^{\rm plug}(\gamma)^2}^{1/2}
-
\E_{\rm boot}W_{\calI}^{\rm plug}(\gamma)&=
\frac{
\operatorname{Var}_{\rm boot}
\brac{W_{\calI}^{\rm plug}(\gamma)}
}{
\sqbrac{\E_{\rm boot}W_{\calI}^{\rm plug}(\gamma)^2}^{1/2}
+
\E_{\rm boot}W_{\calI}^{\rm plug}(\gamma)
}
\\
&\le
\left[
\operatorname{Var}_{\rm boot}
\brac{W_{\calI}^{\rm plug}(\gamma)}
\right]^{1/2},
\end{align*}
\eqref{eq:EF-cal-bootstrap-concentration} and
$\log(|\calG|/\alpha)\lesssim\log N$ imply, for a sufficiently large
universal constant $C$,
\begin{align}
&
\PP_{\rm boot}
\brac{
W_{\calI}^{\rm plug}(\gamma)
<
\sqbrac{\E_{\rm boot}W_{\calI}^{\rm plug}(\gamma)^2}^{1/2}
-
C\kappa
\sqrt{
\frac{\mu_1\log N}
{\mu_0(\mu_0+\mu_1)n_*}
}}
\le
\frac{\alpha_0}{N^{12}|\calG|},
\notag\\
&
\PP_{\rm boot}
\brac{
W_{\calI}^{\rm plug}(\gamma)
>
\sqbrac{\E_{\rm boot}W_{\calI}^{\rm plug}(\gamma)^2}^{1/2}
+
C\kappa
\sqrt{
\frac{\mu_1\log N}
{\mu_0(\mu_0+\mu_1)n_*}
}}
\le
\frac{\alpha_0}{N^{12}|\calG|}.
\label{eq:EF-cal-bootstrap-root-tails}
\end{align}

We next pass from the conditional distribution to the empirical
$(1-5\alpha_0/2)$ bootstrap quantile used in
Algorithm~\ref{alg:bootstrap}. If
$\hat q_{1-5\alpha_0/2,\calI}^{\gamma}$ is smaller than
\[
\sqbrac{\E_{\rm boot}W_{\calI}^{\rm plug}(\gamma)^2}^{1/2}
-
C\kappa
\sqrt{
\frac{\mu_1\log N}
{\mu_0(\mu_0+\mu_1)n_*}
},
\]
then at least $\left\lceil
B\left(1-{5\alpha_0}/{2}\right)
\right\rceil$ of the $B$ bootstrap replicates must fall below this value.
By the first inequality in
\eqref{eq:EF-cal-bootstrap-root-tails}, the expected number of such
replicates is at most ${B\alpha_0}/\brac{N^{12}|\calG|}$. Markov's inequality therefore gives
\begin{align*}
&
\PP_{\rm boot}
\sqbrac{
\hat q_{1-5\alpha_0/2,\calI}^{\gamma}
<
\sqbrac{\E_{\rm boot}W_{\calI}^{\rm plug}(\gamma)^2}^{1/2}
-
C\kappa
\sqrt{
\frac{\mu_1\log N}
{\mu_0(\mu_0+\mu_1)n_*}
}
}\le
\frac{
B\alpha_0/(N^{12}|\calG|)
}{
\left\lceil
B(1-5\alpha_0/2)
\right\rceil
}
\le
\frac{C}{N^{12}|\calG|}.
\end{align*}
Similarly, if
$\hat q_{1-5\alpha_0/2,\calI}^{\gamma}$ is larger than
\[
\sqbrac{\E_{\rm boot}W_{\calI}^{\rm plug}(\gamma)^2}^{1/2}
+
C\kappa
\sqrt{
\frac{\mu_1\log N}
{\mu_0(\mu_0+\mu_1)n_*}
},
\]
then at least $B-
\left\lceil
B\left(1-{5\alpha_0}/{2}\right)
\right\rceil
+1$
bootstrap replicates exceed this value.
The assumption $B\ge
C\alpha_0^{-1}\log(|\calG|/\alpha_0)$ implies $B-
\left\lceil
B\left(1-{5\alpha_0}/{2}\right)
\right\rceil
+1
\ge
B\alpha_0$. Using the second inequality in
\eqref{eq:EF-cal-bootstrap-root-tails}, the expected number of bootstrap
replicates above the upper endpoint is at most ${B\alpha_0}/\brac{N^{12}|\calG|}$. Markov's inequality therefore gives
\begin{align*}
&
\PP_{\rm boot}
\sqbrac{
\hat q_{1-5\alpha_0/2,\calI}^{\gamma}
>
\sqbrac{\E_{\rm boot}W_{\calI}^{\rm plug}(\gamma)^2}^{1/2}
+
C\kappa
\sqrt{
\frac{\mu_1\log N}
{\mu_0(\mu_0+\mu_1)n_*}
}}
\le
\frac{C}{N^{12}|\calG|}.
\end{align*}
A union bound over $\gamma\in\calG$ now gives, with conditional bootstrap
probability at least %
$1-CN^{-12}$%
,
\begin{align}
\sup_{\gamma\in\calG}
\left|
\hat q_{1-5\alpha_0/2,\calI}^{\gamma}
-
\sqbrac{\E_{\rm boot}W_{\calI}^{\rm plug}(\gamma)^2}^{1/2}
\right|
\le
C\kappa
\sqrt{
\frac{\mu_1\log N}
{\mu_0(\mu_0+\mu_1)n_*}
}.
\label{eq:EF-cal-empirical-quantile-root}
\end{align}
\paragraph{Combining the pieces.}
We finally combine the preceding pieces.
By \eqref{eq:EF-cal-relative-score-moments} and \eqref{eq:EF-cal-relative-hessian-moments}, we get
\begin{align}
\sqbrac{\E W_{\calI}^{\rm ideal}(\gamma)^2}^{1/2}
\le{}&
\frac{
1+
C\kappa^3r^{5/4}\sqrt{r+\log N}(\log N)^3/
\sqrt{d_0\wedge d_1}
}{
1-
C\varepsilon_{H,\calI}
\{\kappa^{3/2}+r+\log N\}
}
\sqbrac{\E_{\rm boot}W_{\calI}^{\rm plug}(\gamma)^2}^{1/2}
\notag\\
&+
C\kappa
\sqrt{
\frac{\mu_1}
{\mu_0(\mu_0+\mu_1)}
}
N^{-10}.
\label{eq:EF-cal-ideal-plugin-root}
\end{align}
Choose the fixed constants in \eqref{eq:EF-cal-conditions} and
\eqref{eq:EF-cal-H-varying} so that the numerator's excess above one
and the denominator's deficit below one in the preceding display
are each at most $0.001$. This is possible because those quantities
are bounded by a constant times the square root of the dimension-condition
constant and by a constant times the Hessian-condition constant,
respectively. Then%

\[
\frac{
1+
C\kappa^3r^{5/4}\sqrt{r+\log N}(\log N)^3/
\sqrt{d_0\wedge d_1}
}{
1-
C\varepsilon_{H,\calI}
\{\kappa^{3/2}+r+\log N\}
}
\le
\frac{1.01}{1.005}.
\]
Combining this inequality with
\eqref{eq:EF-cal-empirical-quantile-root} and $\widehat\SE_{\calI,{\sf EF}}(\gamma)
=
1.01
\hat q_{1-5\alpha_0/2,\calI}^{\gamma}$ gives, simultaneously over $\gamma\in\calG$,
\begin{align*}
\sqbrac{\E W_{\calI}^{\rm ideal}(\gamma)^2}^{1/2}
\le{}&
\frac{1}{1.005}
\widehat\SE_{\calI,{\sf EF}}(\gamma)+
C\kappa
\sqrt{
\frac{\mu_1}
{\mu_0(\mu_0+\mu_1)}
}
\brac{
\sqrt{\frac{\log N}{n_*}}
+
N^{-10}}.
\end{align*}
This proves the first inequality in
\eqref{eq:EF-relative-calibration} combined with \eqref{eq:EF-cal-average}. For the second inequality, using the upper side of
\eqref{eq:EF-cal-empirical-quantile-root} gives
\begin{align*}
\widehat\SE_{\calI,{\sf EF}}(\gamma)
\le{}&
1.01
\brac{\E_{\rm boot}W_{\calI}^{\rm plug}(\gamma)^2}^{1/2}+
C\kappa
\sqrt{
\frac{\mu_1\log N}
{\mu_0(\mu_0+\mu_1)n_*}
}.
\end{align*}
By \eqref{eq:EF-cal-relative-hessian-moments} and
\eqref{eq:EF-cal-H-varying},
\begin{align*}
\brac{\E_{\rm boot}W_{\calI}^{\rm plug}(\gamma)^2}^{1/2}
\le{}&
C\brac{\E W_{\calI}^{\rm G}(\gamma)^2}^{1/2}
+
C\kappa
\sqrt{
\frac{\mu_1}
{\mu_0(\mu_0+\mu_1)}
}
N^{-10}.
\end{align*}
Finally, \Cref{lem:row-wise-var-red-completion} and the definition of $\SE_{\calI,{\sf EF}}(\gamma)$ give
\[
\brac{\E W_{\calI}^{\rm G}(\gamma)^2}^{1/2}
\le
C\SE_{\calI,{\sf EF}}(\gamma).
\]
Combining the last three displays yields
\[
\widehat\SE_{\calI,{\sf EF}}(\gamma)
\le
1.01
\left[
C\SE_{\calI,{\sf EF}}(\gamma)
+
C\kappa
\sqrt{
\frac{\mu_1}
{\mu_0(\mu_0+\mu_1)}
}
\sqrt{
\frac{(r+\log N)\log N}{n_*}
}
\right]
\]
simultaneously over $\gamma\in\calG$.

The row-averaging event has probability at least $1-CN^{-12}$%
, and the empirical
bootstrap quantile event has conditional probability at least $1-CN^{-12}$%
 conditional on
the fitted Hessians satisfying \eqref{eq:EF-cal-H-varying}.
Combining these events gives the probability assertion in
\eqref{eq:EF-relative-calibration}.
\end{proof}

\subsection{Proof of \Cref{lem:EF-oracle-baseline-average}}
\label{pf-lem:EF-oracle-baseline-average}
\begin{proof}
The first-order condition for the pooled quadratic problem without factor discrepancy is
\[
\bar\f_{0,i}^{\infty}-\f_{0,i}^{\star}
=-\bigl(\bH_{0,i}^{\star}+\bH_{1,i}^{\star}\bigr)^{-1}
\bigl(\g_{0,i}^{\star}+\g_{1,i}^{\star}\bigr).
\]
By \Cref{prop:JeqH_completion}, the scores have conditional mean zero
and covariance $\bH_{k,i}^{\star}$. Independence of the two views gives
\[
\E\left[
\norm{\bar\f_{0,i}^{\infty}-\f_{0,i}^{\star}}^2
\,\middle|\,
\bF_0^\star,\bF_1^\star,\bB_0^\star,\bB_1^\star
\right]
=\tr\brac{\bigl(\bH_{0,i}^{\star}+\bH_{1,i}^{\star}\bigr)^{-1}}
\le\frac{r}{\mu_0+\mu_1},
\]
where the inequality follows from
$\bH_{k,i}^{\star}\succeq\mu_k\bI_r$.
Average over $i\in\calI$ and apply Markov's inequality.
\end{proof}

\spacingset{1}

\end{document}